\documentclass[11pt,reqno]{amsart}

\usepackage[margin=1in]{geometry}
\usepackage{amsaddr}
\usepackage{amsmath,amssymb,amsthm,mathtools}
\usepackage{booktabs,array,longtable}
\usepackage{xcolor}
\usepackage{tikz}
\usetikzlibrary{arrows.meta,decorations.pathreplacing,positioning,calc}
\usepackage{microtype}
\usepackage[
  colorlinks=true,
  linkcolor=blue!60!black,
  citecolor=blue!60!black,
  urlcolor=blue!60!black,
  breaklinks=true,
  hypertexnames=true,
  bookmarksopen=true,
  bookmarksnumbered=true,
  pdftitle={A Proof of the Symmetric q-Stability Conjecture for Boolean Functions on [1/2, 9]},
  pdfauthor={Adel Javanmard, Vahab Mirrokni, and David P. Woodruff},
]{hyperref}
\usepackage{bookmark}
\usepackage{listings}
\lstdefinestyle{leanspec}{basicstyle=\ttfamily\scriptsize, columns=fullflexible,
  keepspaces=true, breaklines=true, frame=single, framesep=2pt, xleftmargin=2pt,
  xrightmargin=2pt, escapeinside={<@}{@>}, showstringspaces=false,
  aboveskip=4pt, belowskip=4pt}

\newcommand{\LeanRepoLink}{the \href{https://github.com/google-research/symmetric-q-stability-lean}{GitHub repository}}
\newcommand{\BundleLink}{the \href{https://github.com/google-research/symmetric-q-stability-lean}{{GitHub repository}}, release \texttt{v1.0.0}, as the frozen archives \texttt{q9\_audit\_bundle\_\allowbreak v1.0.tar.zst} and \texttt{yu\_gm\_090\_1\_\allowbreak bundle.tar.zst}}

\newcommand{\qnine}[1]{#1}
\newenvironment{qnineenv}{}{}

\newtheorem{theorem}{Theorem}[section]
\newtheorem{proposition}[theorem]{Proposition}
\newtheorem{lemma}[theorem]{Lemma}
\newtheorem{corollary}[theorem]{Corollary}
\newtheorem{conjecture}[theorem]{Conjecture}
\theoremstyle{definition}
\newtheorem{definition}[theorem]{Definition}
\theoremstyle{remark}
\newtheorem{remark}[theorem]{Remark}

\newcommand{\E}{\mathbb{E}}
\newcommand{\Prob}{\mathbb{P}}
\newcommand{\R}{\mathbb{R}}
\newcommand{\Z}{\mathbb{Z}}
\newcommand{\Var}{\operatorname{Var}}
\newcommand{\Inf}{\operatorname{Inf}}
\newcommand{\BSC}{\operatorname{BSC}}
\newcommand{\sh}{\operatorname{sh}}
\newcommand{\erf}{\operatorname{erf}}
\newcommand{\erfc}{\operatorname{erfc}}
\newcommand{\erfcinv}{\operatorname{erfcinv}}
\newcommand{\sgn}{\operatorname{sgn}}
\newcommand{\sinc}{\operatorname{sinc}}
\newcommand{\One}{\mathbf{1}}
\newcommand{\Dcal}{\mathcal{D}}
\newcommand{\Kcal}{\mathcal{K}}
\newcommand{\Scal}{\mathcal{S}}
\newcommand{\Fcal}{\mathcal{F}}
\newcommand{\Gcal}{\mathcal{G}}
\newcommand{\Hcal}{\mathcal{H}}
\newcommand{\Ncal}{\mathcal{N}}
\newcommand{\Ecal}{\mathcal{E}}
\newcommand{\Wcal}{\mathcal{W}}
\newcommand{\Rcal}{\mathcal{R}}
\newcommand{\flip}{\operatorname{flip}}
\newcommand{\fracset}{\operatorname{frac}}
\newcommand{\act}{\operatorname{act}}

\newcommand{\NumSlabs}{37}
\newcommand{\NumAnchors}{50}
\newcommand{\NumLadderAnchors}{31}
\newcommand{\NumMidpointAnchors}{19}
\newcommand{\TotalAnchorBoxesOffline}{476{,}785{,}682}
\newcommand{\TotalAnchorBoxesTierTwo}{476{,}591{,}419}
\newcommand{\TotalSplits}{263{,}006}
\newcommand{\TotalRoots}{13{,}772}
\newcommand{\TotalLeaves}{276{,}778}
\newcommand{\TotalCertLeaves}{256{,}160}
\newcommand{\TotalLorenzLeaves}{245{,}844}
\newcommand{\TotalLowbLeaves}{25{,}717}
\newcommand{\TotalWevenLeaves}{3}
\newcommand{\TotalTiltLeaves}{223{,}091}
\newcommand{\TotalExclLeaves}{20{,}618}
\newcommand{\UniqueBVGroups}{6{,}783}
\newcommand{\UniqueLorenzPrecomp}{102{,}635}
\newcommand{\WorstGap}{-2.628678 \times 10^{-6}}
\newcommand{\WorstRepairedGap}{-2.493697 \times 10^{-4}}

\title[Symmetric $q$-Stability of Boolean Functions on {$[1/2, 9]$}]{%
A Proof of the Symmetric $q$-Stability Conjecture\\
for Boolean Functions \qnine{on $[1/2, 9]$}}

\author[A.~Javanmard, V.~Mirrokni, and D.~P.~Woodruff]{%
Adel Javanmard$^{1,2}$,\quad
Vahab Mirrokni$^{2}$,\quad
David P.~Woodruff$^{2,3}$}
\address{$^{1}$University of Southern California \quad
$^{2}$Google Research\quad
$^{3}$Carnegie Mellon University\\[4pt]
\textnormal{\small\texttt{\char`\{adeljavanmard,mirrokni,woodruffd\char`\}@google.com}}}
\date{\today}

\begin{document}

\begin{abstract}
We prove the symmetric $q$-stability conjecture for Boolean functions at
\qnine{both critical endpoints $q = 1/2$ and $q = 9$} across the entire
correlation range $\rho \in [-1, 1]$, together with the exact characterization
of extremizers. Specifically, for every integer $n \ge 1$, every correlation
$\rho \in [-1, 1]$, and every balanced Boolean function
$g \colon \{-1,1\}^n \to \{0,1\}$ with $\E[g] = 1/2$,
\begin{gather*}
  \E\!\left[\sqrt{T_\rho g} + \sqrt{1 - T_\rho g}\right]
  \;\ge\;
  \sqrt{\frac{1-\rho}{2}} + \sqrt{\frac{1+\rho}{2}}, \\
  \qnine{\E\!\left[(T_\rho g)^9 + (1 - T_\rho g)^9\right]
  \;\le\;
  \left(\frac{1-\rho}{2}\right)^9 + \left(\frac{1+\rho}{2}\right)^9,}
\end{gather*}
where $T_\rho$ denotes the Bonami--Beckner noise operator on the discrete
hypercube $\{-1,1\}^n$. For every interior correlation $0 < |\rho| < 1$,
equality holds \qnine{in the $q = 1/2$ inequality (and likewise in the $q = 9$
inequality)} if and only if $g$ is a dictator or an anti-dictator
($g(x) = \One\{x_i = \pm 1\}$ for some $i \in \{1,\dots,n\}$). At the boundary
correlations, equality holds at $\rho = 0$ for every balanced Boolean function
(with common value $\sqrt{2}$ for $q = 1/2$ \qnine{and $2^{-8}$ for $q = 9$})
and at $|\rho| = 1$ for every Boolean function (with common value $1$ \qnine{in
both cases}). Moreover, \qnine{both inequalities extend} to all balanced
bounded functions $g \colon \{-1,1\}^n \to [0,1]$, with strict inequality on
every non-Boolean input whenever $\rho \ne 0$. \qnine{Combining our two
endpoint theorems at $a = 1/2$ and $b = 9$ via the known $[a, b]$ interval
interpolation property resolves the symmetric $q$-stability
conjecture~\cite[Conjectures~1.4 and~5.16]{Yu2024} across the entire range
$q \in [1/2, 1) \cup (1, 9]$ for all $\rho \in [-1, 1]$, while recovering the
balanced Courtade--Kumar inequality in the $q \to 1$ limit. These two endpoints
are sharp in their respective regimes: odd Majority functions $\mathrm{Maj}_n$
($n \to \infty$) violate dictator optimality for every $0 < q < 1/2$, while at the
upper end the Mossel--O'Donnell correlation distillation problem is formulated
for integer exponents $q$ (previously known up to $q = 5$~\cite{Yu2021}) and
the three-bit majority function $\mathrm{Maj}_3$ violates dictator optimality
at the very next integer $q = 10$~\cite{MosselODonnell2005}, making $q = 9$ the
exact sharp integer ceiling.}
Furthermore, within the general $\Phi$-entropy framework, we consider the general-mean
(unbalanced) counterpart corresponding to order-$1/2$ Tsallis mutual
information, and prove this order-$1/2$ Tsallis mutual information inequality
across the entire high-correlation regime $|\rho| \in [9/10, 1]$.

The proofs of Theorems~\ref{thm:main} and~\ref{thm:bounded_ext} ($q = 1/2$) \qnine{and of Theorem~\ref{thm:main_q9} ($q = 9$), together with the balanced consequences on $[1/2, 9]$ (Corollary~\ref{cor:balanced_consequences}),} including all numerical certificates, are formally verified in Lean~4 with no \texttt{sorry}, no \texttt{native\_decide}, and only Lean's three standard axioms (\LeanRepoLink; Appendix~\ref{app:verification}). \qnine{All $q = 9$ certificates are also independently cross-checked in exact rational arithmetic and \texttt{flint.arb} ball enclosures (zero floating-point casts in certified decisions).}
\end{abstract}

\maketitle

\tableofcontents

\section{Introduction}
\label{sec:intro}

A central theme in discrete harmonic analysis, probability theory, and
information theory is characterizing which Boolean functions on the discrete
hypercube $\{-1,1\}^n$ are most stable---or carry the most information---under
independent coordinatewise noise. Equip $\{-1,1\}^n$ with the uniform
probability measure $\Prob$, with expectation denoted by $\E$. For a correlation
parameter $\rho \in [0, 1]$, set the crossover probability
$d := (1 - \rho)/2 \in [0, 1/2]$. Given $X = (X_1,\dots,X_n)$ uniformly
distributed on $\{-1,1\}^n$, let $Y = (Y_1,\dots,Y_n) \in \{-1,1\}^n$ be formed
by passing each coordinate $X_i$ independently through a memoryless binary
symmetric channel $\BSC(d)$, so that $\Prob(Y_i = X_i \mid X_i) = 1 - d$ and
$\Prob(Y_i = -X_i \mid X_i) = d$. The associated \emph{Bonami--Beckner noise
operator} $T_\rho$ acts on functions $g \colon \{-1,1\}^n \to \R$ by
\begin{equation}\label{eq:Trho_intro}
  (T_\rho g)(x)
  \;:=\;
  \E\bigl[g(Y) \mid X = x\bigr]
  \;=\;
  \sum_{y \in \{-1,1\}^n} (1-d)^{n - d_H(x,y)}\, d^{d_H(x,y)}\, g(y),
\end{equation}
where $d_H(x,y) := |\{i \in \{1,\dots,n\} : x_i \ne y_i\}|$ is the Hamming
distance (with the convention $0^0 := 1$).

For a nonlinear convex (or concave) function $\Phi \colon [0,1] \to \R$, the
\emph{$\Phi$-stability} of a Boolean function
$g \colon \{-1,1\}^n \to \{0,1\}$ is the expectation
$\E[\Phi(T_\rho g)]$~\cite{Yu2021}. When $\Phi(p) = p^2$, Parseval's identity
reduces $\E[(T_\rho g)^2]$ immediately to the weighted Fourier spectrum
$\sum_{S \subseteq \{1,\dots,n\}} \rho^{2|S|} \widehat{g}(S)^2$ (where $\widehat{g}(S)$ are the Walsh--Fourier coefficients defined in Section~\ref{subsec:prelims}), making
dictators ($g(x) = \One\{x_i = 1\}$) and anti-dictators
($g(x) = \One\{x_i = -1\}$) elementary extremizers among all balanced Boolean
functions ($\E[g] = 1/2$). Once $\Phi$ is non-quadratic, however,
$\E[\Phi(T_\rho g)]$ couples Fourier modes of all degrees simultaneously, and
determining whether dictators remain global extremizers becomes notoriously
delicate. Prominent instances of this question include the
\emph{Courtade--Kumar inequality}~\cite{KumarCourtade2013,CourtadeKumar2014}
(originally posed as a conjecture and resolved in full generality in
2026~\cite{CGJLMNW2026,KyTran2026,MahdavifarBeirami2026,kramer2026most}, corresponding to
$\Phi(p) = p\log_2 p + (1-p)\log_2(1-p)$ and maximizing the mutual information
$I(g(X); Y)$), the \emph{Li--M\'edard inequality}~\cite{LiMedard2021,Yu2026}
and its symmetrized counterpart~\cite{BarnesOzgur2020} ($\Phi(p) = p^q$ and
$\Phi(p) = p^q + (1-p)^q$ for $q \in (1, 2)$), higher-order $q$-stability and
non-interactive correlation distillation (NICD) for $q > 2$~\cite{MosselODonnell2005,Yu2021},
and the \emph{Hellinger conjecture}~\cite{ABCJN2017}
($\Phi(p) = -\sqrt{p(1-p)}$).

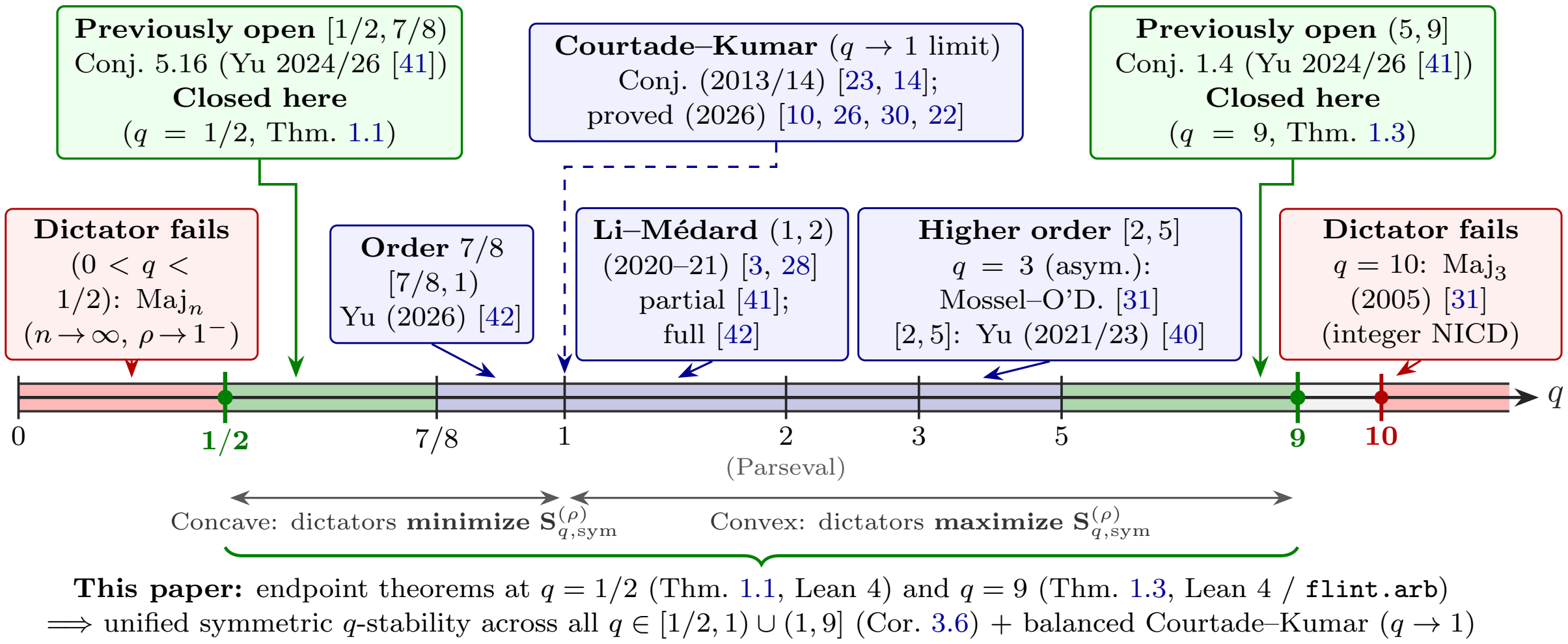
\begin{figure}[t]
\centering
\begin{tikzpicture}[
  x=1cm, y=1cm,
  >=Stealth,
  every node/.style={font=\scriptsize, inner sep=2pt},
  boxnew/.style={draw=green!50!black, fill=green!7, rounded corners=2pt, align=center, line width=0.65pt, inner sep=3pt},
  boxold/.style={draw=blue!55!black, fill=blue!6, rounded corners=2pt, align=center, line width=0.55pt, inner sep=3pt},
  boxfail/.style={draw=red!70!black, fill=red!6, rounded corners=2pt, align=center, line width=0.55pt, inner sep=3pt},
]
  \def\bh{0.14}

  \fill[red!28]           (0.0,-\bh)   rectangle (2.10,\bh);
  \fill[green!50!black!32] (2.10,-\bh)  rectangle (4.25,\bh);
  \fill[blue!55!black!22]  (4.25,-\bh)  rectangle (10.60,\bh);
  \fill[green!50!black!32] (10.60,-\bh) rectangle (13.00,\bh);
  \fill[black!5]          (13.00,-\bh) rectangle (13.85,\bh);
  \fill[red!28]           (13.85,-\bh) rectangle (15.15,\bh);

  \draw[line width=0.7pt, black!80] (0.0,-\bh) -- (15.15,-\bh);
  \draw[line width=0.7pt, black!80] (0.0,\bh)  -- (15.15,\bh);
  \draw[->, line width=0.9pt, black!85] (0.0,0) -- (15.45,0) node[right, font=\small] {$q$};

  \foreach \x in {0.0, 4.25, 5.55, 7.80, 9.15, 10.60} {
    \draw[line width=0.7pt, black!85] (\x,-0.22) -- (\x,0.22);
  }
  \draw[line width=1.2pt, green!50!black] (2.10,-0.26) -- (2.10,0.26);
  \fill[green!50!black] (2.10,0) circle (2.2pt);
  \draw[line width=1.2pt, green!50!black] (13.00,-0.26) -- (13.00,0.26);
  \fill[green!50!black] (13.00,0) circle (2.2pt);
  \draw[line width=1.1pt, red!70!black] (13.85,-0.24) -- (13.85,0.24);
  \fill[red!70!black] (13.85,0) circle (2.0pt);

  \node[below] at (0.0,-0.22)  {$0$};
  \node[below, text=green!45!black] at (2.10,-0.24)  {$\mathbf{1/2}$};
  \node[below] at (4.25,-0.22)  {$7/8$};
  \node[below] at (5.55,-0.22)  {$1$};
  \node[below] at (7.80,-0.22)  {$2$};
  \node[below] at (9.15,-0.22)  {$3$};
  \node[below] at (10.60,-0.22) {$5$};
  \node[below, text=green!45!black] at (13.00,-0.24) {$\mathbf{9}$};
  \node[below, text=red!70!black] at (13.85,-0.22) {$\mathbf{10}$};

  \node[below, font=\tiny, text=black!65] at (7.80,-0.52) {(Parseval)};

  \node[boxfail, text width=2.35cm] (fail_lo) at (1.15, 1.15) {%
    \textbf{Dictator fails}\\($0\!<\!q\!<\!1/2$): $\mathrm{Maj}_n$\\($n\!\to\!\infty$, $\rho\!\to\!1^-$)};
  \draw[->, red!70!black, line width=0.6pt] (fail_lo.south) -- (1.15, 0.20);

  \node[boxold, text width=1.85cm] (yu78) at (4.20, 1.15) {%
    \textbf{Order $7/8$}\\$[7/8, 1)$\\Yu (2026)~\cite{Yu2026}};
  \draw[->, blue!55!black, line width=0.6pt] (yu78.south) -- (4.85, 0.20);

  \node[boxold, text width=2.55cm] (lm) at (7.05, 1.15) {%
    \textbf{Li--M\'edard} $(1, 2)$\\(2020--21)~\cite{BarnesOzgur2020,LiMedard2021}\\partial~\cite{Yu2024}; full~\cite{Yu2026}};
  \draw[->, blue!55!black, line width=0.6pt] (lm.south) -- (6.70, 0.20);

  \node[boxold, text width=3.68cm] (hi_old) at (10.48, 1.15) {%
    \textbf{Higher order} $[2, 5]$\\$q\!=\!3$ (asym.): Mossel--O'D.~\cite{MosselODonnell2005}\\$[2,5]$: Yu (2021/23)~\cite{Yu2021}};
  \draw[->, blue!55!black, line width=0.6pt] (hi_old.south) -- (9.80, 0.20);

  \node[boxfail, text width=2.65cm] (fail_hi) at (14.25, 1.15) {%
    \textbf{Dictator fails}\\$q\!=\!10$: $\mathrm{Maj}_3$ (2005)~\cite{MosselODonnell2005}\\(integer NICD)};
  \draw[->, red!70!black, line width=0.6pt] (fail_hi.south) -- (14.00, 0.22);

  \node[boxnew, text width=3.9cm] (new_lo) at (2.45, 3.20) {%
    \textbf{Previously open} $[1/2, 7/8)$\\
    Conj.~5.16 (Yu 2024/26~\cite{Yu2024})\\
    \textbf{Closed here} ($q = 1/2$, Thm.~\ref{thm:main})};
  \draw[->, green!50!black, line width=0.75pt] (new_lo.south) -- ++(0,-0.25) -| (2.82, 0.20);

  \node[boxold, text width=4.8cm] (ck) at (7.70, 3.20) {%
    \textbf{Courtade--Kumar} ($q \to 1$ limit)\\
    Conj.\ (2013/14)~\cite{KumarCourtade2013,CourtadeKumar2014};\\
    proved (2026)~\cite{CGJLMNW2026,KyTran2026,MahdavifarBeirami2026,kramer2026most}};
  \draw[->, blue!55!black, line width=0.65pt, dashed] (ck.south) -- ++(0,-0.25) -| (5.55, 0.24);

  \node[boxnew, text width=3.9cm] (new_hi) at (12.95, 3.20) {%
    \textbf{Previously open} $(5, 9]$\\
    Conj.~1.4 (Yu 2024/26~\cite{Yu2024})\\
    \textbf{Closed here} ($q = 9$, Thm.~\ref{thm:main_q9})};
  \draw[->, green!50!black, line width=0.75pt] (new_hi.south) -- ++(0,-0.25) -| (12.62, 0.20);

  \draw[<->, line width=0.6pt, black!65] (2.15,-1.02) -- (5.50,-1.02)
    node[midway, below, font=\tiny, text=black!80] {Concave: dictators \textbf{minimize} $\mathbf{S}_{q,\mathrm{sym}}^{(\rho)}$};
  \draw[<->, line width=0.6pt, black!65] (5.60,-1.02) -- (12.95,-1.02)
    node[midway, below, font=\tiny, text=black!80] {Convex: dictators \textbf{maximize} $\mathbf{S}_{q,\mathrm{sym}}^{(\rho)}$};

  \draw[decorate, decoration={brace, amplitude=5pt, mirror}, line width=0.9pt, green!50!black]
    (2.10,-1.52) -- (13.00,-1.52)
    node[midway, below=6pt, align=center, text=black] {%
      \textbf{This paper:} endpoint theorems at $q = 1/2$ (Thm.~\ref{thm:main}, Lean~4) and $q = 9$ (Thm.~\ref{thm:main_q9}, Lean~4 / \texttt{flint.arb})\\
      $\Longrightarrow$ unified symmetric $q$-stability across all $q \in [1/2, 1) \cup (1, 9]$ (Cor.~\ref{cor:balanced_consequences}) + balanced Courtade--Kumar ($q \to 1$)};
\end{tikzpicture}
\caption{\qnine{Landscape of symmetric $q$-stability $\mathbf{S}_{q,\mathrm{sym}}^{(\rho)}(g)$ for balanced Boolean functions across $q > 0$ (axis not to scale). Blue regions denote previously established regimes; green regions highlight the two previously open ranges $[1/2, 7/8)$ and $(5, 9]$ closed by our endpoint theorems at $q = 1/2$ and $q = 9$ together with $[a, b]$ interval interpolation; and red regions indicate sharp counterexamples (asymptotic odd Majority $\mathrm{Maj}_n$ as $\rho \to 1^-$ for every $0 < q < 1/2$, and three-bit majority $\mathrm{Maj}_3$ at $q = 10$~\cite{MosselODonnell2005}). The light-gray non-integer band $(9, 10)$ lies above the sharp integer ceiling $q = 9$ and contains the real threshold $q_* \le 9.862$ where $\mathrm{Maj}_3$ first surpasses dictators. Because the Mossel--O'Donnell NICD problem is formulated for integer $q$ (number of players), $q = 9$ is the exact sharp integer ceiling immediately below the $q = 10$ counterexample, leaving no conjectured gap in Conjectures~1.4 and~5.16 of~\cite{Yu2024}.}}
\label{fig:q_landscape}
\end{figure}

Within the one-parameter family of \emph{symmetric $q$-stabilities}
\begin{equation}\label{eq:sym_q_intro}
  \mathbf{S}_{q,\mathrm{sym}}^{(\rho)}(g)
  \;:=\;
  \E\!\left[(T_\rho g)^q + (1 - T_\rho g)^q\right]
  \qquad (q > 0,\; q \ne 1)
\end{equation}
over balanced Boolean functions $g \colon \{-1,1\}^n \to \{0,1\}$,
\qnine{two critical boundary exponents govern dictator optimality: the lower
threshold $q = 1/2$ and the upper integer threshold $q = 9$.} Intuitively,
more noise-stable Boolean functions produce noisy expectations $T_\rho g$ that
are more concentrated near the endpoints $\{0, 1\}$ (i.e., farther from the
mean $1/2$). Whereas $p \mapsto p^q + (1-p)^q$ is strictly convex on $[0, 1]$
for $q > 1$---so greater concentration near $\{0, 1\}$
increases~\eqref{eq:sym_q_intro} and dictators are candidate maximizers---for
$0 < q < 1$ this map is strictly concave on $[0, 1]$, reversing the extremal
direction so that dictators become the natural candidate \emph{minimizers}
of~\eqref{eq:sym_q_intro} (consistent with the $q \to 1$ derivative limit
$\E[h_2(T_\rho g)]$, where $h_2(p) := -p\log_2 p - (1-p)\log_2(1-p)$ is the binary
Shannon entropy, which dictators minimize in the balanced Courtade--Kumar
inequality). Yet for every $q \in (0, 1/2)$, odd-variable Majority functions
$\mathrm{Maj}_n$ violate dictator optimality for fixed large odd $n$ in the
low-noise regime $d \ll 1/n$ (taking $\rho \to 1^-$, i.e.\ $d \to 0^+$, first
and then $n \to \infty$), because a fraction
$\Theta(n^{-1/2})$ of hypercube vertices lie on the Majority boundary with
sensitivity $(n+1)/2$, producing
$\E[(T_\rho \mathrm{Maj}_n)^q + (1 - T_\rho \mathrm{Maj}_n)^q - 1]
\asymp n^{q - 1/2} d^q \ll d^q$. At the critical lower exponent $q = 1/2$, this
scaling balances precisely ($n^{1/2 - 1/2} = 1$), aligning in the noiseless
limit $\rho \to 1^-$ with the sharp $\ell_{1/2}$-sensitivity isoperimetric
inequality $\E[\sqrt{\mathrm{sens}_g(X)}] \ge 1$ for balanced Boolean functions
$g$ on the hypercube~\cite{BeltranIvanisviliMadrid2026,DIRX2026}, where
$\mathrm{sens}_g(x) := |\{i \in \{1,\dots,n\} : g(x) \ne g(R_i x)\}|$ denotes
the sensitivity of $g$ at $x$ ($R_i x$ negating coordinate $i$). \qnine{At the upper end, in the integer-order $q$-player non-interactive
correlation distillation (NICD) problem, Mossel and
O'Donnell~\cite{MosselODonnell2005} proved dictator optimality for asymmetric
$q = 3$ stability (whereas symmetric $q = 3$ reduces to Parseval's identity) and
observed that it fails at $q = 10$ (where the three-bit majority function
$\mathrm{Maj}_3$ already outperforms dictators), making $q = 9$ the exact sharp
integer ceiling for the Mossel--O'Donnell regime $q \in (2, 9]$;
Yu~\cite{Yu2021} established symmetric $q$-stability up to
$q = 5$, leaving the entire upper conjectured range $q \in (5, 9]$ open.} Motivated by local-optimality and majorization structure,
Yu formulated the \emph{symmetric $q$-stability conjecture} at $q = 1/2$
(Conjecture~5.16 of~\cite{Yu2024}) \qnine{and across $q \in [1, 9]$
(Conjecture~1.4 of~\cite{Yu2024}), positing that dictators and anti-dictators
minimize $\E[\sqrt{T_\rho g} + \sqrt{1 - T_\rho g}]$ and maximize
$\E[(T_\rho g)^q + (1 - T_\rho g)^q]$ for $q \in (1, 9]$ (with $q = 1$
interpreted in the Shannon-entropy limit, and the subrange $q \in (2, 9]$
corresponding to the Mossel--O'Donnell conjecture)} among all balanced Boolean functions
across every dimension $n \ge 1$ and every correlation $\rho \in [0, 1]$.
\qnine{Figure~\ref{fig:q_landscape} summarizes the complete phase diagram of
symmetric $q$-stability across $q > 0$, highlighting the previously known
regimes, the sharp counterexamples, and the two open gaps $[1/2, 7/8)$ and
$(5, 9]$ closed in this paper.}

\qnine{In this paper we resolve both boundary conjectures in full generality
across all correlations $\rho \in [-1, 1]$, together with the exact
characterization of extremizers. We state our main theorems at the lower
critical endpoint $q = 1/2$ (Theorems~\ref{thm:main} and~\ref{thm:bounded_ext})
and at the sharp upper integer endpoint $q = 9$ (Theorem~\ref{thm:main_q9})
immediately below; the unified interval consequence across
$q \in [1/2, 1) \cup (1, 9]$ (Corollary~\ref{cor:balanced_consequences}) is
derived in Section~\ref{sec:formulation}.}

\begin{theorem}[Main Theorem: Symmetric $1/2$-Stability of Balanced Boolean Functions]
\label{thm:main}
Let $n \ge 1$ be an integer, let $\rho \in [0, 1]$, and let
$g \colon \{-1,1\}^n \to \{0,1\}$ be a balanced Boolean function satisfying
$\E[g] = 1/2$. Then
\begin{equation}\label{eq:main_half_stab}
  \E\!\left[\sqrt{T_\rho g} + \sqrt{1 - T_\rho g}\right]
  \;\ge\;
  \sqrt{\frac{1-\rho}{2}} + \sqrt{\frac{1+\rho}{2}}.
\end{equation}
Moreover, the equality cases across $\rho \in [0, 1]$ are characterized as
follows:
\begin{enumerate}
  \item For every interior correlation $\rho \in (0, 1)$, equality holds
        in~\eqref{eq:main_half_stab} if and only if $g$ is a dictator
        ($g(x) = \One\{x_i = 1\}$) or an anti-dictator
        ($g(x) = \One\{x_i = -1\}$) for some $i \in \{1,\dots,n\}$.
  \item For $\rho = 0$, $(T_0 g)(x) \equiv \E[g] = 1/2$, so both sides
        of~\eqref{eq:main_half_stab} equal $\sqrt{2}$ for every balanced
        Boolean function $g$.
  \item For $\rho = 1$, $(T_1 g)(x) = g(x) \in \{0,1\}$, so both sides
        of~\eqref{eq:main_half_stab} equal $1$ for every Boolean function $g$.
\end{enumerate}
\end{theorem}

By antipodal reflection $\rho \mapsto -\rho$ and an extreme-point splitting of
the fixed-balance hypercube polytope $\{g \colon \{-1,1\}^n \to [0,1] : \E[g] = 1/2\}$,
Theorem~\ref{thm:main} extends immediately to all correlations
$\rho \in [-1, 1]$, all dimensions $n \ge 0$ (extending $T_\rho$ to $\rho \in [-1, 1]$ and $n \ge 0$ as in Section~\ref{subsec:prelims}), and all balanced bounded
functions, with strict inequality at every non-Boolean input whenever
$\rho \ne 0$.

\begin{theorem}[Extension to {$\rho \in [-1, 1]$} and Balanced Bounded Functions]
\label{thm:bounded_ext}
Let $n \ge 0$ be an integer, let $\rho \in [-1, 1]$, and let
$g \colon \{-1,1\}^n \to [0,1]$ satisfy $\E[g] = 1/2$. Then
\begin{equation}\label{eq:bounded_half_stab}
  \E\!\left[\sqrt{T_\rho g} + \sqrt{1 - T_\rho g}\right]
  \;\ge\;
  \sqrt{\frac{1-\rho}{2}} + \sqrt{\frac{1+\rho}{2}},
\end{equation}
with equality characterized across all $n \ge 0$ and $\rho \in [-1, 1]$ as
follows:
\begin{enumerate}
  \item For $0 < |\rho| < 1$, equality holds in~\eqref{eq:bounded_half_stab} if
        and only if $n \ge 1$ and $g$ is a dictator or an anti-dictator.
  \item For $|\rho| = 1$, equality holds in~\eqref{eq:bounded_half_stab} if and
        only if $g$ is Boolean ($g(x) \in \{0,1\}$ for all $x \in \{-1,1\}^n$,
        which requires $n \ge 1$ since $\E[g] = 1/2$).
  \item For $\rho = 0$, equality holds in~\eqref{eq:bounded_half_stab} for
        every balanced bounded function $g$.
\end{enumerate}
\end{theorem}

\begin{qnineenv}
At the sharp upper integer endpoint $q = 9$, our companion main theorem
resolves (together with Theorem~\ref{thm:main} on $[1, 2)$) Conjecture~1.4 of~\cite{Yu2024} (and the Mossel--O'Donnell conjecture)
across all correlations $\rho \in [-1, 1]$ and all balanced bounded functions,
with the exact same characterization of extremizers.

\begin{theorem}[Main Theorem: Symmetric $9$-Stability Across {$\rho \in [-1, 1]$} and Balanced Bounded Functions]
\label{thm:main_q9}
Let $n \ge 0$ be an integer, let $\rho \in [-1, 1]$ ($d = (1 - |\rho|)/2$), and
let $g \colon \{-1,1\}^n \to [0,1]$ be a balanced bounded function satisfying
$\E[g] = 1/2$ (in particular, any balanced Boolean function
$g \colon \{-1,1\}^n \to \{0,1\}$ for $n \ge 1$). Then
\begin{equation}\label{eq:main_q9}
  \mathbf{S}_{9,\mathrm{sym}}^{(\rho)}(g)
  \;=\; \E\!\left[(T_\rho g)^9 + (1 - T_\rho g)^9\right]
  \;\le\; d^9 + (1 - d)^9.
\end{equation}
Moreover, the equality cases across all $n \ge 0$ and $\rho \in [-1, 1]$ are
characterized as follows:
\begin{enumerate}
  \item For every interior correlation $0 < |\rho| < 1$, equality holds
        in~\eqref{eq:main_q9} if and only if $n \ge 1$ and $g$ is a dictator
        ($g(x) = \One\{x_i = 1\}$) or an anti-dictator
        ($g(x) = \One\{x_i = -1\}$) for some $i \in \{1,\dots,n\}$; in
        particular, strict inequality holds for every balanced Boolean function
        that is neither a dictator nor an anti-dictator and for every
        non-Boolean balanced bounded function.
  \item For $|\rho| = 1$, equality holds in~\eqref{eq:main_q9} if and only if
        $g$ is Boolean (both sides equal $1$).
  \item For $\rho = 0$, equality holds in~\eqref{eq:main_q9} for every balanced
        bounded function $g$ (both sides equal $2^{-8}$).
\end{enumerate}
\end{theorem}
\end{qnineenv}

Because $q = 1/2$ lies strictly below $q = 1$ \qnine{and $q = 9$ lies at the
sharp integer ceiling above $q = 1$, Theorems~\ref{thm:main}
and~\ref{thm:main_q9} together anchor both ends of} a hierarchy of functional and
information-theoretic inequalities on the hypercube. As detailed in
Section~\ref{sec:formulation}, combining Theorem~\ref{thm:main} at $a = 1/2$
\qnine{with Theorem~\ref{thm:main_q9} at $b = 9$ via} the established $[a, b]$
interval interpolation property for symmetric
$q$-stability~\cite{BarnesOzgur2020,Yu2021,Yu2024} immediately resolves
symmetric $q$-stability across the entire \qnine{range
$q \in [1/2, 1) \cup (1, 9]$} for all $\rho \in [-1, 1]$---recovering the
symmetrized Li--M\'edard inequality~\cite{LiMedard2021,BarnesOzgur2020} on
$(1, 2)$, the balanced Courtade--Kumar inequality in the derivative limit
$q \to 1$, \qnine{and closing the entire previously open higher-order gap
$q \in (5, 9]$ between~\cite{Yu2021} and the $q = 10$ counterexample
of~\cite{MosselODonnell2005}, with strict dictator/anti-dictator uniqueness on
$0 < |\rho| < 1$ (Corollary~\ref{cor:balanced_consequences}).} Furthermore,
within the general $\Phi$-entropy / $\Phi$-mutual information
framework~\cite{ChenNair2024,Yu2021,Yu2024}, we formulate the general-mean
(unbalanced) counterpart corresponding to order-$1/2$ Tsallis mutual
information and prove that binary Shannon entropy $h_2(p)$ is strictly
increasing and strictly convex in $\sqrt{p} + \sqrt{1-p} - 1$
(Lemma~\ref{lem:unbalanced_ck}, proved in Appendix~\ref{app:unbalanced_ck}).
Consequently, dictator optimality for order-$1/2$ Tsallis mutual information
directly implies the unbalanced Courtade--Kumar inequality with strict dictator
uniqueness; combining this with our universal high-correlation profile proves
both the order-$1/2$ Tsallis mutual information inequality and (as a
self-contained $q = 1/2$ corollary) the unbalanced Courtade--Kumar inequality
across $|\rho| \in [9/10, 1]$ (Theorem~\ref{thm:tsallis_high_rho}).

\medskip
\noindent\textbf{Lean~4 formalization \qnine{and computational verification}.}
The \qnine{$q = 1/2$} proof (Theorems~\ref{thm:main} and~\ref{thm:bounded_ext}, Sections~\ref{subsec:sec4_global}--\ref{subsec:sec4_synthesis} and Appendices~\ref{app:global}--\ref{app:high_rho}), including all analytic reductions and numerical certificates, is verified end-to-end in Lean~4 \qnine{(libraries \texttt{QStab} and \texttt{YuHalf}). The $q = 9$ proof (Theorem~\ref{thm:main_q9}, Sections~\ref{subsec:sec4_q9_setup}--\ref{subsec:sec4_q9_synthesis} and Appendices~\ref{app:q9_exterior}--\ref{app:q9_ell}), together with the balanced consequences on $[1/2, 9]$ of Corollary~\ref{cor:balanced_consequences}, is likewise formally verified in Lean~4 (library \texttt{YuQ9}, built on \texttt{QStab} and \texttt{YuHalf}); every component is kernel-checked, and the final assembly is compositional (Appendix~\ref{subsec:verif_q9_lean}). Both formalizations contain no \texttt{sorry} and no \texttt{native\_decide} and depend only on Lean's three standard axioms; Appendix~\ref{app:verification} records their specifications (verbatim), traceability to this manuscript, axiom audits, and mechanization boundaries.} The Lean~4 formalizations and instructions for reproducing the verification are available at \LeanRepoLink. Supplementary materials supporting the computer-assisted parts of the proof \qnine{(the independent exact-rational and \texttt{flint.arb} cross-check bundle \texttt{q9\_audit\_bundle} for $q = 9$ and the standalone \texttt{flint.arb} verifier \texttt{cert\_yu\_gm\_arb.py} for $q = 1/2$)} are available at \BundleLink.

\subsection{Main Contributions}
\label{subsec:contributions}

We summarize our principal contributions:
\begin{itemize}
  \item \textbf{Resolution of the symmetric $1/2$-stability conjecture across all correlations:}
        We prove Theorem~\ref{thm:main} (resolving Conjecture~5.16 of~\cite{Yu2024})
        for every dimension $n \ge 1$ and every correlation $\rho \in [0, 1]$,
        and extend it in Theorem~\ref{thm:bounded_ext} to all $\rho \in [-1, 1]$,
        all $n \ge 0$, and all balanced bounded functions
        $g \colon \{-1,1\}^n \to [0,1]$, with a complete characterization of
        extremizers in every regime.
  \item \qnine{\textbf{Resolution of the symmetric $9$-stability conjecture across all correlations:}
        We prove Theorem~\ref{thm:main_q9} (resolving Conjecture~1.4
        of~\cite{Yu2024} together with Theorem~\ref{thm:main}) for every dimension $n \ge 0$, every correlation
        $\rho \in [-1, 1]$, and all balanced bounded functions
        $g \colon \{-1,1\}^n \to [0,1]$ (with strict dictator/anti-dictator
        uniqueness for $0 < |\rho| < 1$), closing the entire previously open
        interval $q \in (5, 9]$ between~\cite{Yu2021} and the three-bit
        majority ($\mathrm{Maj}_3$) counterexample at
        $q = 10$~\cite{MosselODonnell2005}.}
  \item \textbf{Universal geometric-mean Gaussian-isoperimetric inequality and singular semigroup bounds (of independent interest):}
        En route to Theorem~\ref{thm:main}, we establish several standalone
        functional inequalities for Boolean functions of \emph{arbitrary} bias
        $\E[g] \in [0, 1]$ that are of independent interest: (i)~a universal
        high-correlation geometric-mean inductive bound
        $\sqrt{y(g)\,z(g)} \ge S(\E[g])$ on $\rho \in [9/10, 1)$ for monotone
        Boolean functions (Theorem~\ref{thm:gm_inductive}, with dual normalized
        functionals $y(g), z(g)$ defined in Section~\ref{subsec:outline}),
        where $S$ matches the normalized Gaussian isoperimetric profile
        identically on $[1/4, 3/4]$ and its AM--GM consequence extends by
        monotone rearrangement to all Boolean functions, directly implying
        general-mean order-$1/2$ Tsallis mutual information and unbalanced
        Courtade--Kumar bounds; (ii)~a desingularized Dirichlet-energy edge
        comparison along the Bonami--Beckner semigroup
        (Lemma~\ref{lem:flow_F_conc}) overcoming the singular boundary
        curvature of $\sqrt{p} + \sqrt{1-p}$; and (iii)~an explicit analytic
        minimal-influence bound for all monotone Boolean functions depending on
        at least four coordinates via a four-coordinate Rademacher test
        (Lemma~\ref{lem:b4_analytic}).
  \item \qnine{\textbf{Closed-form elliptic-cone two-point subsolution and quantitative Khintchine and spectral inequalities (of independent interest):}
        En route to Theorem~\ref{thm:main_q9}, we derive standalone
        dimension-free inequalities in discrete isoperimetry and Fourier
        analysis of independent interest: (i)~a closed-form \emph{elliptic-cone
        two-point Gaussian subsolution} $\widetilde{\Phi}_r$ (defined in
        Section~\ref{subsec:sec4_q9_ell}) globally certified
        on $[0, 1]^4$ across $\NumAnchors{}$ correlation anchors
        (Proposition~\ref{prop:q9_lorenz}, Lemmas~\ref{lem:q9_ell_hess}--\ref{lem:q9_sheppard_borell}),
        which tensorizes across all dimensions $n$ to yield sharp Lorenz tail
        bounds for $T_\rho g$ strengthening the discrete Sheppard--Borell
        Gaussian noise-stability bound on Boolean sections; and (ii)~a suite of sharp quantitative
        Rademacher and Boolean spectral inequalities, including a third-order
        Stein-kernel Khintchine refinement (Lemma~\ref{lem:q9_refined_stein}),
        Gaussian-smoothed Fourier--Khintchine and $S_4$-Lagrange Neyman--Pearson
        fourth-moment lower bounds (Theorems~\ref{thm:q9_fk}
        and~\ref{thm:q9_s4_lagrange}), a cosine-lattice fourth-moment bound
        (Proposition~\ref{prop:q9_cos2pi}), an exact even-degree spectral cap
        for mean-zero ternary sections of balanced monotone functions
        (Theorem~\ref{thm:q9_weven}), and
        quantitative low-$\beta$ (small maximal degree-$1$ coefficient $\beta$) Gaussian-chaos inequalities
        (Proposition~\ref{prop:q9_lowb}).}
  \item \textbf{Unified \qnine{$[1/2, 9]$} symmetric $q$-stability and general-mean Tsallis / Courtade--Kumar bounds:}
        Combining Theorem~\ref{thm:main} \qnine{($a = 1/2$) and
        Theorem~\ref{thm:main_q9} ($b = 9$)} with the known $[a, b]$ interval
        interpolation property resolves balanced symmetric $q$-stability across
        \qnine{the entire sharp range $q \in [1/2, 1) \cup (1, 9]$} and recovers
        both the symmetrized Li--M\'edard inequality on $(1, 2)$ and the
        balanced Courtade--Kumar inequality across $[-1, 1]$ (with an
        alternative direct Jensen proof for the latter). For arbitrary bias, we
        prove that $h_2(p)$ is strictly increasing and strictly convex in
        $\sqrt{p} + \sqrt{1-p} - 1$ (Lemma~\ref{lem:unbalanced_ck}), show that
        dictator optimality for order-$1/2$ Tsallis mutual information directly
        implies the unbalanced Courtade--Kumar inequality, and establish both
        unconditionally across $|\rho| \in [9/10, 1]$
        (Theorem~\ref{thm:tsallis_high_rho}).
  \item \textbf{Formal verification in Lean~4 and multi-tier certified interval arithmetic \qnine{($q = 1/2$ and $q = 9$)}:}
        The entire \qnine{$q = 1/2$} proof (Theorems~\ref{thm:main} and~\ref{thm:bounded_ext})
        across the full correlation range
        $\rho \in [-1, 1]$---spanning all global reductions, all four
        correlation regimes, and every finite rational and interval
        certificate---has been formally verified from first principles in
        Lean~4 (\texttt{v4.33.1} with Mathlib) across $837$ source files with
        zero \texttt{sorry}s and zero \texttt{native\_decide}s (with the
        high-correlation certificates independently cross-checked by a standalone
        $96$-bit \texttt{flint.arb} verifier). \qnine{The $q = 9$ proof
        (Theorem~\ref{thm:main_q9}) and the balanced consequences on $[1/2, 9]$
        (Corollary~\ref{cor:balanced_consequences}) are formally verified in the
        Lean~4 library \texttt{YuQ9} (same toolchain and Mathlib revision), whose
        kernel re-checks every exterior reduction and analytic engine, all
        \TotalLeaves{} leaves of the \NumSlabs{}-slab interior cover, and the
        four-dimensional elliptic-cone certificates, again with zero
        \texttt{sorry}s, zero \texttt{native\_decide}s, and only the three
        standard axioms (Appendix~\ref{subsec:verif_q9_lean}). In addition,
        every numerical certificate in the $q = 9$ proof is independently
        cross-checked by the standalone computational bundle
        \texttt{q9\_audit\_bundle} strictly in exact rational/integer arithmetic
        and \texttt{flint.arb} ball enclosures (zero floating-point casts in
        certified decisions), passing full Tier-1 adversarial audits, $100\%$
        $9$-host 3D interior replay ($\TotalLeaves{}/\TotalLeaves{}$ leaves), and
        $100\%$ $9$-host 4D anchor re-certification ($\NumAnchors{}/\NumAnchors{}$
        anchors, $\TotalAnchorBoxesTierTwo{}$ boxes).}
\end{itemize}

\subsection{Outline of the Proof\texorpdfstring{\qnine{s}}{s}}
\label{subsec:outline}

\leavevmode\par\medskip
\noindent\textbf{\qnine{Part I: Outline of the $q = 1/2$ proof (Sections~\ref{subsec:sec4_global}--\ref{subsec:sec4_synthesis}, Appendices~\ref{app:global}--\ref{app:high_rho}).}}

\smallskip
\noindent At the critical exponent $q = 1/2$, no single analytical technique suffices
across the entire correlation interval $\rho \in (0, 1)$ because the governing
obstruction changes fundamentally with the noise level. Near $\rho = 0$ (high noise), the noisy values $(T_\rho g)(x) \in [0, 1]$
concentrate near $1/2$, where the scalar function
$\varphi_{1/2}(p) := \sqrt{p} + \sqrt{1-p}$ ($p \in [0, 1]$) is smooth and
$\E[\varphi_{1/2}(T_\rho g)]$ is governed by low-degree Fourier moments. Near the
noiseless boundary $\rho \to 1^-$ (small crossover probability
$d = (1 - \rho)/2 \to 0^+$), by contrast, $(T_\rho g)(x)$ approaches the
singular endpoints $\{0, 1\}$ where the second derivative
$\varphi_{1/2}''(p) = -\frac{1}{4}\bigl(p^{-3/2} + (1-p)^{-3/2}\bigr)$ blows up, the
dictator excess over $1$ scales as
$\sqrt{d} + \sqrt{1-d} - 1 = \sqrt{d} + O(d) = \Theta(\sqrt{1-\rho})$, and
Majority functions match this $\Theta(\sqrt{d})$ scaling up to a constant
factor, requiring an inductive argument calibrated to the exact Gaussian
isoperimetric geometry near balance ($\E[g] = 1/2$). Between these two extremes lies
an intermediate noise zone where low-$\rho$ moment expansions lose positivity
while fixed boundary-layer asymptotics near $\rho = 1$ are not yet sharp.

\medskip
\noindent\textbf{Global reductions (Section~\ref{subsec:sec4_global}, Appendix~\ref{app:global}).}
Our proof begins with three reductions shared across all regimes.
\begin{enumerate}
  \item \emph{Signed reformulation, boundary cases, and convex-hull lifting.}
        Passing between a $\{0,1\}$-valued function $g$ and its signed
        counterpart $f := 2g - 1 \colon \{-1,1\}^n \to \{-1, 1\}$ (which is
        balanced when $\E[f] = 0$) identifies
        $\sqrt{T_\rho g} + \sqrt{1 - T_\rho g}$ with $D(T_\rho f)$, where
        \[
          D(t) \;:=\; \sqrt{\frac{1+t}{2}} + \sqrt{\frac{1-t}{2}}
               \;=\; \sqrt{1 + \sqrt{1 - t^2}}
               \qquad (t \in [-1, 1])
        \]
        is even and strictly concave on $[-1, 1]$ (Lemma~\ref{lem:D_basic}).
        The target inequality~\eqref{eq:main_half_stab} is thus equivalent to
        nonnegativity of the \emph{half-order stability deficit}
        $\Delta_\rho(f) := \E[D(T_\rho f)] - D(|\rho|)$. Direct verification
        handles the degenerate endpoints $n = 0$, $\rho = 0$, and $|\rho| = 1$,
        while antipodal sign reflection $x \mapsto -x$ gives
        $\Delta_{-\rho}(f) = \Delta_\rho(f)$, reducing $\rho \in [-1, 1]$ to
        $\rho \in (0, 1)$ (Proposition~\ref{prop:boundary_regimes}). Moreover,
        because $D$ is strictly concave and $T_\rho$ is injective for
        $\rho \ne 0$, splitting any non-Boolean balanced bounded function at a
        pair of fractional vertices lifts any Boolean inequality
        $\Delta_\rho(h) \ge 0$ to all balanced bounded functions
        $f \colon \{-1,1\}^n \to [-1, 1]$, strictly so on non-Boolean inputs
        when $\rho \ne 0$ (Lemma~\ref{lem:hull}).
  \item \emph{Monotone rearrangement with strict equality tracking.}
        Applying sequential coordinate polarization---replacing $g$ along each
        coordinate $i = 1, \dots, n$ by the unique function that is
        nondecreasing in $x_i$ on each edge while keeping the same edge
        sum---preserves $\E[g]$ and cannot increase $\E[D(T_\rho f)]$. Because
        $D$ is strictly concave and the transition kernel of $T_\rho$ is
        strictly positive for $\rho \in (0, 1)$, equality persists across this
        rearrangement if and only if $g$ differs from its monotone output solely
        by negating a subset of coordinates (Lemma~\ref{lem:compression}). It
        therefore suffices to establish $\Delta_\rho(f) \ge 0$ (with equality
        only for dictators) on \emph{monotone} balanced Boolean functions.
  \item \emph{Analytic four-variable minimal-influence bound.}
        Our dimension-induction proofs in the moderate-to-high and
        high-correlation regimes slice a monotone Boolean function $g$ along a
        coordinate $i$ of smallest positive \emph{influence}
        $\Inf_i(g) := \Prob(g(X) \ne g(R_i X))$ (where $R_i X$
        flips the $i$-th bit of $X$). Whenever $g$ depends on at least four
        coordinates, testing $g$ against the sum of four active coordinates
        yields an explicit, purely analytic piecewise-linear upper bound on its
        minimal positive influence as a function of $\E[g]$
        (Lemma~\ref{lem:b4_analytic}, bounded by $3/8$ at balance and vanishing
        linearly as $\E[g] \to 0$ or $1$). This guarantees that the inductive
        coordinate slice never produces an excessively large jump in the subcube
        means, while base cases depending on at most three variables are handled
        directly.
\end{enumerate}

\medskip
\noindent\textbf{Four-regime decomposition, explicit overlaps, and acyclic dependency structure.}
Define the exact threshold constants
$r_* := 11139/10000 = 1.1139$ and
$R_* := \sqrt{1 - (r_*^2 - 1)^2} \approx 0.97058$.
We cover the open correlation interval $(0, 1)$ by four overlapping subintervals:
\begin{equation}\label{eq:outline_cover}
  (0, 1)
  \;=\;
  \underbrace{\left(0,\, \frac{1}{4}\right]}_{\text{Regime~I (Sec.~\ref{subsec:sec4_low})}}
  \;\cup\;
  \underbrace{\left[\frac{1}{4},\, \frac{27}{50}\right]}_{\text{Regime~II (Sec.~\ref{subsec:sec4_cont})}}
  \;\cup\;
  \underbrace{\left[\frac{13}{25},\, R_*\right]}_{\text{Regime~III (Sec.~\ref{subsec:sec4_mid})}}
  \;\cup\;
  \underbrace{\left[\frac{9}{10},\, 1\right)}_{\text{Regime~IV (Sec.~\ref{subsec:sec4_high})}}.
\end{equation}
Consecutive intervals meet or overlap with explicit room to spare:
\begin{itemize}
  \item Regimes~I and~II meet at $\rho = 1/4 = 0.25$;
  \item Regimes~II and~III overlap on $[13/25,\, 27/50] = [0.52,\, 0.54]$;
  \item Regimes~III and~IV overlap on $[9/10,\, R_*] \approx [0.90,\, 0.97058]$.
        (In particular, since Regime~IV covers $[9/10, 1)$, only the subrange
        $[13/25, 9/10]$ of Regime~III is logically needed to close $(0, 1)$,
        while retaining all of $[13/25, R_*]$ provides an independent double
        proof across $[9/10, R_*]$.)
\end{itemize}
Crucially, the logical dependency graph among the four regimes is strictly
acyclic (zero circularity):
\begin{align*}
  \text{Global Reductions (Sec.~\ref{subsec:sec4_global})}
  &\;\longrightarrow\;
  \bigl\{\text{Regime~I},\; \text{Regime~III},\; \text{Regime~IV}\bigr\}, \\
  \text{Regime~III (at $\rho_0 = 27/50$)}
  &\;\longrightarrow\;
  \text{Regime~II}.
\end{align*}
Specifically, Regimes~I (Theorem~\ref{thm:low_rho}), III
(Theorem~\ref{thm:mid_rho}), and~IV (Theorem~\ref{thm:high_rho}) rely solely on
the global reductions of Section~\ref{subsec:sec4_global} and are mutually
independent. Regime~II (Theorem~\ref{thm:flow}) proves unconditionally on
$[1/4, 27/50]$ that the deficit $\Delta_\rho(f)$ of a non-dictator cannot cross
zero as $\rho$ decreases, and then initializes this downward continuation from
the single starting point (or \emph{anchor}) $\rho_0 = 27/50 = 0.54 \in [13/25, R_*]$
already certified by Regime~III (Corollary~\ref{cor:start_27_50}). Below we
sketch the core ideas and obstacles of each regime in this logical order
(Section~\ref{sec:proof_main} presents the technical details in increasing order
of $\rho$ and assembles the full proof in Section~\ref{subsec:sec4_synthesis}).

\begin{enumerate}
  \item \textbf{Regime~I: Low correlations $\rho \in (0, 1/4]$ (Section~\ref{subsec:sec4_low}, Theorem~\ref{thm:low_rho}).}
        Write $u := T_\rho f$ for a monotone balanced signed Boolean function
        $f = 2g - 1$, and expand $1 - D(u)/\sqrt{2} = \sum_{k=1}^\infty c_k u^{2k}$
        with positive Taylor coefficients $c_k > 0$ (Lemma~\ref{lem:bonami}).
        By Parseval's identity, any balanced non-dictator $f$ has strictly less
        than full degree-$1$ Fourier weight
        $W := \sum_{i=1}^n \widehat{f}(\{i\})^2 < 1$ (where
        $\widehat{f}(\{i\}) = \E[f(X)X_i]$), leaving positive weight
        $1 - W > 0$ on degrees $k \ge 2$. Because $T_\rho$ attenuates each
        degree-$k$ Fourier mode by $\rho^k$, this higher-degree weight is
        damped by at least $\rho^4$ rather than $\rho^2$, reducing the leading
        second moment $\E[u^2]$ relative to a dictator by at least
        $\rho^2(1 - \rho^2)(1 - W)$ and thereby favoring the desired lower
        bound on $\E[D(u)]$. The central obstacle is that higher even moments
        $\E[u^{2k}]$ ($k \ge 2$) enter $D(u)$ with negative signs and could
        overwhelm this quadratic gain if $u$ had heavy tails. We split according
        to the largest degree-$1$ Fourier coefficient
        $a := \max_i |\widehat{f}(\{i\})| \in [0, 1]$:
        \begin{itemize}
          \item In the \emph{bulk regime} ($a \le 9/10$), where no single
                coordinate dominates, we bound the fourth and sixth moments
                using $L^4$ and $L^6$ Bonami hypercontractivity
                (Lemma~\ref{lem:bonami}) together with exact moment bounds for
                sums of independent Rademacher variables, an FKN-type lower
                bound on $1 - W$, and a Hermite polynomial upper bound
                $|Z| \le \mathcal{H}_5(Z^2)$ of degree~$5$ in $Z^2$ on the
                normalized linear part $Z := W^{-1/2}\sum_{i=1}^n \widehat{f}(\{i\}) X_i$
                that forces $W$ uniformly away from $1$ when all
                individual influences are small (Lemma~\ref{lem:low_fourier} and
                Proposition~\ref{prop:low_bulk_neardict}).
          \item In the complementary \emph{near-dictator regime}
                ($a \in [9/10, 1)$), where $f$ is close to a single coordinate
                and hypercontractive series bounds become too coarse as
                $a \to 1^-$, we instead replace $D(u) = \omega(u^2)$ by a global
                quadratic lower bound in $u^2$ centered at $\E[u^2]$ and control
                the resulting variance $\Var(u^2)$ analytically all the way up to
                $a \to 1^-$ (Proposition~\ref{prop:low_bulk_neardict}).
        \end{itemize}

  \item \textbf{Regime~III: Moderate-to-high correlations $\rho \in [13/25, R_*]$ (Section~\ref{subsec:sec4_mid}, Theorem~\ref{thm:mid_rho}).}
        Here we induct on the hypercube dimension $n$ by restricting a monotone
        Boolean function $g$ along its coordinate $i$ of smallest positive
        influence into two $(n-1)$-dimensional subcubes $g_0 \le g_1$, whose
        means $c_0 = c - x/2$ and $c_1 = c + x/2$ lie symmetrically on either
        side of $c := \E[g]$ at separation $c_1 - c_0 = x := \Inf_i(g)$. Because $T_\rho g$ averages $T_\rho g_0$
        and $T_\rho g_1$ with weights $(1-d, d)$ on one half of the cube and
        $(d, 1-d)$ on the other, the inductive aim is to lower-bound the
        normalized stability functional by a chosen concave function of the
        mean $c$---referred to as a \emph{profile}---that equals $1$ at
        $c = 1/2$.

        A key obstacle is that inducting directly on the symmetric excess
        $s_1(p) := \sqrt{p} + \sqrt{1-p} - 1$ fails at intermediate
        correlations: because $s_1(p) = s_1(1-p)$ treats sparse functions
        ($c < 1/2$) and dense functions ($c > 1/2$) identically, the concavity
        gain from averaging the two unequal subcubes $T_\rho g_0$ and
        $T_\rho g_1$ cannot absorb the curvature loss across the profile. We
        resolve this by splitting $2s_1(p) = G_{\mathrm{mid}}(p) + G_{\mathrm{mid}}(1-p)$
        using an \emph{asymmetric kernel} $G_{\mathrm{mid}}$---smooth on $(0, 1)$
        and continuous on $[0, 1]$---that breaks
        symmetry across $p = 1/2$ while vanishing at $\{0, 1\}$
        (Lemma~\ref{lem:mid_scalar_conds}). Partitioning $[13/25, R_*]$ into
        $10$ contiguous subintervals (\emph{cells}) and assigning each cell a
        tailored degree-$14$ polynomial profile in the signed mean $2\E[g] - 1$,
        a pointwise two-point concavity inequality combined with
        Cauchy--Schwarz aggregation across subcube fibers propagates the
        one-sided inductive lower bound on $\E[G_{\mathrm{mid}}(T_\rho g)]$
        across all dimensions $n$ (Proposition~\ref{prop:mid_inductive}). At
        balance ($\E[g] = 1/2$), averaging this one-sided bound for a monotone
        function $g$ and its \emph{monotone dual} $g^*(x) := 1 - g(-x)$ cancels
        the asymmetry and yields Theorem~\ref{thm:mid_rho}. In particular,
        Regime~III is proved completely independently and supplies the
        continuation anchor at $\rho_0 = 27/50$ (Corollary~\ref{cor:start_27_50}).

  \item \textbf{Regime~II: Semigroup continuation across $\rho \in [1/4, 27/50]$ (Section~\ref{subsec:sec4_cont}, Theorem~\ref{thm:flow}).}
        To bridge the gap between $\rho = 1/4$ and $\rho = 13/25$ without
        delicate intermediate moment bounds or high-degree profile fits, we
        propagate positivity of $\Delta_\rho(f) = \E[D(T_\rho f)] - D(\rho)$
        \emph{downward} in $\rho$ along the continuous noise semigroup
        $\{T_\rho\}$, starting from the anchor $\rho_0 = 27/50$ proved in
        Regime~III (Corollary~\ref{cor:start_27_50}). Differentiating
        $\Delta_\rho(f)$ with respect to $\rho$ via the Ornstein--Uhlenbeck
        generator expresses $-\rho \frac{d}{d\rho}\Delta_\rho(f)$ as the
        difference between a weighted Dirichlet energy of $T_\rho f$ (summing
        nonlinear increments across hypercube edges) and the corresponding
        dictator energy (Lemma~\ref{lem:flow_F_conc}). If a non-dictator $f$
        ever violated or tied dictator stability on $[1/4, 27/50)$, then at its
        largest crossing point $\rho \in [1/4, 27/50)$ we would simultaneously
        have $\Delta_\rho(f) = 0$ and $\frac{d}{d\rho}\Delta_\rho(f) \ge 0$,
        forcing its weighted Dirichlet energy to be at most that of a dictator.

        The technical obstacle is that $-D''(t)$ blows up as $|t| \to 1$,
        making direct edge-by-edge comparisons unstable. We desingularize the
        energy by introducing a smooth, strictly increasing \emph{calibration
        map} $F$ (defined via $F(t) = \int_0^t \sqrt{-D''(z)}\,dz$) whose convexity
        properties yield a clean hyperbolic-cosine edge inequality comparing
        every hypercube edge to a centered dictator edge
        (Lemma~\ref{lem:flow_F_conc}). Pairing this edge comparison with a
        variance decomposition and a level-$1$ spectral spread estimate on
        $F(T_\rho f)$ across a $98$-cell partition of $[1/4, 27/50]$ shows that
        no non-dictator can satisfy the crossing condition
        (Lemma~\ref{lem:flow_cert}), preventing $\Delta_\rho(f)$ from ever
        reaching zero on $[1/4, 27/50]$.

  \item \textbf{Regime~IV: High-correlation boundary layer $\rho \in [9/10, 1)$ (Section~\ref{subsec:sec4_high}, Theorem~\ref{thm:high_rho}).}
        Write $b(p) := 2(\sqrt{p} + \sqrt{1-p} - 1)$ for twice the symmetric
        excess, with dictator value $b(d)$ at crossover probability
        $d = (1 - \rho)/2 \in (0, 0.05]$. Two obstructions arise
        simultaneously in the singular limit $d \to 0^+$: first, no family of
        bounded-degree polynomial profiles can match both the linear boundary
        slope near $c \in \{0, 1\}$ and the sharp Gaussian isoperimetric
        curvature at $c = 1/2$ uniformly as $d \to 0^+$; second, for any
        asymmetric kernel $G$ satisfying $G(p) + G(1-p) = 2b(p)$, the one-sided
        normalized expectation $y(g) := \E[G(T_\rho g)]/b(d)$ has asymmetric
        limits on sparse versus dense monotone functions as $d \to 0^+$, so no
        single symmetric profile can lower-bound $y(g)$ alone down to $d = 0$.

        We overcome both obstructions at once by pairing $g$ with its monotone
        dual $g^*(x) = 1 - g(-x)$, setting $z(g) := y(g^*) = \E[G(1 - T_\rho g)]/b(d)$,
        and inducting on their \emph{geometric mean}:
        \[
          \sqrt{y(g)\, z(g)} \;\ge\; S\bigl(\E[g]\bigr)
        \]
        (Theorem~\ref{thm:gm_inductive}), using a single $d$-independent
        rational-algebraic asymmetric kernel $G$ (Proposition~\ref{prop:check0})
        and a single universal closed-form $C^{1,1}$ symmetric profile $S(c)$
        (Lemma~\ref{lem:S_props}). By the arithmetic-mean--geometric-mean
        (AM--GM) inequality,
        $\E[b(T_\rho g)]/b(d) = \frac{1}{2}(y(g) + z(g)) \ge \sqrt{y(g)\,z(g)} \ge S(\E[g])$,
        which recovers Theorem~\ref{thm:high_rho} at balance ($S(1/2) = 1$) and
        simultaneously yields the general-mean order-$1/2$ Tsallis mutual
        information inequality (Theorem~\ref{thm:tsallis_high_rho}) for
        arbitrary $\E[g] \in [0, 1]$. By construction, $S(c)$ coincides
        identically with the normalized Gaussian isoperimetric profile
        $Y(c) := \sqrt{2\pi}\,\Phi'(\Phi^{-1}(c))$ on $[1/4, 3/4]$ (where $\Phi$
        denotes the standard Gaussian cumulative distribution function (CDF),
        matching the exact curvature needed to defeat Majority functions near
        $c = 1/2$) and splices smoothly onto a linear ray near $c \in \{0, 1\}$.
        Partitioning $d \in (0, 0.05]$ into $19$ exact rational intervals
        (\emph{bands}), a pointwise two-point inequality
        (Theorem~\ref{thm:lemma34}) together with Cauchy--Schwarz minimax
        duality (Lemma~\ref{lem:cs_reduction}) reduces the entire
        $n$-dimensional induction step to a two-dimensional inequality in the
        mean $c = \E[g]$ and minimal influence $x = \Inf_i(g)$
        (Proposition~\ref{prop:checks134}). Because the
        global curvature product $\sup_c (-S''(c)S(c)/8)$ lies strictly below the
        two-point constant on every band, the small-influence and tiny-mean
        regions close purely analytically, reducing the remaining bulk domain to
        a compact two-dimensional interval-arithmetic check verified inside
        Lean's kernel.
\end{enumerate}

\begin{qnineenv}
\bigskip
\noindent\textbf{Part II: Outline of the $q = 9$ proof (Sections~\ref{subsec:sec4_q9_setup}--\ref{subsec:sec4_q9_synthesis}, Appendices~\ref{app:q9_exterior}--\ref{app:q9_ell}).}

\smallskip
\noindent For the upper critical exponent $q = 9$, writing $f = 2g - 1 \colon \{-1,1\}^n \to \{-1,1\}$
for the signed representation and rescaling
$D_9(t) := \bigl(\frac{1+t}{2}\bigr)^9 + \bigl(\frac{1-t}{2}\bigr)^9$ converts
the target inequality into $\E[F_9(T_\rho f)] \le F_9(|\rho|)$, where
\[
  F_9(t) \;:=\; 2^8 D_9(t) - 1 \;=\; 36 t^2 + 126 t^4 + 84 t^6 + 9 t^8
\]
is an even, strictly convex degree-$8$ polynomial. Because $F_9$ is even and
strictly convex on $[-1, 1]$, the exact same global reductions established for
$q = 1/2$ (Section~\ref{subsec:sec4_global})---antipodal reflection
$\rho \mapsto -\rho$, balanced polytope lifting to $[-1, 1]$-valued functions,
and sequential monotone rearrangement with strict equality tracking---reduce
Theorem~\ref{thm:main_q9} to proving the strict inequality
$\E[F_9(T_\rho f)] < F_9(\rho)$ for every balanced, monotone, non-dictator
Boolean function $f \colon \{-1,1\}^n \to \{-1,1\}$ and every $\rho \in (0, 1)$
(Lemma~\ref{lem:q9_reductions}).

The central analytical difficulty at $q = 9$ is that it sits at the exact
sharp integer ceiling immediately below the Mossel--O'Donnell counterexample at
$q = 10$, where the three-bit majority function $\mathrm{Maj}_3$ already
strictly outperforms dictators~\cite{MosselODonnell2005}. Unlike the singular endpoint behavior at $q = 1/2$, here
$F_9$ is smooth everywhere, but the dictator margin becomes razor-thin across
intermediate correlations ($\rho \in [0.45, 0.80]$), where functions with
moderate-to-small maximal influence behave like discrete Majority functions or
Gaussian halfspaces. To isolate and defeat these near-extremizers directly, we
organize the proof around a coordinate section decomposition and a non-circular
split into five exterior regimes and a compact three-dimensional interior
domain.

\begin{enumerate}
  \item \textbf{Coordinate section decomposition and domain reduction (Section~\ref{subsec:sec4_q9_setup}).}
        Relabeling coordinates so that $x_1$ carries the largest degree-$1$
        Fourier coefficient $\beta := \widehat{f}(\{1\}) = \max_i \widehat{f}(\{i\}) \in [0, 1]$
        (so the Hamming distance from $f$ to the nearest signed dictator is
        $\delta_{\mathrm{dict}}(f) = (1 - \beta)/2$), we split $f$ along $x_1$
        into two functions of the remaining $n - 1$ coordinates
        $z = (x_2, \dots, x_n)$: a ternary section
        $f_0 \colon \{-1,1\}^{n-1} \to \{-1, 0, +1\}$ with $\E[f_0] = 0$ and a
        Boolean indicator $f_1 \colon \{-1,1\}^{n-1} \to \{0, 1\}$ with
        $\E[f_1] = \beta$, defined by
        $f_0(z) := \frac{f(+1, z) + f(-1, z)}{2}$ and
        $f_1(z) := \frac{f(+1, z) - f(-1, z)}{2}$, so that
        $f(x_1, z) = f_0(z) + x_1 f_1(z)$ with $f_0 f_1 = 0$ and
        $f_0^2 + f_1 = f_0^2 + f_1^2 = 1$ (using $f(+1, z) \ge f(-1, z)$ by
        monotonicity). Letting
        $v := \sum_{i=2}^n \widehat{f}(\{i\})^2$ denote the remaining degree-$1$
        Fourier weight, the total level-$1$ Fourier weight is
        $W_1(f) = \beta^2 + v$ and Parseval's identity on $f_0$ imposes the
        budget $\beta + v \le 1$. Averaging over $x_1 = \pm 1$ expresses the
        objective purely in terms of the two smoothed section variables
        $\bar{a} := T_\rho f_0$ and $\bar{b} := T_\rho f_1$, while symmetry
        allows us to fold the joint law onto the half-space where the linear
        part $L_0(z) := \sum_{i=2}^n \widehat{f}(\{i\}) z_i$ is nonnegative.

  \item \textbf{Five self-contained exterior regimes (Section~\ref{subsec:sec4_q9_exterior}, Propositions~\ref{prop:q9_claim1}--\ref{prop:q9_claim5}).}
        Five analytical and low-dimensional reductions (proved in
        Appendix~\ref{app:q9_exterior}) dispose of all parameters outside the
        compact three-dimensional interior box
        $(\rho, \beta, v) \in [3/20, 15/16] \times [0, 15/16] \times [0, 29/32]$
        with $W_1(f) \in [2/5, 29/32]$:
        \begin{itemize}
          \item \emph{Structural level-$1$ cap (Claim~1):} Whenever
                $\delta_{\mathrm{dict}}(f) \ge 1/32$ ($\beta \le 15/16$),
                H\"older's inequality (for large $\beta$) and a refined
                Stein-method Khintchine bound (for small $\beta$) force
                $W_1(f) \le 29/32$ (Proposition~\ref{prop:q9_claim1}).
          \item \emph{Small correlation $\rho \in (0, 3/20]$ (Claim~2):}
                Expanding $T_\rho f = \rho L + R$ into its linear part $L$ and
                higher-degree remainder $R$ and bounding the degree-$4, 6, 8$
                terms via Bonami--Beckner hypercontractivity against the
                degree-$2$ stability gap $\rho^2 - \E[(T_\rho f)^2]$ closes
                $(0, 3/20]$ with large margin (Proposition~\ref{prop:q9_claim2}).
          \item \emph{Near-dictator regime $\delta_{\mathrm{dict}}(f) \le 1/32$ (Claim~3):}
                Writing $f$ as a perturbation of $x_1$ via the two disjoint
                error indicators where $f(\pm 1, z) \ne \pm 1$, forward
                indicator hypercontractivity and exact rational Bernstein
                checks resolve all $\rho \in [3/20, 1)$
                (Proposition~\ref{prop:q9_claim3}).
          \item \emph{Small level-$1$ weight $W_1(f) \le 2/5$ (Claim~4):}
                Combining Parseval's spectral deficit, Bonami--Beckner moments,
                a small section subcover on $[1/4, 42/100]$, and our
                elliptic-cone tail bounds closes $\rho \in [3/20, 99/100]$
                (Proposition~\ref{prop:q9_claim4}).
          \item \emph{High correlation $\rho \in [15/16, 1)$ with $\delta_{\mathrm{dict}}(f) \ge 1/32$ (Claim~5):}
                A section subcover resolves $[15/16, 99/100]$, while on the
                near-$1$ tail $\rho \in [99/100, 1)$ we combine the spectral
                deficit with the balanced Courtade--Kumar entropy bound---which
                in the present paper already follows directly from our
                independent $q = 1/2$ theorem (Theorem~\ref{thm:main} via
                Remark~\ref{rem:jensen_balanced_ck}, as well as independently
                from~\cite{CGJLMNW2026})---to close $[99/100, 1)$ analytically
                (Proposition~\ref{prop:q9_claim5}).
        \end{itemize}

  \item \textbf{Interior dual relaxation and six dimension-free analytic engines (Sections~\ref{subsec:sec4_q9_engines}--\ref{subsec:sec4_q9_synthesis}).}
        On the remaining interior box $(\rho, \beta, v) \in [3/20, 15/16] \times [0, 15/16] \times [0, 29/32]$
        with $W_1(f) \in [2/5, 29/32]$, we relax the $n$-dimensional problem to
        certifying a nonnegative linear combination of dimension-free valid
        inequalities on the low-dimensional section variables
        $(\bar{a}, \bar{b}, L_0, f_0, f_1)$ whose expectation upper bound stays
        strictly below $F_9(\rho)$ across a gap-free $\NumSlabs{}$-slab partition
        ($\TotalLeaves{}$ boxes). Six complementary analytic engines overcome the
        local obstructions in different subregions (Appendices~\ref{app:q9_base97}--\ref{app:q9_ell}):
        (i)~base spectral, regression, forward hypercontractive, and
        Stein-kernel Khintchine inequalities (Proposition~\ref{prop:q9_base97_valid}
        and Lemma~\ref{lem:q9_refined_stein});
        (ii)~Gaussian-smoothed Fourier--Khintchine bounds, a cosine-lattice
        fourth-moment bound, and tilted two-point Gaussian Neyman--Pearson /
        $S_4$-Lagrange duality that jointly control the discrete Majority ridge
        by coupling the level-$1$ weight of $f_1$ with the fourth-moment
        deviation of $L_0$ (Theorems~\ref{thm:q9_fk} and~\ref{thm:q9_s4_lagrange}
        and Proposition~\ref{prop:q9_cos2pi});
        (iii)~Borell reverse hypercontractivity and cubic Eaton--Pinelis tail
        bounds for Rademacher sums (Appendix~\ref{app:q9_spectral});
        (iv)~an exact even-degree spectral cap capturing near-odd symmetry in
        the tiny-$\beta$ Gaussian corner (Theorem~\ref{thm:q9_weven});
        (v)~low-$\beta$ Gaussian-chaos cuts locking the exponential moments and
        error-function regression of $L_0$ (Proposition~\ref{prop:q9_lowb}); and
        (vi)~a closed-form \emph{elliptic-cone two-point Gaussian subsolution}
        globally certified on $[0, 1]^4$ across $\NumAnchors{}$ correlation anchors
        (Proposition~\ref{prop:q9_lorenz}, Lemmas~\ref{lem:q9_ell_hess}--\ref{lem:q9_corner_planes}),
        which tensorizes across the hypercube to deliver sharp tail
        (\emph{Lorenz}) bounds across the entire core range
        $\rho \in [0.34, 0.82]$. As recorded in Section~\ref{subsec:sec4_q9_setup},
        the dependency graph across Claims~1--5 and the interior partition is
        strictly acyclic, and every certified box inequality is verified in
        exact rational/integer arithmetic and \texttt{flint.arb} ball
        enclosures (Appendix~\ref{app:verification}).
\end{enumerate}
\end{qnineenv}

\subsection{Organization of the Paper}
\label{subsec:organization}

The remainder of the paper is organized as follows. Section~\ref{sec:related}
surveys prior work on the Courtade--Kumar inequality, the Li--M\'edard and
Mossel--O'Donnell problems, $\Phi$-stability, and recent progress on fractional
$q$-stability. Section~\ref{sec:formulation} establishes our unified notation,
records the formal statements of the related inequalities and conjectures,
derives the \qnine{unified $[1/2, 9]$} balanced
consequences via the established $[a, b]$ interval interpolation property
(Corollary~\ref{cor:balanced_consequences}), and develops the general-mean
$\Phi$-entropy / order-$1/2$ Tsallis mutual information framework, proving
dictator optimality on $|\rho| \in [9/10, 1]$ together with its implication for
the unbalanced Courtade--Kumar inequality (Lemma~\ref{lem:unbalanced_ck} and
Theorem~\ref{thm:tsallis_high_rho}). Section~\ref{sec:proof_main} presents the
technical architecture of the proofs of Theorems~\ref{thm:main}
and~\ref{thm:bounded_ext} \qnine{(Sections~\ref{subsec:sec4_global}--\ref{subsec:sec4_synthesis})
and Theorem~\ref{thm:main_q9}
(Sections~\ref{subsec:sec4_q9_setup}--\ref{subsec:sec4_q9_synthesis})} across
all correlation regimes, stating every intermediate lemma, proposition, and
theorem in unified notation alongside proof sketches and assembling the global
proofs inline. To keep the main text streamlined, complete proofs of all
intermediate results and the certificate tables are provided in the appendices;
the bulk machine-generated certificate data (the $98$-cell continuation and
base-case certificates for $q = 1/2$ and, for $q = 9$, the \NumSlabs{}-slab
interior cover, the four-dimensional anchor certificates, and the exterior
subcovers) are contained in the accompanying Lean~4 formalizations and
computational cross-check bundle (Appendix~\ref{app:verification}):
Appendix~\ref{app:unbalanced_ck} proves Lemma~\ref{lem:unbalanced_ck},
Proposition~\ref{prop:profile_to_deficit}, and
Theorem~\ref{thm:tsallis_high_rho}; Appendix~\ref{app:global} proves the global
reductions of Section~\ref{subsec:sec4_global};
Appendices~\ref{app:low_rho}--\ref{app:high_rho} give the complete proofs and
certificate tables for the four $q = 1/2$ correlation regimes of
Sections~\ref{subsec:sec4_low}--\ref{subsec:sec4_high}; \qnine{Appendices~\ref{app:q9_exterior}--\ref{app:q9_ell}
give the complete proofs and certificate tables for all $q = 9$ exterior
reductions, analytic engines, and the $\NumAnchors{}$-anchor elliptic-cone subsolution of
Sections~\ref{subsec:sec4_q9_setup}--\ref{subsec:sec4_q9_ell};} and
Appendix~\ref{app:verification} documents the Lean~4 formalizations
\qnine{for $q = 1/2$ and $q = 9$ (verbatim specifications, traceability to this
manuscript, axiom audits, and mechanization boundaries) together with the
independent multi-tier exact-rational / \texttt{flint.arb} computational
cross-checks}.

\section{Related Work}
\label{sec:related}

The study of extremal Boolean functions under the Bonami--Beckner noise operator
lies at the crossroads of Shannon theory, hypercontractivity, and discrete
isoperimetry~\cite{ODonnell2014}. We review the principal lines of research
most closely connected to Theorem~\ref{thm:main} \qnine{and Theorem~\ref{thm:main_q9}}.

\subsection{The Courtade--Kumar Inequality}
\label{subsec:rel_ck}

Motivated by distributed hypothesis testing, regulatory network inference, and
single-bit compression of noisy sources, Kumar and
Courtade~\cite{KumarCourtade2013} and Courtade and
Kumar~\cite{CourtadeKumar2014} posed the \emph{Most Informative Boolean Function
Conjecture}: when $X \sim \mathrm{Unif}(\{-1,1\}^n)$ and $Y$ is the output of
passing $X$ coordinatewise through $\BSC(d)$ ($d = (1-\rho)/2$), every Boolean
function $g \colon \{-1,1\}^n \to \{0,1\}$ satisfies
\begin{equation}\label{eq:ck_rel}
  I\bigl(g(X); Y\bigr) \;\le\; 1 - h_2(d),
\end{equation}
where $h_2(p) := -p\log_2 p - (1-p)\log_2(1-p)$ is the binary Shannon entropy in
bits, so that dictators and anti-dictators maximize mutual information.

Over the ensuing decade,~\eqref{eq:ck_rel} became one of the flagship open
problems in information theory and Boolean analysis. Early work via maximal
correlation and strong data processing inequalities (Erkip--Cover; see
Anantharam, Gohari, Kamath, and Nair~\cite{AGKN2013}) yielded the dimension-free
bound $I(g(X); Y) \le \rho^2$, which falls short of $1 - h_2(d) = \frac{1}{2\ln 2}\rho^2 + O(\rho^4)$
by a factor of $2\ln 2$ at high noise. Ordentlich, Shayevitz, and
Weinstein~\cite{OSW2016} improved this universal upper bound across
$d \in (1/3, 1/2)$ ($\rho \in (0, 1/3)$) for balanced functions and observed
that the Friedgut--Kalai--Naor (FKN) theorem~\cite{FKN2002,ODonnell2014} implies
dictator optimality for balanced functions in a sufficiently small low-noise
neighborhood $\rho \in [1 - \delta_0, 1]$ (see also Kindler, O'Donnell, and
Witmer~\cite{KOW2015} for fixed-mean and low-noise analyses). At the opposite
extreme, Samorodnitsky~\cite{Samorodnitsky2015,Samorodnitsky2016} proved in a
celebrated tour de force that~\eqref{eq:ck_rel} holds in the high-noise regime
$\rho \in [0, \rho_0]$ for an absolute constant $\rho_0 > 0$ and \emph{all}
(including unbalanced) Boolean functions.

Several natural variants and relaxations were also investigated. Pichler,
Piantanida, and Matz~\cite{PPM2018} resolved the \emph{two-function} counterpart
completely via hypercontractivity, proving that $I(f(X); g(Y)) \le 1 - h_2(d)$
for every pair of Boolean functions $f, g \colon \{-1,1\}^n \to \{0,1\}$ and all
$\rho \in [0, 1]$, with equality for $\rho \in (0, 1)$ solely when $f$ and $g$
are dictators or anti-dictators on the same coordinate ($f(x) = \One\{x_i = \sigma_1\}$,
$g(y) = \One\{y_i = \sigma_2\}$ for some $i \in \{1,\dots,n\}$ and independent
$\sigma_1, \sigma_2 \in \{-1, +1\}$). Seeking an algebraic surrogate with similar boundary geometry,
Anantharam, Bogdanov, Chakrabarti, Jayram, and Nair~\cite{ABCJN2017} formulated
the \emph{Hellinger conjecture}, replacing binary Shannon entropy $h_2(p)$ by
$2\sqrt{p(1-p)} = \sqrt{1 - (2p-1)^2}$; following partial progress in small
correlations, low dimensions, and weak forms~\cite{DFR2026}, recent preprints
have established the Hellinger conjecture via calibrated semigroup and
asymmetric inductive methods~\cite{OpenAIHellinger2026} (and for antipodal
Boolean functions~\cite{Ky2026Hellinger}). Within the $\Phi$-stability and
majorization framework, Yu~\cite{Yu2021,Yu2024} proved that dictators are strict
\emph{local} maximizers of $\Phi$-stability among balanced Boolean functions for
strictly convex $\Phi$ and confirmed the \emph{balanced} Courtade--Kumar
inequality across the broad explicit range $\rho \in [0, 0.914]$. More recently,
Gohari and Nair~\cite{GohariNair2021}, Chen and Nair~\cite{ChenNair2024}, and
Chen, Gohari, and Nair~\cite{CGN2025}
developed auxiliary-receiver, generalized $\Phi$-entropy (for arbitrary-mean
Boolean functions), and differential-equation (Bellman) approaches along the
Ornstein--Uhlenbeck channel path, while Javanmard and
Woodruff~\cite{JavanmardWoodruff2026} derived optimal high-noise entropy bounds
and generalized coordinatewise mutual information inequalities.

In September 2026, the conjecture~\eqref{eq:ck_rel} was resolved in full
generality across all dimensions $n \ge 1$, all correlations $\rho \in [0, 1]$,
and all (balanced and unbalanced) Boolean functions by independent
breakthroughs: Chen, Gohari, Javanmard, Lin, Mirrokni, Nair, and
Woodruff~\cite{CGJLMNW2026} established a low-dimensional hybrid Bellman
inequality along the differential channel path, formally verifying the entire
analytical and numerical proof end-to-end in Lean; Ky and Tran~\cite{KyTran2026} independently proved dictator
optimality via an entropy-production barrier method and subsequently established
sharp dimension-independent quantitative stability~\cite{KyTranStability2026};
and Mahdavifar and Beirami~\cite{MahdavifarBeirami2026} gave a proof together
with multibit extensions. 
Subsequently, Kramer and Saglam~\cite{kramer2026most} provided an alternative
proof by induction on the dimension~$n$. Their argument parametrizes the
inequality by the output mean $\mu = \mathbb{E}[C]$, yielding a refined bound
that interpolates between Shannon and Tsallis entropies.
Throughout the remainder of the paper we therefore
refer to~\eqref{eq:ck_rel} as the \emph{Courtade--Kumar inequality}. Our
Theorem~\ref{thm:main} establishes a strictly stronger fractional functional
inequality at $q = 1/2$ that recovers the balanced Courtade--Kumar inequality
across all $\rho \in [-1, 1]$ (while our order-$1/2$ Tsallis mutual information
theorem recovers the unbalanced Courtade--Kumar inequality across
$|\rho| \in [9/10, 1]$) and simultaneously resolves symmetric $q$-stability
across the entire fractional range $q \in [1/2, 1)$.

\subsection{The Li--M\'edard Inequality and Symmetrized Equivalences}
\label{subsec:rel_lm}

To bridge hypercontractive $L^q$-norms and Shannon mutual information, Li and
M\'edard~\cite{LiMedard2021} studied the \emph{asymmetric $q$-stability}
$\E[(T_\rho g)^q]$ of balanced Boolean functions $g \colon \{-1,1\}^n \to \{0,1\}$
for $q \in (1, 2)$, conjecturing that dictators maximize $\E[(T_\rho g)^q]$ for
every $q \in (1, 2)$ and every $\rho \in [0, 1]$ (they verified the cases close
to $q = 2$ and high/low noise limits). Observing that
$I(g(X); Y) = 1 - \E[h_2(T_\rho g)]$ differentiates the symmetric combination
$(T_\rho g)^q + (1 - T_\rho g)^q$ rather than $(T_\rho g)^q$ alone at $q = 1$,
Barnes and \"Ozg\"ur~\cite{BarnesOzgur2020} introduced the \emph{symmetrized
Li--M\'edard conjecture}---asserting that dictators maximize
$\E[(T_\rho g)^q + (1 - T_\rho g)^q]$ over balanced Boolean functions for all
$q \in (1, 2)$---and proved a striking equivalence theorem via Laguerre's
generalization of Descartes' rule of signs: for any fixed $\rho \in (0, 1)$,
the balanced Courtade--Kumar inequality holds if and only if the symmetrized
Li--M\'edard inequality holds uniformly across the entire interval $q \in (1, 2)$
(and validity at any single $q_0 \in (1, 2)$ automatically propagates across
$[q_0, 2]$). Using local optimality, level-1 Fourier bounds, and majorization of
$T_\rho g$, Yu~\cite{Yu2024} proved the symmetrized Li--M\'edard inequality
unconditionally for all $q \in [1.36, 2)$ and all $\rho \in [0, 1]$, as well as
for $q \in (1, 1.36)$ when $\rho \in [0, 0.914]$.

Note the exact scope of Barnes and \"Ozg\"ur's equivalence: while the balanced
Courtade--Kumar inequality ($q = 1$) is equivalent to the \emph{symmetrized}
Li--M\'edard inequality across all $q \in (1, 2)$, it does \emph{not} imply the
\emph{asymmetric} Li--M\'edard inequality on $(1, 2)$ (which remained open
until~\cite{Yu2026}), nor symmetric $q$-stability for any fractional exponent
$q < 1$ or any higher-order exponent $q > 2$. By contrast, establishing
symmetric $q$-stability at an exponent $a < 1$ below the entropy point $q = 1$
propagates \emph{upward} through $q = 1$ across $[a, 2]$, simultaneously
establishing symmetric $q$-stability on $[a, 1)$ and recovering both the
balanced Courtade--Kumar inequality and the full symmetrized Li--M\'edard
inequality on $(1, 2)$ (and jointly with an upper endpoint $b > 2$, across
$[a, 1) \cup (1, b]$).

\subsection{Higher-Order \texorpdfstring{$q$}{q}-Stability (\texorpdfstring{$q > 2$}{q > 2}), NICD, and \texorpdfstring{$\Phi$}{Phi}-Stability}
\label{subsec:rel_mossel}

For integer exponents $q \in \{3, 4, 5, \dots\}$, the asymmetric functional
$\E[(T_\rho g)^q]$ represents the \emph{all-ones} agreement probability
$\Prob(g(Y^{(1)}) = \dots = g(Y^{(q)}) = 1)$ in $q$-player
\emph{non-interactive correlation distillation} (NICD) from a common noisy
source, whereas the symmetric functional
$\mathbf{S}_{q,\mathrm{sym}}^{(\rho)}(g) = \E[(T_\rho g)^q + (1 - T_\rho g)^q]$
represents the \emph{overall} $q$-player agreement probability
$\Prob(g(Y^{(1)}) = \dots = g(Y^{(q)}))$. Both the asymmetric and symmetric
$q$-stability problems for $q \in \{3, 4, 5, \dots\}$ over balanced Boolean
functions were studied by Mossel and O'Donnell~\cite{MosselODonnell2005}: while
symmetric $3$-stability reduces to Parseval's identity since
$p^3 + (1-p)^3 = \frac{1 + 3(2p-1)^2}{4}$, they solved the nontrivial
asymmetric $3$-stability problem among balanced Boolean functions, and observed
in the negative direction that neither
asymmetric nor symmetric $q$-stability is maximized by dictator functions at
$q = 10$ (specifically, the three-bit majority function $\mathrm{Maj}_3$
already outperforms dictators at $q = 10$, e.g.\ at $\rho = 1/2$, while larger
odd Majority functions also surpass dictators at higher $q$; see also
O'Donnell~\cite{ODonnell2014}).

In~\cite{Yu2021}, Yu unified these problems within the framework of
\emph{$\Phi$-stability} (maximizing $\E[\Phi(T_\rho g)]$ over Boolean functions
of given mean for convex $\Phi \colon [0,1] \to \R$, using Fourier
concentration, hypercontractivity, majorization, and refined FKN bounds) and
improved the $q \ge 2$ regime by proving that for balanced Boolean functions,
asymmetric $q$-stability is maximized by dictators for all $q \in [2, 3]$ and
symmetric $q$-stability is maximized by dictators for all $q \in [2, 5]$.
Because the Mossel--O'Donnell NICD problem is formulated for integer player
counts $q \in \{3, 4, \dots\}$ (giving the higher-order Mossel--O'Donnell
conjecture for $q \in (2, 9]$) and dictator optimality fails at $q = 10$,
$q = 9$ is the sharp maximum integer exponent; accordingly, Yu~\cite{Yu2024}
(Conjecture~1.4) conjectured that balanced symmetric $q$-stability holds across
$q \in [1, 9]$ (with $q = 1$ understood in the Shannon-entropy limit). \qnine{Our Theorem~\ref{thm:main_q9}
establishes symmetric $q$-stability at this sharp upper integer endpoint
$q = 9$ across all dimensions $n \ge 0$ and all correlations $\rho \in [-1, 1]$
(with strict dictator/anti-dictator uniqueness for $0 < |\rho| < 1$), closing
the entire previously open range $q \in (5, 9]$ between Yu's $q \in [2, 5]$
theorem~\cite{Yu2021} and Mossel and O'Donnell's $q = 10$ counterexample
($\mathrm{Maj}_3$)~\cite{MosselODonnell2005}, and thereby resolving
(together with Theorem~\ref{thm:main} on $[1, 2)$) Conjecture~1.4 of~\cite{Yu2024} in full.}

\subsection{Fractional \texorpdfstring{$q$}{q}-Stability (\texorpdfstring{$0 < q < 1$}{0 < q < 1}): Order \texorpdfstring{$7/8$}{7/8} vs.\ Symmetric Order \texorpdfstring{$1/2$}{1/2}}
\label{subsec:rel_fractional}

The fractional regime $0 < q < 1$ presents severe analytical obstructions absent
for $q > 1$: the power kernel $p \mapsto p^q$ has unbounded derivative
$q p^{q-1} \to +\infty$ and unbounded negative curvature
$q(q-1) p^{q-2} \to -\infty$ at $p = 0$, causing perturbative FKN arguments,
smooth Taylor expansions, and global strong data processing bounds to fail near
the noiseless boundary $\rho \to 1^-$ and near the Boolean corners $p \in \{0,1\}$.

Very recently, Yu~\cite{Yu2026} achieved a major advance in the one-sided
(asymmetric) fractional setting by proving that dictators minimize the
\emph{order-$7/8$ stability} $\E[(T_\rho g)^{7/8}]$ over all balanced Boolean
functions $g \colon \{-1,1\}^n \to \{0,1\}$ across all dimensions $n \ge 1$ and
all correlations $\rho \in [0, 1]$ (uniquely for $\rho \in (0, 1)$). By
one-sided Laguerre interpolation across $[7/8, 2]$, Yu's order-$7/8$ theorem
implies that balanced dictators minimize $\E[(T_\rho g)^q]$ for all
$q \in [7/8, 1)$, maximize $\E[(T_\rho g)^q]$ for all $q \in (1, 2)$ (thereby
resolving the original asymmetric Li--M\'edard conjecture~\cite{LiMedard2021}),
and maximize the one-sided entropy functional $\E[T_\rho g \log T_\rho g]$
(recovering the balanced Courtade--Kumar inequality).

Our Theorem~\ref{thm:main} differs from and complements~\cite{Yu2026} in three
fundamental ways:
\begin{enumerate}
  \item \textbf{Reaching the critical exponent $q = 1/2$:} Whereas~\cite{Yu2026}
        treats $q = 7/8$ (and hence $q \in [7/8, 1)$), leaving the
        more singular regime $q \in [1/2, 7/8)$ open, Theorem~\ref{thm:main}
        establishes symmetric $q$-stability all the way down to the sharp
        isoperimetric threshold $q = 1/2$ (below which dictators cease to be
        extremal), and hence across the full fractional interval
        $q \in [1/2, 1)$.
  \item \textbf{Boundary-layer singularity at $\rho \to 1^-$:} At $q = 1/2$, the
        dictator benchmark $\sqrt{d} + \sqrt{1-d} - 1 = \sqrt{d} - d/2 + O(d^2)$
        scales as $\Theta(\sqrt{1-\rho})$ rather than $(1-\rho)^{7/8}$.
        Controlling general Boolean functions at this critical square-root scale
        requires matching the exact Gaussian isoperimetric curvature constant
        $\pi/4$ and tracking cancellations between $T_\rho g$ and
        $1 - T_\rho g$ across dual subcubes.
  \item \textbf{Relative convexity bridge to unbalanced mutual information:}
        Because the one-sided theorem of~\cite{Yu2026} applies to balanced
        Boolean functions ($\E[g] = 1/2$), its $q \to 1$ consequence yields
        the Courtade--Kumar inequality in the balanced setting. By contrast,
        within the general $\Phi$-entropy framework, pairing order-$1/2$ Tsallis
        mutual information with our strict relative convexity theorem for
        $h_2(p)$ over $\sqrt{p} + \sqrt{1-p} - 1$ (Lemma~\ref{lem:unbalanced_ck})
        yields a direct bridge to the \emph{unbalanced} Courtade--Kumar
        inequality, proving both across $|\rho| \in [9/10, 1]$ from our
        universal high-correlation profile (Theorem~\ref{thm:tsallis_high_rho}).
\end{enumerate}
\paragraph{{\bf Concurrent and subsequent work.}}
Concurrently and independently with the present work, Chen, Watanabe, and
Yu~\cite{CWY2026} established the symmetric noise stability inequality at the
endpoint $q = 1/2$. Subsequently, Ky~\cite{Ky2026} built on the normalization
and induction techniques introduced in Section~\ref{subsec:sec4_high} of this paper to complete a
proof of the asymmetric half-order noise stability conjecture across all
dimensions and correlations, and extended this approach to Boolean functions of
arbitrary mean to establish our Conjecture~\ref{conj:tsallis_half} on half-order Tsallis mutual
information.

\section{Problem Formulation, Related Inequalities, and Implications}
\label{sec:formulation}

In this section we establish our unified notation across $\{0,1\}$-valued and
$\{-1,1\}$-valued representations, record the formal statements of the related
inequalities and conjectures in the literature \qnine{together with our main
symmetric $9$-stability theorem (Theorem~\ref{thm:main_q9})}, deduce the
balanced consequences of Theorem~\ref{thm:main} \qnine{and
Theorem~\ref{thm:main_q9} across $q \in [1/2, 1) \cup (1, 9]$} via the
established $[a, b]$ interval interpolation property, and develop the
general-mean $\Phi$-entropy / order-$1/2$ Tsallis mutual information framework
together with our high-correlation theorem and its implication for the
unbalanced Courtade--Kumar inequality.

\subsection{Preliminaries: Noise Operator, Signed Representation, and Stability Functions}
\label{subsec:prelims}

For $n \ge 0$, let $\{-1,1\}^n$ carry the uniform probability measure
$\Prob(X = x) = 2^{-n}$ (with $\{-1,1\}^0 := \{\emptyset\}$ a singleton of mass
$1$), expectation $\E$, and variance $\Var(u) := \E[(u - \E[u])^2]$. Every
function $u \colon \{-1,1\}^n \to \R$ admits the unique Walsh--Fourier expansion
\begin{equation}\label{eq:walsh}
  u(x) \;=\; \sum_{S \subseteq \{1,\dots,n\}} \widehat{u}(S)\,\chi_S(x),
  \qquad
  \chi_S(x) \;:=\; \prod_{i \in S} x_i,
  \qquad
  \widehat{u}(S) \;:=\; \E\bigl[u(X)\,\chi_S(X)\bigr],
\end{equation}
with $\widehat{u}(\emptyset) = \E[u]$ and Parseval's identity
$\E[u(X)^2] = \sum_{S \subseteq \{1,\dots,n\}} \widehat{u}(S)^2$.
\qnine{We denote by $W_k(u) := \sum_{|S| = k} \widehat{u}(S)^2$ the degree-$k$
Fourier weight of $u$ (in particular $W_1(u) = \sum_{i=1}^n \widehat{u}(\{i\})^2$).}
For any correlation $\rho \in [-1, 1]$, set the crossover parameter
\begin{equation}\label{eq:d_def}
  d \;:=\; \frac{1 - |\rho|}{2} \;\in\; \Bigl[0, \frac{1}{2}\Bigr],
\end{equation}
so that $d = (1 - \rho)/2$ whenever $\rho \in [0, 1]$. The Bonami--Beckner noise
operator $T_\rho$ acts on $u \colon \{-1,1\}^n \to \R$ equivalently via its
product transition kernel or its Walsh--Fourier multiplier:
\begin{equation}\label{eq:Trho_fourier}
  (T_\rho u)(x)
  \;=\; \sum_{y \in \{-1,1\}^n} \left(\frac{1+\rho}{2}\right)^{n - d_H(x,y)}
        \left(\frac{1-\rho}{2}\right)^{d_H(x,y)} u(y)
  \;=\; \sum_{S \subseteq \{1,\dots,n\}} \rho^{|S|} \widehat{u}(S)\,\chi_S(x),
\end{equation}
with $0^0 := 1$. For $\rho \in [0, 1]$, $(T_\rho u)(y) = \E[u(X) \mid Y = y]$
where $(X, Y)$ is a $\rho$-correlated uniform hypercube pair generated by
$\BSC(d)$.

Throughout the paper, we pass freely between $\{0,1\}$-valued Boolean functions
$g \colon \{-1,1\}^n \to \{0,1\}$ (or bounded functions $g \colon \{-1,1\}^n \to [0,1]$)
and their signed counterparts
\begin{equation}\label{eq:fg_bijection}
  f \;:=\; 2g - 1 \colon \{-1,1\}^n \to \{-1,1\} \quad (\text{or } [-1,1]),
  \qquad
  g \;=\; \frac{1 + f}{2},
\end{equation}
denoting their expectations by $c := \E[g] \in [0, 1]$ and
$m := \E[f] = 2c - 1 \in [-1, 1]$, respectively. By linearity and $T_\rho 1 = 1$,
we have $T_\rho f = 2 T_\rho g - 1$ and $T_\rho g = \frac{1 + T_\rho f}{2}$. A
function is \emph{balanced} if $c = 1/2$, equivalently $m = 0$. For $n \ge 1$,
the \emph{$i$-th dictator} and \emph{$i$-th anti-dictator} are
$g(x) = \One\{x_i = 1\} = (1 + x_i)/2$ ($f(x) = x_i$) and
$g(x) = \One\{x_i = -1\} = (1 - x_i)/2$ ($f(x) = -x_i$); in signed terminology
we refer collectively to $f(x) = \pm x_i$ as signed dictators (or simply
dictators when clear from context). For any Boolean $g$ ($f = 2g - 1$) and
coordinate $i \in \{1,\dots,n\}$, let $R_i \colon \{-1,1\}^n \to \{-1,1\}^n$
negate coordinate $i$; the \emph{$i$-th influence} of $g$ is
\begin{equation}\label{eq:inf_def}
  \Inf_i(g)
  \;:=\; \Prob\bigl(g(X) \ne g(R_i X)\bigr)
  \;=\; \E\!\left[\left(\frac{f(X) - f(R_i X)}{2}\right)^2\right]
  \;=\; \sum_{S \ni i} \widehat{f}(S)^2.
\end{equation}
Equip $\{-1,1\}^n$ with the coordinatewise partial order ($x \le y$ iff
$x_i \le y_i$ for all $i$); $g$ (equivalently $f$) is \emph{monotone} if
$x \le y \implies g(x) \le g(y)$, in which case
$\Inf_i(g) = \E[g|_{x_i=1} - g|_{x_i=-1}] = \widehat{f}(\{i\}) \ge 0$. We denote
by $\act(g) = \act(f) := \{i \in \{1,\dots,n\} : g|_{x_i=1} \not\equiv g|_{x_i=-1}\}$
the set of \emph{active} coordinates of $g$.

\begin{definition}[$\Phi$-Stability and Asymmetric/Symmetric $q$-Stability~\cite{LiMedard2021,BarnesOzgur2020,Yu2021,Yu2024}]
\label{def:stabilities}
Let $n \ge 0$, let $\rho \in [-1, 1]$ ($d = (1 - |\rho|)/2$), and let
$g \colon \{-1,1\}^n \to [0, 1]$ be a bounded function (in particular, any
Boolean function $g \colon \{-1,1\}^n \to \{0, 1\}$).
\begin{enumerate}
  \item For a continuous function $\Phi \colon [0,1] \to \R$, the
        \emph{$\Phi$-stability} of $g$ at correlation $\rho$ is
        $\mathbf{S}_\Phi^{(\rho)}(g) := \E[\Phi(T_\rho g)]$.
  \item For a real exponent $q > 0$ (primarily $q \ne 1$, since
        $\mathbf{S}_{1,\mathrm{sym}}^{(\rho)}(g) \equiv 1$), the \emph{(asymmetric)
        $q$-stability} and \emph{symmetric $q$-stability} of $g$ at correlation
        $\rho$ are
        \begin{equation}\label{eq:def_q_stab}
          \mathbf{S}_q^{(\rho)}(g) \;:=\; \E\!\left[(T_\rho g)^q\right],
          \qquad
          \mathbf{S}_{q,\mathrm{sym}}^{(\rho)}(g)
          \;:=\; \E\!\left[(T_\rho g)^q + (1 - T_\rho g)^q\right]
          \;=\; \mathbf{S}_q^{(\rho)}(g) + \mathbf{S}_q^{(\rho)}(1 - g),
        \end{equation}
        with $0^q := 0$. For any dictator or anti-dictator $g_{\mathrm{dict}}$
        ($n \ge 1$), $\mathbf{S}_q^{(\rho)}(g_{\mathrm{dict}}) = \frac{1}{2}(d^q + (1-d)^q)$
        and $\mathbf{S}_{q,\mathrm{sym}}^{(\rho)}(g_{\mathrm{dict}}) = d^q + (1-d)^q$.
\end{enumerate}
\end{definition}

Writing $\varphi_q(p) := p^q + (1-p)^q$, we have
$\varphi_q''(p) = q(q-1)\bigl(p^{q-2} + (1-p)^{q-2}\bigr)$ on $(0, 1)$, so $\varphi_q$
is strictly concave for $0 < q < 1$ and strictly convex for $q > 1$. At $q = 1$,
$\varphi_1(p) \equiv 1$, and differentiating at $q = 1$ yields the binary Shannon
entropy in bits ($0\log_2 0 := 0$):
\begin{equation}\label{eq:entropy_deriv}
  -\frac{1}{\ln 2}\left.\frac{d}{dq}\right|_{q=1} \varphi_q(p)
  \;=\; -p\log_2 p - (1-p)\log_2(1-p)
  \;=:\; h_2(p),
\end{equation}
so that for any Boolean function $g \colon \{-1, 1\}^n \to \{0, 1\}$ and
$\rho$-correlated pair $(X, Y)$ ($\rho \in [0, 1]$),
\begin{equation}\label{eq:mi_formula}
  I\bigl(g(X); Y\bigr)
  \;=\; H\bigl(g(X)\bigr) - H\bigl(g(X) \mid Y\bigr)
  \;=\; h_2\bigl(\E[g]\bigr) - \E\bigl[h_2(T_\rho g)\bigr],
\end{equation}
with $I(g_{\mathrm{dict}}(X); Y) = 1 - h_2(d)$.

Finally, at $q = 1/2$ \qnine{and $q = 9$}, we fix the following equivalent
scalar stability functions on $p \in [0, 1]$ and $t = 2p - 1 \in [-1, 1]$ (used
consistently throughout the remainder of the paper):
\begin{align}
  s_1(p) &\;:=\; \sqrt{p} + \sqrt{1-p} - 1,
  & b(p) &\;:=\; 2\,s_1(p) \;=\; 2\bigl(\sqrt{p} + \sqrt{1-p} - 1\bigr), \label{eq:b_s1_def} \\
  D(t) &\;:=\; \sqrt{\frac{1+t}{2}} + \sqrt{\frac{1-t}{2}}
        \;=\; \sqrt{1 + \sqrt{1 - t^2}},
  & \psi_0(t) &\;:=\; D(t) - 1 \;=\; s_1\!\left(\frac{1+t}{2}\right). \label{eq:D_psi0_def}
\end{align}
\begin{qnineenv}
More generally, for every real exponent $q > 0$, set
$D_q(t) := \bigl(\frac{1+t}{2}\bigr)^q + \bigl(\frac{1-t}{2}\bigr)^q = \varphi_q\bigl(\frac{1+t}{2}\bigr)$
(so $D_{1/2}(t) = D(t)$ and $\mathbf{S}_{q,\mathrm{sym}}^{(\rho)}(g) = \E[D_q(T_\rho f)]$).
At $q = 9$, binomial expansion yields the normalized even degree-$8$ strictly
convex polynomial
\begin{equation}\label{eq:q9_F9_explicit}
  F_9(t) \;:=\; 2^8 D_9(t) - 1
         \;=\; 36 t^2 + 126 t^4 + 84 t^6 + 9 t^8,
\end{equation}
which satisfies $F_9(0) = 0$, $F_9(1) = 255$, $F_9'(1) = 1152$, and
$F_9''(t) \ge 72 > 0$ on $\R$. We also write
$\widetilde{h}_2(p) := (\ln 2)\,h_2(p) = -p\ln p - (1-p)\ln(1-p)$ for the
natural-logarithm binary entropy (in nats), and for any signed Boolean function
$f \colon \{-1,1\}^n \to \{-1,1\}$ ($n \ge 1$) we denote its Hamming distance to signed
dictators by
$\delta_{\mathrm{dict}}(f) := \min_{i \in \{1,\dots,n\},\, \sigma \in \{-1,+1\}} \Prob(f \ne \sigma x_i)$.
\end{qnineenv}
For any bounded $g \colon \{-1,1\}^n \to [0,1]$ ($f = 2g - 1 \colon \{-1,1\}^n \to [-1,1]$)
and $\rho \in [-1, 1]$ ($d = (1 - |\rho|)/2$), we define the \emph{symmetric
$1/2$-stability deficit}
\begin{align}
  \Delta_\rho(g) \;=\; \Delta_\rho(f)
  &\;:=\; \E\!\left[\sqrt{T_\rho g} + \sqrt{1 - T_\rho g}\right]
          - \bigl(\sqrt{d} + \sqrt{1-d}\bigr) \nonumber \\
  &\;=\; \E\bigl[D(T_\rho f)\bigr] - D(|\rho|)
   \;=\; \E\bigl[s_1(T_\rho g)\bigr] - s_1(d). \label{eq:Delta_rho_def}
\end{align}

\subsection{Formal Statements of Related Inequalities and Conjectures}
\label{subsec:conjectures}

We now record the precise statements of the four primary problems discussed in
Section~\ref{sec:related}.

\begin{conjecture}[Symmetric $q$-Stability Conjecture at $q = 1/2$; Conjecture~5.16 of~\cite{Yu2024}]
\label{conj:sym_half}
For every integer $n \ge 1$, every correlation $\rho \in [0, 1]$
($d = (1-\rho)/2$), and every balanced Boolean function
$g \colon \{-1,1\}^n \to \{0,1\}$ with $\E[g] = 1/2$,
\begin{equation}\label{eq:conj_sym_half}
  \mathbf{S}_{1/2,\mathrm{sym}}^{(\rho)}(g)
  \;=\; \E\!\left[\sqrt{T_\rho g} + \sqrt{1 - T_\rho g}\right]
  \;\ge\; \sqrt{d} + \sqrt{1-d},
\end{equation}
or equivalently, for $\rho \in [0, 1)$, $\E[b(T_\rho g)] / b(d) \ge 1$, with
equality for $\rho \in (0, 1)$ if and only if $g$ is a dictator or an
anti-dictator.
\end{conjecture}

\begin{theorem}[Courtade--Kumar Inequality~\cite{KumarCourtade2013,CourtadeKumar2014,CGJLMNW2026,KyTran2026,MahdavifarBeirami2026}]
\label{thm:ck}
Let $n \ge 1$, $\rho \in [0, 1]$, and $d = (1-\rho)/2$, and let $(X, Y)$ be a
$\rho$-correlated uniform hypercube pair.
\begin{enumerate}
  \item \textbf{(Balanced case.)} For every balanced Boolean function
        $g \colon \{-1,1\}^n \to \{0,1\}$ with $\E[g] = 1/2$,
        \begin{equation}\label{eq:ck_balanced}
          I\bigl(g(X); Y\bigr) \;=\; 1 - \E\bigl[h_2(T_\rho g)\bigr]
          \;\le\; 1 - h_2(d),
          \qquad\text{i.e.,}\qquad
          \E\bigl[h_2(T_\rho g)\bigr] \;\ge\; h_2(d).
        \end{equation}
  \item \textbf{(General / Unbalanced case.)} For every Boolean function
        $g \colon \{-1,1\}^n \to \{0,1\}$ (without restriction on $\E[g]$),
        \begin{equation}\label{eq:ck_unbalanced}
          I\bigl(g(X); Y\bigr)
          \;=\; h_2\bigl(\E[g]\bigr) - \E\bigl[h_2(T_\rho g)\bigr]
          \;\le\; 1 - h_2(d).
        \end{equation}
\end{enumerate}
For every interior correlation $\rho \in (0, 1)$, equality holds
in~\eqref{eq:ck_balanced} or~\eqref{eq:ck_unbalanced} if and only if $g$ is a
dictator or an anti-dictator (while at $\rho = 0$ equality holds for all $g$,
and at $\rho = 1$ equality holds in~\eqref{eq:ck_unbalanced} if and only if $g$
is balanced).
\end{theorem}

\begin{theorem}[Li--M\'edard Inequality~\cite{LiMedard2021,Yu2026} and Symmetrized Form~\cite{BarnesOzgur2020,Yu2024,Yu2026}]
\label{thm:lm}
Let $n \ge 1$, $\rho \in [0, 1]$, $d = (1-\rho)/2$, and $q \in (1, 2)$, and let
$g \colon \{-1,1\}^n \to \{0,1\}$ be balanced ($\E[g] = 1/2$).
\begin{enumerate}
  \item \textbf{(Original / Asymmetric Li--M\'edard inequality~\cite{LiMedard2021,Yu2026}.)}
        \begin{equation}\label{eq:lm_asym}
          \mathbf{S}_q^{(\rho)}(g) \;=\; \E\!\left[(T_\rho g)^q\right]
          \;\le\; \frac{d^q + (1-d)^q}{2}.
        \end{equation}
  \item \textbf{(Symmetrized Li--M\'edard inequality~\cite{BarnesOzgur2020,Yu2024,Yu2026}.)}
        \begin{equation}\label{eq:lm_sym}
          \mathbf{S}_{q,\mathrm{sym}}^{(\rho)}(g)
          \;=\; \E\!\left[(T_\rho g)^q + (1 - T_\rho g)^q\right]
          \;\le\; d^q + (1-d)^q.
        \end{equation}
\end{enumerate}
For $\rho \in (0, 1)$ and $q \in (1, 2)$, equality holds in~\eqref{eq:lm_asym}
or~\eqref{eq:lm_sym} if and only if $g$ is a dictator or an anti-dictator.
\end{theorem}

\begin{conjecture}[Symmetric $q$-Stability on {$q \in [1, 9]$} and the Mossel--O'Donnell Conjecture ({$q \in (2, 9]$})~\cite{MosselODonnell2005,Yu2021,Yu2024}]
\label{conj:mossel}
Let $n \ge 1$ and $\rho \in [0, 1]$ ($d = (1-\rho)/2$). For balanced Boolean
functions $g \colon \{-1,1\}^n \to \{0,1\}$ ($\E[g] = 1/2$), Conjecture~1.4
of~\cite{Yu2024} posits that symmetric $q$-stability holds across $q \in [1, 9]$:
namely,
\begin{equation}\label{eq:sym_q_2_9}
  \mathbf{S}_{q,\mathrm{sym}}^{(\rho)}(g)
  \;=\; \E\!\left[(T_\rho g)^q + (1 - T_\rho g)^q\right]
  \;\le\; d^q + (1-d)^q
\end{equation}
holds for every $q \in (1, 9]$ (with $q = 1$ understood in the Shannon-entropy
derivative limit, i.e., the balanced Courtade--Kumar inequality), with equality
for $\rho \in (0, 1)$ if and only if $g$ is a dictator or an anti-dictator; its
higher-order subrange $q \in (2, 9]$ is the Mossel--O'Donnell conjecture. Here
the nontrivial asymmetric case $q = 3$ was proved by
Mossel and O'Donnell~\cite{MosselODonnell2005} (whereas symmetric $q = 3$
reduces to Parseval's identity), the ranges $q \in [2, 3]$
(asymmetric) and $q \in [2, 5]$ (symmetric) were proved by Yu~\cite{Yu2021},
leaving $q \in (5, 9]$ open, while Mossel and O'Donnell~\cite{MosselODonnell2005}
observed that in the integer-order $q$-player NICD problem, dictator optimality
fails at the very next integer $q = 10$ (via the three-bit majority function
$\mathrm{Maj}_3$) for both asymmetric and symmetric $q$-stability, making
$q = 9$ the exact sharp integer ceiling (see also~\cite{Yu2021} for small-mean
NICD variants).
\end{conjecture}

\begin{qnineenv}
Theorem~\ref{thm:main_q9} in Section~\ref{sec:intro} resolves
Conjecture~\ref{conj:mossel} at the sharp upper endpoint $q = 9$ across all
correlations $\rho \in [-1, 1]$ and all balanced bounded functions
$g \colon \{-1,1\}^n \to [0,1]$, with exact characterization of extremizers. In
terms of the signed counterpart $f := 2g - 1 \colon \{-1,1\}^n \to [-1,1]$
($\E[f] = 0$) and the centered polynomial $F_9$ of~\eqref{eq:q9_F9_explicit},
inequality~\eqref{eq:main_q9} is identically equivalent to
$\E[F_9(T_\rho f)] \le F_9(|\rho|)$.
\end{qnineenv}

\subsection{Balanced Consequences: \texorpdfstring{\qnine{Symmetric $q$-Stability on $[1/2, 9]$}}{Symmetric q-Stability on [1/2, 9]} and the Courtade--Kumar Inequality}
\label{subsec:interval}

A structural feature of symmetric $q$-stability, established via Laguerre's
generalization of Descartes' rule of signs by Barnes and
\"Ozg\"ur~\cite{BarnesOzgur2020} and Yu~\cite{Yu2021,Yu2024}, is the
\emph{$[a, b]$ interval interpolation property}: for any fixed
$\rho \in (0, 1)$ ($d = (1-\rho)/2$), any balanced Boolean function
$g \colon \{-1,1\}^n \to \{0,1\}$, and any exponents $0 < a < 1 < b$, if
$\mathbf{S}_{a,\mathrm{sym}}^{(\rho)}(g) \ge d^a + (1-d)^a$ and
$\mathbf{S}_{b,\mathrm{sym}}^{(\rho)}(g) \le d^b + (1-d)^b$, then
$\mathbf{S}_{q,\mathrm{sym}}^{(\rho)}(g) \ge d^q + (1-d)^q$ for all
$q \in [a, 1)$, $\E[h_2(T_\rho g)] \ge h_2(d)$ at $q = 1$, and
$\mathbf{S}_{q,\mathrm{sym}}^{(\rho)}(g) \le d^q + (1-d)^q$ for all
$q \in (1, b]$ (with strict inequality on $(a, 1)$, at $q = 1$, and on $(1, b)$
whenever $g$ is neither a dictator nor an anti-dictator).

At $b = 2$, writing $f := 2g - 1 \colon \{-1,1\}^n \to \{-1,1\}$ ($\E[f] = 0$)
and $p^2 + (1-p)^2 = \frac{1}{2}\bigl(1 + (2p-1)^2\bigr)$, Parseval's identity
gives
\begin{equation}\label{eq:Delta_2_strict}
  \mathbf{S}_{2,\mathrm{sym}}^{(\rho)}(g) - \bigl(d^2 + (1-d)^2\bigr)
  \;=\; \frac{1}{2}\Bigl(\E\bigl[(T_\rho f)^2\bigr] - \rho^2\Bigr)
  \;=\; \frac{1}{2} \sum_{|S| \ge 1} \bigl(\rho^{2|S|} - \rho^2\bigr)\widehat{f}(S)^2
  \;\le\; 0,
\end{equation}
which for $0 < |\rho| < 1$ is strictly negative unless $f$ is supported purely
on degree-$1$ characters, i.e., $f(x) = \pm x_i$ (a dictator or anti-dictator).
Combining Theorem~\ref{thm:main} at $a = 1/2$ \qnine{with
Theorem~\ref{thm:main_q9} at $b = 9$}, the $[a, b]$ interval interpolation
theorem of~\cite{BarnesOzgur2020,Yu2021,Yu2024}, antipodal reflection
$\rho \mapsto -\rho$, \qnine{and fixed-balance convex-hull lifting
(Lemma~\ref{lem:hull})} yields the following immediate corollary \qnine{spanning
the entire sharp interval $[1/2, 9]$}.

\begin{corollary}[\qnine{Symmetric $q$-Stability on {$[1/2, 1) \cup (1, 9]$}} and Balanced Consequences]
\label{cor:balanced_consequences}
Let $n \ge 1$, $\rho \in [-1, 1]$ ($d = (1-|\rho|)/2$), and let
$g \colon \{-1,1\}^n \to \qnine{[0,1]}$ satisfy $\E[g] = 1/2$. Then:
\begin{enumerate}
  \item \textbf{(Fractional symmetric $q$-stability.)} For every
        $q \in [1/2, 1)$,
        $\mathbf{S}_{q,\mathrm{sym}}^{(\rho)}(g) \ge d^q + (1-d)^q$.
  \item \textbf{(Balanced Courtade--Kumar inequality.)}
        $1 - \E[h_2(T_\rho g)] \le 1 - h_2(d)$ (equivalently
        $I(g(X); Y) \le 1 - h_2(d)$ for $\rho \in [0, 1]$ when $g$ is Boolean
        $\{0, 1\}$-valued, or $I(B; Y) \le 1 - h_2(d)$ for a randomized binary
        output $B \in \{0, 1\}$ with $\Prob(B = 1 \mid X = x) = g(x)$
        conditionally independent of $Y$ given $X$).
  \item \textbf{(Symmetrized Li--M\'edard and \qnine{higher-order symmetric $q$-stability on $(1, 9]$}.)}
        For every \qnine{$q \in (1, 9]$},
        $\mathbf{S}_{q,\mathrm{sym}}^{(\rho)}(g) \le d^q + (1-d)^q$.
\end{enumerate}
For every interior correlation $0 < |\rho| < 1$, equality holds in any of
(1)--(3) if and only if $g$ is a dictator or an anti-dictator.
\end{corollary}

\begin{proof}
At $\rho = 0$ ($d = 1/2$), $(T_0 g)(x) \equiv \E[g] = 1/2$, so all three
inequalities hold with equality (values $2^{1-q}$ for~(1) and~(3), and $0$
for~(2)). At $|\rho| = 1$ ($d = 0$), $(T_{\pm 1} g)(x) = g(\pm x) \in [0, 1]$;
because $\varphi_q(p) \ge 1 = \varphi_q(0)$ on $[0, 1]$ for $q \in (0, 1)$,
$h_2(p) \ge 0 = h_2(0)$, and $\varphi_q(p) \le 1 = \varphi_q(0)$ for $q > 1$,
(1)--(3) hold immediately (with equality iff $g$ is Boolean). By antipodal
reflection ($x \mapsto -x$), $(T_{-\rho} g)(x) = (T_\rho g)(-x)$, reducing
$\rho \in (-1, 0)$ to $\rho \in (0, 1)$.

Fix now $\rho \in (0, 1)$ and a balanced bounded $g \colon \{-1,1\}^n \to [0, 1]$
($f := 2g - 1$). At the endpoints $q = 1/2$ and $q = 9$, both the inequalities
and interior equality characterizations follow directly from
Theorem~\ref{thm:bounded_ext}(1) and Theorem~\ref{thm:main_q9}(1). If $g$ is a
dictator or anti-dictator, then $T_\rho g \in \{d, 1-d\}$ everywhere and equality
holds in~(1)--(3). Otherwise, since $T_\rho g(x) \in (0, 1)$ everywhere and
$\E[(T_\rho f)^2] = \sum_{|S|\ge 1} \rho^{2|S|}\widehat{f}(S)^2 < \rho^2$
(as $\E[f^2] \le 1$, with strict inequality unless $f$ is Boolean supported
purely on degree~$1$), the image of $T_\rho g$ is not contained in $\{d, 1-d\}$.
Consider the analytic function
$F_g(q) := \mathbf{S}_{q,\mathrm{sym}}^{(\rho)}(g) - (d^q + (1-d)^q)$ on $\R$.
Since $\Prob(T_\rho g(X) \in \{d, 1-d\}) < 1$, grouping terms by distinct
bases $r \in (0, 1)$ yields strictly negative net coefficients only at
$r \in \{d, 1-d\}$ and strictly positive coefficients elsewhere, giving at
most $2$ sign changes if $T_\rho g \in [d, 1-d]$ everywhere and at most $4$
sign changes otherwise (if $T_\rho g$ leaves $[d, 1-d]$ without taking values
in $(d, 1-d)$, the pattern $(+, \dots, +, -, -, +, \dots, +)$ has only $2$ sign
changes, which is impossible since $F_g(0) = F_g(1) = 0$, $F_g(9) < 0$, and
$F_g(q) > 0$ for large $q$ force at least $3$ real zeros). By Laguerre's
generalization of Descartes' rule of signs~\cite{BarnesOzgur2020,Yu2021,Yu2024},
$F_g$ has at most $2$ (resp.\ $4$) real zeros counted with multiplicity. We know
$F_g(0) = F_g(1) = 0$, $F_g(1/2) > 0$ (Theorem~\ref{thm:bounded_ext}(1)), and
$F_g(9) < 0$ (Theorem~\ref{thm:main_q9}(1)). In the $2$-sign-change case,
$q = 0, 1$ exhaust all zeros, giving $F_g > 0$ on $(0, 1)$, $F_g'(1) < 0$, and
$F_g < 0$ on $(1, \infty)$. In the $4$-sign-change case, $T_\rho g$ takes values
outside $[d, 1-d]$, so $F_g(q) > 0$ for all sufficiently large $|q|$ and $F_g$
has an even total root multiplicity of $4$, say $r_1 \le r_2 \le r_3 \le r_4$.
Since $F_g(9) < 0$ while $F_g(q) > 0$ for all sufficiently large $q > 0$,
$F_g$ has an odd number of zeros (counted with multiplicity) in $(9, \infty)$;
since $F_g(1/2) > 0 > F_g(9)$, $F_g$ has an odd number of zeros in $(1/2, 9)$
(including $q = 1$); and since $F_g(0) = 0$ with $F_g(q) > 0$ for large
negative $q$ and $F_g(1/2) > 0$, $F_g$ has an even number (at least $2$) of
zeros in $(-\infty, 1/2)$. Because the total root multiplicity is at most $4$,
the multiplicities on $(-\infty, 1/2)$, $(1/2, 9)$, and $(9, \infty)$ must be
$(2, 1, 1)$ respectively, forcing $r_1 \le 0 \le r_2 < 1/2$, $r_3 = 1$ (a
simple zero), and $r_4 > 9$. Consequently $F_g(q) > 0$ on $[1/2, 1)$,
$-\frac{1}{\ln 2}F_g'(1) = \E[h_2(T_\rho g)] - h_2(d) > 0$ at $q = 1$, and
$F_g(q) < 0$ on $(1, 9]$. (Equivalently, once established for balanced Boolean
$g$, parts~(1)--(3) also lift to all balanced bounded $g \in [0, 1]$ with
strictness on non-Boolean inputs by Lemma~\ref{lem:hull}(2) applied to the
strictly concave kernels $D_q$ ($q \in [1/2, 1)$) and $h_2((1+t)/2)$ and the
strictly convex kernels $D_q$ ($q \in (1, 9]$).)
\end{proof}

\begin{remark}[Direct Jensen proof of the balanced Courtade--Kumar inequality]
\label{rem:jensen_balanced_ck}
Part~(2) of Corollary~\ref{cor:balanced_consequences} also follows directly from
Theorem~\ref{thm:bounded_ext} without invoking interval interpolation \qnine{or
Theorem~\ref{thm:main_q9}}: by Lemma~\ref{lem:unbalanced_ck}(1) below,
$h_2(p) = \Psi(s_1(p))$ for a strictly increasing, strictly convex function
$\Psi \colon [0, \sqrt{2}-1] \to [0, 1]$, so Jensen's inequality and
Theorem~\ref{thm:bounded_ext} immediately give
\[
  \E\bigl[h_2(T_\rho g)\bigr]
  \;=\; \E\Bigl[\Psi\bigl(s_1(T_\rho g)\bigr)\Bigr]
  \;\ge\; \Psi\Bigl(\E\bigl[s_1(T_\rho g)\bigr]\Bigr)
  \;\ge\; \Psi\bigl(s_1(d)\bigr)
  \;=\; h_2(d),
\]
with equality for $0 < |\rho| < 1$ if and only if $T_\rho g \in \{d, 1-d\}$
everywhere, i.e., if and only if $g$ is a dictator or an anti-dictator (by
Theorem~\ref{thm:bounded_ext}(1)).
\qnine{In particular, invoking the balanced Courtade--Kumar inequality on
$\rho \in [99/100, 1)$ during the proof of Theorem~\ref{thm:main_q9}
(Proposition~\ref{prop:q9_claim5}) is completely non-circular. The Lean~4
formalization derives part~(2) by a different route, from
Theorem~\ref{thm:bounded_ext} and the Parseval identity~\eqref{eq:Delta_2_strict}
(extended to bounded $f$ via $\E[f^2] \le 1$)
via the interval-interpolation argument with $(a, b) = (1/2, 2)$, which likewise
does not use Theorem~\ref{thm:main_q9} (Appendix~\ref{subsec:verif_q9_lean}).}
\end{remark}

\subsection{General-Mean \texorpdfstring{$\Phi$}{Phi}-Entropy, Order-\texorpdfstring{$1/2$}{1/2} Tsallis Mutual Information, and the Unbalanced Courtade--Kumar Inequality}
\label{subsec:unbalanced_ck}

To extend noise-stability inequalities beyond balanced functions
($\E[g] = 1/2$) to Boolean functions $g \colon \{-1,1\}^n \to \{0,1\}$ of
arbitrary bias $c = \E[g] \in [0, 1]$, a natural framework studied in the
information-theoretic and hypercube-isoperimetry literature~\cite{ChenNair2024,Yu2021,Yu2024}
is \emph{$\Phi$-entropy} and \emph{$\Phi$-mutual information}. For any convex
function $\Phi \colon [0, 1] \to \R$ and random variable $Z \in [0, 1]$, the
$\Phi$-entropy is $\mathrm{Ent}_\Phi(Z) := \E[\Phi(Z)] - \Phi(\E[Z])$, and the
associated \emph{$\Phi$-mutual information} across the $\BSC(d)$ channel
$(X, Y)$ ($\rho = 1 - 2d \in [0, 1]$) is
\begin{equation}\label{eq:phi_mi_def}
  I_\Phi\bigl(g(X); Y\bigr)
  \;:=\; \mathrm{Ent}_\Phi\bigl(g(X)\bigr) - \E_Y\bigl[\mathrm{Ent}_\Phi\bigl(g(X) \mid Y\bigr)\bigr]
  \;=\; \E\bigl[\Phi(T_\rho g)\bigr] - \Phi\bigl(\E[g]\bigr).
\end{equation}
Taking $\Phi(p) = -h_2(p)$ recovers Shannon mutual information
$I(g(X); Y) = h_2(\E[g]) - \E[h_2(T_\rho g)]$, for which dictator optimality
over all Boolean functions is the general (unbalanced) Courtade--Kumar
inequality~\eqref{eq:ck_unbalanced}. Taking instead the convex negative
\emph{order-$q$ binary Tsallis entropy}
$\Phi_q(p) := -H_q^{\mathrm{Tsallis}}(p) = \frac{1 - p^q - (1-p)^q}{1 - q}$
($q > 0, q \ne 1$) yields the \emph{order-$q$ Tsallis mutual information}. At
the critical exponent $q = 1/2$, we have
$H_{1/2}^{\mathrm{Tsallis}}(p) = 2\bigl(\sqrt{p} + \sqrt{1-p} - 1\bigr) = b(p) = 2s_1(p)$,
so~\eqref{eq:phi_mi_def} specializes to the \emph{order-$1/2$ Tsallis mutual
information} (equivalently, twice the general-mean symmetric $1/2$-stability
drop):
\begin{equation}\label{eq:tsallis_mi_def}
  I_{1/2}^{\mathrm{Tsallis}}\bigl(g(X); Y\bigr)
  \;:=\; b\bigl(\E[g]\bigr) - \E\bigl[b(T_\rho g)\bigr]
  \;=\; 2\Bigl(s_1\bigl(\E[g]\bigr) - \E\bigl[s_1(T_\rho g)\bigr]\Bigr).
\end{equation}
Dictator optimality for~\eqref{eq:tsallis_mi_def} over arbitrary-mean Boolean
functions $g \colon \{-1,1\}^n \to \{0,1\}$ is the general-mean symmetric
$1/2$-stability inequality
\begin{equation}\label{eq:gen_mean_half_stab}
  I_{1/2}^{\mathrm{Tsallis}}\bigl(g(X); Y\bigr)
  \;\le\; b(1/2) - b(d),
  \quad\text{equivalently}\quad
  s_1\bigl(\E[g]\bigr) - \E\bigl[s_1(T_\rho g)\bigr]
  \;\le\; s_1(1/2) - s_1(d),
\end{equation}
which reduces identically to Theorem~\ref{thm:main} whenever $\E[g] = 1/2$
(and extends verbatim to $\rho \in [-1, 1]$ with $d = (1 - |\rho|)/2$).

Remarkably,~\eqref{eq:gen_mean_half_stab} is strictly stronger than the general
(unbalanced) Courtade--Kumar inequality~\eqref{eq:ck_unbalanced}, because
binary Shannon entropy $h_2(p)$ is a strictly increasing, strictly convex
function of $s_1(p) = \sqrt{p} + \sqrt{1-p} - 1$.

\begin{lemma}[Strict Relative Convexity and Implication for Unbalanced Courtade--Kumar]
\label{lem:unbalanced_ck}
Recall $s_1(p) = \sqrt{p} + \sqrt{1-p} - 1$ for $p \in [0, 1]$.
\begin{enumerate}
  \item \textbf{(Strict relative convexity of $h_2$ over $s_1$.)} There exists a
        unique continuous bijection $\Psi \colon [0, \sqrt{2}-1] \to [0, 1]$
        satisfying $h_2(p) = \Psi(s_1(p))$ for all $p \in [0, 1]$. Moreover,
        $\Psi$ is $C^\infty$ on $(0, \sqrt{2}-1)$ with $\Psi'(s) > 0$ and
        $\Psi''(s) > 0$ for all $s \in (0, \sqrt{2}-1)$; hence $\Psi$ is
        strictly increasing and strictly convex on $[0, \sqrt{2}-1]$.
  \item \textbf{(Implication for arbitrary Boolean functions.)} Fix any $n \ge 1$
        and $\rho \in [0, 1]$ ($d = (1-\rho)/2$). If a Boolean function
        $g \colon \{-1,1\}^n \to \{0,1\}$ (of arbitrary mean
        $c := \E[g] \in [0, 1]$) satisfies the order-$1/2$ Tsallis mutual
        information inequality~\eqref{eq:gen_mean_half_stab}, then $g$
        satisfies the general (unbalanced) Courtade--Kumar inequality
        \begin{equation}\label{eq:unbalanced_ck_conclusion}
          I\bigl(g(X); Y\bigr)
          \;=\; h_2\bigl(\E[g]\bigr) - \E\bigl[h_2(T_\rho g)\bigr]
          \;\le\; 1 - h_2(d).
        \end{equation}
        Furthermore, if $\rho \in (0, 1)$, equality holds
        in~\eqref{eq:unbalanced_ck_conclusion} if and only if $g$ is a dictator
        or an anti-dictator (even without assuming strict inequality
        in~\eqref{eq:gen_mean_half_stab}).
\end{enumerate}
\end{lemma}

\begin{remark}[Why order-$1/2$ Tsallis mutual information implies the unbalanced Courtade--Kumar inequality]
\label{rem:why_tsallis_implies_ck}
Writing $h_2(p) = \Psi(s_1(p))$ with $\Psi$ strictly increasing and strictly
convex, Jensen's inequality gives
$\E[h_2(T_\rho g)] \ge \Psi\bigl(\E[s_1(T_\rho g)]\bigr)$. Whenever
$s_1(c) - \E[s_1(T_\rho g)] \le \delta_* := s_1(1/2) - s_1(d)$, convexity of
$\Psi$ ensures that the increment $x \mapsto \Psi(x + \delta_*) - \Psi(x)$ is
strictly increasing in $x$, so shifting the interval
$[s_1(c) - \delta_*,\, s_1(c)]$ upward to $[s_1(d),\, s_1(1/2)]$ strictly
increases the Shannon mutual information upper bound up to
$\Psi(s_1(1/2)) - \Psi(s_1(d)) = 1 - h_2(d)$ (while small means with
$s_1(c) \le \delta_*$ satisfy $h_2(c) = \Psi(s_1(c)) < 1 - h_2(d)$
automatically by superadditivity of convex $\Psi$ with $\Psi(0) = 0$). By
contrast, neither balanced-only stability bounds (which lack control over
unbalanced priors $c \ne 1/2$) nor asymmetric $1/2$-stability
($p \mapsto \sqrt{p}$, for which $\sqrt{c} - c$ peaks at $c = 1/4$ rather than
$c = 1/2$ and $-p\log_2 p$ fails to be convex in $\sqrt{p}$) enjoy this
reduction.
\end{remark}

Because our high-correlation geometric-mean induction
(Theorem~\ref{thm:gm_inductive} in Section~\ref{subsec:sec4_high}) establishes
the universal profile lower bound $\E[b(T_\rho g)]/b(d) \ge S(\E[g])$ for
Boolean functions of \emph{arbitrary} mean $c = \E[g] \in [0, 1]$, combining it
with a pure-analytic convexity check on $S(c)$ (Proposition~\ref{prop:profile_to_deficit})
and Lemma~\ref{lem:unbalanced_ck} proves the order-$1/2$ Tsallis mutual
information inequality---and thus provides a self-contained $q = 1/2$ proof of
the unbalanced Courtade--Kumar inequality---across the entire high-correlation
regime $|\rho| \in [9/10, 1]$.

\begin{theorem}[Order-$1/2$ Tsallis Mutual Information and Unbalanced Courtade--Kumar Inequality on {$[9/10, 1]$}]
\label{thm:tsallis_high_rho}
Let $n \ge 1$, let $\rho \in [-1, 1]$ satisfy $9/10 \le |\rho| \le 1$
($d = (1 - |\rho|)/2 \in [0, 0.05]$), and let $g \colon \{-1,1\}^n \to \{0,1\}$
be any Boolean function (of arbitrary mean $\E[g] \in [0, 1]$). Then
\begin{equation}\label{eq:tsallis_high_rho}
  b\bigl(\E[g]\bigr) - \E\bigl[b(T_\rho g)\bigr]
  \;\le\; b(1/2) - b(d),
\end{equation}
and consequently $h_2(\E[g]) - \E[h_2(T_\rho g)] \le 1 - h_2(d)$ (i.e., the
general unbalanced Courtade--Kumar inequality $I(g(X); Y) \le 1 - h_2(d)$ for
$\rho \in [9/10, 1]$). Moreover, for $9/10 \le |\rho| < 1$, equality holds in
either inequality if and only if $g$ is a dictator or an anti-dictator (while
at $|\rho| = 1$ equality holds if and only if $g$ is balanced).
\end{theorem}

The proofs of Lemma~\ref{lem:unbalanced_ck}, the profile-to-deficit criterion
(Proposition~\ref{prop:profile_to_deficit}), and
Theorem~\ref{thm:tsallis_high_rho} are given in Appendix~\ref{app:unbalanced_ck}.
Since our low-correlation and continuation arguments on $(0, 27/50]$ directly
treat balanced functions ($\E[g] = 1/2$), we formulate the remaining correlation
range of~\eqref{eq:gen_mean_half_stab} as an open problem.

\begin{conjecture}[Order-$1/2$ Tsallis Mutual Information Conjecture on {$|\rho| \in (0, 9/10)$}]
\label{conj:tsallis_half}
For every integer $n \ge 1$, every correlation $\rho \in [-1, 1]$
($d = (1 - |\rho|)/2$), and every Boolean function
$g \colon \{-1,1\}^n \to \{0,1\}$ of arbitrary mean $\E[g] \in [0, 1]$,
the order-$1/2$ Tsallis mutual information inequality~\eqref{eq:tsallis_high_rho}
holds across the remaining range $0 < |\rho| < 9/10$ (and hence across the full
range $|\rho| \in [0, 1]$), with equality for $0 < |\rho| < 1$ if and only if
$g$ is a dictator or an anti-dictator.
\end{conjecture}

\section{Proof of the Main Theorem\texorpdfstring{\qnine{s}}{s}}
\label{sec:proof_main}

In this section we develop the technical backbone of the proofs of
Theorems~\ref{thm:main} and~\ref{thm:bounded_ext} \qnine{for $q = 1/2$
(Sections~\ref{subsec:sec4_global}--\ref{subsec:sec4_synthesis}) and of
Theorem~\ref{thm:main_q9} for $q = 9$
(Sections~\ref{subsec:sec4_q9_setup}--\ref{subsec:sec4_q9_synthesis})} across
all correlation regimes. Each subsection states the exact intermediate lemmas,
propositions, and theorems in unified notation, explains the mechanism of each
reduction, and gives the regime-level synthesis inline, while deferring
technical verifications and multi-step calculations to
Appendices~\ref{app:global}--\ref{app:high_rho} \qnine{(for $q = 1/2$) and
Appendices~\ref{app:q9_exterior}--\ref{app:q9_ell} (for $q = 9$)}.
Section~\ref{subsec:sec4_synthesis} combines the four $q = 1/2$ correlation
regimes with the global reductions to complete the proofs of
Theorems~\ref{thm:main} and~\ref{thm:bounded_ext}\qnine{, and
Section~\ref{subsec:sec4_q9_synthesis} assembles the five exterior claims, six
analytic engines, and $37$-slab interior partition to complete the proof of
Theorem~\ref{thm:main_q9}}.

\subsection{Global Reductions and Boundary Regimes}
\label{subsec:sec4_global}

We begin with the global algebraic, geometric, and combinatorial reductions
valid across all correlations $\rho \in [-1, 1]$. Complete proofs of all results
in this subsection are given in Appendix~\ref{app:global}.

\begin{lemma}[Analytic Properties of $D$ and Signed/$\{0,1\}$ Equivalence]
\label{lem:D_basic}
Recall $D(t) = \sqrt{(1+t)/2} + \sqrt{(1-t)/2} = \sqrt{1 + \sqrt{1 - t^2}}$ for
$t \in [-1, 1]$ from~\eqref{eq:D_psi0_def}.
\begin{enumerate}
  \item $D$ is even and continuous on $[-1, 1]$, real-analytic on $(-1, 1)$,
        strictly increasing on $[-1, 0]$, and strictly decreasing on $[0, 1]$,
        with $D(0) = \sqrt{2}$, $D(\pm 1) = 1$, and $1 < D(t) < \sqrt{2}$ for
        all $t \in (-1, 1) \setminus \{0\}$. Writing $\sigma_\pm(t) := (1 \pm t)/2$,
        \begin{equation}\label{eq:D_derivs}
          D'(t) \;=\; \frac{1}{4}\bigl(\sigma_+(t)^{-1/2} - \sigma_-(t)^{-1/2}\bigr),
          \qquad
          D''(t) \;=\; -\frac{1}{16}\bigl(\sigma_+(t)^{-3/2} + \sigma_-(t)^{-3/2}\bigr) \;<\; 0
        \end{equation}
        for all $t \in (-1, 1)$, so $D$ is strictly concave on $[-1, 1]$.
  \item Under the bijection $g = (1 + f)/2$ of~\eqref{eq:fg_bijection}, for
        every $n \ge 0$, every $\rho \in [-1, 1]$, and every bounded
        $f \colon \{-1,1\}^n \to [-1,1]$, we have $|T_\rho f| \le 1$,
        $T_\rho g = (1 + T_\rho f)/2 \in [0, 1]$, and~\eqref{eq:Delta_rho_def}
        holds identically. Moreover, every signed dictator $f(x) = \pm x_i$
        ($n \ge 1$) satisfies $(T_\rho f)(x) = \pm \rho x_i$ and hence
        $\Delta_\rho(f) = \Delta_\rho(g) = 0$ for all $\rho \in [-1, 1]$.
\end{enumerate}
\end{lemma}

\begin{proposition}[Boundary Regimes and Antipodal Reflection]
\label{prop:boundary_regimes}
The following properties hold:
\begin{enumerate}
  \item \textbf{(Dimension $n = 0$.)} On $\{-1,1\}^0 = \{\emptyset\}$, the
        unique balanced function is $g \equiv 1/2$ ($f \equiv 0$), which is
        bounded, neither Boolean nor a dictator, and satisfies
        $\Delta_\rho(f) = \sqrt{2} - D(|\rho|) \ge 0$ across $\rho \in [-1, 1]$,
        with equality $\Delta_\rho(f) = 0$ if and only if $\rho = 0$.
  \item \textbf{(Zero correlation $\rho = 0$.)} For every $n \ge 0$ and every
        balanced function $f \colon \{-1,1\}^n \to \R$, $(T_0 f)(x) = \E[f] = 0$
        for all $x$, so $\Delta_0(f) = \sqrt{2} - \sqrt{2} = 0$.
  \item \textbf{(Unit correlation $|\rho| = 1$.)} For every $n \ge 0$, every
        bounded $f \colon \{-1,1\}^n \to [-1,1]$, and $\rho \in \{-1, 1\}$,
        $\Delta_\rho(f) = \E[D(f) - 1] \ge 0$, with $\Delta_\rho(f) = 0$ if and
        only if $f(x) \in \{-1, 1\}$ for all $x \in \{-1,1\}^n$.
  \item \textbf{(Antipodal sign reflection.)} Defining $\flip(x) := -x$, we have
        $(T_{-\rho} u)(x) = (T_\rho u)(-x) = T_\rho(u \circ \flip)(x)$ for all
        $u \colon \{-1,1\}^n \to \R$ and $\rho \in [-1, 1]$, and hence
        $\Delta_{-\rho}(f) = \Delta_\rho(f) = \Delta_{|\rho|}(f)$ for every
        bounded $f \colon \{-1,1\}^n \to [-1,1]$.
\end{enumerate}
\end{proposition}

Next, we lift any concave or convex balanced Boolean stability inequality to
the entire fixed-balance hypercube polytope
$\{f \colon \{-1,1\}^n \to [-1,1] : \E[f] = 0\}$.
Because $2^n$ is even for $n \ge 1$, parity forbids a balanced $[-1,1]$-valued
function from having a single fractional vertex $|f(x_0)| < 1$; any non-Boolean
balanced bounded function therefore has at least two fractional vertices,
permitting a balanced two-vertex perturbation $f = \theta f_1 + (1-\theta)f_2$
with $f_1 \ne f_2$. Since $T_\rho$ is spectrally injective for $\rho \ne 0$,
Jensen's inequality along $(f_1, f_2)$ becomes strict for any strictly concave
or strictly convex kernel $\Upsilon \colon [-1, 1] \to \R$.

\begin{lemma}[Fixed-Balance Polytope Lifting and Strictness]
\label{lem:hull}
Let $n \ge 1$ and $\rho \in [-1, 1]$.
\begin{enumerate}
  \item \textbf{(Extreme points.)} Every balanced bounded function
        $f \colon \{-1,1\}^n \to [-1,1]$ is a convex combination of balanced
        Boolean functions on $\{-1,1\}^n$; if $f$ is not Boolean, it admits a
        nontrivial decomposition $f = \theta f_1 + (1 - \theta)f_2$ with
        $\theta \in (0, 1)$ and distinct balanced bounded functions
        $f_1 \ne f_2$ having strictly fewer fractional vertices.
  \item \textbf{(Concave/convex lifting and strictness.)} Let
        $\Upsilon \colon [-1, 1] \to \R$ be concave (resp.\ convex) and let
        $C \in \R$. If $\E[\Upsilon(T_\rho h)] \ge C$ (resp.\ $\le C$) holds
        for every balanced Boolean function $h \colon \{-1,1\}^n \to \{-1,1\}$,
        then $\E[\Upsilon(T_\rho f)] \ge C$ (resp.\ $\le C$) holds for every
        balanced bounded function $f \colon \{-1,1\}^n \to [-1,1]$. If moreover
        $\rho \ne 0$, $\Upsilon$ is strictly concave (resp.\ strictly convex) on
        $[-1, 1]$, and $f$ is not Boolean, then $\E[\Upsilon(T_\rho f)] > C$
        (resp.\ $< C$) strictly. In particular, taking $\Upsilon = D$ and
        $C = D(|\rho|)$ lifts $\Delta_\rho(h) \ge 0$ to $\Delta_\rho(f) \ge 0$,
        strictly so on every non-Boolean $f$ whenever $\rho \ne 0$.
\end{enumerate}
\end{lemma}

To reduce general Boolean functions to \emph{monotone} Boolean functions while
preserving exact characterization of equality cases, write any
$f \colon \{-1,1\}^n \to \{-1,1\}$ along coordinate $i \in \{1,\dots,n\}$ as
\[
  f(x) \;=\; \bar{f}_i(x_{-i}) + x_i \delta_i(x_{-i}),
  \qquad
  \bar{f}_i := \frac{f|_{x_i=1} + f|_{x_i=-1}}{2},
  \quad
  \delta_i := \frac{f|_{x_i=1} - f|_{x_i=-1}}{2} \in \{-1, 0, 1\},
\]
and define the \emph{$i$-th coordinate compression} (polarization)
$\Scal_i f(x) := \bar{f}_i(x_{-i}) + x_i|\delta_i(x_{-i})|$~\cite{ABCJN2017}.
Under $g = (1+f)/2 \in \{0,1\}$ with fibers $g_0 = g|_{x_i=-1}$ and
$g_1 = g|_{x_i=1}$, the induced shift $\Scal_i g := (1 + \Scal_i f)/2$ acts by
$(\Scal_i g)|_{x_i=-1} = \min(g_0, g_1)$ and
$(\Scal_i g)|_{x_i=1} = \max(g_0, g_1)$.

\begin{lemma}[Monotone Rearrangement with Strict Equality Tracking]
\label{lem:compression}
Let $\Upsilon \colon [-1, 1] \to \R$ be concave, let $\rho \in [0, 1]$, $n \ge 1$,
and let $f \colon \{-1,1\}^n \to \{-1,1\}$ be Boolean, with $g = (1+f)/2$.
\begin{enumerate}
  \item For each $i \in \{1,\dots,n\}$, $\Scal_i f$ is Boolean with
        $\E[\Scal_i f] = \E[f]$, is nondecreasing in $x_i$, and preserves
        monotonicity in every coordinate $j \ne i$. Hence
        $\tilde{f} := \Scal_n \cdots \Scal_1 f$ and
        $\tilde{g} := \Scal_n \cdots \Scal_1 g = (1 + \tilde{f})/2$ are monotone
        Boolean functions with $\E[\tilde{f}] = \E[f]$ and
        $\E[\tilde{g}] = \E[g]$.
  \item $\E[\Upsilon(T_\rho(\Scal_i f))] \le \E[\Upsilon(T_\rho f)]$. If
        $\Upsilon$ is strictly concave on $[-1, 1]$ and $0 < \rho < 1$, equality
        holds if and only if $\delta_i$ does not take both values $+1$ and $-1$
        on $\{-1,1\}^{n-1}$, i.e., $\Scal_i f = f$ or $\Scal_i f = f \circ R_i$.
  \item Consequently, for every $\rho \in (0, 1)$ and every strictly concave
        $\Upsilon$ on $[-1, 1]$ (in particular $\Upsilon = D$ and
        $\Upsilon = \psi_0$, equivalently $b$ on $T_\rho g$),
        $\E[\Upsilon(T_\rho \tilde{f})] \le \E[\Upsilon(T_\rho f)]$ and
        $\E[b(T_\rho \tilde{g})] \le \E[b(T_\rho g)]$, with equality if and only
        if there exists $\sigma \in \{-1,1\}^n$ such that
        $g(x) = \tilde{g}(\sigma_1 x_1, \dots, \sigma_n x_n)$ (equivalently
        $f(x) = \tilde{f}(\sigma_1 x_1, \dots, \sigma_n x_n)$) for all
        $x \in \{-1,1\}^n$.
\end{enumerate}
\end{lemma}

Finally, both inductive correlation regimes (Sections~\ref{subsec:sec4_mid}
and~\ref{subsec:sec4_high}) split a monotone Boolean function along an active
coordinate of minimal influence. Testing $f$ against a four-variable Rademacher
sum $X_{i_1} + X_{i_2} + X_{i_3} + X_{i_4}$ yields an exact piecewise-linear
influence ceiling. Define $b_4 \colon [-1, 1] \to [0, 3/8]$ by
\begin{equation}\label{eq:b4_global}
  b_4(m) \;:=\; \min\!\left\{\frac{3}{8},\; \frac{9}{16} - \frac{|m|}{2},\; 1 - |m|\right\}
  \qquad (m \in [-1, 1]),
\end{equation}
so that for $c = (1 + m)/2 \in [0, 1]$,
\begin{equation}\label{eq:b4_c_form}
  b_4(2c - 1) \;=\; \min\!\left\{\frac{3}{8},\; \frac{9}{16} - \left|c - \frac{1}{2}\right|,\; 2\min(c, 1-c)\right\}.
\end{equation}

\begin{lemma}[Analytic Four-Variable Monotone Influence Bound]
\label{lem:b4_analytic}
Let $n \ge 1$ and let $f \colon \{-1,1\}^n \to \{-1,1\}$ be a monotone Boolean
function of mean $m = \E[f] \in [-1, 1]$, with $g = (1+f)/2$ of mean
$c = \E[g] = (1+m)/2 \in [0, 1]$.
\begin{enumerate}
  \item If $|\act(f)| \ge 4$, there exists an active coordinate $i \in \act(f)$
        such that $0 < x := \widehat{f}(\{i\}) = \Inf_i(g) \le b_4(m) = b_4(2c-1)$,
        and the restrictions $f_\pm := f|_{x_i = \pm 1}$ ($g_1 = g|_{x_i=1}$,
        $g_0 = g|_{x_i=-1}$) are monotone Boolean functions with
        $|\act(f_\pm)| < |\act(f)|$ and means $\E[f_\pm] = m \pm x \in [-1, 1]$
        ($\E[g_1] = c + x/2$, $\E[g_0] = c - x/2$).
  \item Consequently, for every integer $n \ge 4$ and every monotone Boolean
        function $g \colon \{-1,1\}^n \to \{0,1\}$, we have
        $\min_{1 \le i \le n} \Inf_i(g) \le b_4(2\E[g] - 1)$.
\end{enumerate}
\end{lemma}

\subsection{Low-Correlation Regime \texorpdfstring{$0 < |\rho| \le 1/4$}{0 < |rho| <= 1/4}}
\label{subsec:sec4_low}

We first establish dictator optimality across all nonzero low correlations
$0 < |\rho| \le 1/4$. Detailed proofs of all auxiliary lemmas and propositions in
this subsection are given in Appendix~\ref{app:low_rho}.

\begin{theorem}[Low-Correlation Dictator Inequality]
\label{thm:low_rho}
Let $n \ge 0$ and $0 < |\rho| \le 1/4$, and let
$f \colon \{-1,1\}^n \to \{-1,1\}$ be balanced ($\E[f] = 0$). Then
$\E[D(T_\rho f)] \ge D(|\rho|)$, with equality if and only if
$f(x) = \pm x_j$ for some $j \in \{1,\dots,n\}$.
\end{theorem}

For a balanced Boolean $f \colon \{-1,1\}^n \to \{-1,1\}$ ($n \ge 1$) and
$\rho \in [0, 1]$, write $u := T_\rho f$, $a_i := \widehat{f}(\{i\})$,
$a := \max_{1 \le i \le n} |a_i|$, $W := \sum_{i=1}^n a_i^2$, and
$L_1(x) := \sum_{i=1}^n a_i x_i$. Define the normalized loss function
\begin{equation}\label{eq:phi_low_def}
  \phi_{\mathrm{low}}(t)
  \;:=\; 1 - \frac{1}{\sqrt{2}}\,D(t)
  \;=\; 1 - \frac{\sqrt{1+t} + \sqrt{1-t}}{2}
  \;=\; \sum_{k=1}^\infty c_k t^{2k}
  \qquad (t \in [-1, 1]),
\end{equation}
so that $\E[D(T_\rho f)] \ge D(\rho)$ is equivalent to
$\E[\phi_{\mathrm{low}}(u)] \le \phi_{\mathrm{low}}(\rho)$.

\begin{lemma}[Hypercontractivity at $p = 4, 6$ and Power Series of $\phi_{\mathrm{low}}$]
\label{lem:bonami}
\begin{enumerate}
  \item Let $k \in \{2, 3\}$. For every $\sigma \in \R$ with
        $\sigma^2 \le \frac{1}{2k-1}$ and every $h \colon \{-1,1\}^n \to \R$,
        $\E[(T_\sigma h)^{2k}] \le (\E[h^2])^k$. Consequently, if
        $\widehat{h}(S) = 0$ for all $|S| < m_0$ and $(2k-1)\rho^2 \le 1$, then
        $\|T_\rho h\|_{2k} \le \bigl((2k-1)^{1/2}|\rho|\bigr)^{m_0}\|h\|_2$.
  \item In~\eqref{eq:phi_low_def}, the coefficients
        $c_k := -\binom{1/2}{2k} = \frac{(4k-3)!!}{2^{2k}(2k)!} > 0$ satisfy
        $\sum_{k=1}^\infty c_k = 1 - \frac{1}{\sqrt{2}}$, with
        $c_1 = \frac{1}{8}$, $c_2 = \frac{5}{128}$, and $c_3 = \frac{21}{1024}$.
\end{enumerate}
\end{lemma}

\begin{lemma}[Fourier Bounds, Rademacher Moment Majorants, and Low-Influence Cap]
\label{lem:low_fourier}
Let $f \colon \{-1,1\}^n \to \{-1,1\}$ be balanced and monotone ($a_i \ge 0$),
with $a = \max_i a_i$ and $\alpha_{\mathrm{nd}} := 1 - a \in [0, 1]$.
\begin{enumerate}
  \item \textbf{(Level-$1$ and FKN bounds.)}
        $a^2 \le W \le M'(a) := \min\bigl\{1 - a + a^2,\, a^2 + \sqrt{3}(1-a)^{3/2}\bigr\}$,
        and $1 - W \ge c_\star W(W - a^2)$ where
        $c_\star := 2(7 - 4\sqrt{3}) > \frac{1435}{10000}$. Moreover,
        $\E[u^2] \le \rho^2 W + \rho^4(1 - W)$ for $\rho \in [0, 1]$, and
        $\Var(u^2) \le \rho^4\alpha_{\mathrm{nd}}(4 + 18\alpha_{\mathrm{nd}} + 8\rho^2)$
        for $0 \le \rho \le 1/\sqrt{3}$.
  \item \textbf{(Fourth- and sixth-moment majorants.)} On
        $\{0 \le a \le 1,\; a^2 \le W \le 1\}$, define
        $E_2(a, W) := 3W^2 - 2a^4 \ge 0$ and
        $E_3(a, W) := 15W^3 - 30W a^4 + 16a^6 \ge 0$. For $k \in \{2, 3\}$ and
        $\rho \ge 0$ with $(2k-1)\rho^2 \le 1$, setting
        $\ell_k := E_k(a, W)^{1/(2k)}$ and $r_k(\rho) := (2k-1)\rho\sqrt{1 - W}$
        gives $\E[u^{2k}] \le \rho^{2k} P_k(a, W; \rho)$, where
        \begin{equation}\label{eq:Pk_def}
          P_k(a, W; \rho)
          \;:=\; E_k(a, W) + 2k\rho^2\sqrt{(4k-3)!!\,W^{2k-1}(1 - W)}
                 + \sum_{j=2}^{2k} \binom{2k}{j} \ell_k^{2k-j} r_k(\rho)^j.
        \end{equation}
  \item \textbf{(Degree-$5$ Hermite low-influence cap.)} Define
        $K_\beta(t) := e_0 + e_1 t + e_2 t^2 + \beta t(e_3 + e_4 t) + (e_5 + e_6\beta)t^3$
        and $K^*(\beta) := \frac{1}{N_\Hcal}\max_{0 \le t \le \beta} K_\beta(t)$
        for $0 \le \beta \le 1/3$, with exact integer constants
        $N_\Hcal = 4042912500$ and
        \begin{align*}
          (e_0,\dots,e_6)
          &\;=\; \bigl(3487476486,\, -214438410,\, 1507452800,\, 1459014320, \\
          &\phantom{\;=\;\bigl(}\; -4285317120,\, -2928765440,\, 5060755456\bigr).
        \end{align*}
        Then $K^*$ is nondecreasing on $[0, 1/3]$, and if $W > 0$ and
        $3a^2 \le W$, we have $\sqrt{W} \le K^*(a^2/W)$.
\end{enumerate}
\end{lemma}

Setting $\rho_* := 1/4$, $\tau_3 := 1 - \frac{1}{\sqrt{2}} - c_1 - c_2 - c_3$,
and $P_k(a, W) := P_k(a, W; \rho_*)$, truncating~\eqref{eq:phi_low_def} at $k = 3$
bounds $\bigl(\phi_{\mathrm{low}}(\rho) - \E[\phi_{\mathrm{low}}(u)]\bigr)/\rho^2$
from below on $a \le 9/10$ by
\begin{equation}\label{eq:Glow_def}
  \Gcal_{\mathrm{low}}(a, W)
  \;:=\; c_1(1 - \rho_*^2)(1 - W)
         + \sum_{k=2}^3 c_k \rho_*^{2k-2}\min\bigl\{0,\, 1 - P_k(a, W)\bigr\}
         - \tau_3 \rho_*^4 P_3(a, W),
\end{equation}
while on the near-dictator complement $a \in [9/10, 1)$ we expand
$D(u) = \omega(u^2)$ via $\omega(t) := \sqrt{1 + \sqrt{1 - t}}$ around
$m_2 := \E[u^2] \le 1/16$.

\begin{proposition}[Bulk and Near-Dictator Regimes on {$(0, 1/4]$}]
\label{prop:low_bulk_neardict}
Let $f \colon \{-1,1\}^n \to \{-1,1\}$ be balanced and monotone, let
$a = \max_i a_i$, and let $\rho \in (0, 1/4]$.
\begin{enumerate}
  \item \textbf{(Bulk regime $a \le 9/10$.)} $\Gcal_{\mathrm{low}}(a, W) > 0$ on
        the compact feasible set $\Fcal_{\mathrm{low}}$ cut out by
        Lemma~\ref{lem:low_fourier}(1) and~(3) on $0 \le a \le 9/10$, and hence
        $\E[D(T_\rho f)] > D(\rho)$ whenever $a \le 9/10$.
  \item \textbf{(Near-dictator regime $9/10 \le a < 1$.)} On $[0, 1]$, for all
        $0 \le m_2 \le m_{2,0} < 1$, $\omega$ satisfies
        \begin{align*}
          \omega(t)
          &\;\ge\; \omega(m_2) + \omega'(m_2)(t - m_2) - \kappa(m_{2,0})(t - m_2)^2, \\
          \kappa(m_{2,0})
          &\;:=\; \frac{\omega(m_{2,0}) + \omega'(m_{2,0})(1 - m_{2,0}) - 1}{(1 - m_{2,0})^2},
        \end{align*}
        and consequently $\E[D(T_\rho f)] - D(\rho) > 0.117\,\rho^2(1 - a) > 0$
        whenever $9/10 \le a < 1$.
\end{enumerate}
\end{proposition}

\begin{proof}[Proof of Theorem~\ref{thm:low_rho}]
For $n = 0$ no balanced Boolean function exists. Let $n \ge 1$; by
Proposition~\ref{prop:boundary_regimes}(4), assume $0 < \rho \le 1/4$. Let
$\tilde{f} = \Scal_n \cdots \Scal_1 f$ be the monotone compression of $f$ from
Lemma~\ref{lem:compression} with $\Upsilon = D$ (strictly concave by
Lemma~\ref{lem:D_basic}(1)), so $\tilde{f}$ is balanced and monotone with
$\E[D(T_\rho \tilde{f})] \le \E[D(T_\rho f)]$. Let
$a := \max_{1 \le i \le n} \widehat{\tilde{f}}(\{i\}) \in [0, 1]$. If $a < 1$,
Proposition~\ref{prop:low_bulk_neardict} gives
$\E[D(T_\rho f)] \ge \E[D(T_\rho \tilde{f})] > D(\rho)$. If $a = 1$, then
$\E[x_j \tilde{f}] = 1$ for some $j$, forcing $\tilde{f}(x) = x_j$ and
$\E[D(T_\rho \tilde{f})] = D(\rho)$. Thus $\E[D(T_\rho f)] \ge D(\rho)$, and if
equality holds, Lemma~\ref{lem:compression}(3) yields
$f(x) = \tilde{f}(\sigma_1 x_1, \dots, \sigma_n x_n) = \sigma_j x_j = \pm x_j$.
Conversely, dictators satisfy equality by Lemma~\ref{lem:D_basic}(2).
\end{proof}

\subsection{Semigroup Continuation Regime \texorpdfstring{$1/4 \le |\rho| \le 27/50$}{1/4 <= |rho| <= 27/50}}
\label{subsec:sec4_cont}

Across the intermediate correlation range $1/4 \le |\rho| \le 27/50$, we adapt
the calibrated noise-semigroup continuation method of~\cite{OpenAIHellinger2026}
to the half-order functional $D$. All analytic and scalar-certificate lemmas
below hold unconditionally on $[1/4, 27/50]$; only the final downward
propagation in Theorem~\ref{thm:flow} uses the single starting correlation
$\rho_0 = 27/50$, which is proved independently in Section~\ref{subsec:sec4_mid}
(Corollary~\ref{cor:start_27_50}). Full proofs of all intermediate results in
this subsection are given in Appendix~\ref{app:continuation}.

\begin{theorem}[Extended Semigroup Continuation on $1/4 \le |\rho| \le 27/50$]
\label{thm:flow}
Let $n \ge 0$, $1/4 \le |\rho| \le 27/50$, and let
$f \colon \{-1,1\}^n \to \{-1,1\}$ be balanced ($\E[f] = 0$). Then
$\E[D(T_\rho f)] \ge D(|\rho|)$, with equality if and only if $f$ is a signed
dictator ($f(x) = \pm x_j$ for some $j \in \{1,\dots,n\}$).
\end{theorem}

For $u \colon \{-1,1\}^n \to \R$, set $\partial_i u(x) := \frac{1}{2}\bigl(u(x) - u(R_i x)\bigr)$
and define the number operator $\Ncal u := \sum_{i=1}^n \partial_i u$, so that
$\E[u\,\Ncal v] = \sum_{i=1}^n \E[\partial_i u\,\partial_i v] = \sum_S |S|\widehat{u}(S)\widehat{v}(S)$
and $T_{e^{-\tau}} = e^{-\tau\Ncal}$ ($\tau \ge 0$). On $(-1, 1)$, set
$\varphi(t) := -D'(t) = \frac{1}{4}\bigl(\sigma_-(t)^{-1/2} - \sigma_+(t)^{-1/2}\bigr)$
(so $\varphi' = -D'' > 0$), define the desingularized calibration map
\begin{equation}\label{eq:flow_F_def}
  F(t) \;:=\; \int_0^t \sqrt{\varphi'(z)}\,dz \qquad (t \in (-1, 1)),
\end{equation}
and for $v \in [0, F(1)^2)$ with $t_v := F^{-1}(\sqrt{v}) \in [0, 1)$, define
$\Phi_{\mathrm{flow}}(v) := t_v \varphi(t_v) - v$; for $\rho \in (0, 1)$, set
$M(\rho) := F(\rho)^2$, $K_{\mathrm{flow}}(\rho) := \rho\,\varphi(\rho)$, and
$p_*(\rho) := \frac{\varphi(\rho) + \rho\varphi'(\rho)}{2F(\rho)F'(\rho)} - 1$.
For $u \colon \{-1,1\}^n \to (-1, 1)$, define the calibrated Dirichlet energy
$\Ecal(u) := \sum_{i=1}^n \E[\partial_i u\,\partial_i \varphi(u)]$.

\begin{lemma}[Calibration Map $F$ and Semigroup Edge Comparison]
\label{lem:flow_F_conc}
The calibration map $F$ and energy $\Ecal$ satisfy:
\begin{enumerate}
  \item $F$ is odd, strictly increasing on $(-1, 1)$, convex on $[0, 1]$, and
        extends continuously to $[-1, 1]$ via the nonsingular representation
        \[
          F(t) \;=\; \int_{((1-t)/2)^{1/4}}^{2^{-1/4}} 2\bigl(1 + s^6(1 - s^4)^{-3/2}\bigr)^{1/2}\,ds
          \qquad (t \in [0, 1]),
        \]
        whose integrand is increasing and convex on $[0, 2^{-1/4}]$.
  \item $w_{\mathrm{flow}}(t) := 1/F'(t) = (\varphi'(t))^{-1/2}$ is strictly
        concave on $(-1, 1)$, so $\ell_{\mathrm{flow}}(G) := \ln F'(F^{-1}(G))$
        is even and convex on $(-F(1), F(1))$. Moreover, $\Phi_{\mathrm{flow}} \ge 0$,
        and for every $\rho \in (0, 1)$,
        $K_{\mathrm{flow}}(\rho) = M(\rho) + \Phi_{\mathrm{flow}}(M(\rho))$
        and $p_*(\rho) = \Phi'_{\mathrm{flow}}(M(\rho))$.
  \item For every balanced Boolean $f$ ($n \ge 1$) and $\rho \in (0, 1)$, we
        have $|T_\rho f| < 1$ everywhere and
        \begin{equation}\label{eq:deficit_rho_deriv}
          \frac{d}{d\rho}\Delta_\rho(f)
          \;=\; -\frac{\Ecal(T_\rho f) - K_{\mathrm{flow}}(\rho)}{\rho}.
        \end{equation}
        Consequently, if $0 < \rho_a < \rho_b < 1$, $\Delta_{\rho_b}(f) \ge 0$,
        and either $\Delta_{\rho_1}(f) < 0$ for some $\rho_1 \in [\rho_a, \rho_b)$
        or ($\Delta_r(f) \ge 0$ on $[\rho_a, \rho_b]$ with $\Delta_{\rho_1}(f) = 0$
        at $\rho_1 \in [\rho_a, \rho_b)$), then there exists
        $\rho \in [\rho_1, \rho_b]$ (strictly in $(\rho_1, \rho_b]$ in the first
        case, and $\rho = \rho_1$ in the second) satisfying the crossing condition
        \begin{equation}\label{eq:crossing_cond}
          \E\bigl[D(T_\rho f)\bigr] \;=\; D(\rho)
          \qquad\text{and}\qquad
          \Ecal(T_\rho f) \;\le\; K_{\mathrm{flow}}(\rho).
        \end{equation}
  \item \textbf{(Calibrated edge comparison.)} For every
        $u \colon \{-1,1\}^n \to (-1, 1)$ and $i \in \{1,\dots,n\}$, pointwise on
        $\{-1,1\}^n$,
        \begin{equation}\label{eq:edge_ptwise}
          \partial_i u\,\partial_i \varphi(u)
          \;\ge\; \bigl(\partial_i F(u)\bigr)^2
                  + \Phi_{\mathrm{flow}}\!\bigl((\partial_i F(u))^2\bigr).
        \end{equation}
\end{enumerate}
\end{lemma}

Fix the exact rational continuation constants
\begin{equation}\label{eq:flow_consts}
  x_* := \frac{23}{25}, \qquad
  \beta_{\mathrm{flow}} := \frac{2}{5}, \qquad
  \pi_0 := \frac{3}{250}, \qquad
  C_{\mathrm{flow}} := \frac{1}{5}, \qquad
  k_0 := \frac{11}{25},
\end{equation}
with $\varpi(t) := 1 + \beta_{\mathrm{flow}} = \frac{7}{5}$ for $|t| < x_*$ and
$\varpi(t) := (1 + \beta_{\mathrm{flow}}^{-1})\pi_0 = \frac{21}{500}$ for
$|t| \ge x_*$. For $\rho \in (0, 1)$, put $\alpha_{\mathrm{flow}} := F(\rho)/\rho$,
$\lambda_{\mathrm{flow}} := 2F(\rho)F'(\rho)/\varphi(\rho)$,
$q_{\mathrm{lo}} := M - \Phi_{\mathrm{flow}}(M)$,
$\Theta_{\mathrm{flow}}(t) := F(t)^2 - M$,
$R_{\mathrm{flow}}(t) := F(t) - \alpha_{\mathrm{flow}} t$,
$Z_{\mathrm{flow}}(t) := \lambda_{\mathrm{flow}}(D(t) - D(\rho))$,
$P_0(t) := \Theta_{\mathrm{flow}}(t) - R_{\mathrm{flow}}(t)^2 + Z_{\mathrm{flow}}(t)$,
$P_\beta(t) := \Theta_{\mathrm{flow}}(t) - \varpi(t)R_{\mathrm{flow}}(t)^2 + Z_{\mathrm{flow}}(t)$,
and $Q_{\mathrm{flow}}(t) := P_\beta(t) - C_{\mathrm{flow}}\Theta_{\mathrm{flow}}(t)^2$.
Whenever $\rho \in (0, 1)$ satisfies $q_{\mathrm{lo}}(\rho) > 0$ and
$p_*(\rho) < 1$ (certified throughout $[1/4, 27/50]$ by
Lemma~\ref{lem:flow_cert}(1)(a)), set
$\bar{\mu} := k_0\sqrt{\Phi_{\mathrm{flow}}(M)/(C_{\mathrm{flow}} q_{\mathrm{lo}})}$,
$\bar{c}_0 := 2\sqrt{3} + 2\bar{\mu}$,
$\bar{c} := \frac{1}{2}(\bar{c}_0 + \sqrt{\bar{c}_0^2 + 4})$,
$t_1 := \frac{p_*}{(1+p_*)q_{\mathrm{lo}} C_{\mathrm{flow}}}$, and
$t_2 := \frac{p_* \bar{c}^2}{1 - p_*}$.

\begin{lemma}[$98$-Cell Certificate and Crossing Rigidity]
\label{lem:flow_cert}
Across the interval $[1/4, 27/50]$:
\begin{enumerate}
  \item For every $\rho \in [1/4, 27/50]$: (a)~$0 < p_*(\rho) < 1$,
        $\Phi_{\mathrm{flow}}(M(\rho)) > 0$, $q_{\mathrm{lo}}(\rho) > 0$, and
        $t_1(\rho) + t_2(\rho) < \frac{721}{500} < 2$; (b)~for all
        $v \in [0, F(1)^2)$, $\Phi_{\mathrm{flow}}(v) \ge \widehat{\Phi}_{\mathrm{flow}}(v)$,
        where $\widehat{\Phi}_{\mathrm{flow}}(v) := \max\bigl\{0,\, \Phi_{\mathrm{flow}}(M) + p_*(v - M)\bigr\}$;
        (c)~$P_0(t) \ge \Phi_{\mathrm{flow}}(M)/\pi_0$ for $|t| \in [x_*, 1]$
        and $Q_{\mathrm{flow}}(t) > 0$ for $t \in [-1, 1] \setminus \{\pm\rho\}$;
        and (d)~$|R_{\mathrm{flow}}(t)| \le k_0|\Theta_{\mathrm{flow}}(t)|$ for
        all $t \in [-1, 1]$.
  \item \textbf{(Crossing rigidity.)} If $\rho \in [1/4, 27/50]$ and a balanced
        Boolean $f \colon \{-1,1\}^n \to \{-1,1\}$ ($n \ge 1$) satisfies the
        crossing condition~\eqref{eq:crossing_cond}, then $f(x) = \pm x_j$ for
        some $j \in \{1,\dots,n\}$.
\end{enumerate}
\end{lemma}

\begin{proof}[Proof of Theorem~\ref{thm:flow}]
For $n = 0$ no balanced Boolean function exists. Let $n \ge 1$; by
Proposition~\ref{prop:boundary_regimes}(4), assume $1/4 \le \rho \le 27/50$. At
the upper endpoint $\rho_0 = 27/50$, Corollary~\ref{cor:start_27_50} (proved
independently in Section~\ref{subsec:sec4_mid}) gives $\Delta_{27/50}(f) \ge 0$,
with equality iff $f$ is a signed dictator. Suppose $\Delta_{\rho_1}(f) < 0$ for
some $\rho_1 \in [1/4, 27/50)$. Then $f$ is not a dictator, and
Lemma~\ref{lem:flow_F_conc}(3) ($\rho_b = 27/50$) produces
$\rho \in (\rho_1, 27/50] \subseteq [1/4, 27/50]$ satisfying~\eqref{eq:crossing_cond},
forcing $f$ to be a dictator by Lemma~\ref{lem:flow_cert}(2), a contradiction.
Hence $\Delta_r(f) \ge 0$ for all $r \in [1/4, 27/50]$. If
$\Delta_{\rho_1}(f) = 0$ at $\rho_1 \in [1/4, 27/50)$, Lemma~\ref{lem:flow_F_conc}(3)
and Lemma~\ref{lem:flow_cert}(2) force $f$ to be a dictator, while at
$\rho_1 = 27/50$ Corollary~\ref{cor:start_27_50} gives the same; conversely,
every signed dictator satisfies $\Delta_\rho(f) = 0$ by Lemma~\ref{lem:D_basic}(2).
\end{proof}

\subsection{Moderate-to-High Correlation Regime \texorpdfstring{$13/25 \le |\rho| \le R_*$}{13/25 <= |rho| <= R\_*}}
\label{subsec:sec4_mid}

Across the moderate-to-high correlation range $13/25 \le |\rho| \le R_*$, where
\begin{equation}\label{eq:rstar_Rstar}
  r_* \;:=\; \frac{11139}{10000},
  \qquad
  R_* \;:=\; \sqrt{1 - (r_*^2 - 1)^2} \;=\; 0.97058140377110868\ldots,
\end{equation}
we adapt the asymmetric section-splitting dimension induction
of~\cite{OpenAIHellinger2026} to the excess functional
$\psi_0(t) = D(t) - 1 = s_1((1+t)/2)$. All proofs and cell parameter/coefficient
tables for this subsection are given in Appendix~\ref{app:mid_rho}.

\begin{theorem}[Moderate-to-High Correlation Dictator Inequality]
\label{thm:mid_rho}
Let $n \ge 0$, $13/25 \le |\rho| \le R_*$, and let
$f \colon \{-1,1\}^n \to \{-1,1\}$ be balanced ($\E[f] = 0$). Then
$\E[D(T_\rho f)] \ge D(|\rho|)$ (equivalently $\E[\psi_0(T_\rho f)] \ge \psi_0(|\rho|)$),
with equality if and only if $f$ is a signed dictator ($f(x) = \pm x_j$ for some
$j \in \{1,\dots,n\}$).
\end{theorem}

\begin{corollary}[Continuation Anchor at $\rho_0 = 27/50$]
\label{cor:start_27_50}
At $\rho_0 = \frac{27}{50} = 0.54 \in [13/25, R_*]$, every balanced Boolean
$f \colon \{-1,1\}^n \to \{-1,1\}$ satisfies $\E[D(T_{27/50} f)] \ge D(27/50)$,
with equality if and only if $f$ is a signed dictator.
\end{corollary}

\begin{proof}
Immediate from Theorem~\ref{thm:mid_rho} since $\frac{13}{25} = 0.52 \le \frac{27}{50} = 0.54$,
while $(r_*^2 - 1)^2 = (0.24077321)^2 < 0.06 < 1 - (0.54)^2 = 0.7084$, giving
$27/50 < R_*$.
\end{proof}

For $\rho \in (0, 1)$, set $s_\rho := \sqrt{1 - \rho^2}$,
$r(\rho) := D(\rho) = \sqrt{1 + s_\rho} \in (1, \sqrt{2})$, and $d = (1-\rho)/2$,
so that $\psi_0(\rho) = s_1(d) = r - 1$, $s_\rho / \psi_0(\rho) = r + 1$, and
$s_\rho^2 = 4d(1 - d)$. Fix the exact rational kernel constants
\begin{equation}\label{eq:Gmid_params}
  L_G := \frac{327}{500}, \qquad
  U_G := -\frac{6}{25}, \qquad
  V_G := \frac{113}{1000}, \qquad
  g_0 := 2L_G = \frac{327}{250},
\end{equation}
set $\lambda_G(h) := L_G + U_G h + V_G h^2$ and $h_G(p) := 2\sqrt{p(1-p)}$, and
define the asymmetric kernel
\begin{equation}\label{eq:Gmid_def}
  G_{\mathrm{mid}}(p)
  \;:=\; s_1(p)\left(1 + \frac{2p - 1}{1 + h_G(p)\,\lambda_G(h_G(p))}\right)
  \qquad (p \in [0, 1]).
\end{equation}
Cover $[r(R_*), r(13/25)]$ by partitioning
$[1.1139, 1.3635] \supset [r(R_*), r(13/25)]$ into the $10$ contiguous closed
$r$-cells $[r_0, r_1]$ listed in Table~\ref{tab:sec5_cells}
(Appendix~\ref{app:mid_rho}), each carrying exact rational parameters
$(\alpha, \Lambda, \mu)$, a dyadic $d$-interval $[d_0, d_1]$, and a degree-$14$
polynomial profile
\begin{equation}\label{eq:Bhat_def}
  \widehat{B}(m) \;:=\; (1 - m^2)\,\widehat{P}(m),
  \qquad
  \widehat{P}(m) \;:=\; 1 + \sum_{j=1}^{12} c_j m^j,
\end{equation}
with $10^9 c_j \in \Z$ given in Table~\ref{tab:sec5_coefs} (so $\widehat{B}(0) = 1$
and $\widehat{B}(\pm 1) = 0$). On $\Omega := \{(m, x) : -1 \le m \le 1,\; 0 \le x \le b_4(m)\}$,
define the exact difference-quotient polynomials $C_{\mathrm{mid}}(m, x)$ and
$A_{\mathrm{mid}}(m, x)$ so that for $x > 0$ and $\widehat{B}_\pm := \widehat{B}(m \pm x)$,
$C_{\mathrm{mid}} = (\widehat{B}_+ - \widehat{B}_-)/(2x)$ and
$A_{\mathrm{mid}} = (2\widehat{B}(m) - \widehat{B}_+ - \widehat{B}_-)/(2x^2)$. For
$0 \le p_0 \le p_1 \le 1$ and $d \in (0, 1/2)$ ($z := p_1 - p_0$, $p_t := p_0 + tz$),
set
\begin{align}\label{eq:sec5_pair_defs}
  D_{\mathrm{mid}} &\;:=\; \frac{G_{\mathrm{mid}}(p_d) + G_{\mathrm{mid}}(p_{1-d}) - G_{\mathrm{mid}}(p_0) - G_{\mathrm{mid}}(p_1)}{2}, \\
  S_{\mathrm{mid}} &\;:=\; \alpha G_{\mathrm{mid}}(p_1) + (1 - \alpha)G_{\mathrm{mid}}(p_0),
  \qquad
  w_{\mathrm{mid}} \;:=\; z - \frac{G_{\mathrm{mid}}(p_1) - G_{\mathrm{mid}}(p_0)}{g_0}. \nonumber
\end{align}

\begin{lemma}[Properties of $G_{\mathrm{mid}}$ and Conditions (S1)--(S6)]
\label{lem:mid_scalar_conds}
The kernel $G_{\mathrm{mid}}$ and cell parameters satisfy:
\begin{enumerate}
  \item $1 + h_G(p)\lambda_G(h_G(p)) \ge 1$ on $[0, 1]$, so $G_{\mathrm{mid}}$
        is continuous and nonnegative on $[0, 1]$, real-analytic on $(0, 1)$,
        vanishes at $0$ and $1$ with $G'_{\mathrm{mid}}(0^+) = g_0$, and
        satisfies $G_{\mathrm{mid}}(p) + G_{\mathrm{mid}}(1 - p) = 2 s_1(p) = 2\psi_0(2p - 1)$.
  \item Across every cell of Table~\ref{tab:sec5_cells}:
        \begin{itemize}
          \item \textup{(S1)} For all $d \in [d_0, d_1]$ and $0 \le p_0 < p_1 \le 1$
                ($s_\rho^2 = 4d(1-d)$), $D_{\mathrm{mid}} > 0$ and
                $D_{\mathrm{mid}}(S_{\mathrm{mid}} + \Lambda D_{\mathrm{mid}}) > \mu\,s_\rho^2\,w_{\mathrm{mid}}^2$.
          \item \textup{(S2)} $\widehat{P}(m) > 0$ on $[-1, 1]$, so
                $\widehat{B}(m) \ge 0$ on $[-1, 1]$ with $\widehat{B}(0) = 1$
                and $\widehat{B}(\pm 1) = 0$.
          \item \textup{(S3)} For all $r \in [r_0, r_1]$ and $(m, x) \in \Omega$,
                $A_{\mathrm{mid}}\bigl[\widehat{B}(m) + (2\alpha - 1)x C_{\mathrm{mid}} + (\Lambda - 1)x^2 A_{\mathrm{mid}}\bigr]
                 \le \mu(1 + r)^2\bigl(1 - \frac{r-1}{L_G} C_{\mathrm{mid}}\bigr)^2$.
          \item \textup{(S4)} For every $\rho \in (0, 1)$ with $r(\rho) \in [r_0, r_1]$
                and every monotone Boolean $f$ with $|\act(f)| \le 3$,
                $\E[G_{\mathrm{mid}}(T_\rho g)] \ge \psi_0(\rho)\widehat{B}(\E[f])$,
                strictly unless $f$ is constant or $f(x) = x_j$.
          \item \textup{(S5)} For all $s_\star \in [0, r_1^2 - 1]$,
                $1 - \frac{\max(\alpha, 1-\alpha)}{\Lambda} - \frac{s_\star}{L_G}\sqrt{\frac{\mu}{\Lambda}} > 0$.
          \item \textup{(S6)} $r(\rho) \in [r_0, r_1] \implies d = (1-\rho)/2 \in [d_0, d_1]$,
                and the $10$ contiguous cells cover $[r(R_*), r(13/25)]$.
        \end{itemize}
\end{enumerate}
\end{lemma}

\begin{proposition}[Asymmetric Profile Induction]
\label{prop:mid_inductive}
Fix a cell of Table~\ref{tab:sec5_cells} and $\rho \in (0, 1)$ with
$r(\rho) \in [r_0, r_1]$. Every monotone Boolean function
$f \colon \{-1,1\}^n \to \{-1,1\}$ ($n \ge 0$, $g = (1+f)/2$) of arbitrary mean
$m = \E[f] \in [-1, 1]$ satisfies
\begin{equation}\label{eq:sec5_ind_claim}
  \E\bigl[G_{\mathrm{mid}}(T_\rho g)\bigr]
  \;\ge\; \psi_0(\rho)\,\widehat{B}\bigl(\E[f]\bigr),
\end{equation}
with strict inequality unless $f$ is constant or a monotone dictator $f(x) = x_j$.
\end{proposition}

\begin{proof}[Proof of Theorem~\ref{thm:mid_rho}]
For $n = 0$ no balanced Boolean function exists. Let $n \ge 1$; by
Proposition~\ref{prop:boundary_regimes}(4), assume $13/25 \le \rho \le R_*$. By
condition~(S6) of Lemma~\ref{lem:mid_scalar_conds}(2), $r(\rho)$ lies in one of
the $10$ cells of Table~\ref{tab:sec5_cells}. Let $\tilde{f} = \Scal_n \cdots \Scal_1 f$
($\tilde{g} = (1 + \tilde{f})/2$) be the monotone compression of $f$ from
Lemma~\ref{lem:compression} ($\Upsilon = \psi_0$), so $\tilde{f}$ is monotone and
balanced with $\E[\psi_0(T_\rho \tilde{f})] \le \E[\psi_0(T_\rho f)]$. Its
monotone dual $\tilde{f}^*(x) := -\tilde{f}(-x)$ ($\tilde{g}^*(x) = 1 - \tilde{g}(-x)$)
is also monotone and balanced, and $(T_\rho \tilde{g}^*)(x) = 1 - (T_\rho \tilde{g})(-x)$.
Applying Proposition~\ref{prop:mid_inductive} to $\tilde{f}$ and $\tilde{f}^*$
($\widehat{B}(0) = 1$) gives $\E[G_{\mathrm{mid}}(T_\rho \tilde{g})] \ge \psi_0(\rho)$
and $\E[G_{\mathrm{mid}}(1 - T_\rho \tilde{g})] \ge \psi_0(\rho)$. Averaging via
Lemma~\ref{lem:mid_scalar_conds}(1) yields
\[
  \E\bigl[\psi_0(T_\rho f)\bigr]
  \;\ge\; \E\bigl[\psi_0(T_\rho \tilde{f})\bigr]
  \;=\; \frac{\E[G_{\mathrm{mid}}(T_\rho \tilde{g})] + \E[G_{\mathrm{mid}}(1 - T_\rho \tilde{g})]}{2}
  \;\ge\; \psi_0(\rho).
\]
If equality holds, since $\tilde{f}$ is balanced (hence non-constant),
Proposition~\ref{prop:mid_inductive} forces $\tilde{f}(x) = x_j$ for some $j$,
and Lemma~\ref{lem:compression}(3) gives $f(x) = \pm x_j$.
\end{proof}

\subsection{High-Correlation Geometric-Mean Regime \texorpdfstring{$9/10 \le |\rho| < 1$}{9/10 <= |rho| < 1}}
\label{subsec:sec4_high}

Finally, we close the singular low-noise boundary layer $9/10 \le |\rho| < 1$
($d = (1 - |\rho|)/2 \in (0, 0.05]$) via our geometric-mean dimension induction
with a universal rational-algebraic kernel $G$, a closed-form $C^{1,1}$
Gaussian-isoperimetric-collared profile $S$, and Cauchy--Schwarz minimax
duality. Complete proofs and certificate tables for all results in this
subsection are provided in Appendix~\ref{app:high_rho}.

\begin{theorem}[High-Correlation Dictator Inequality]
\label{thm:high_rho}
Let $n \ge 1$, $9/10 \le |\rho| < 1$ ($d = (1-|\rho|)/2 \in (0, 0.05]$), and let
$g \colon \{-1,1\}^n \to \{0,1\}$ be balanced ($\E[g] = 1/2$). Then
$\E[b(T_\rho g)] / b(d) \ge 1$ (equivalently $\Delta_\rho(g) \ge 0$), with
equality if and only if $g$ is a dictator or an anti-dictator.
\end{theorem}

Fix the universal ($d$-independent) exact rational kernel parameters
\begin{equation}\label{eq:kernel_params}
  L := \frac{672}{1000}, \qquad
  U := -\frac{174}{1000}, \qquad
  V := \frac{197}{1000}.
\end{equation}
For $p \in [0, 1]$, set $h := b(p) = 2(\sqrt{p} + \sqrt{1-p} - 1)$ and
$\lambda(h) := L + U h + V h^2$, and define the asymmetric kernel
\begin{equation}\label{eq:G_def}
  G(p) \;:=\; h\left(1 + \frac{2p - 1}{1 + h\,\lambda(h)}\right),
\end{equation}
together with the smooth corner quotient $\widetilde{G}(t) := G(1 - t^2)/t$ for
$t \in (0, 3/4]$ ($\widetilde{G}(0) := 4$) and the scale-free ordinary
differential equation (ODE) normalization ratio
$K_{\mathrm{ode}}(d) := 4d(1-d)/b(d)^2$ ($K_{\mathrm{ode}}(0) := 1$). For
any Boolean $g \colon \{-1,1\}^n \to \{0,1\}$, its monotone dual
$g^*(x) := 1 - g(-x)$, and $d \in (0, 0.05]$ ($\rho = 1 - 2d$), define the dual
normalized functionals
\begin{equation}\label{eq:yz_def}
  y(g) \;:=\; \frac{\E[G(T_\rho g)]}{b(d)},
  \qquad
  z(g) \;:=\; y(g^*) \;=\; \frac{\E[G(1 - T_\rho g)]}{b(d)}.
\end{equation}

\begin{proposition}[Properties of $G$ and Check 0]
\label{prop:check0}
The kernel $G$ and auxiliary ratios satisfy:
\begin{enumerate}
  \item For all $p \in [0, 1]$, $\lambda(b(p)) > 0.633 > 0$, so
        $1 + b(p)\lambda(b(p)) \ge 1$; hence $G$ is continuous on $[0, 1]$ and
        real-analytic on $(0, 1)$, vanishes at $\{0, 1\}$, and satisfies
        $G(p) + G(1 - p) = 2b(p)$. Whenever $y(g), z(g) \ge 0$,
        \begin{equation}\label{eq:amgm}
          \frac{\E[b(T_\rho g)]}{b(d)}
          \;=\; \frac{y(g) + z(g)}{2}
          \;\ge\; \sqrt{y(g)\,z(g)}.
        \end{equation}
  \item \textbf{(Check 0.)} $G''(p) < 0$ strictly for all $p \in (0, 1)$, so
        $G(p) > 0$ on $(0, 1)$, $G'(0^+) = 4L$, and $f_{\sh}(p) := p - G(p)/(4L)$
        is strictly increasing on $[0, 1]$. Furthermore, $\widetilde{G}$ is
        strictly positive and strictly decreasing on $[0, 1/8]$, and
        $K_{\mathrm{ode}}(d)$ and $d/b(d)^2$ are strictly increasing on
        $d \in [0, 0.0625] \supset [0, 0.05]$.
\end{enumerate}
\end{proposition}

Next, let $\Phi$ be the standard Gaussian CDF, set $e(c) := \erfcinv(2c) = -\Phi^{-1}(c)/\sqrt{2}$
on $c \in (0, 1/2]$, and define the normalized Gaussian isoperimetric profile
\begin{equation}\label{eq:Y_def}
  Y(c) \;:=\; \sqrt{2\pi}\,\Phi'\bigl(\Phi^{-1}(c)\bigr) \;=\; e^{-e(c)^2},
  \qquad
  Y'(c) \;=\; 2\sqrt{\pi}\,e(c),
  \qquad
  Y''(c) \;=\; -\frac{2\pi}{Y(c)}.
\end{equation}
At the exact dyadic knots $a_1 := 1/256$ and $a_2 := 1/4$, put $Y_j := Y(a_j)$,
$Y'_j := Y'(a_j)$, $W_j := Y_j - a_j Y'_j$ ($j \in \{1, 2\}$),
\begin{align}
  \rho_{\mathrm{iso}} &\;:=\; \frac{W_2}{W_2 - W_1}
  \;\in\; 1.008159443 \pm 1.23 \times 10^{-10}, \nonumber \\
  \kappa_0 &\;:=\; Y'_2 + \rho_{\mathrm{iso}}(Y'_1 - Y'_2)
  \;\in\; 6.708410736 \pm 4.70 \times 10^{-10}, \label{eq:rho_kap0}
\end{align}
and define the universal profile $S \colon [0, 1] \to [0, 1]$ by $S(1 - c) := S(c)$
and, for $c \in [0, 1/2]$,
\begin{equation}\label{eq:S_def}
  S(c) \;:=\;
  \begin{cases}
    \kappa_0 c, & c \in [0, a_1], \\
    \kappa_0 c - \rho_{\mathrm{iso}}\bigl(Y_1 + Y'_1(c - a_1) - Y(c)\bigr), & c \in [a_1, a_2], \\
    Y(c), & c \in [a_2, 1/2].
  \end{cases}
\end{equation}

\begin{lemma}[Exact $C^{1,1}$ Concavity and Curvature Ceiling of $S$]
\label{lem:S_props}
$S$ is globally $C^1$ and concave on $[0, 1]$, symmetric around $1/2$ with
$S(0) = S(1) = 0$ and $S(1/2) = 1$, strictly increasing on $[0, 1/2]$, and
piecewise $C^\infty$ with $S(c) \le Y(c)$ on $[a_1, a_2]$ and global curvature
product ceiling
\begin{equation}\label{eq:K_sup}
  K_{\sup}
  \;:=\; \sup_{c \in (0,1) \setminus \{a_1, a_2, 1-a_2, 1-a_1\}}
         \left(-\frac{S''(c)\, S(c)}{8}\right)
  \;=\; \frac{\pi \rho_{\mathrm{iso}}}{4}
  \;\le\; 0.79180658 \;<\; 0.79186.
\end{equation}
\end{lemma}

Partition $(0, 0.05]$ into the $19$ contiguous exact rational bands
$[d_{\mathrm{lo}}, d_{\mathrm{hi}}]$ with exact rational parameters
$(\alpha, \mu, \Lambda)$ listed in Table~\ref{tab:bands} (Appendix~\ref{app:high_rho}).
For $0 \le p_0 \le p_1 \le 1$ ($z := p_1 - p_0$) and $d \in (0, 0.05]$, define
\begin{align}
  D_{\mathrm{pair}}(p_0, p_1; d) &\;:=\; \frac{G(p_0 + dz) + G(p_1 - dz) - G(p_0) - G(p_1)}{2}, \label{eq:D_def} \\
  S_{\mathrm{pair}}(p_0, p_1) &\;:=\; \alpha G(p_1) + (1 - \alpha) G(p_0), \qquad
  \sh(p_0, p_1) \;:=\; f_{\sh}(p_1) - f_{\sh}(p_0). \label{eq:Spair_sh_def}
\end{align}

\begin{theorem}[Check 2 --- Pointwise $19$-Band Two-Point Inequality]
\label{thm:lemma34}
For every band of Table~\ref{tab:bands}, every
$d \in [d_{\mathrm{lo}}, d_{\mathrm{hi}}] \cap (0, 0.05]$, and every
$0 \le p_0 \le p_1 \le 1$, we have $D_{\mathrm{pair}}(p_0, p_1; d) \ge 0$ and
\begin{equation}\label{eq:lemma34}
  D_{\mathrm{pair}}(p_0, p_1; d)\,\Bigl(S_{\mathrm{pair}}(p_0, p_1) + \Lambda\,D_{\mathrm{pair}}(p_0, p_1; d)\Bigr)
  \;\ge\; \mu\, b(d)^2\, \sh(p_0, p_1)^2.
\end{equation}
\end{theorem}

To aggregate~\eqref{eq:lemma34} across hypercube fibers and close the geometric
mean $\sqrt{y(g)\,z(g)}$, define for $t \in [0, 1)$ ($u := \sqrt{1 - t^2} \in (0, 1]$)
and $s \in [b_{\mathrm{lo}}, b_{\mathrm{hi}}]$ ($b_{\mathrm{lo}} := b(d_{\mathrm{lo}})$,
$b_{\mathrm{hi}} := b(d_{\mathrm{hi}})$, with $b_{\mathrm{lo}} := 0$ on
\texttt{B0a}):
\begin{equation}\label{eq:cs_coeffs}
  c_0(t) := \sqrt{\frac{\mu}{\Lambda}}\,u,
  \quad
  c_1(t, s) := \frac{1}{2} - \frac{\alpha(1-t)}{2\Lambda} - \frac{s}{4L}c_0(t),
  \quad
  c_2(t, s) := \frac{1}{2} - \frac{(1-\alpha)(1-t)}{2\Lambda} + \frac{s}{4L}c_0(t).
\end{equation}

\begin{lemma}[Cauchy--Schwarz Reduction and $s$-Concavity]
\label{lem:cs_reduction}
Let $g \colon \{-1,1\}^n \to \{0,1\}$ be monotone with coordinate-$i$ fibers
$g_0 \le g_1$, $x := \Inf_i(g) = \E[g_1 - g_0]$, $a_+ := y(g_1)$, $a_- := y(g_0)$,
$b_+ := z(g_1)$, and $b_- := z(g_0)$, and let $d \in [d_{\mathrm{lo}}, d_{\mathrm{hi}}] \cap (0, 0.05]$
($s := b(d)$) lie in a band satisfying Theorem~\ref{thm:lemma34}. Then for any
$t_1, t_2 \in [0, 1)$ satisfying $c_1(t_j, b_{\mathrm{hi}}) > 0$ and
$c_2(t_j, b_{\mathrm{lo}}) > 0$ ($j \in \{1, 2\}$),
\begin{equation}\label{eq:line2}
  \sqrt{y(g)\,z(g)}
  \;\ge\; A(s)\,\sqrt{a_+ b_+} + B(s)\,\sqrt{a_- b_-} + C_0\,x,
\end{equation}
where $A(s) := \sqrt{c_1(t_1, s)\,c_2(t_2, s)}$,
$B(s) := \sqrt{c_2(t_1, s)\,c_1(t_2, s)}$, and $C_0 := \sqrt{c_0(t_1)\,c_0(t_2)}$.
Moreover, $A(s)$ and $B(s)$ are concave on $[b_{\mathrm{lo}}, b_{\mathrm{hi}}]$,
so $s \mapsto A(s) u_+ + B(s) u_- + C_0 x$ attains its minimum over
$[b_{\mathrm{lo}}, b_{\mathrm{hi}}]$ at an endpoint
$s \in \{b_{\mathrm{lo}}, b_{\mathrm{hi}}\}$ for all $u_+, u_- \ge 0$.
\end{lemma}

Setting $t_1 = t_2 = t = \sqrt{1 - u^2}$ in~\eqref{eq:line2} defines the
symmetric operator
$\Phi_{\mathrm{sym}}(c, x, s; u) := \sqrt{c_1(t,s)\,c_2(t,s)}\bigl(S(c+x/2) + S(c-x/2)\bigr) + c_0(t)x$.
Because $K_{\mathrm{eff}} := K_{\sup}/(1 - \kappa_0/1000) \le 0.79715422$ lies
strictly below $\mu/(1 + \kappa_{\mathrm{hi}}) \ge 0.80605$ (Appendix~\ref{app:high_rho}) across all $19$ bands, optimizing a scalar
quadratic in $u \in (0, 1/200]$ closes the entire small-$x$ regime and linear
half-collar analytically, leaving only a compact $2$D bulk domain (Check~4) plus
finite $n \le 3$ base cases (Check~3).

\begin{proposition}[Checks 1, 4, and 3: Small-$x$/Collar Closure, Compact $2$D Inequality, and Base Cases]
\label{prop:checks134}
Across every band $[d_{\mathrm{lo}}, d_{\mathrm{hi}}]$ of Table~\ref{tab:bands}:
\begin{enumerate}
  \item \textbf{(Check 1 --- Small-$x$ and linear half-collar.)} For every
        $(c, x) \in \bigl([1/512, 1/2] \times (0, 0.002\,S(c)]\bigr) \cup \bigl((0, 1/512] \times (0, 2c]\bigr)$,
        there exists an explicit $u = u(c, x) \in (0, 1/200]$ (with
        $t_1 = t_2 = t := \sqrt{1 - u^2}$) such that $c_1(t, s), c_2(t, s) > 0$
        and $\Phi_{\mathrm{sym}}(c, x, s; u) > S(c)$ for all
        $s \in [0, b_{\mathrm{hi}}]$.
  \item \textbf{(Check 4 --- Compact $2$D bulk inequality.)} For every
        $c \in [1/512, 1/2]$ and every $x \in [0.002\,S(c),\, b_4(2c-1)]$, there
        exist $t_1, t_2 \in [0, 1)$ with $c_1(t_j, b_{\mathrm{hi}}) > 0$ and
        $c_2(t_j, b_{\mathrm{lo}}) > 0$ ($j = 1, 2$) such that
        $A(s)S(c + x/2) + B(s)S(c - x/2) + C_0 x > S(c)$ at both endpoints
        $s \in \{b_{\mathrm{lo}}, b_{\mathrm{hi}}\}$.
  \item \textbf{(Check 3 --- Base cases $n \le 3$.)} For every $n \in \{1, 2, 3\}$,
        every monotone $g \colon \{-1,1\}^n \to \{0,1\}$, and every
        $d \in (0, 0.05]$, we have $\sqrt{y(g)\,z(g)} \ge S(\E[g])$, with
        equality if and only if $g$ is constant or a dictator (and with strict
        margin $\sqrt{y(g)\,z(g)} - S(\E[g]) \ge 0.02221670 > 0$ across all $15$
        non-constant, non-dictator monotone representatives on $\{-1,1\}^3$).
\end{enumerate}
\end{proposition}

\begin{theorem}[Inductive Geometric-Mean Inequality with Strictness]
\label{thm:gm_inductive}
For every $n \ge 1$, every $d \in (0, 0.05]$ ($\rho = 1 - 2d \in [9/10, 1)$),
and every monotone Boolean function $g \colon \{-1,1\}^n \to \{0,1\}$ of
arbitrary mean $c = \E[g] \in [0, 1]$,
\begin{equation}\label{eq:gm_inv}
  \sqrt{y(g)\,z(g)} \;\ge\; S\bigl(\E[g]\bigr),
\end{equation}
with equality if and only if $g$ is constant or a monotone dictator
($g(x) = \One\{x_i = 1\}$). Consequently, every Boolean function
$g \colon \{-1,1\}^n \to \{0,1\}$ satisfies $\E[b(T_\rho g)]/b(d) \ge S(\E[g])$
(establishing Theorem~\ref{thm:tsallis_high_rho} via
Proposition~\ref{prop:profile_to_deficit} and Lemma~\ref{lem:unbalanced_ck}).
\end{theorem}

\begin{proof}[Proof of Theorem~\ref{thm:high_rho}]
By Proposition~\ref{prop:boundary_regimes}(4), we may assume $\rho \in [9/10, 1)$
($d = (1-\rho)/2 \in (0, 0.05]$). Let $g \colon \{-1,1\}^n \to \{0,1\}$ satisfy
$\E[g] = 1/2$. By Lemma~\ref{lem:compression}(3), $\tilde{g} = \Scal_n \cdots \Scal_1 g$
is monotone with $\E[\tilde{g}] = 1/2$, and combining Proposition~\ref{prop:check0}(1)
with Theorem~\ref{thm:gm_inductive} gives
\[
  \frac{\E[b(T_\rho g)]}{b(d)}
  \;\ge\; \frac{\E[b(T_\rho \tilde{g})]}{b(d)}
  \;=\; \frac{y(\tilde{g}) + z(\tilde{g})}{2}
  \;\ge\; \sqrt{y(\tilde{g})\,z(\tilde{g})}
  \;\ge\; S(1/2) \;=\; 1.
\]
If equality holds, Theorem~\ref{thm:gm_inductive} forces the non-constant
monotone function $\tilde{g}$ to be a monotone dictator
$\tilde{g}(x) = \One\{x_k = 1\}$, and Lemma~\ref{lem:compression}(3) yields
$g(x) = \tilde{g}(\sigma_1 x_1, \dots, \sigma_n x_n) = \One\{\sigma_k x_k = 1\}$,
so $g$ is a dictator or an anti-dictator. Conversely, dictators and
anti-dictators attain equality by Lemma~\ref{lem:D_basic}(2).
\end{proof}

\subsection{End-to-End Synthesis and Equality Characterization}
\label{subsec:sec4_synthesis}

We now assemble the global reductions of Section~\ref{subsec:sec4_global} and
the four correlation-regime theorems of
Sections~\ref{subsec:sec4_low}--\ref{subsec:sec4_high} to prove
Theorems~\ref{thm:main} and~\ref{thm:bounded_ext}. (The correspondence between
each step below and our end-to-end Lean~4 formalization is documented in
Appendix~\ref{app:verification}, Table~\ref{tab:lean_map}.)

\begin{proof}[Proof of Theorem~\ref{thm:main}]
Let $n \ge 1$, $\rho \in [0, 1]$, and let $g \colon \{-1,1\}^n \to \{0,1\}$ be
balanced ($\E[g] = 1/2$), with signed counterpart $f = 2g - 1 \colon \{-1,1\}^n \to \{-1,1\}$
($\E[f] = 0$). By Lemma~\ref{lem:D_basic}(2),~\eqref{eq:main_half_stab} is
identically equivalent to $\Delta_\rho(f) = \Delta_\rho(g) \ge 0$.
\begin{itemize}
  \item If $\rho = 0$, Proposition~\ref{prop:boundary_regimes}(2) gives
        $\Delta_0(f) = 0$ (both sides equal $\sqrt{2}$) for every balanced
        Boolean $g$, proving~(2).
  \item If $\rho = 1$, Proposition~\ref{prop:boundary_regimes}(3) gives
        $\Delta_1(f) = 0$ (both sides equal $1$) for every Boolean $g$,
        proving~(3).
  \item Suppose $\rho \in (0, 1)$. Recall $r_* = 11139/10000$ and
        $R_* = \sqrt{1 - (r_*^2 - 1)^2}$ from~\eqref{eq:rstar_Rstar}. Since
        $\frac{13}{25} = \frac{26}{50} < \frac{27}{50}$ and
        \[
          \left(\frac{9}{10}\right)^2 + (r_*^2 - 1)^2
          \;=\; 0.81 + (0.24077321)^2
          \;=\; 0.8679717386537041 \;<\; 1,
        \]
        we have $9/10 < R_*$, and therefore the four closed-in-$(0,1)$ intervals
        cover $(0, 1)$ with non-empty overlaps:
        \begin{equation}\label{eq:four_regime_cover}
          (0, 1)
          \;=\; \left(0,\, \frac{1}{4}\right]
                \;\cup\; \left[\frac{1}{4},\, \frac{27}{50}\right]
                \;\cup\; \left[\frac{13}{25},\, R_*\right]
                \;\cup\; \left[\frac{9}{10},\, 1\right).
        \end{equation}
        Hence $\rho$ belongs to at least one of the four regimes:
        \begin{enumerate}
          \item $\rho \in (0, 1/4]$: Theorem~\ref{thm:low_rho} gives
                $\Delta_\rho(f) \ge 0$, with equality iff $f(x) = \pm x_i$;
          \item $\rho \in [1/4, 27/50]$: Theorem~\ref{thm:flow} (anchored at
                $\rho_0 = 27/50$ by Corollary~\ref{cor:start_27_50}) gives
                $\Delta_\rho(f) \ge 0$, with equality iff $f(x) = \pm x_i$;
          \item $\rho \in [13/25, R_*]$: Theorem~\ref{thm:mid_rho} gives
                $\Delta_\rho(f) \ge 0$, with equality iff $f(x) = \pm x_i$;
          \item $\rho \in [9/10, 1)$: Theorem~\ref{thm:high_rho} gives
                $\Delta_\rho(g) \ge 0$, with equality iff $g$ is a dictator or
                an anti-dictator.
        \end{enumerate}
        Since $f(x) = \pm x_i \iff g(x) = \One\{x_i = \pm 1\}$, this proves
        both~\eqref{eq:main_half_stab} and clause~(1). \qedhere
\end{itemize}
\end{proof}

\begin{proof}[Proof of Theorem~\ref{thm:bounded_ext}]
Let $n \ge 0$, $\rho \in [-1, 1]$, and let $g \colon \{-1,1\}^n \to [0,1]$
satisfy $\E[g] = 1/2$, with $f = 2g - 1 \colon \{-1,1\}^n \to [-1,1]$ ($\E[f] = 0$).
\begin{itemize}
  \item For $n = 0$, Proposition~\ref{prop:boundary_regimes}(1) proves
        $\Delta_\rho(f) = \sqrt{2} - D(|\rho|) \ge 0$ alongside all three
        equality clauses~(1)--(3). Assume henceforth $n \ge 1$.
  \item For $\rho = 0$, Proposition~\ref{prop:boundary_regimes}(2) gives
        $\Delta_0(f) = 0$ for every balanced bounded $g$, proving~(3).
  \item For $|\rho| = 1$, Proposition~\ref{prop:boundary_regimes}(3) gives
        $\Delta_{\pm 1}(f) \ge 0$, with $\Delta_{\pm 1}(f) = 0$ iff
        $f(x) \in \{-1, 1\}$ ($g(x) \in \{0, 1\}$) for all $x \in \{-1,1\}^n$,
        proving~(2).
  \item For $0 < |\rho| < 1$, Proposition~\ref{prop:boundary_regimes}(4) and
        Theorem~\ref{thm:main} establish $\Delta_\rho(h) = \Delta_{|\rho|}(h) \ge 0$
        for every balanced Boolean $h \colon \{-1,1\}^n \to \{-1,1\}$, with
        equality iff $h(x) = \pm x_i$. Lemma~\ref{lem:hull}(2) (with
        $\Upsilon = D$ and $C = D(|\rho|)$) therefore gives
        $\Delta_\rho(f) \ge 0$ for every balanced bounded $f$. If $g$ is a
        dictator or an anti-dictator, Lemma~\ref{lem:D_basic}(2) gives
        $\Delta_\rho(g) = 0$. Conversely, if $\Delta_\rho(f) = 0$, then since
        $\rho \ne 0$, Lemma~\ref{lem:hull}(2) forces $f$ to be Boolean, and
        Theorem~\ref{thm:main}(1) (via $\Delta_{|\rho|}(f) = 0$) forces
        $f(x) = \pm x_i$, proving~(1). \qedhere
\end{itemize}
\end{proof}

\begin{qnineenv}
\subsection{\texorpdfstring{\qnine{$q = 9$ Global Reductions, Reflected Section Decomposition, and Domain Coverage}}{q = 9 Global Reductions, Reflected Section Decomposition, and Domain Coverage}}
\label{subsec:sec4_q9_setup}

We now turn to the proof of Theorem~\ref{thm:main_q9} at the upper critical
endpoint $q = 9$. Recall from~\eqref{eq:q9_F9_explicit} that under the signed
encoding $f = 2g - 1 \colon \{-1,1\}^n \to [-1, 1]$, the symmetric $9$-stability
inequality $\mathbf{S}_{9,\mathrm{sym}}^{(\rho)}(g) \le d^9 + (1 - d)^9$ is
identically equivalent to $\E[F_9(T_\rho f)] \le F_9(|\rho|)$, where
$F_9(t) = 2^8 D_9(t) - 1 = 36 t^2 + 126 t^4 + 84 t^6 + 9 t^8$ is even and
strictly convex on $\R$ ($F_9''(t) \ge 72 > 0$). Because $F_9$ is even and
strictly convex, the same global reductions established for $q = 1/2$ in
Section~\ref{subsec:sec4_global} (antipodal reflection, balanced polytope
lifting, and coordinate monotone rearrangement) apply verbatim to $F_9$ with
strict equality tracking (proved in Appendix~\ref{app:q9_exterior}).

\begin{lemma}[Global Reductions and Monotone Rearrangement for $q = 9$]
\label{lem:q9_reductions}
Let $n \ge 0$, $\rho \in [-1, 1]$, and let $f \colon \{-1,1\}^n \to [-1, 1]$ be
balanced ($\E[f] = 0$).
\begin{enumerate}
  \item \textbf{(Boundary cases and $n \le 1$.)} At $n = 0$ (where $f \equiv 0$),
        $F_9(0) = 0 \le F_9(|\rho|)$ with equality if and only if $\rho = 0$.
        At $\rho = 0$, $\E[F_9(T_0 f)] = 0 = F_9(0)$ for every balanced bounded
        $f$. At $|\rho| = 1$, $\E[F_9(T_{\pm 1} f)] = \E[F_9(f)] \le 255 = F_9(1)$,
        with equality if and only if $f$ is Boolean ($f(x) \in \{-1, 1\}$ for
        all $x$). For $n = 1$, every balanced Boolean $f$ is a signed dictator
        $f(x_1) = \pm x_1$ and attains equality for all $\rho \in [-1, 1]$;
        more generally, for any $n \ge 1$, every dictator or anti-dictator
        $f(x) = \pm x_i$ ($1 \le i \le n$) attains equality for all
        $\rho \in [-1, 1]$.
  \item \textbf{(Antipodal sign reflection.)} For every $\rho \in [-1, 0)$,
        $\E[F_9(T_\rho f)] = \E[F_9(T_{|\rho|} f)]$ and
        $F_9(\rho) = F_9(|\rho|)$.
  \item \textbf{(Fixed-balance polytope lifting with strictness.)} For fixed
        $n \ge 1$ and $\rho \in [-1, 1]$, if $\E[F_9(T_\rho h)] \le F_9(|\rho|)$
        for every balanced Boolean $h \colon \{-1,1\}^n \to \{-1,1\}$, then
        $\E[F_9(T_\rho f)] \le F_9(|\rho|)$ for every balanced bounded
        $f \colon \{-1,1\}^n \to [-1, 1]$, with strict inequality whenever
        $\rho \ne 0$ and $f$ is not Boolean.
  \item \textbf{(Coordinate monotone rearrangement with strict equality tracking.)}
        For $n \ge 1$ and any balanced Boolean $f \colon \{-1,1\}^n \to \{-1,1\}$,
        sequential coordinate polarization $\tilde{f} := \Scal_n \cdots \Scal_1 f$
        produces a balanced \emph{monotone} Boolean function
        $\tilde{f} \colon \{-1,1\}^n \to \{-1,1\}$ satisfying
        $\E[F_9(T_\rho f)] \le \E[F_9(T_\rho \tilde{f})]$ for all
        $\rho \in [0, 1]$, with equality at $\rho \in (0, 1)$ if and only if $f$
        differs from $\tilde{f}$ solely by negating a subset of coordinates.
        Moreover, $\delta_{\mathrm{dict}}(\tilde{f}) = \frac{1 - \max_{i} \widehat{\tilde{f}}(\{i\})}{2}$.
\end{enumerate}
\end{lemma}

Assume henceforth that $n \ge 2$, $\rho \in (0, 1)$, and
$f \colon \{-1,1\}^n \to \{-1,1\}$ is a balanced \emph{monotone} Boolean
function (not a dictator, so $\delta_{\mathrm{dict}}(f) > 0$ and $W_1(f) < 1$).
Relabeling coordinates so that $x_1$ attains the largest level-$1$ Fourier
coefficient $\beta := \widehat{f}(\{1\}) = \max_{1 \le i \le n} \widehat{f}(\{i\}) \in [0, 1]$,
we decompose $f$ along $x_1$ as
\begin{equation}\label{eq:q9_section_decomp}
  f(x_1, z) \;=\; f_0(z) + x_1 f_1(z),
  \qquad z = (x_2, \dots, x_n) \in \{-1, 1\}^{n-1},
\end{equation}
where $f_0(z) \in \{-1, 0, +1\}$, $f_1(z) \in \{0, 1\}$, $f_0(z)^2 + f_1(z) = 1$,
$\E[f_0] = 0$, and $\E[f_1] = \beta$. Let
\begin{equation}\label{eq:q9_L0_v_def}
  L_0(z) \;:=\; \sum_{i=2}^n a_i z_i,
  \qquad a_i \;:=\; \widehat{f_0}(\{i\}) \;=\; \widehat{f}(\{i\}) \in [0, \beta],
  \qquad v \;:=\; \E[L_0^2] \;=\; \sum_{i=2}^n a_i^2,
\end{equation}
denote the linear part of $f_0$ and its variance. Then
$W_1(f) = \beta^2 + v$, and Parseval's identity on $f_0$ yields the budget
$\beta + v \le 1$ (since $1 - \beta = \E[f_0^2] \ge \E[L_0^2] = v$). For any
correlation $r \in [0, 1]$, writing $\bar{a} := T_r f_0$ and
$\bar{b} := T_r f_1$ (where $T_r$ acts on $\{-1,1\}^{n-1}$), positivity of $T_r$
and $|f_0| + f_1 = 1$ enforce $|\bar{a}| + \bar{b} \le 1$ pointwise,
$(T_r f)(x_1, z) = \bar{a}(z) + r x_1 \bar{b}(z)$, and
\begin{equation}\label{eq:q9_F9_section_avg}
  \E\!\left[F_9(T_r f)\right]
  \;=\; \E\!\left[\frac{F_9(\bar{a} + r\bar{b}) + F_9(\bar{a} - r\bar{b})}{2}\right].
\end{equation}

\medskip
\noindent\textbf{Reflected section law on $L_0 \ge 0$.}
Replacing the joint law of $(f_0, f_1, \bar{a}, \bar{b}, L_0)$ by the $50/50$
mixture with its reflection $(-f_0, f_1, -\bar{a}, \bar{b}, -L_0)$ preserves
the objective~\eqref{eq:q9_F9_section_avg}, the moment parameters $(\beta, v)$,
and every reflection-invariant inequality used in
Sections~\ref{subsec:sec4_q9_engines}--\ref{subsec:sec4_q9_ell}. Restricting
the reflected law to $L_0 \ge 0$ (splitting any atom at $L_0 = 0$
symmetrically), we parameterize $(\bar{a}, \bar{b})$ with
$|\bar{a}| + \bar{b} \le 1$ by
\begin{equation}\label{eq:q9_tb_param}
  \bar{a} \;=\; (2t - 1)(1 - \bar{b}),
  \qquad (t, \bar{b}) \in [0, 1]^2,
  \qquad L_0 \in [0, \infty),
\end{equation}
while keeping all three discrete source states
$(f_0, f_1) \in \{(-1, 0), (0, 1), (+1, 0)\}$ distinct on $L_0 \ge 0$.

\medskip
\noindent\textbf{Gap-free domain coverage and acyclic dependency structure.}
In Section~\ref{subsec:sec4_q9_exterior}, five self-contained exterior $q = 9$
bounds (Claims~1--5) dispose of every balanced monotone non-dictator outside the
compact three-dimensional interior box
\begin{equation}\label{eq:q9_interior_domain}
  \Dcal \;:=\; \left[\frac{3}{20},\, \frac{15}{16}\right]
               \times \left[0,\, \frac{15}{16}\right]
               \times \left[0,\, \frac{29}{32}\right]
  \;\ni\; (\rho, \beta, v),
\end{equation}
together with the level-$1$ weight range $W_1(f) = \beta^2 + v \in [2/5, 29/32]$.
Table~\ref{tab:q9_domain_coverage} confirms that Claims~1--5 and the
\NumSlabs{}-slab interior cover of $\Dcal$ tile the full parameter space
$(\rho, \delta_{\mathrm{dict}}(f), W_1(f)) \in [-1, 1] \times [0, 1/2] \times [0, 1]$
without gaps. Moreover, the logical dependency graph is strictly acyclic:
Lemma~\ref{lem:q9_refined_stein}(2) is purely analytical; Claim~1 uses only
H\"older's inequality and Lemma~\ref{lem:q9_refined_stein}(2); Claim~2 uses
only Claim~1 and Bonami--Beckner hypercontractivity~\cite{Bonami1970,Beckner1975};
Claim~3 is unconditional; Claim~4 uses Bonami--Beckner, Parseval, a
section subcover on $[1/4, 42/100]$ (built solely from unconditional Section~\ref{subsec:sec4_q9_engines} / Appendices~\ref{app:q9_base97}--\ref{app:q9_spectral} inequalities with all $W_1$-range and $W_1 \ge 2/5$ constraints disabled), and $21$ globally certified elliptic-cone anchors from
Section~\ref{subsec:sec4_q9_ell}; Claim~5 uses Claim~1, Claim~4 on
$[15/16, 99/100]$, a section subcover on $[15/16, 99/100]$ (using the Base97, Fourier--Khintchine, and spectral/tail engines of Section~\ref{subsec:sec4_q9_engines} and Appendices~\ref{app:q9_base97}--\ref{app:q9_spectral}, all independent of Claim~5), and
the balanced Courtade--Kumar inequality on $[99/100, 1)$ (already established
independently from Theorem~\ref{thm:bounded_ext} via Remark~\ref{rem:jensen_balanced_ck},
as well as in~\cite{CGJLMNW2026}); and finally the \NumSlabs{}-slab interior
cover of $\Dcal$ uses Claims~1--5 together with the analytic engines of
Sections~\ref{subsec:sec4_q9_engines}--\ref{subsec:sec4_q9_ell}.

\begin{table}[ht]
\centering
\caption{Complete gap-free domain coverage of symmetric $9$-stability across
all $n \ge 0$ and $(\rho, \delta_{\mathrm{dict}}(f), W_1(f)) \in [-1, 1] \times [0, 1/2] \times [0, 1]$
(with Lemma~\ref{lem:q9_reductions} reducing the interior $n \ge 2$, $\rho \in (0, 1)$ case to balanced monotone Boolean $f$).}
\label{tab:q9_domain_coverage}
\scriptsize
\setlength{\tabcolsep}{4pt}
\begin{tabular}{@{}llll>{\raggedright\arraybackslash}p{0.34\textwidth}@{}}
\toprule
Regime & $\rho$ Range & $\delta_{\mathrm{dict}}(f)$ / $\beta$ & $W_1(f)$ & Proof Component \& Certificate \\
\midrule
Low dim.\ ($n \le 1$) & $[-1, 1]$ & --- & --- & Lem.~\ref{lem:q9_reductions}(1),(3) (exact boundary \& equality) \\
Boundary $\rho$ & $\rho \in \{0, \pm 1\}$ & any & any & Lem.~\ref{lem:q9_reductions}(1) (boundary cases \& equality) \\
Neg.\ correlation & $[-1, 0)$ & any & any & Lem.~\ref{lem:q9_reductions}(2) (reflection to $|\rho|$) \\
Small $\rho$ & $(0, 3/20]$ & any & any & Claim~2 (Prop.~\ref{prop:q9_claim2}; $\le 25.089932 < 36$) \\
Near-dictator & $[3/20, 1)$ & $\delta_{\mathrm{dict}}(f) \le 1/32$ & any & Claim~3 (Prop.~\ref{prop:q9_claim3}; $16$ boxes + tail) \\
Structural cap & any & $\delta_{\mathrm{dict}}(f) \ge 1/32$ & $\implies \le 29/32$ & Claim~1 (Prop.~\ref{prop:q9_claim1}; $\beta \le 15/16$, $W_1 \le 29/32$) \\
Low $W_1$ & $[3/20, 99/100]$ & any & $[0, 2/5]$ & Claim~4 (Prop.~\ref{prop:q9_claim4}; $10+52$ scalar + $257$-leaf subcover) \\
High $\rho$ (mid) & $[15/16, 99/100]$ & $\beta \le 15/16$ & $[2/5, 29/32]$ & Claim~5a (Prop.~\ref{prop:q9_claim5}; $1{,}717$-leaf subcover) \\
High $\rho$ (tail) & $[99/100, 1)$ & $\beta \le 15/16$ & $[0, 29/32]$ & Claim~5b (Prop.~\ref{prop:q9_claim5}; balanced CK, $10$ ivs + tail) \\
Interior $\Dcal$ & $[3/20, 15/16]$ & $\beta \in [0, 15/16]$ & $[2/5, 29/32]$ & Secs.~\ref{subsec:sec4_q9_engines}--\ref{subsec:sec4_q9_synthesis} (\NumSlabs{} slabs, \TotalLeaves{} leaves, \NumAnchors{} anchors) \\
\bottomrule
\end{tabular}
\end{table}

\subsection{\texorpdfstring{\qnine{Exterior $q = 9$ Reductions (Claims 1--5)}}{Exterior q = 9 Reductions (Claims 1--5)}}
\label{subsec:sec4_q9_exterior}

We now state the five self-contained exterior $q = 9$ bounds for balanced
monotone Boolean functions $f \colon \{-1,1\}^n \to \{-1,1\}$ with
$\beta = \max_i \widehat{f}(\{i\}) = 1 - 2\delta_{\mathrm{dict}}(f)$. Every
numerical check across these five claims is certified in exact rational
Bernstein and \texttt{flint.arb} ball arithmetic (\texttt{verify\_exterior\_q9.py}).
Complete proofs and Table~\ref{tab:q9_claim1_env} are given in
Appendix~\ref{app:q9_exterior}.

\begin{proposition}[Claim 1: Structural Level-$1$ Cap and Low-$\beta$ Envelope]
\label{prop:q9_claim1}
Let $f \colon \{-1, 1\}^n \to \{-1, 1\}$ be balanced and monotone with
$\beta = \max_i \widehat{f}(\{i\})$.
\begin{enumerate}
  \item Whenever $\delta_{\mathrm{dict}}(f) \ge 1/32$, one has
        $\beta \le 15/16$ and $W_1(f) \le 29/32$ (hence
        $v = W_1(f) - \beta^2 \le 29/32$).
  \item On $\beta \in [0, 1/2]$, $W_1(f) \le W_{1,\max}(\beta)$, where
        $W_{1,\max}(\beta)$ is the $10$-piece rational upper envelope recorded
        in Table~\ref{tab:q9_claim1_env} (Appendix~\ref{app:q9_exterior}; in
        particular, $W_{1,\max}(\beta) \le 17/20$ everywhere on $[0, 1/2]$).
\end{enumerate}
\end{proposition}

\begin{proposition}[Claim 2: Small-Correlation $q = 9$ Stability on {$(0, 3/20]$}]
\label{prop:q9_claim2}
For every balanced monotone Boolean function $f \colon \{-1, 1\}^n \to \{-1, 1\}$
and every $\rho \in [0, 3/20]$, $\E[F_9(T_\rho f)] \le F_9(\rho)$, with strict
inequality whenever $\rho > 0$ and $f$ is not a dictator.
\end{proposition}

\begin{proposition}[Claim 3: Near-Dictator $q = 9$ Stability on {$\delta_{\mathrm{dict}}(f) \le 1/32$}]
\label{prop:q9_claim3}
For every balanced monotone Boolean function $f \colon \{-1, 1\}^n \to \{-1, 1\}$
with $\delta_{\mathrm{dict}}(f) \le 1/32$ and every $\rho \in [3/20, 1]$,
$\E[F_9(T_\rho f)] \le F_9(\rho)$, with strict inequality whenever
$\delta_{\mathrm{dict}}(f) > 0$ and $\rho < 1$.
\end{proposition}

\begin{proposition}[Claim 4: Low-$W_1$ Stability on {$\rho \in [3/20, 99/100]$}]
\label{prop:q9_claim4}
For every balanced monotone Boolean function $f \colon \{-1, 1\}^n \to \{-1, 1\}$
with $W_1(f) \le 2/5$ and every $\rho \in [3/20, 99/100]$,
$\E[F_9(T_\rho f)] < F_9(\rho)$.
\end{proposition}

\begin{proposition}[Claim 5: High-Correlation Stability Outside the Near-Dictator Cap]
\label{prop:q9_claim5}
For every balanced monotone Boolean function $f \colon \{-1, 1\}^n \to \{-1, 1\}$
with $\delta_{\mathrm{dict}}(f) \ge 1/32$ and every $\rho \in [15/16, 1]$,
$\E[F_9(T_\rho f)] \le F_9(\rho)$, with strict inequality whenever $\rho < 1$.
\end{proposition}

\medskip
\noindent\textbf{Proof mechanisms (Appendix~\ref{app:q9_exterior}).}
In Proposition~\ref{prop:q9_claim1}, H\"older's inequality ($p = 4/3$, $p' = 4$)
on $v = \E[f_0 L_0]$ bounds $W_1(f) \le \beta^2 + \sqrt{3}(1 - \beta)^{3/2} < 29/32$
on $[1/2, 15/16]$, while the refined Peano--Stein--Fej\'er Khintchine bound
(Lemma~\ref{lem:q9_refined_stein}(2)) certifies the $10$-piece envelope on
$[0, 1/2]$. In Proposition~\ref{prop:q9_claim2}, expanding $T_\rho f = \rho L + R$
and bounding the degree-$4, 6, 8$ excesses against the degree-$2$ deficit
$\rho^2 - \E[(T_\rho f)^2] \ge \rho^2(1 - \rho^2)(1 - W_1(f))$ via
Bonami--Beckner $(2 \to m)$ hypercontractivity and a nonsingular
$\eta = 1 - \beta$ reparameterization yields
$\E[F_9(T_\rho f)] - F_9(\rho) \le -(36 - 25.089932)(\rho^2 - \E[(T_\rho f)^2]) < 0$.
In Proposition~\ref{prop:q9_claim3}, writing $f(x_1, z) = x_1(1 - 2A(x_1, z))$
with disjoint error fibers $A_\pm$ of mean $\delta = \delta_{\mathrm{dict}}(f)$
and applying forward indicator hypercontractivity closes $[3/20, 15/16]$ via
$16$ exact 3D rational Bernstein boxes (gap $\le -0.34438\,\delta$) and
$[15/16, 1)$ via an analytic tail inequality (gap $\le -500.4696(1-\rho)\delta$).
Proposition~\ref{prop:q9_claim4} combines the spectral deficit
$\E[U^2 - r_+^2 U] \le W_1 \max_{r \in [r_-, r_+]} r^2(1-r)$ on each subinterval
$[r_-, r_+]$ ($U := |T_\rho f|$), Bonami--Beckner
moments on $[3/20, 1/4]$, a $257$-leaf section subcover on
$[1/4, 42/100]$, and $52$ scalar intervals on $[42/100, 99/100]$ (using $21$ of
our $50$ elliptic-cone anchors). Finally, Proposition~\ref{prop:q9_claim5}
combines Claim~4 with a $1{,}717$-leaf section subcover on $[15/16, 99/100]$,
and on $[99/100, 1)$ pairs the spectral deficit with the balanced
Courtade--Kumar natural-log entropy bound
$\E[\widetilde{h}_2(\frac{1 + T_\rho f}{2})] \ge \widetilde{h}_2(\frac{1 + \rho}{2})$
(proved directly from Theorem~\ref{thm:bounded_ext} via Remark~\ref{rem:jensen_balanced_ck},
as well as independently in~\cite{CGJLMNW2026}), certifying strict positive
margin across $10$ discrete intervals on $[99/100, 9999/10000]$ and an analytic
tail on $[9999/10000, 1)$.

\subsection{\texorpdfstring{\qnine{Section-Coupling Relaxation, Fourier--Khintchine Engines, and Spectral/Chaos Cuts}}{Section-Coupling Relaxation, Fourier--Khintchine Engines, and Spectral/Chaos Cuts}}
\label{subsec:sec4_q9_engines}

On each rational box $R \times B \times V = [r_-, r_+] \times [B_-, B_+] \times [V_-, V_+] \subseteq \Dcal$
with upper anchor $r_0 := r_+$, we either prove analytically that no surviving
reflected monotone section law with $W_1(f) \in [2/5, 29/32]$ exists in
$B \times V$ (an \emph{exact box exclusion}) or exhibit a rational dual
combination of dimension-free valid inequalities (with unrestricted-sign
equality multipliers and nonnegative inequality multipliers) dominating
$\frac{1}{2}\bigl(F_9(\bar{a} + r_0\bar{b}) + F_9(\bar{a} - r_0\bar{b})\bigr)$
pointwise on $(t, \bar{b}, L_0) \in [0, 1]^2 \times [0, \infty)$ and
$f_0 \in \{-1, 0, +1\}$, whose certified expectation upper bound across
$(r, \beta, v) \in R \times B \times V$ lies strictly below $F_9(r)$. We record
the five non-elliptic analytic engines below; their full statements,
coefficients, and complete proofs appear in
Appendices~\ref{app:q9_base97}--\ref{app:q9_spectral}.

\medskip
\noindent\textbf{Engine 1: Active Base97 inequalities and Stein-kernel bootstrap (Appendix~\ref{app:q9_base97}).}
Set $u_1 := T_r \One_{\{f_0=+1\}} = \frac{1 - \bar{b} + \bar{a}}{2}$,
$u_2 := T_r \One_{\{f_0=-1\}} = \frac{1 - \bar{b} - \bar{a}}{2}$,
$v_1 := T_r \One_{\{f_0 + f_1 = +1\}} = \frac{1 + \bar{b} + \bar{a}}{2}$,
$v_2 := T_r \One_{\{f_0 - f_1 = -1\}} = \frac{1 + \bar{b} - \bar{a}}{2}$,
$B_s := B_- + B_+$, $B_p := B_- B_+$, $B_m := B_s/2$, $V_m := (V_- + V_+)/2$,
$C_B(f_1) := B_s f_1 - B_p$, and let $L_j(v) = s_j^* v + z_j^*$ be the upper
secant of $v \mapsto v^j$ on $[V_-, V_+]$. Across the $98$-slot base interface
(\texttt{exact\_stein97.py} and \texttt{exact\_q9.py}), $12$ legacy or
inactive multiplier slots ($\{38, 39, 67, 68, 69,\dots,75, 97\}$) are
permanently disabled to zero (Table~\ref{tab:q9_banned_rows}), leaving five
linear equalities and $86$ active inequality rows.

\begin{proposition}[Validity of Equalities $h_0$--$h_4$ and Active Base97 Families]
\label{prop:q9_base97_valid}
Let $[r_-, r_+] \times [B_-, B_+] \times [V_-, V_+] \subseteq [0, 1]^3$ and
$r_0 \in [r_+, 1]$. For every $r \in [r_-, r_+]$ and every section law
$(f_0, f_1, \bar{a}, \bar{b}, L_0)$ arising from a balanced monotone Boolean
function $f$ whose distinguished coordinate $x_1$ attains
$\beta = \max_i \widehat{f}(\{i\})$ (so $a_i \in [0, \beta]$) with
$(\beta, v) \in [B_-, B_+] \times [V_-, V_+]$:
\begin{enumerate}
  \item The five linear equalities hold: $\E[1] = 1$, $\E[\bar{b} - f_1] = 0$,
        $\E[f_0 L_0 - L_0^2] = 0$, $\E[\bar{a} L_0 - r L_0^2] = 0$, and
        $\frac{1}{3}\E[(\bar{a} - r^3 f_0)L_0^3 - r(1 - r^2) L_0^4] = 0$.
  \item All $86$ active Base97 inequality rows hold on their stated domains:
        box, Parseval ($\beta + v \le 1$), and McCormick rows (Rows~$0$--$4$ and~$7$--$10$);
        $W_1$-range rows (Row~$5$ valid when $W_1(f) \le 29/32$, Row~$6$ valid when $W_1(f) \ge 2/5$);
        six spectral energy rows (Rows~$11$--$16$); Gaussian Rademacher even
        moments and $L_0^4, L_0^6$ coefficient-cap rows (Rows~$17$--$25$);
        coupled quadratic-form spectral energies (Rows~$26$--$37$); forward
        indicator hypercontractivity (Rows~$40$--$49$, valid for $r \in [0, r_0]$);
        fourth/fifth conditional regressions and lower Rademacher moments (Rows~$50$--$57$);
        combined degree-$3$/degree-$5$ chaos calibrations (Rows~$58$--$66$);
        and Khintchine coefficient-cap rows (Rows~$76$--$96$, valid when
        $W_1(f) \ge 2/5$ and $B_+^2 < w_{\min} := \max(2/5, B_-^2 + V_-)$, and disabled to zero otherwise).
\end{enumerate}
Moreover, the $12$ outward-rounded source moment enclosures and degree-$10$
Bernstein transfer of Appendix~\ref{app:q9_base97} rigorously propagate any
dual bound built at $r_0 \in [r_+, 1]$ across all $r \in [r_-, r_+]$, and the
five non-Fourier box exclusions are sound: \texttt{source\_parseval} and
\texttt{island\_khintchine} hold unconditionally, \texttt{w1\_range} holds
relative to $W_1(f) \in [2/5, 29/32]$, and \texttt{refined}/\texttt{stein97}
hold whenever $B_+^2 < w_{\min}$ (moreover, any triggered \texttt{refined}/\texttt{stein97}
exclusion forces $B_-^2 + V_- > \kappa^2 > 2/5$, making the exclusion unconditional).
\end{proposition}

\begin{lemma}[Refined Peano--Stein--Fej\'er and Certified Stein-Kernel Bootstrap]
\label{lem:q9_refined_stein}
Let $W = \sum_{i=1}^m u_i X_i$ be a normalized Rademacher sum
($\sum_{i=1}^m u_i^2 = 1$, $u_i \ne 0$,
$0 < \delta := \max_i |u_i| \le \bar{\delta} < 1$), $a_0 := \sqrt{2/\pi} < \kappa := 399/500$,
$C_0 \ge (1 - \bar{\delta}^2)^{-1/2}$, and
$h_{\mathrm{St}}(x) := \int_0^\infty t^3 e^{-x t - t^2/2}\,dt$ ($x \ge 0$). Then:
\begin{enumerate}
  \item \textbf{(Basic cap, Rows $76$--$82$.)}
        $\E|W| \le a_0\bigl(1 + \frac{\delta^2}{\sqrt{1 - \delta^2}}\bigr) \le \kappa + C_0\delta^2$.
  \item \textbf{(Refined Fej\'er cap, Rows $83$--$89$.)}
        $\E|W| \le a_0\bigl(1 + (\frac{1}{2\sqrt{1 - \delta^2}} - \frac{1}{8})\delta^2\bigr)$.
  \item \textbf{(Certified Stein-kernel bootstrap, Rows $90$--$96$.)} Each of
        the $5$ exact rational quartic minorants
        $p_j(x) = a_j - b_j x + c_j x^2 - d_j x^4$ ($b_j, c_j, d_j \ge 0$) in
        Table~\ref{tab:q9_stein_minorants} (Appendix~\ref{app:q9_base97})
        satisfies $p_j(x) \le h_{\mathrm{St}}(x)$ on $[0, \infty)$; setting
        $M := \min\bigl(1, \kappa(1 + (C_0/2 - 1/8)\bar{\delta}^2)\bigr)$ and
        $I := \min\bigl(\frac{3}{4}, \max(\frac{3}{8}, \max_{1 \le j \le 5}(a_j - b_j M + c_j(1 - \bar{\delta}^2) - 3 d_j))\bigr)$,
        one obtains
        $\E|W| \le a_0\bigl(1 + (\frac{1}{2\sqrt{1 - \delta^2}} - \frac{I}{3})\delta^2\bigr)$.
\end{enumerate}
\end{lemma}

\medskip
\noindent\textbf{Engine 2: Gaussian-smoothed Fourier--Khintchine, Cosine-Lattice, and Mode 4 $S_4$-Lagrange engines (Appendix~\ref{app:q9_fourier}).}
Along the discrete Majority ridge ($\beta \in [0.25, 0.55]$,
$v \in [0.45, 0.62]$), closing the dual requires bounding $W_1(f_1)$ jointly
with the fourth-moment deficit $2 S_4(f_0) := 2\sum_{j=2}^n a_j^4 = 3 v^2 - \E[L_0^4]$ (where $a_j = \widehat{f}(\{j\})$ as in~\eqref{eq:q9_L0_v_def}).
Define, for $s > 0$
($\sigma := \sqrt{1 + s^2}$, $a_0 := \sqrt{2/\pi}$),
\begin{align}
  I_{\exp}(T, \alpha) &:= \frac{2}{\pi}\int_T^\infty \frac{e^{-\alpha t^2/2}}{t^2}\,dt,
  \label{eq:q9_Iexp} \\
  I_{\mathrm{body}}(u; s) &:= \frac{2}{\pi}\int_0^{\pi/(2|u|)} e^{-\sigma^2 t^2/2}\frac{1 - e^{u^2 t^2/2}\cos(u t)}{t^2}\,dt,
  \label{eq:q9_Iexp_Ibody} \\
  I_{\cos}(u; s) &:= \frac{2}{\pi}\,u^2 \int_{\pi/(2|u|)}^\infty e^{-s^2 t^2/2}\frac{|\cos(u t)|^{1/u^2}}{t^2}\,dt.
  \label{eq:q9_Icos}
\end{align}

\begin{theorem}[Gaussian-Smoothed Fourier--Khintchine Bound]
\label{thm:q9_fk}
Let $W = \sum_{i=1}^m u_i X_i$ be a normalized Rademacher sum
($\sum_{i=1}^m u_i^2 = 1$, $u_i \ne 0$, $\max_i |u_i| \le \delta < 1$). For
every $s > 0$ ($\sigma = \sqrt{1 + s^2}$, $T_{\mathrm{cut}} = \pi/(2\delta)$),
\begin{equation}\label{eq:q9_fk_main}
  \E|W| - a_0
  \;\le\; a_0(\sigma - 1) + 2 I_{\exp}(T_{\mathrm{cut}}, \sigma^2)
          + \sum_{i=1}^m \bigl(I_{\mathrm{body}}(u_i; s) + I_{\cos}(u_i; s)\bigr).
\end{equation}
Moreover,
$I_{\mathrm{body}}(u; s)/u^4 \le \frac{a_0}{\sigma^3}\bigl(\frac{1}{12} + \frac{u^2}{15\sigma^2} + \frac{15 \cdot 43}{10000}\frac{u^4}{\sigma^4}\bigr)$,
and $|u| \mapsto I_{\cos}(u; s)/u^4$ is strictly increasing on
$(0, u_{\mathrm{mono}}]$, where $u_{\mathrm{mono}} := \frac{s\pi}{\sqrt{1 + s^2}}$.
\end{theorem}

Applied to the balanced odd-symmetrizations
$\widetilde{F}_\pm(x_0, z) := x_0 f(\pm 1, x_0 z)$, Theorem~\ref{thm:q9_fk}
(augmented by the five certified refinements \texttt{SPLIT}, $m$-\texttt{BIG},
\texttt{NEW\_c}, convex-tangent pairs, and $5$-vertex polygon maximization in
Appendix~\ref{app:q9_fourier}) certifies coupled linear bounds on
$(W_1(f_1), 2 S_4(f_0))$ with 2D tilts $(g_B, g_V)$, generating active
Rows~$98$ and~$115$--$132$ as well as the \texttt{fourier\_w1d} exclusion. Two
sharper companions handle structured discrete ridges:

\begin{proposition}[Cosine-Lattice $2 S_4(f_0)$ Bound]
\label{prop:q9_cos2pi}
For any balanced monotone Boolean function (so $f_0 \in \{-1, 0, +1\}$) on any box $(\beta, v) \in [B_-, B_+] \times [V_-, V_+]$ with $V_- > 0$ and
$B_+ < 74/100$,
\begin{equation}\label{eq:q9_cos2pi_pmin}
  \prod_{j=2}^n \cos(2\pi a_j)
  \;=\; \E\bigl[\cos(2\pi L_0)\bigr]
  \;\ge\; 1 - 2\pi^2(1 - B_- - V_-)
  \;=:\; P_{\min}.
\end{equation}
Whenever $P_{\min} > 0$, the set $A := \{j \ge 2 : |a_j| \in (1/4, B_+]\}$ has
even cardinality $k = |A|$: if $k = 0$, then
$\prod_{j=2}^n \cos(2\pi a_j) \le \exp(-2\pi^2 V_-)$; if $k \ge 2$ is even,
then $U := \sum_{j \in A} a_j^2$ satisfies
$k/16 < U \le U_{\max}(k) := \min(V_+, k B_+^2)$ and
\[
  \prod_{j=2}^n \cos(2\pi a_j)
  \;\le\; \mathcal{G}_k(U)
  \;:=\; \bigl(-\cos(2\pi\sqrt{U/k})\bigr)^k
         \exp\!\bigl(-2\pi^2\max(0, V_- - U)\bigr).
\]
Consequently, certifying $\exp(-2\pi^2 V_-) < P_{\min}$ excludes $k = 0$;
for each surviving even $k \ge 2$, certifying $\mathcal{G}_k(U) < P_{\min}$ for
all $U \in (k/16, U_{\mathrm{lb}}(k)]$ (where $U_{\mathrm{lb}}(k) \in (k/16, U_{\max}(k)]$
is any such certified threshold) yields $S_4(f_0) \ge U_{\mathrm{lb}}(k)^2/k$
(and pruning $k$ whenever $U_{\mathrm{lb}}(k)^2/k > B_+^2 V_+$ or
$\mathcal{G}_k < P_{\min}$ on $(k/16, U_{\max}(k)]$); taking the minimum over
all surviving even $k \ge 2$ gives a box-wide positive lower bound on $S_4(f_0)$
once $k = 0$ is excluded, or excludes the box if no even $k \ge 0$ survives.
\end{proposition}

\begin{theorem}[Mode 4: Two-Point Gaussian Neyman--Pearson and $S_4$-Lagrange Dual]
\label{thm:q9_s4_lagrange}
Let $W = \sum_{j=1}^m u_j X_j$ be a normalized Rademacher sum
($\sum u_j^2 = 1$, $u_j \ne 0$, $\max_j |u_j| \le \delta < 1$,
$S := \sum u_j^4 \le \delta^2$). For rational parameters $\mu \ge 0$,
$\Delta \ge 0$, $\tau > 0$, let
$\nu := \frac{1}{2}\Ncal(\mu - \Delta, \tau^2) + \frac{1}{2}\Ncal(\mu + \Delta, \tau^2)$
and $\Phi_{\mu,\Delta,\tau}(w) := \E_{M \sim \nu}[(w - M)_+ + (-w - M)_+]$.
Then for any $\{0, \pm 1\}$-valued $h$ with $\E|h| = p$,
$\E[h W] \le p\,\mu + \E[\Phi_{\mu,\Delta,\tau}(W)]$. Moreover, for any panel
partition $0 < t_0 < t_1 < \dots < t_J = t_{\max}$ ($t_0 \le T_{\mathrm{cut}} \le t_{\max}$;
valid also for $t_{\max} < T_{\mathrm{cut}}$ since panel terms are nonnegative)
and multipliers $\lambda_0, \dots, \lambda_{J-1} \ge 0$, with the audited
body coefficient $M_{\mathrm{body}}$, panel weights $c_j$, tail integral
$I_{\exp}^{\mathrm{tot}}$, and strictly convex lobe upper bounds $H_j$ defined
explicitly in Appendix~\ref{app:q9_fourier}
(\eqref{eq:q9_Mbody_exact}--\eqref{eq:q9_Iexp_tot_exact}), for $Z \sim \Ncal(0, 1)$,
\begin{equation}\label{eq:q9_Fcap_exact}
  \E\!\left[\Phi_{\mu,\Delta,\tau}(W)\right]
  - \E\!\left[\Phi_{\mu,\Delta,\tau}(Z)\right]
  \;\le\; M_{\mathrm{body}} S + I_{\exp}^{\mathrm{tot}}
          + \sum_{j=0}^{J-1} c_j \min\!\bigl(1,\; e^{\lambda_j S + H_j}\bigr)
  \;=:\; F_{\mathrm{cap}}(S).
\end{equation}
\end{theorem}

\medskip
\noindent\textbf{Engines 3--5: Hypercontractive, Eaton--Pinelis tail, even-degree spectral, and low-$\beta$ Gaussian-chaos cuts (Appendix~\ref{app:q9_spectral}).}
Borell $\sqrt{\cdot}$-reverse hypercontractivity (RHC)~\cite{Borell1982}
(Rows~$99$--$102$) and complement forward hypercontractivity (HC)
(Rows~$103$--$110$) follow from $(n-1)$-dimensional exponent monotonicity on
$r \in [0, r_0]$, while the partial-noise Jensen identity
$\bar{a} + r_0 x_1 \bar{b} = T_{r/r_0}^{\mathrm{rest}}(T_{r_0} f)$ yields
the full-cube forward HC cuts (Rows~$111$--$114$) uniformly on $r \in [0, r_0]$; for Rademacher tails,
the Eaton--Pinelis theorem~\cite{Eaton1970,Pinelis1994} bounds
$\E[(|L_0| - t)_+^3] \le \E[(|\sqrt{V_+}\,Z| - t)_+^3]$ ($Z \sim \Ncal(0, 1)$).
In the tiny-$\beta$ Gaussian corner ($\beta \in [0, 1/10]$, $v \approx 2/\pi$),
two additional engines lock the even-degree Fourier weight
$W_{\mathrm{even}}(f_0) := \sum_{|S| \ge 2\text{ even}} \widehat{f_0}(S)^2$
and the Gaussian-chaos regression of $\bar{a}$ onto $L_0$:

\begin{theorem}[Exact Even-Degree Spectral Cap]
\label{thm:q9_weven}
Let $f_0 \colon \{-1,1\}^{m} \to \{-1, 0, +1\}$ satisfy $\E[f_0] = 0$ and
$\E[f_0^2] = 1 - \beta$, and let $L_0(z) = \sum_{i=1}^m a_i z_i$ be its linear
part with $\max_i |a_i| \le \beta$ and $\E[L_0^2] = v > 0$. For every
$\sigma > 0$,
\begin{equation}\label{eq:q9_weven}
  W_{\mathrm{even}}(f_0)
  \;\le\; \frac{\E|L_0| - v}{2\sigma} + \frac{\sigma}{\sqrt{\sigma^2 + v}}
          + 2\Phi\!\left(-\frac{\pi\sigma}{2\beta}\right),
\end{equation}
yielding three degree-$2$ spectral inequalities for all $r \in [0, r_0]$
(Appendix~\ref{app:q9_spectral}).
\end{theorem}

\begin{proposition}[Low-$\beta$ Gaussian-Chaos Cuts: \texttt{exp\_y} and \texttt{erf\_lin}]
\label{prop:q9_lowb}
Under the hypotheses of Proposition~\ref{prop:q9_base97_valid} with
$0 < r_- \le r \le r_+ < 1$ and $\alpha := B_+ > 0$ (when $\alpha = 0$,
$L_0 \equiv 0$ so $\E[e^{-\theta L_0^2}] = 1$ and
$\erf(\beta_0 L_0) = \erf(\beta_* L_0) = 0$ trivially):
\begin{enumerate}
  \item For every $\theta > 0$, setting $u_0 := 5/4$ and
        $c_0 := (-\ln\cos u_0 - u_0^2/2)/u_0^4 > 0$,
        \begin{align*}
          \E\!\left[e^{-\theta L_0^2}\right]
          &\;\ge\; \frac{1}{\sqrt{1 + 2\theta V_+}}
                   - 3 c_0 \alpha^2 (2\theta)^2 \max_{v \in [V_-, V_+]} \frac{v}{(1 + 2\theta v)^{5/2}}
                   - 2\erfc\!\left(\frac{u_0}{2\alpha\sqrt{\theta}}\right), \\
          \E\!\left[e^{-\theta L_0^2}\right]
          &\;\le\; \frac{1}{\sqrt{1 + 2\theta V_-}} + \erfc\!\left(\frac{\pi}{4\alpha\sqrt{\theta}}\right).
        \end{align*}
  \item For every $\beta_0 > 0$, letting
        $\gamma_{\min}^2 := \frac{\beta_0^2 r_-^2}{1 + 2\beta_0^2(1 - r_-^2)V_+}$,
        $\gamma_{\max}^2 := \frac{\beta_0^2 r_+^2}{1 + 2\beta_0^2(1 - r_+^2)V_-}$,
        and $\beta_* := (\gamma_{\min}\gamma_{\max})^{1/2}$,
        \[
          \bigl|\E\bigl[\bar{a}\erf(\beta_0 L_0) - f_0\erf(\beta_* L_0)\bigr]\bigr|
          \;\le\; \sqrt{1 - B_-}\,\bigl(E_{\mathrm{shift}} + E_{\mathrm{disc}} + E_{\mathrm{tail}}\bigr),
        \]
        with the explicit Frullani shift, discretization, and high-frequency
        tail bounds $E_{\mathrm{shift}}$, $E_{\mathrm{disc}}$, and
        $E_{\mathrm{tail}}$ proved in Appendix~\ref{app:q9_spectral}.
\end{enumerate}
\end{proposition}

\subsection{\texorpdfstring{\qnine{Closed-Form Elliptic-Cone Two-Point Subsolution and $50$-Anchor Ladder}}{Closed-Form Elliptic-Cone Two-Point Subsolution and 50-Anchor Ladder}}
\label{subsec:sec4_q9_ell}

Across the core correlation band $r \in [0.34, 0.82]$, polynomial and
hypercontractive inequalities alone cannot separate dictators from Majority
functions. We overcome this obstruction with a single closed-form
variable-correlation Gaussian two-point subsolution family
(\texttt{certify\_phi\_ell\_global.py}). For exact rational parameters
$0 < r < r_{\mathrm{ell},0} < r_{\mathrm{ell},1} < r_{\mathrm{SB}} < 1$
(with $r_{\mathrm{SB}} \ge \sin(\pi r / 2)$), $c_{\mathrm{ell}} \in (0, 1)$,
and $a_u, a_v, d_{\mathrm{ell}}, \varepsilon > 0$, define on $(0, 1)^2$ with
$x := \Phi^{-1}(a)$ and $y := \Phi^{-1}(b)$:
\begin{align}
  \rho_{\mathrm{ell}}(x, y) &:= r_{\mathrm{ell},0} + (r_{\mathrm{ell},1} - r_{\mathrm{ell},0})
    \exp\!\left(-\bigl(\sqrt{a_u(x + y)^2 + a_v(x - y)^2 + d_{\mathrm{ell}}^2} - d_{\mathrm{ell}}\bigr)\right),
    \label{eq:q9_ell_rho} \\
  F_{\mathrm{ell}}(a, b) &:= \Lambda_{-\rho_{\mathrm{ell}}(x, y)}^{\mathrm{Gauss}}(a, b)
    \;=\; \Prob(G_1 \le x,\; G_2 \le y), \nonumber \\
  &\qquad (G_1, G_2) \sim \Ncal\!\left(0, \begin{pmatrix} 1 & -\rho_{\mathrm{ell}}(x, y) \\ -\rho_{\mathrm{ell}}(x, y) & 1 \end{pmatrix}\right),
    \label{eq:q9_ell_F} \\
  \widehat{\Phi}_{\mathrm{ell}}(a, b) &:= c_{\mathrm{ell}}\,F_{\mathrm{ell}}(a, b) + (1 - c_{\mathrm{ell}})\max(0, a + b - 1),
    \label{eq:q9_ell_phihat} \\
  \widetilde{\Phi}_r(a, b) &:= \max\!\Bigl(\widehat{\Phi}_{\mathrm{ell}}(a, b) - \varepsilon,\; \Lambda_{-r_{\mathrm{SB}}}^{\mathrm{Gauss}}(a, b)\Bigr),
    \label{eq:q9_ell_phitilde}
\end{align}
extended continuously to $[0, 1]^2$ by $F_{\mathrm{ell}}(0, b) = F_{\mathrm{ell}}(a, 0) = 0$,
$F_{\mathrm{ell}}(a, 1) = a$, and $F_{\mathrm{ell}}(1, b) = b$ (continuity up to
$\partial([0, 1]^2)$ is immediate from Plackett's identity
$\partial_\rho \Lambda_{-\rho}^{\mathrm{Gauss}}(a, b) = -\phi_2(x, y; -\rho) < 0$
(where $\phi_2(x, y; -\rho) := \frac{1}{2\pi\sqrt{1-\rho^2}}\exp\bigl(-\frac{x^2 + 2\rho x y + y^2}{2(1-\rho^2)}\bigr)$
is the bivariate standard normal density of correlation $-\rho$) and
$\rho_{\mathrm{ell}} \in [r_{\mathrm{ell},0}, r_{\mathrm{ell},1}]$, which
squeeze $\max(0, a + b - 1) \le \Lambda_{-r_{\mathrm{ell},1}}^{\mathrm{Gauss}}(a, b) \le F_{\mathrm{ell}}(a, b) \le \Lambda_{-r_{\mathrm{ell},0}}^{\mathrm{Gauss}}(a, b) \le \min(a, b)$
on $(0, 1)^2$). Complete proofs
of the four results below and the full \NumAnchors{}-anchor parameter table
(Table~\ref{tab:q9_ladder}) are given in Appendix~\ref{app:q9_ell}.

\begin{proposition}[Two-Point Tensorization to Box-Uniform, Separable, and $4$-Hinge $f$-Channel Bounds]
\label{prop:q9_lorenz}
Let $r \in [0, 1]$, and suppose $\widetilde{\Phi}_r \colon [0, 1]^2 \to [0, 1]$
matches $\max(0, a + b - 1)$ on $\partial([0, 1]^2)$ (i.e., $0, 0, a, b$ on the
four edges) and satisfies the global two-point inequality for all
$(a, b) \in [0, 1]^2$ and all $(h, k)$ with $a \pm h, b \pm k \in [0, 1]$
(equivalently, all corner tuples $(a+h, a-h, b+k, b-k) \in [0, 1]^4$):
\begin{align}
  \Delta_r \widetilde{\Phi}_r(a, b; h, k)
  \;:=\;& \frac{1 + r}{4}\bigl(\widetilde{\Phi}_r(a + h, b + k) + \widetilde{\Phi}_r(a - h, b - k)\bigr) \nonumber \\
  &+ \frac{1 - r}{4}\bigl(\widetilde{\Phi}_r(a + h, b - k) + \widetilde{\Phi}_r(a - h, b + k)\bigr)
   - \widetilde{\Phi}_r(a, b) \;\ge\; 0.
  \label{eq:q9_2pt_ineq}
\end{align}
Then for every finite $m$, every $n \ge 1$, every Boolean
$h_{\mathrm{bool}} \colon \{-1, 1\}^m \to \{0, 1\}$
with mean $\mu = \E[h_{\mathrm{bool}}]$, every $r' \in [0, r]$, and every $\tau \in (0, 1)$:
\begin{enumerate}
  \item \textbf{(1-function Lorenz tail bound.)}
        $\E[(T_{r'} h_{\mathrm{bool}} - \tau)_+] \le U_{\widetilde{\Phi}_r}(\tau; \mu) := \sup_{\alpha \in [0, 1]}((1 - \tau)\alpha - \widetilde{\Phi}_r(1 - \mu, \alpha))$,
        which is nondecreasing in $\mu$ and yields reflection-invariant bounds
        on the $u_{1,2}$-, $v_{1,2}$-, $\bar{b}$-, and $(1-\bar{b})$-channels
        of Section~\ref{subsec:sec4_q9_setup} (and Section~\ref{subsec:sec4_q9_engines}).
  \item \textbf{(Separable $1$-step bound.)} For any balanced Boolean
        $f \colon \{-1, 1\}^n \to \{-1, 1\}$ satisfying~\eqref{eq:q9_section_decomp}
        ($g = \frac{1 + f}{2}$, $\E[f_0] = 0$, $\E[f_1] = \beta$,
        $\mu_\pm := (1 \pm \beta)/2$),
        \begin{align*}
          &\E\!\left[(T_{r'} g - \tau)_+\right]
           \;\le\; U_{b,1}(\tau; \beta) \\
          &\quad :=\; \sup_{\alpha_+, \alpha_- \in [0, 1]}
             \Biggl((1 - \tau)\frac{\alpha_+ + \alpha_-}{2} \\
          &\qquad\qquad\qquad
             - \frac{1 + r}{4}\bigl(\widetilde{\Phi}_r(1 - \mu_+, \alpha_+) + \widetilde{\Phi}_r(1 - \mu_-, \alpha_-)\bigr) \\
          &\qquad\qquad\qquad
             - \frac{1 - r}{4}\bigl(\widetilde{\Phi}_r(1 - \mu_+, \alpha_-) + \widetilde{\Phi}_r(1 - \mu_-, \alpha_+)\bigr)\Biggr).
        \end{align*}
  \item \textbf{(Quarter-weighted $4$-hinge $f$-channel cut.)} For any
        balanced Boolean $f$ as in~(2), every $r_{\mathrm{box}} \in [0, r]$,
        and every $r' \in [0, r_{\mathrm{box}}]$, setting $\bar{a} := T_{r'} f_0$,
        $\bar{b} := T_{r'} f_1$,
        $f_{1,\mathrm{br}} := \frac{1 + \bar{a} + r_{\mathrm{box}}\bar{b}}{2}$,
        and $f_{2,\mathrm{br}} := \frac{1 + \bar{a} - r_{\mathrm{box}}\bar{b}}{2}$,
        \begin{align*}
          &\E\!\left[\frac{(f_{1,\mathrm{br}} - \tau)_+ + (1 - f_{1,\mathrm{br}} - \tau)_+ + (f_{2,\mathrm{br}} - \tau)_+ + (1 - f_{2,\mathrm{br}} - \tau)_+}{4}\right] \\
          &\qquad \;\le\; \min\!\bigl(U_{\widetilde{\Phi}_r}(\tau; 1/2),\; U_{b,1}(\tau; \beta)\bigr).
        \end{align*}
\end{enumerate}
\end{proposition}

\begin{lemma}[Variable-Correlation Hessian Positivity and Global Tail]
\label{lem:q9_ell_hess}
With $x = \Phi^{-1}(a)$, $y = \Phi^{-1}(b)$, standard normal density
$\phi(z) := (2\pi)^{-1/2} e^{-z^2/2}$, and
$R := \sqrt{a_u(x + y)^2 + a_v(x - y)^2 + d_{\mathrm{ell}}^2}$, the Hessian of
$F_{\mathrm{ell}}$ satisfies
\[
  F_{\mathrm{ell}, aa} = \frac{\phi_2(x, y; -\rho_{\mathrm{ell}})}{\phi(x)^2}\widetilde{A}_{\mathrm{ell}},
  \qquad
  F_{\mathrm{ell}, bb} = \frac{\phi_2(x, y; -\rho_{\mathrm{ell}})}{\phi(y)^2}\widetilde{B}_{\mathrm{ell}},
  \qquad
  F_{\mathrm{ell}, ab} = \frac{\phi_2(x, y; -\rho_{\mathrm{ell}})}{\phi(x)\phi(y)}\widetilde{C}_{\mathrm{ell}},
\]
with explicit reduced Hessian coefficients
$\widetilde{A}_{\mathrm{ell}}, \widetilde{B}_{\mathrm{ell}}, \widetilde{C}_{\mathrm{ell}}$
and analytic tail envelopes $\widetilde{A}_{\mathrm{tail}}, T_1, T_2, T_3, T_{3c}, T_4$
(defined in Appendix~\ref{app:q9_ell}) certifying
$\widetilde{A}_{\mathrm{ell}}, \widetilde{B}_{\mathrm{ell}}, \widetilde{C}_{\mathrm{ell}} > 0$
and $\widetilde{A}_{\mathrm{ell}}\widetilde{B}_{\mathrm{ell}} - r^2 \widetilde{C}_{\mathrm{ell}}^2 > 0$
on the tail $R \ge R_0 \ge 2$ (the certification uses $R_0 = 12$ uniformly
across all \NumAnchors{} anchors of Table~\ref{tab:q9_ladder}), which combined with 2D
\texttt{flint.arb} quadtree certification on $R \le R_0$ proves global
positivity on $(0, 1)^2$ across all \NumAnchors{} anchors.
\end{lemma}

\begin{lemma}[Sheppard--Borell Sufficiency for $r_{\mathrm{SB}} \ge \sin(\pi r / 2)$]
\label{lem:q9_sheppard_borell}
For every $r \in (0, 1)$ and every $\gamma \in [\sin(\pi r / 2), 1)$, the
global two-point inequality
$\Delta_r \Lambda_{-\gamma}^{\mathrm{Gauss}}(a, b; h, k) \ge 0$ holds
for all $(a, b) \in [0, 1]^2$ and all $(h, k)$ with $a \pm h, b \pm k \in [0, 1]$
(via Borell's Gaussian noise stability
theorem~\cite{Borell1985} and Sheppard's formula~\cite{Sheppard1899}).
\end{lemma}

\begin{lemma}[Separately-Convex and Supermodular Corner Supporting Planes]
\label{lem:q9_corner_planes}
Let $\Psi \colon [0, 1]^2 \to \R$ be separately convex in $a$ and $\alpha$,
supermodular, coordinatewise nondecreasing, and coordinatewise $1$-Lipschitz (so its one-sided partial
derivatives exist everywhere and satisfy
$0 \le \Psi_a^+, \Psi_\alpha^+ \le 1$ on $[0, 1)$ and
$0 \le \Psi_a^-, \Psi_\alpha^- \le 1$ on $(0, 1]$, remaining finite even at
boundary endpoints $a, \alpha \in \{0, 1\}$). Then on every non-degenerate
rectangle $[a_0, a_1] \times [\alpha_l, \alpha_h] \subseteq [0, 1]^2$
($0 \le a_0 < a_1 \le 1$, $0 \le \alpha_l < \alpha_h \le 1$),
\begin{align}
  \Psi(a, \alpha) &\ge \Psi(a_0, \alpha_l) + \Psi_a^+(a_0, \alpha_l)(a - a_0)
                       + \Psi_\alpha^+(a_0, \alpha_l)(\alpha - \alpha_l),
  \label{eq:q9_plane_ll} \\
  \Psi(a, \alpha) &\ge \Psi(a_1, \alpha_h) - \Psi_a^-(a_1, \alpha_h)(a_1 - a)
                       - \Psi_\alpha^-(a_1, \alpha_h)(\alpha_h - \alpha),
  \label{eq:q9_plane_ur}
\end{align}
providing sound second-order box-uniform upper bounds on
$\sup_{\beta \in [B_-, B_+]} U_{b,1}(\tau; \beta)$ without assuming 2D joint
convexity of $F_{\mathrm{ell}}$.
\end{lemma}

Combining Lemmas~\ref{lem:q9_ell_hess}--\ref{lem:q9_sheppard_borell} with the
4D symmetry reduction, boundary-strip Sheppard--Borell elimination, 2D small-step
collar, and adaptive 4D \texttt{flint.arb} branch-and-bound detailed in
Appendix~\ref{app:q9_ell} globally certifies~\eqref{eq:q9_2pt_ineq} across all
\NumAnchors{} rational anchors in Table~\ref{tab:q9_ladder}
(\TotalAnchorBoxesTierTwo{} 4D \texttt{flint.arb} boxes, \texttt{left = 0} on
every anchor).

\subsection{\texorpdfstring{\qnine{Global $37$-Slab Interior Partition and Proof of Theorem~\ref{thm:main_q9}}}{Global 37-Slab Interior Partition and Proof of the Main q = 9 Theorem}}
\label{subsec:sec4_q9_synthesis}

The compact interior box
$\Dcal = [3/20, 15/16] \times [0, 15/16] \times [0, 29/32]$ is partitioned
without gaps or overlaps into \NumSlabs{} contiguous exact rational $R$-slabs
(\texttt{q9\_cover.json.gz}, \TotalRoots{} root cells): $2$ low-$r$ Lorenz-free
slabs $[3/20, 1/4]$ and $[1/4, 34/100]$; $32$ core anchored slabs comprising
$[34/100, 2/5]$ (using Anchor~\#1 at $r = 93/200$ via Proposition~\ref{prop:q9_lorenz}'s
contraction $r' \le r$) together with the \NumLadderAnchors{} exact ladder
intervals $[2/5, r_1^{\mathrm{L}}], [r_1^{\mathrm{L}}, r_2^{\mathrm{L}}], \dots, [r_{30}^{\mathrm{L}}, r_{31}^{\mathrm{L}}]$
spanning $[2/5, 41/50]$ (where $r_1^{\mathrm{L}} = 93/200 < \dots < r_{31}^{\mathrm{L}} = 41/50$
are the \NumLadderAnchors{} ladder anchors of Table~\ref{tab:q9_ladder}, paired
with the \NumMidpointAnchors{} midpoint anchors); and $3$
high-$r$ Lorenz-free slabs $[41/50, 17/20]$, $[17/20, 9/10]$, and
$[9/10, 15/16]$. Across \TotalSplits{}
adaptive binary splits along $R$, $B$, and $V$, every one of the \TotalLeaves{}
leaves is either an exact analytic exclusion (\TotalExclLeaves{} leaves:
\texttt{fourier\_w1d}: $6{,}158$; \texttt{w1\_range}: $5{,}609$;
\texttt{refined}: $4{,}075$; \texttt{stein97}: $2{,}399$;
\texttt{source\_parseval}: $1{,}468$; \texttt{island\_khintchine}: $909$) or a
certified dual box (\TotalCertLeaves{} leaves) passing \texttt{exact\_q9.verify}
with zero multipliers on all $12$ hard-banned rows and worst certified
expectation gap $\WorstGap < 0$ (Leaf~\#174553). Inside \texttt{positive\_q9},
pointwise nonnegativity of the dual residual across every $L_0$-knot segment
$(t, \bar{b}, L_0) \in [0, 1]^2 \times [L_a, L_b]$ up to the finite tail cutoff
$K > 0$ (the largest active Eaton--Pinelis or Taylor knot) and on the unbounded
tail $L_0 \ge K$ is certified strictly in exact integer and rational arithmetic:
(i)~across \TotalLorenzLeaves{} Lorenz-hinge leaves, each active hinge
$w\max(0, X(t, \bar{b}) - \tau)$ ($w \ge 0$) is dropped when $\max \le 0$,
folded directly into the Bernstein tensor when $\min \ge 0$, and on any
straddling sub-box with $v_{\mathrm{hg}} := X(t, \bar{b}) - \tau \in [\mathrm{lo}, \mathrm{hi}]$
($\mathrm{lo} < 0 < \mathrm{hi}$) lower-bounded by the valid homogeneous linear
minorant $\alpha v_{\mathrm{hg}} \le \max(0, v_{\mathrm{hg}})$ with truncated
rational slope
$\alpha := \lfloor 256\cdot\mathrm{hi}/(\mathrm{hi} - \mathrm{lo})\rfloor/256 \in [0, 255/256] \subset [0, 1]$
(valid for all $v_{\mathrm{hg}} \in \R$);
(ii)~$490$ Borell-radical leaves use exact integer-\texttt{isqrt} AM--GM
tangents; and
(iii)~the unbounded tail $L_0 \ge K$ is reduced to checking exact Bernstein
nonnegativity of every power coefficient in $s := L_0 - K \ge 0$ (folding exact
asymptotic limits and monotone tail errors for active \texttt{exp\_y} and
\texttt{erf\_lin} cuts into the $j = 0$ coefficient, as detailed in
Appendix~\ref{app:q9_spectral}; full multi-tier replay, negative controls, and
TCB disclosure appear in Appendix~\ref{app:verification}).

\begin{proof}[Proof of Theorem~\ref{thm:main_q9}]
Let $n \ge 0$, $\rho \in [-1, 1]$ ($d = (1 - |\rho|)/2$), and let
$g \colon \{-1,1\}^n \to [0, 1]$ satisfy $\E[g] = 1/2$, with signed counterpart
$f := 2g - 1 \colon \{-1,1\}^n \to [-1, 1]$ ($\E[f] = 0$). By~\eqref{eq:q9_F9_explicit},
\eqref{eq:main_q9} is identically equivalent to $\E[F_9(T_\rho f)] \le F_9(|\rho|)$.
\begin{itemize}
  \item If $n = 0$, $\rho = 0$, or $|\rho| = 1$, all assertions and equality
        clauses~(1)--(3) hold directly by Lemma~\ref{lem:q9_reductions}(1).
        Assume henceforth $n \ge 1$ and $0 < |\rho| < 1$.
  \item By Lemma~\ref{lem:q9_reductions}(2)--(3), it suffices to prove that for
        every correlation $\rho \in (0, 1)$ and every balanced Boolean function
        $h \colon \{-1,1\}^n \to \{-1,1\}$, $\E[F_9(T_\rho h)] \le F_9(\rho)$,
        with strict inequality whenever $h$ is not a signed dictator (which then
        lifts to all balanced bounded $f$, strictly so on non-Boolean inputs).
        For $n = 1$, every balanced Boolean $h$ is a signed dictator
        (Lemma~\ref{lem:q9_reductions}(1)); assume $n \ge 2$ and $h$ is not a
        signed dictator.
  \item Applying sequential monotone rearrangement
        $\tilde{f} := \Scal_n \cdots \Scal_1 h$ (Lemma~\ref{lem:q9_reductions}(4))
        yields a balanced monotone Boolean function $\tilde{f}$ with
        $\E[F_9(T_\rho h)] \le \E[F_9(T_\rho \tilde{f})]$. If $\tilde{f}$ is a
        dictator, then since $h$ is not a signed dictator, $h$ cannot differ
        from $\tilde{f}$ solely by negating a subset of coordinates, so
        Lemma~\ref{lem:q9_reductions}(4) gives the strict inequality
        $\E[F_9(T_\rho h)] < \E[F_9(T_\rho \tilde{f})] = F_9(\rho)$.
  \item Assume therefore that $\tilde{f}$ is a balanced monotone non-dictator,
        so $\delta_{\mathrm{dict}}(\tilde{f}) = (1 - \beta)/2 > 0$ and
        $W_1(\tilde{f}) < 1$. We cover all parameters $(\rho, \beta, v)$ via
        Table~\ref{tab:q9_domain_coverage}:
        \begin{enumerate}
          \item If $\rho \in (0, 3/20]$, Proposition~\ref{prop:q9_claim2} gives
                $\E[F_9(T_\rho \tilde{f})] < F_9(\rho)$.
          \item If $\rho \in [3/20, 1)$ and $\delta_{\mathrm{dict}}(\tilde{f}) \le 1/32$,
                Proposition~\ref{prop:q9_claim3} gives
                $\E[F_9(T_\rho \tilde{f})] < F_9(\rho)$.
          \item Otherwise $\delta_{\mathrm{dict}}(\tilde{f}) > 1/32$, so
                Proposition~\ref{prop:q9_claim1}(1) forces $\beta \le 15/16$
                and $W_1(\tilde{f}) \le 29/32$. If $\rho \in [15/16, 1)$,
                Proposition~\ref{prop:q9_claim5} gives
                $\E[F_9(T_\rho \tilde{f})] < F_9(\rho)$. If
                $\rho \in [3/20, 15/16]$ and $W_1(\tilde{f}) \le 2/5$,
                Proposition~\ref{prop:q9_claim4} gives
                $\E[F_9(T_\rho \tilde{f})] < F_9(\rho)$.
          \item Every remaining balanced monotone non-dictator $\tilde{f}$
                satisfies $(\rho, \beta, v) \in \Dcal$ and
                $W_1(\tilde{f}) \in [2/5, 29/32]$. Passing to its reflected
                section law on $L_0 \ge 0$ (Section~\ref{subsec:sec4_q9_setup}),
                the gap-free \NumSlabs{}-slab partition (\TotalLeaves{} leaves)
                certifies via the valid inequalities of
                Sections~\ref{subsec:sec4_q9_engines}--\ref{subsec:sec4_q9_ell}
                that $\E[F_9(T_\rho \tilde{f})] - F_9(\rho) \le \WorstGap < 0$
                on every non-excluded box.
        \end{enumerate}
        Thus $\E[F_9(T_\rho h)] < F_9(\rho)$ for
        every balanced Boolean $h$ that is not a signed dictator, completing the proof of
        Theorem~\ref{thm:main_q9} (and hence of
        Corollary~\ref{cor:balanced_consequences}). \qedhere
\end{itemize}
\end{proof}
\end{qnineenv}

\section*{Statement on AI Use}

The results of this work have been obtained through extensive use of Google Gemini-4 models, Stellar Colosseum~\cite{lin2026stellar} and \texttt{Antigravity/teamwork}, a multi-agent orchestration framework in Google Antigravity, across four stages:
\begin{enumerate}
  \item \textbf{Proof discovery and mathematical formulation.} AI systems assisted in exploring proof strategies across the overlapping correlation regimes, designing candidate auxiliary kernels, inductive profiles, and duality reductions (including the rational-algebraic kernel $G$, the $C^{1,1}$ Gaussian-isoperimetric-collared profile $S$, and the Cauchy--Schwarz reduction in the high-correlation $q = 1/2$ regime\qnine{, as well as the closed-form elliptic-cone two-point subsolution $\widetilde{\Phi}_r$, Fourier--Khintchine / $S_4$-Lagrange tilted engines, and self-contained exterior reductions in the $q = 9$ proof}), and stress-testing intermediate inequalities against asymptotic and boundary-layer counterexamples.
  \item \textbf{Numerical certification and adversarial auditing.} AI systems assisted in writing and refining standalone interval-arithmetic certification code (including the Zero-Float \texttt{flint.arb} verifier \texttt{cert\_yu\_gm\_arb.py} \qnine{for $q = 1/2$ and the multi-tier exact-rational / \texttt{flint.arb} verification pipeline \texttt{q9\_audit\_bundle} for $q = 9$}) and in conducting multi-pass adversarial audits of proofs, scripts, and numerical tables to identify and eliminate boundary-case omissions, floating-point leaks, and cross-artifact discrepancies.
  \item \textbf{Formal verification in Lean~4.} AI systems assisted in developing, refactoring, and completing the Lean~4 (\texttt{v4.33.1}) formalization \qnine{of the $q = 1/2$ proof} across the \texttt{QStab} and \texttt{YuHalf} libraries (Appendix~\ref{app:verification}), \qnine{as well as the \texttt{YuQ9} library formalizing the $q = 9$ proof and the balanced consequences on $[1/2, 9]$}.
  \item \textbf{Manuscript preparation.} AI systems assisted in harmonizing notation across regimes \qnine{and exponents}, structuring the exposition between the main text and appendices, drafting and polishing prose, and verifying internal cross-references and bibliographic consistency.
\end{enumerate}

The authors directed the research program and proof architecture, independently inspected the formal specifications \texttt{YuHalf/Spec.lean} \qnine{and \texttt{YuQ9/Spec.lean} (both reproduced verbatim in Appendix~\ref{app:verification})} to ensure faithful correspondence with Theorems~\ref{thm:main} and~\ref{thm:bounded_ext} \qnine{and with Theorem~\ref{thm:main_q9} and Corollary~\ref{cor:balanced_consequences} (as well as the independent multi-tier audit and TCB boundaries of \texttt{q9\_audit\_bundle})}, and reviewed and verified the prose, citations, and downstream analytic implications in Sections~\ref{sec:intro}--\ref{sec:formulation} and Appendix~\ref{app:unbalanced_ck}. The authors take full responsibility for the accuracy, originality, and integrity of the entire manuscript.

\phantomsection

\clearpage
\appendix
\section{Proofs for Order-\texorpdfstring{$1/2$}{1/2} Tsallis Mutual Information and the Unbalanced Courtade--Kumar Inequality}
\label{app:unbalanced_ck}

In this appendix we give complete, self-contained analytical proofs of
Lemma~\ref{lem:unbalanced_ck}, the profile-to-deficit criterion
(Proposition~\ref{prop:profile_to_deficit}), and
Theorem~\ref{thm:tsallis_high_rho}.

\begin{proof}[Proof of Lemma~\ref{lem:unbalanced_ck}]
\textbf{Part (1): Existence, monotonicity, and strict convexity of $\Psi$.}
Recall $s_1(p) = \sqrt{p} + \sqrt{1-p} - 1$ and
$h_2(p) = -\frac{1}{\ln 2}\bigl(p\ln p + (1-p)\ln(1-p)\bigr)$ for $p \in [0, 1]$
(with $h_2(0) = h_2(1) = 0$). Both $s_1$ and $h_2$ are continuous on $[0, 1]$
and symmetric about $p = 1/2$, i.e., $s_1(1-p) = s_1(p)$ and $h_2(1-p) = h_2(p)$.
On $(0, 1/2)$,
\begin{equation}\label{eq:s1_h2_derivs}
  s_1'(p) \;=\; \frac{1}{2}\Bigl(p^{-1/2} - (1-p)^{-1/2}\Bigr) \;>\; 0,
  \qquad
  h_2'(p) \;=\; \frac{1}{\ln 2}\ln\!\left(\frac{1-p}{p}\right) \;>\; 0.
\end{equation}
Thus the restriction $s_1|_{[0, 1/2]} \colon [0, 1/2] \to [0, \sqrt{2}-1]$ is a
continuous, strictly increasing bijection (and a $C^\infty$ diffeomorphism on
$(0, 1/2)$) with $s_1(0) = 0$ and $s_1(1/2) = \sqrt{2}-1$. Defining
$\Psi \colon [0, \sqrt{2}-1] \to [0, 1]$ by
$\Psi(s) := h_2\bigl((s_1|_{[0,1/2]})^{-1}(s)\bigr)$, symmetry of $s_1$ and
$h_2$ under $p \leftrightarrow 1 - p$ gives $h_2(p) = \Psi(s_1(p))$ for every
$p \in [0, 1]$, and uniqueness holds because $s_1([0, 1]) = [0, \sqrt{2}-1]$.
Since $h_2|_{[0,1/2]}$ is also a continuous, strictly increasing bijection onto
$[0, 1]$, $\Psi$ is a continuous, strictly increasing bijection from
$[0, \sqrt{2}-1]$ onto $[0, 1]$, with $\Psi(0) = 0$ and $\Psi(\sqrt{2}-1) = 1$.

To prove $\Psi''(s) > 0$ on $(0, \sqrt{2}-1)$, introduce for $p \in (0, 1/2)$
the odds-root variable
\[
  t(p) \;:=\; \sqrt{\frac{1-p}{p}} \;\in\; (1, \infty).
\]
Notice that $p \mapsto t(p)$ is a $C^\infty$ strictly decreasing diffeomorphism
from $(0, 1/2)$ onto $(1, \infty)$ ($t'(p) = -\frac{1}{2} p^{-3/2}(1-p)^{-1/2} < 0$),
with inverse $p = (1 + t^2)^{-1}$ and $1 - p = t^2(1 + t^2)^{-1}$. Substituting
$\ln\!\bigl(\frac{1-p}{p}\bigr) = 2\ln t$ and
$p^{-1/2} - (1-p)^{-1/2} = \sqrt{1 + t^2} - t^{-1}\sqrt{1 + t^2}
= \frac{t - 1}{t}\sqrt{1 + t^2}$ into~\eqref{eq:s1_h2_derivs}, the chain rule
gives, for all $p \in (0, 1/2)$,
\begin{equation}\label{eq:Psi_prime}
  \Psi'\bigl(s_1(p)\bigr)
  \;=\; \frac{h_2'(p)}{s_1'(p)}
  \;=\; \frac{4}{\ln 2}\,\phi_{\mathrm{ent}}(t(p)),
  \qquad
  \phi_{\mathrm{ent}}(t) \;:=\; \frac{t \ln t}{(t - 1)\sqrt{1 + t^2}} \quad (t > 1).
\end{equation}
Since $\phi_{\mathrm{ent}}(t) > 0$ for all $t > 1$, we have $\Psi'(s) > 0$ on
$(0, \sqrt{2}-1)$. Differentiating $\ln \phi_{\mathrm{ent}}(t)$ for $t > 1$ yields
\begin{equation}\label{eq:log_phi_deriv}
  \frac{\phi'_{\mathrm{ent}}(t)}{\phi_{\mathrm{ent}}(t)}
  \;=\; \frac{1}{t} + \frac{1}{t\ln t} - \frac{1}{t - 1} - \frac{t}{1 + t^2}
  \;=\; \frac{1}{t}\!\left(\frac{1}{\ln t} - \frac{1}{t - 1} - \frac{t^2}{1 + t^2}\right).
\end{equation}
For every $t > 1$, strict convexity of $u \mapsto 1/u$ on $[1, t]$ and Jensen's
(Hermite--Hadamard midpoint) inequality give
\[
  \ln t
  \;=\; \int_1^t \frac{du}{u}
  \;>\; (t - 1)\,\frac{1}{(1 + t)/2}
  \;=\; \frac{2(t - 1)}{t + 1}.
\]
Taking reciprocals (both sides are positive for $t > 1$) gives
$\frac{1}{\ln t} - \frac{1}{t - 1} < \frac{t + 1}{2(t - 1)} - \frac{1}{t - 1} = \frac{1}{2}$,
whereas $t > 1$ implies $t^2 > 1$ and $\frac{t^2}{1 + t^2} > \frac{1}{2}$.
Combining these two strict inequalities in~\eqref{eq:log_phi_deriv} shows that
$\phi'_{\mathrm{ent}}(t) < 0$ for all $t > 1$. Differentiating~\eqref{eq:Psi_prime}
with respect to $p \in (0, 1/2)$ therefore yields
\[
  \Psi''\bigl(s_1(p)\bigr)\, s_1'(p)
  \;=\; \frac{4}{\ln 2}\,\phi'_{\mathrm{ent}}\bigl(t(p)\bigr)\,t'(p)
  \;>\; 0,
\]
since $\phi'_{\mathrm{ent}}(t(p)) < 0$ and $t'(p) < 0$. Dividing by $s_1'(p) > 0$
proves $\Psi''(s) > 0$ for all $s \in (0, \sqrt{2}-1)$. Because $\Psi$ is
continuous on $[0, \sqrt{2}-1]$ and $\Psi'' > 0$ on $(0, \sqrt{2}-1)$, $\Psi$
is strictly convex on $[0, \sqrt{2}-1]$.

\medskip
\noindent\textbf{Part (2): Deduction of the general Courtade--Kumar inequality and equality cases.}
Let $c := \E[g] \in [0, 1]$. For the boundary correlations: if $\rho = 0$
($d = 1/2$), then $T_0 g \equiv c$, so $I(g(X); Y) = h_2(c) - h_2(c) = 0 = 1 - h_2(1/2)$;
if $\rho = 1$ ($d = 0$), then $T_1 g = g \in \{0, 1\}$, so
$I(g(X); Y) = h_2(c) \le 1 = 1 - h_2(0)$. Assume henceforth that $\rho \in (0, 1)$,
so $d \in (0, 1/2)$, $s_1(d) \in (0, \sqrt{2}-1)$, and
\[
  \delta_* \;:=\; s_1(1/2) - s_1(d) \;>\; 0.
\]
If $g$ is constant ($c \in \{0, 1\}$), then $T_\rho g \equiv c$, so
$I(g(X); Y) = 0 < 1 - h_2(d)$, giving strict inequality in~\eqref{eq:unbalanced_ck_conclusion}.

Assume now that $g$ is non-constant, so $c \in (0, 1)$ and every value of
$T_\rho g$ lies strictly in $(0, 1)$ (since every transition weight
$(1-d)^{n - d_H(y,x)} d^{d_H(y,x)}$ is strictly positive for $d \in (0, 1/2)$).
Consequently, $s_1(T_\rho g(y)) \in (0, \sqrt{2}-1]$ for all $y \in \{-1,1\}^n$,
and $s_0 := \E[s_1(T_\rho g)] > 0$. Applying Jensen's inequality to the strictly
convex function $\Psi$ from Part~(1) yields
\begin{equation}\label{eq:app_jensen}
  \E\bigl[h_2(T_\rho g)\bigr]
  \;=\; \E\Bigl[\Psi\bigl(s_1(T_\rho g)\bigr)\Bigr]
  \;\ge\; \Psi(s_0),
\end{equation}
with equality in~\eqref{eq:app_jensen} if and only if $s_1(T_\rho g)$ is
constant on $\{-1,1\}^n$. We consider two exhaustive cases according to the size
of $s_1(c) \in (0, s_1(1/2)]$:

\smallskip
\noindent\emph{Case A: $s_1(c) \le \delta_* = s_1(1/2) - s_1(d)$.}
Here $a := s_1(c) > 0$ and $b_0 := s_1(d) > 0$ satisfy $a + b_0 \le s_1(1/2)$.
Because $\Psi$ is strictly convex on $[0, s_1(1/2)]$ with $\Psi(0) = 0$ and
$a, b_0 > 0$, the secant slope of $\Psi$ on $[0, a]$ is strictly smaller than on
$[b_0, a + b_0]$:
\[
  \frac{\Psi(a) - \Psi(0)}{a} \;<\; \frac{\Psi(a + b_0) - \Psi(b_0)}{a},
  \qquad\text{whence}\qquad
  \Psi(a) \;<\; \Psi(a + b_0) - \Psi(b_0).
\]
Since $\Psi$ is increasing, $\Psi(a + b_0) \le \Psi(s_1(1/2)) = 1$, while
$\Psi(b_0) = h_2(d)$ and $\Psi(s_0) > \Psi(0) = 0$. Combining these
with~\eqref{eq:app_jensen} gives
\[
  h_2(c) - \E\bigl[h_2(T_\rho g)\bigr]
  \;\le\; \Psi(a) - \Psi(s_0)
  \;<\; \Psi(a)
  \;<\; 1 - h_2(d),
\]
establishing~\eqref{eq:unbalanced_ck_conclusion} with \emph{strict} inequality
throughout Case~A.

\smallskip
\noindent\emph{Case B: $s_1(c) > \delta_* = s_1(1/2) - s_1(d)$.}
Set $x_0 := s_1(c) - \delta_* \in (0, s_1(d)]$, with $x_0 = s_1(d)$ iff
$s_1(c) = s_1(1/2)$ (i.e., $c = 1/2$). By hypothesis~\eqref{eq:gen_mean_half_stab},
$s_0 = \E[s_1(T_\rho g)] \ge s_1(c) - \delta_* = x_0 > 0$. Since $\Psi$ is
strictly increasing on $[0, s_1(1/2)]$, we have $\Psi(s_0) \ge \Psi(x_0)$, with
equality iff $s_0 = x_0$. Moreover, because $\Psi$ is strictly convex on
$[0, s_1(1/2)]$ and $\delta_* > 0$, the increment function
$x \mapsto \Psi(x + \delta_*) - \Psi(x)$ has derivative
$\Psi'(x + \delta_*) - \Psi'(x) > 0$ on $(0, s_1(d))$ and is continuous on
$[0, s_1(d)]$, hence \emph{strictly increasing} on $[0, s_1(d)]$. Using
$s_1(c) = x_0 + \delta_*$, $s_1(d) + \delta_* = s_1(1/2)$, and~\eqref{eq:app_jensen},
\begin{align}
  h_2(c) - \E\bigl[h_2(T_\rho g)\bigr]
  &\;\le\; \Psi(x_0 + \delta_*) - \Psi(s_0) \label{eq:app_chain1}\\
  &\;\le\; \Psi(x_0 + \delta_*) - \Psi(x_0) \label{eq:app_chain2}\\
  &\;\le\; \Psi\bigl(s_1(d) + \delta_*\bigr) - \Psi\bigl(s_1(d)\bigr)
   \;=\; 1 - h_2(d), \label{eq:app_chain3}
\end{align}
proving~\eqref{eq:unbalanced_ck_conclusion}.

Finally, suppose equality holds in~\eqref{eq:unbalanced_ck_conclusion} for some
$\rho \in (0, 1)$. Then $g$ cannot be constant or fall into Case~A, so Case~B
applies and equality holds in~\eqref{eq:app_chain1}--\eqref{eq:app_chain3}:
equality in~\eqref{eq:app_chain3} forces $x_0 = s_1(d)$ and hence $c = 1/2$;
equality in~\eqref{eq:app_chain2} forces $s_0 = x_0 = s_1(d)$; and equality
in~\eqref{eq:app_chain1} (i.e., in~\eqref{eq:app_jensen}) forces
$s_1(T_\rho g(y)) \equiv s_1(d)$ across $\{-1,1\}^n$, so
$(T_\rho g)(y) \in \{d, 1-d\}$ for every $y \in \{-1,1\}^n$. For
$f = 2g - 1 \colon \{-1,1\}^n \to \{-1,1\}$, we then have $\E[f] = 0$ and
$(T_\rho f)(y) \in \{\pm\rho\}$ for all $y$, so $\E[(T_\rho f)^2] = \rho^2$.
By~\eqref{eq:Delta_2_strict}, this holds for $\rho \in (0, 1)$ iff
$f(x) = \pm x_i$, i.e., $g$ is a dictator or an anti-dictator.
\end{proof}

\begin{proposition}[From Multiplicative Inductive Profiles to Order-$1/2$ Tsallis Mutual Information]
\label{prop:profile_to_deficit}
Fix $\rho \in (0, 1)$ ($d = (1-\rho)/2 \in (0, 1/2)$) and let
$S_\rho \colon [0, 1] \to [0, 1]$ be any profile. Then the scalar surrogate
inequality $s_1(c) - s_1(d)\,S_\rho(c) \le s_1(1/2) - s_1(d)$ holds for all
$c \in [0, 1]$ if and only if
\begin{equation}\label{eq:profile_criterion}
  s_1(d)\,\bigl(1 - S_\rho(c)\bigr) \;\le\; s_1(1/2) - s_1(c)
  \qquad \forall c \in [0, 1].
\end{equation}
Consequently, whenever $S_\rho$ satisfies~\eqref{eq:profile_criterion} and
$\E[s_1(T_\rho g)] \ge s_1(d)\,S_\rho(\E[g])$ holds for every $n \ge 1$ and
every Boolean function $g \colon \{-1,1\}^n \to \{0,1\}$,
the order-$1/2$ Tsallis mutual information inequality~\eqref{eq:gen_mean_half_stab}
holds for all $n \ge 1$ and all Boolean $g$. In particular:
\begin{enumerate}
  \item If $S_\rho(c) = S(c)$ is independent of $\rho$ and coincides near
        $c = 1/2$ with the normalized Gaussian isoperimetric profile
        $Y(c) = \exp\bigl(-\frac{1}{2}\Phi^{-1}(c)^2\bigr)$ (where $\Phi$
        denotes the standard Gaussian CDF),
        then~\eqref{eq:profile_criterion} requires
        $s_1(d) \le \frac{\sqrt{2}}{2\pi} \approx 0.225079$ (i.e.,
        $\rho \ge \rho_{\mathrm{crit}} \approx 0.86555$). Conversely, for our
        universal profile $S(c)$ in~\eqref{eq:S_def}, the strict inequality
        $s_1(d)\bigl(1 - S(c)\bigr) < s_1(1/2) - s_1(c)$ holds for every
        $c \in [0, 1] \setminus \{1/2\}$ and every $d \in (0, 0.05]$ (i.e.,
        $\rho \in [9/10, 1)$).
  \item In the high-noise limit $\rho \to 0^+$ ($d \to 1/2^-$, where
        $s_1(d) \to s_1(1/2)$),~\eqref{eq:profile_criterion} is equivalent to
        \[
          S_\rho(c)
          \;\ge\; 1 - \frac{s_1(1/2) - s_1(c)}{s_1(d)}
          \;=\; \frac{s_1(c)}{s_1(1/2)}
                - \frac{\sqrt{2}}{8\,s_1(1/2)}\!\left(1 - \frac{s_1(c)}{s_1(1/2)}\right)\rho^2
                + O(\rho^4)
        \]
        uniformly in $c \in [0, 1]$. Since $s_1(c) \sim \sqrt{c}$ as
        $c \to 0^+$, no $\rho$-independent profile $S(c)$ vanishing as $O(c)$
        (more generally, no family $\{S_\rho\}$ obeying a $\rho$-uniform linear
        bound $S_\rho(c) \le M c$ on a $\rho$-independent neighborhood $[0, c_0]$) can
        satisfy~\eqref{eq:profile_criterion} uniformly as $\rho \to 0^+$.
\end{enumerate}
\end{proposition}

\begin{proof}
Rearranging $s_1(c) - s_1(d)S_\rho(c) \le s_1(1/2) - s_1(d)$ directly
yields~\eqref{eq:profile_criterion}. Moreover, if
$\E[s_1(T_\rho g)] \ge s_1(d) S_\rho(c)$ ($c = \E[g]$), subtracting this bound
from $s_1(c)$ gives
\[
  s_1(c) - \E\bigl[s_1(T_\rho g)\bigr]
  \;\le\; \bigl(s_1(1/2) - s_1(d)\bigr)
          + \Bigl[s_1(d)\bigl(1 - S_\rho(c)\bigr) - \bigl(s_1(1/2) - s_1(c)\bigr)\Bigr],
\]
which immediately implies~\eqref{eq:gen_mean_half_stab} whenever~\eqref{eq:profile_criterion} holds. For~(1), expanding in
$z := 1 - 2c \to 0$ gives $\Phi^{-1}(c) = -\sqrt{\pi/2}\,z + O(z^3)$ and
$1 - Y(c) = \frac{\pi}{4}z^2 + O(z^4)$, while
$s_1(1/2) - s_1(c) = \frac{\sqrt{2}}{8}z^2 + O(z^4)$, giving the necessary
ratio $s_1(d) \le \frac{\sqrt{2}/8}{\pi/4} = \frac{\sqrt{2}}{2\pi}$.

To prove the strict global bound for $S(c)$ in~\eqref{eq:S_def} across all
$c \in [0, 1/2)$ and $d \in (0, 0.05]$ ($s_1(d) \le s_1(0.05)$), we first note
that $Y(c) > 4c(1 - c)$ for all $c \in (0, 1/2)$. Indeed, setting
$g_Y(c) := Y(c) - 4c(1 - c)$, we have $g_Y''(c) = 8 - 2\pi/Y(c)$ (using $Y''(c) = -2\pi/Y(c)$ from~\eqref{eq:Y_def}), which is
strictly increasing on $(0, 1/2]$ from $-\infty$ at $0^+$ to $8 - 2\pi > 0$ at
$1/2$, hence vanishes at a unique $c_* \in (0, 1/2)$: on $[c_*, 1/2]$, strict
convexity with $g_Y(1/2) = g_Y'(1/2) = 0$ gives $g_Y > 0$ on $[c_*, 1/2)$ (in
particular $g_Y(c_*) > 0$), and on $[0, c_*]$, strict concavity with
$g_Y(0) = 0 < g_Y(c_*)$ gives $g_Y > 0$ on $(0, c_*]$. Next, putting
$s := \sqrt{c} + \sqrt{1-c} \in (1, \sqrt{2})$ (so $2\sqrt{c(1-c)} = s^2 - 1$),
we obtain the algebraic identity
\begin{align*}
  4c(1 - c)\bigl(c^{-3/2} + (1 - c)^{-3/2}\bigr) - 4\sqrt{2}
  &\;=\; \frac{4\bigl(s(3 - s^2) - \sqrt{2}(s^2 - 1)\bigr)}{s^2 - 1} \\
  &\;=\; \frac{4(\sqrt{2} - s)\bigl(s^2 + 2\sqrt{2}\,s + 1\bigr)}{s^2 - 1}
  \;>\; 0.
\end{align*}
Combining this with $Y(c) > 4c(1 - c)$ yields
$-s_1''(c) = \frac{1}{4}\bigl(c^{-3/2} + (1-c)^{-3/2}\bigr) > \frac{\sqrt{2}}{4c(1-c)} > \frac{\sqrt{2}}{Y(c)} = \frac{\sqrt{2}}{2\pi}\bigl(-Y''(c)\bigr)$
for every $c \in (0, 1/2)$. Now set
$H_{\mathrm{def}}(c) := s_1(1/2) - s_1(c) - s_1(0.05)\bigl(1 - S(c)\bigr)$.
By Lemma~\ref{lem:S_props} (and Appendix~\ref{app:high_rho}),
$S''(c) \ge \rho_{\mathrm{iso}} Y''(c)$ holds on every open piece of
$(0, 1/2) \setminus \{a_1, a_2\}$ (since $0 > Y''(c) > \rho_{\mathrm{iso}} Y''(c)$),
while $s_1(0.05) < 0.1983$ and $\rho_{\mathrm{iso}} < 1.0082$ give
$s_1(0.05)\rho_{\mathrm{iso}} < 0.2000 < \frac{\sqrt{2}}{2\pi}$. Hence
\[
  H''_{\mathrm{def}}(c)
  \;=\; -s_1''(c) + s_1(0.05)S''(c)
  \;>\; \left(\frac{\sqrt{2}}{2\pi} - s_1(0.05)\rho_{\mathrm{iso}}\right)\bigl(-Y''(c)\bigr)
  \;>\; 0
\]
for every $c \in (0, 1/2) \setminus \{a_1, a_2\}$. Because $H_{\mathrm{def}}$ is
continuous on $[0, 1/2]$ and $C^1$ on $(0, 1/2]$ with
$H_{\mathrm{def}}(1/2) = H'_{\mathrm{def}}(1/2) = 0$, it follows that
$H'_{\mathrm{def}}(c) < 0$ on $(0, 1/2)$ and $H_{\mathrm{def}}(c) > 0$ strictly
for every $c \in [0, 1/2)$. Symmetry $S(1-c) = S(c)$ extends this to
$c \in [0, 1] \setminus \{1/2\}$, and $s_1(d) \le s_1(0.05)$ completes~(1).
For~(2), rewriting~\eqref{eq:profile_criterion} as
$S_\rho(c) \ge 1 - (s_1(1/2) - s_1(c))/s_1(d)$ and expanding
$s_1(d) = \sqrt{1 + \sqrt{1 - \rho^2}} - 1 = s_1(1/2) - \frac{\sqrt{2}}{8}\rho^2 + O(\rho^4)$
yields
$1/s_1(d) = 1/s_1(1/2) + \frac{\sqrt{2}}{8\,s_1(1/2)^2}\rho^2 + O(\rho^4)$,
giving the displayed uniform expansion in $\rho^2$. Finally, if a family
$\{S_\rho\}$ satisfies $S_\rho(c) \le M c$ on a $\rho$-independent neighborhood $[0, c_0]$ for a constant $M$
independent of $\rho$, evaluating at $c = \rho^2$ yields
$S_\rho(\rho^2) \le M\rho^2$, whereas the right-hand side equals
$s_1(\rho^2)/s_1(1/2) - O(\rho^2) = \frac{\rho}{s_1(1/2)} - O(\rho^2)$,
which strictly exceeds $M\rho^2$ for all sufficiently small $\rho > 0$.
\end{proof}

\begin{proof}[Proof of Theorem~\ref{thm:tsallis_high_rho}]
By Proposition~\ref{prop:boundary_regimes}(4), we have
$\E[\psi(T_{-\rho} g)] = \E[\psi(T_\rho g)]$ for $\psi \in \{b, h_2\}$, so we
may assume $\rho \in [9/10, 1]$ ($d = (1-\rho)/2 \in [0, 0.05]$). At $\rho = 1$ ($d = 0$),
$T_1 g = g \in \{0, 1\}$ gives $b(T_1 g) \equiv 0$, so
$b(\E[g]) - \E[b(T_1 g)] = b(\E[g]) \le b(1/2) = b(1/2) - b(0)$ with equality
iff $\E[g] = 1/2$ (and likewise $h_2(\E[g]) \le 1$). Assume now
$\rho \in [9/10, 1)$ ($d \in (0, 0.05]$), and set $c := \E[g] \in [0, 1]$. By
Theorem~\ref{thm:gm_inductive}, $\E[s_1(T_\rho g)] \ge s_1(d)\,S(c)$. Using
Proposition~\ref{prop:profile_to_deficit}(1),
\[
  s_1(c) - \E\bigl[s_1(T_\rho g)\bigr]
  \;\le\; s_1(c) - s_1(d)\,S(c)
  \;\le\; s_1(1/2) - s_1(d),
\]
proving~\eqref{eq:tsallis_high_rho} (after multiplying by $2$), with strict
inequality whenever $c \ne 1/2$. If equality holds in~\eqref{eq:tsallis_high_rho},
then $c = 1/2$, and Theorem~\ref{thm:high_rho} forces $g$ to be a dictator or
an anti-dictator. Finally, Lemma~\ref{lem:unbalanced_ck}(2) yields
$I(g(X); Y) \le 1 - h_2(d)$ with the exact same equality characterization.
\end{proof}

\section{Proofs for Global Reductions and Boundary Regimes}
\label{app:global}

This appendix provides the complete proofs of all results stated in
Section~\ref{subsec:sec4_global}.

\subsection{Proof of Lemma~\ref{lem:D_basic}}
(1)~For $t \in [-1, 1]$, both $(1 \pm t)/2 \ge 0$, so
$\sqrt{(1+t)/2} + \sqrt{(1-t)/2} \ge 0$ and its square equals
$\frac{1+t}{2} + \frac{1-t}{2} + 2\sqrt{(1 - t^2)/4} = 1 + \sqrt{1 - t^2}$.
Evenness $D(-t) = D(t)$, continuity on $[-1, 1]$, strict monotonicity on
$[-1, 0]$ and $[0, 1]$, and the extreme values $D(0) = \sqrt{2}$, $D(\pm 1) = 1$
are immediate from $D(t) = \sqrt{1 + \sqrt{1 - t^2}}$. Differentiating
$D(t) = \sigma_+(t)^{1/2} + \sigma_-(t)^{1/2}$ via $\sigma'_\pm(t) = \pm 1/2$
yields~\eqref{eq:D_derivs}. Since $D'' < 0$ on $(-1, 1)$, $D$ is strictly concave
on $(-1, 1)$, and continuity at $\pm 1$ extends strict concavity to $[-1, 1]$.

(2)~For $\rho \in [-1, 1]$, the transition weights in~\eqref{eq:Trho_fourier}
are nonnegative and sum over $y \in \{-1,1\}^n$ to
$\bigl(\frac{1+\rho}{2} + \frac{1-\rho}{2}\bigr)^n = 1$, so $|f| \le 1$ implies
$|T_\rho f| \le 1$ and $T_\rho g = (1 + T_\rho f)/2 \in [0, 1]$. Evaluating~(1)
at $t = (T_\rho f)(x)$ and $t = |\rho|$ gives~\eqref{eq:Delta_rho_def}. For
$f(x) = \varepsilon x_i$ ($\varepsilon \in \{-1, 1\}$), $f = \varepsilon \chi_{\{i\}}$,
so $(T_\rho f)(x) = \varepsilon\rho x_i \in \{\pm\rho\}$ and
$D((T_\rho f)(x)) = D(|\rho|)$ everywhere, whence $\Delta_\rho(f) = 0$. \qed

\subsection{Proof of Proposition~\ref{prop:boundary_regimes}}
(1)~Since $\{-1,1\}^0 = \{\emptyset\}$, $\E[f] = f(\emptyset) = 0$ forces
$f \equiv 0$, so $T_\rho f \equiv 0$ and $\Delta_\rho(f) = \sqrt{2} - D(|\rho|) \ge 0$
with equality iff $\rho = 0$ by Lemma~\ref{lem:D_basic}(1).

(2)~At $\rho = 0$, every weight in~\eqref{eq:Trho_fourier} equals $2^{-n}$, so
$(T_0 f)(x) = \E[f] = 0$ identically.

(3)~At $\rho = 1$, $(T_1 f)(x) = f(x)$; at $\rho = -1$, $(T_{-1} f)(x) = f(-x)$.
Since $x \mapsto -x$ is a measure-preserving bijection and $D(\pm 1) = 1$, in
both cases $\Delta_\rho(f) = 2^{-n}\sum_{x \in \{-1,1\}^n} (D(f(x)) - 1) \ge 0$,
which vanishes iff $D(f(x)) = 1$ for all $x$, i.e., $f(x) \in \{-1, 1\}$ for all $x$.

(4)~Since $d_H(-x, y) = n - d_H(x, y) = d_H(x, -y)$, replacing $\rho$ by $-\rho$
in~\eqref{eq:Trho_fourier} swaps $(1 \pm \rho)/2$, replacing $d_H(x, y)$ by
$d_H(-x, y)$ and giving $(T_{-\rho} u)(x) = (T_\rho u)(-x) = T_\rho(u \circ \flip)(x)$.
Averaging $D \circ T_{-\rho} f = (D \circ T_\rho f) \circ \flip$ yields
$\Delta_{-\rho}(f) = \Delta_\rho(f) = \Delta_{|\rho|}(f)$. \qed

\subsection{Proof of Lemma~\ref{lem:hull}}
For any bounded $f \colon \{-1,1\}^n \to [-1,1]$, define its fractional set
$\fracset(f) := \{x \in \{-1,1\}^n : |f(x)| < 1\}$; $f$ is Boolean iff
$|\fracset(f)| = 0$.

\emph{Step 1 ($|\fracset(f)| \ne 1$).} If $\fracset(f) = \{x_0\}$ for a balanced
bounded $f$ ($n \ge 1$), let $k_+ := |\{z \ne x_0 : f(z) = +1\}|$. Balance gives
$f(x_0) = -\sum_{z \ne x_0} f(z) = (2^n - 1) - 2k_+$, which is an odd integer
since $2^n$ is even for $n \ge 1$, so $|f(x_0)| \ge 1$, contradicting
$x_0 \in \fracset(f)$.

\emph{Step 2 (Two-point splitting when $|\fracset(f)| \ge 2$).} Pick $x \ne y$ in
$\fracset(f)$ and set $f_t := f + t(\One_{\{x\}} - \One_{\{y\}})$, with
$t_- := \max(-1 - f(x),\, f(y) - 1) < 0 < \min(1 - f(x),\, 1 + f(y)) =: t_+$.
Then $f_1 := f_{t_-}$ and $f_2 := f_{t_+}$ are distinct, balanced, bounded, and
satisfy $\fracset(f_j) \subsetneq \fracset(f)$ ($j = 1, 2$), with
$f = \theta f_1 + (1 - \theta)f_2$ for $\theta := t_+/(t_+ - t_-) \in (0, 1)$.

\emph{Step 3 (Proof of~(1) and~(2)).} Strong induction on $|\fracset(f)|$
(using Step~1 to rule out $|\fracset(f)| = 1$ and Step~2 for
$|\fracset(f)| \ge 2$) proves~(1) unconditionally. For~(2), by replacing
$(\Upsilon, C)$ with $(-\Upsilon, -C)$ if necessary, assume $\Upsilon$ is concave and
$\E[\Upsilon(T_\rho h)] \ge C$ for every balanced Boolean $h$. Writing
$f = \sum_k \lambda_k h_k$ as a convex combination of balanced Boolean
functions by~(1), linearity of $T_\rho$ and Jensen's inequality give
$\E[\Upsilon(T_\rho f)] \ge \sum_k \lambda_k \E[\Upsilon(T_\rho h_k)] \ge C$.
If moreover $\rho \ne 0$, $\Upsilon$ is strictly concave on $[-1, 1]$, and
$|\fracset(f)| \ge 2$, let $f = \theta f_1 + (1 - \theta)f_2$ ($f_1 \ne f_2$,
$\theta \in (0, 1)$) be the one-step split of Step~2. Since
$\widehat{T_\rho(f_1 - f_2)}(S) = \rho^{|S|}(\widehat{f_1}(S) - \widehat{f_2}(S))$
and $\rho \ne 0$, Parseval's identity gives $(T_\rho f_1)(x_*) \ne (T_\rho f_2)(x_*)$
at some $x_* \in \{-1,1\}^n$. Strict concavity of $\Upsilon$ at $x_*$ and the
weak bound applied to $f_1, f_2$ yield
$\E[\Upsilon(T_\rho f)] > \theta\E[\Upsilon(T_\rho f_1)] + (1 - \theta)\E[\Upsilon(T_\rho f_2)] \ge C$.
Specializing to $\Upsilon = D$ (strictly concave by Lemma~\ref{lem:D_basic}(1))
and $C = D(|\rho|)$ yields the $\Delta_\rho$ statement. \qed

\subsection{Proof of Lemma~\ref{lem:compression}}
(1)~Since $\max$ and $\min$ of $\{-1,1\}$-valued functions take values in
$\{-1,1\}$ and preserve monotonicity in every coordinate $j \ne i$, $\Scal_i f$
is Boolean with $\E[\Scal_i f] = \E[\bar{f}_i] = \E[f]$, nondecreasing in $x_i$,
and preserves monotonicity in $x_j$ ($j \ne i$). Iterating over $i = 1,\dots,n$
yields monotone Boolean $\tilde{f}$ and $\tilde{g}$ with preserved expectations.

(2)~Let $T'_\rho$ be the noise operator on $\{-1,1\}^{n-1}$ (excluding coordinate
$i$), and put $\sigma_* := T'_\rho \bar{f}_i$, $\delta_* := T'_\rho \delta_i$, and
$\delta^\sharp := T'_\rho|\delta_i|$. By the product kernel~\eqref{eq:Trho_fourier},
$T_\rho f = \sigma_* + \rho x_i \delta_*$ and
$T_\rho(\Scal_i f) = \sigma_* + \rho x_i \delta^\sharp$, with
$\sigma_* \pm \rho\delta^\sharp \in [-1, 1]$ and $|\delta_*| \le \delta^\sharp$
pointwise. For any concave $\Upsilon$ on $[-1, 1]$ and $0 \le |w_1| \le w_2$ with
$c_0 \pm w_2 \in [-1, 1]$, writing $c_0 \pm w_1$ as convex combinations of
$c_0 + w_2$ and $c_0 - w_2$ gives
$\Upsilon(c_0 + w_2) + \Upsilon(c_0 - w_2) \le \Upsilon(c_0 + w_1) + \Upsilon(c_0 - w_1)$,
strictly so whenever $\Upsilon$ is strictly concave and $|w_1| < w_2$. Averaging
over $x_{-i}$ proves $\E[\Upsilon(T_\rho(\Scal_i f))] \le \E[\Upsilon(T_\rho f)]$.
If $\Upsilon$ is strictly concave and $0 < \rho < 1$, all transition weights of
$T'_\rho$ are strictly positive; since $\delta_i \in \{-1, 0, 1\}$, we have
$|\delta_*(x_{-i})| = \delta^\sharp(x_{-i})$ iff $\delta_i$ never takes both $+1$
and $-1$, i.e., $\Scal_i f = f$ or $\Scal_i f = f \circ R_i$ (both of which give
equality since $R_i$ commutes with $T_\rho$ and preserves $\Prob$).

(3)~Applying~(2) sequentially to $f_k := \Scal_k f_{k-1}$ ($f_0 := f$), equality
holds iff $f_k \in \{f_{k-1}, f_{k-1} \circ R_k\}$ for every $k = 1,\dots,n$,
which is equivalent to $f(x) = \tilde{f}(\sigma_1 x_1, \dots, \sigma_n x_n)$ for
some $\sigma \in \{-1,1\}^n$. \qed

\subsection{Proof of Lemma~\ref{lem:b4_analytic}}
(1)~Choose $i \in \act(f)$ minimizing $\widehat{f}(\{i\})$, so $x := \widehat{f}(\{i\}) > 0$.
Since $f = \frac{1}{2}(f_+ + f_-) + \frac{1}{2}x_i(f_+ - f_-)$, we have
$\E[f_\pm] = m \pm x \in [-1, 1]$, giving $x \le 1 - |m|$, while $f_\pm$ are
monotone with $\act(f_\pm) \subseteq \act(f) \setminus \{i\}$, so
$|\act(f_\pm)| < |\act(f)|$. Pick four distinct active coordinates
$i_1, i_2, i_3, i_4 \in \act(f)$ and put $Z(X) := X_{i_1} + X_{i_2} + X_{i_3} + X_{i_4}$.
Since $Z$ takes values $\{-4, -2, 0, 2, 4\}$ with probabilities
$\frac{1}{16}(1, 4, 6, 4, 1)$, we have $\E[|Z|] = \frac{24}{16} = \frac{3}{2}$
and $\E[|Z \mp 2|] = \frac{36}{16} = \frac{9}{4}$. Using $|f(X)| = 1$ everywhere,
$4x \le \E[f(X)Z(X)] \le \E[|Z|] = 3/2 \implies x \le 3/8$, and
$4x \le \E[\pm 2f(X) + |Z \mp 2|] = \pm 2m + 9/4 \implies x \le 9/16 - |m|/2$.
Combining all three bounds gives $x \le b_4(m)$.

(2)~For $n \ge 4$, if $|\act(g)| \ge 4$ apply~(1); if $|\act(g)| \le 3$, some
coordinate $i \in \{1,\dots,n\} \setminus \act(g)$ has $\Inf_i(g) = 0 \le b_4(2\E[g] - 1)$. \qed

\section{Proofs for the Low-Correlation Regime \texorpdfstring{$0 < |\rho| \le 1/4$}{0 < |rho| <= 1/4}}
\label{app:low_rho}

This appendix gives the complete proofs of Lemma~\ref{lem:bonami},
Lemma~\ref{lem:low_fourier}, and Proposition~\ref{prop:low_bulk_neardict} from
Section~\ref{subsec:sec4_low}.

\subsection{Proof of Lemma~\ref{lem:bonami}}
(1)~For $\E[(T_\sigma h)^{2k}] \le (\E[h^2])^k$ ($k \in \{2, 3\}$,
$\sigma^2 \le \frac{1}{2k-1}$), induct on $n$~\cite{Bonami1970,ODonnell2014}.
For $n = 0$, $h$ is constant and both sides equal $h^{2k}$. For $n \ge 1$, write
$h(x', x_n) = \alpha_0(x') + x_n\beta_0(x')$, so $T_\sigma h = A_0 + \sigma x_n B_0$
with $A_0 = T_\sigma\alpha_0$ and $B_0 = T_\sigma\beta_0$. Averaging over
$x_n \in \{-1, 1\}$ gives:
\begin{itemize}
  \item for $k = 2$ ($\sigma^2 \le 1/3$):
        $\frac{1}{2}((A_0 + \sigma B_0)^4 + (A_0 - \sigma B_0)^4)
         = A_0^4 + 6\sigma^2 A_0^2 B_0^2 + \sigma^4 B_0^4
         \le (A_0^2 + B_0^2)^2$;
  \item for $k = 3$ ($\sigma^2 \le 1/5$):
        $\frac{1}{2}((A_0 + \sigma B_0)^6 + (A_0 - \sigma B_0)^6)
         = A_0^6 + 15\sigma^2 A_0^4 B_0^2 + 15\sigma^4 A_0^2 B_0^4 + \sigma^6 B_0^6
         \le (A_0^2 + B_0^2)^3$.
\end{itemize}
Taking expectations over $x'$, applying the $L^k$ triangle inequality to
$A_0^2 + B_0^2$, and invoking the induction hypothesis on $\alpha_0, \beta_0$ gives
$\bigl(\E[(T_\sigma h)^{2k}]\bigr)^{1/k} \le \|A_0^2 + B_0^2\|_k
 \le \|T_\sigma\alpha_0\|_{2k}^2 + \|T_\sigma\beta_0\|_{2k}^2
 \le \E[\alpha_0^2] + \E[\beta_0^2] = \E[h^2]$.
When $\widehat{h}(S) = 0$ for $|S| < m_0$ and $(2k-1)\rho^2 \le 1$, set
$\sigma := (2k-1)^{-1/2}$ and $\tau := \rho/\sigma = (2k-1)^{1/2}\rho$
($\tau^2 \le 1$). Since $T_\rho = T_\sigma T_\tau$, Parseval gives
$\E[(T_\rho h)^{2k}] \le (\E[(T_\tau h)^2])^k
 = \bigl(\sum_{|S| \ge m_0} \tau^{2|S|}\widehat{h}(S)^2\bigr)^k
 \le (\tau^{2m_0}\E[h^2])^k$.

(2)~For $j \ge 1$, $\binom{1/2}{j} = \frac{1}{j!}\prod_{\ell=0}^{j-1}(\frac{1}{2} - \ell) = O(j^{-3/2})$
has $j - 1$ negative factors, so $\sqrt{1 + t} = \sum_{j=0}^\infty \binom{1/2}{j} t^j$
converges absolutely on $[-1, 1]$. Averaging at $\pm t$ cancels odd powers and
yields $\phi_{\mathrm{low}}(t) = \sum_{k=1}^\infty c_k t^{2k}$ with
$c_k = -\binom{1/2}{2k} > 0$ and $\sum_{k=1}^\infty c_k = \phi_{\mathrm{low}}(1) = 1 - 2^{-1/2}$. \qed

\subsection{Proof of Lemma~\ref{lem:low_fourier}}
(1)~Relabel coordinates so that $a_1 = a$, and write
$f(x) = \bar{f}_1(x') + x_1\delta_1(x')$ with $x' = (x_2,\dots,x_n)$.
Monotonicity and $f \in \{-1, 1\}$ imply $\delta_1 \in \{0, 1\}$ and
$\bar{f}_1 \in \{-1, 0, 1\}$ with $\bar{f}_1^2 = 1 - \delta_1$. Thus
$\E[\delta_1] = a$, $\E[\bar{f}_1] = \E[f] = 0$,
$\E[\bar{f}_1^2] = 1 - a = \alpha_{\mathrm{nd}}$, and
$\widehat{\bar{f}_1}(\{i\}) = a_i$ for $i \ge 2$. Put $Y_1 := \sum_{i \ge 2} a_i x_i$.
Bessel's inequality gives $\E[Y_1^2] \le \E[\bar{f}_1^2] = \alpha_{\mathrm{nd}}$,
while $\E[Y_1^4] = 3(\E[Y_1^2])^2 - 2\sum_{i \ge 2} a_i^4 \le 3(\E[Y_1^2])^2$.
Since $|\bar{f}_1| \in \{0, 1\}$, H\"older's inequality with $(4/3, 4)$ gives
$\E[Y_1^2] = \E[\bar{f}_1 Y_1] \le (\E[|\bar{f}_1|^{4/3}])^{3/4}\|Y_1\|_4
 \le \alpha_{\mathrm{nd}}^{3/4} 3^{1/4}(\E[Y_1^2])^{1/2}$, so
$\E[Y_1^2] \le \sqrt{3}\,\alpha_{\mathrm{nd}}^{3/2}$; adding $a_1^2 = a^2$ gives
$W \le M'(a)$.

For the FKN bound~\cite{FKN2002}, put $R_{\ge 2} := f - L_1$ ($\E[R_{\ge 2}^2] = 1 - W$)
and $P := L_1^2 - W = \sum_{i \ne j} a_i a_j x_i x_j$, so
$V_P := \E[P^2] = 2(W^2 - \sum_i a_i^4) \ge 2W(W - a^2)$. Squaring
$f L_1 = W + P + R_{\ge 2} L_1$ (since $f^2 \equiv 1$, $\E[(f L_1)^2] = \E[L_1^2] = W$)
and taking expectations gives
$W = W^2 + V_P + \E[R_{\ge 2}^2 L_1^2] + 2\langle R_{=3}, (L_1 P)_{=3}\rangle$.
Since $\|(L_1 P)_{=3}\|_2^2 = 36\sum_{i<j<k} a_i^2 a_j^2 a_k^2 \le 3W V_P$ and
$W(1 - W) \le 1 - W$, Cauchy--Schwarz gives $V_P \le (1 - W) + 2\sqrt{3(1 - W)V_P}$.
If $V_P > 0$, $t := \sqrt{(1-W)/V_P}$ satisfies $t^2 + 2\sqrt{3}\,t \ge 1$, so
$t \ge 2 - \sqrt{3}$ and $1 - W \ge (7 - 4\sqrt{3})V_P \ge c_\star W(W - a^2)$.
Parseval gives $\E[u^2] = \sum_{\ell \ge 1} \rho^{2\ell} W_\ell \le \rho^2 W + \rho^4(1 - W)$.
Finally, with $U_{\bar{f}} := T'_\rho \bar{f}_1$ and $U_\delta := T'_\rho \delta_1$,
$u^2 = (U_{\bar{f}}^2 + \rho^2 U_\delta^2) + 2\rho x_1 U_{\bar{f}} U_\delta$ gives
$\Var(u^2) \le 2\Var(U_{\bar{f}}^2) + 2\rho^4\Var(U_\delta^2) + 4\rho^2\E[U_{\bar{f}}^2 U_\delta^2]$.
Since $\E[\bar{f}_1] = 0$, Parseval's identity gives
$\E[U_{\bar{f}}^2] \le \rho^2\E[\bar{f}_1^2] = \rho^2\alpha_{\mathrm{nd}}$,
and for $3\rho^2 \le 1$, Lemma~\ref{lem:bonami}(1) ($k = 2, m_0 = 1$) gives
$\Var(U_{\bar{f}}^2) \le \E[U_{\bar{f}}^4] \le 9\rho^4\alpha_{\mathrm{nd}}^2$, while
$0 \le U_\delta \le 1$ gives $4\rho^2\E[U_{\bar{f}}^2 U_\delta^2] \le 4\rho^4\alpha_{\mathrm{nd}}$
and $\Var(U_\delta^2) \le 4\E[(U_\delta - a)^2] \le 4\rho^2 a\alpha_{\mathrm{nd}} \le 4\rho^2\alpha_{\mathrm{nd}}$,
yielding $\Var(u^2) \le \rho^4\alpha_{\mathrm{nd}}(4 + 18\alpha_{\mathrm{nd}} + 8\rho^2)$.

(2)~Comparing multinomial coefficients with standard Gaussian moments gives
$\E[L_1^{2\ell}] \le (2\ell - 1)!!\,W^\ell$ for all $\ell \ge 1$. With
$\sigma_p := \sum_i |a_i|^p$, Rademacher cumulants ($\kappa_2 = 1, \kappa_4 = -2, \kappa_6 = 16$)
give $\E[L_1^4] = 3W^2 - 2\sigma_4 \le E_2(a, W)$ and
$\E[L_1^6] = 15W^3 - 30W\sigma_4 + 16\sigma_6 \le E_3(a, W)$ (since
$\sigma_4 \ge a^4$, $\sigma_6 \le a^2\sigma_4$, and $16a^2 - 30W \le -14a^2 \le 0$
on $a^2 \le W$). Writing $W = a^2 + \tau$ ($\tau \ge 0$) gives
$E_2 = a^4 + 6a^2\tau + 3\tau^2 \ge 0$ and
$E_3 = a^6 + 15a^4\tau + 45a^2\tau^2 + 15\tau^3 \ge 0$. Decomposing
$u = \rho L_1 + R$ ($R := T_\rho(f - L_1)$), Lemma~\ref{lem:bonami}(1) ($m_0 = 2$)
gives $\|R\|_{2k} \le \rho r_k(\rho)$. In
$\E[u^{2k}] = \sum_{j=0}^{2k}\binom{2k}{j}\rho^{2k-j}\E[L_1^{2k-j}R^j]$, H\"older
bounds $j = 0$ and $j \ge 2$, while at $j = 1$ odd parity eliminates level~$2$
of $R$, so $|\E[L_1^{2k-1}R]| = |\E[L_1^{2k-1}T_\rho(f_{\ge 3})]|
 \le \rho^3\sqrt{1 - W}\,\|L_1^{2k-1}\|_2 \le \rho^3\sqrt{(4k-3)!!\,W^{2k-1}(1 - W)}$,
proving~\eqref{eq:Pk_def}.

(3)~Let $\Hcal_5(y) := \frac{1}{N_\Hcal}\sum_{m=0}^5 \eta_m y^m$ be the degree-$5$
Hermite interpolant to $\sqrt{y}$ at $y \in \{9/16, 4, 9\}$, with
$(\eta_0,\dots,\eta_5) = (1260006516,\, 3660186285,\, -1008169920,\, 191446315,\, -17928800,\, 637696)$.
Direct expansion gives
$N_\Hcal(\Hcal_5(r^2) - r) = (r - 3/4)^2(r - 2)^2(r - 3)^2\Pi(r)$ where
$\Pi(r) = 637696 r^4 + 7333504 r^3 + 32887600 r^2 + 69981024 r + 62222544 > 0$
for $r \ge 0$, so $|z| \le \Hcal_5(z^2)$ for all $z \in \R$. Setting
$b_j := a_j/\sqrt{W}$, $Z := \sum_j b_j x_j$, $\tilde{\sigma}_p := \sum_j |b_j|^p$
($\tilde{\sigma}_2 = 1$, $\beta := a^2/W \le 1/3$, $t := \tilde{\sigma}_4 \in [0, \beta]$),
Rademacher moments up to $Z^{10}$ ($\kappa_8 = -272, \kappa_{10} = 7936$) yield
$N_\Hcal\E[\Hcal_5(Z^2)] = e_0 + e_1 t + e_2 t^2 + \tilde{\sigma}_6(e_3 + e_4 t) + e_5\tilde{\sigma}_8 + e_6\tilde{\sigma}_{10}$.
On $0 \le t \le \beta \le 1/3$, $e_3 + e_4 t > 0$, $e_6 > 0$, and
$e_5 + e_6\beta < 0$; using $\tilde{\sigma}_{10} \le \beta\tilde{\sigma}_8$, $\tilde{\sigma}_8 \ge t^3$,
and $\tilde{\sigma}_6 \le \beta t$ gives $N_\Hcal\E[\Hcal_5(Z^2)] \le K_\beta(t) \le N_\Hcal K^*(\beta)$.
Since $|f| \le 1$, $\sqrt{W} = \E[f Z] \le \E[|Z|] \le \E[\Hcal_5(Z^2)] \le K^*(\beta)$,
and $\partial_\beta K_\beta(t) = t(e_3 + e_4 t + e_6 t^2) \ge 0$ ($e_4^2 < 4e_3 e_6$)
shows $K^*$ is nondecreasing on $[0, 1/3]$. \qed

\subsection{Proof of Proposition~\ref{prop:low_bulk_neardict}}
(1)~Exact rational branch-and-bound over $[a_0, a_1] \times [W_0, W_1] \subseteq [0, 9/10] \times [0, 1]$
(formalized in Lean~4 in \texttt{QStab.Cert.BulkCheck} and verified in
\texttt{small\_noise.py} across $983$ boxes of max depth $16$: $404$ positive
leaves, $88$ infeasible leaves) clips each box to $W \ge a^2$ (discarding
$W_1 < a_0^2$ before evaluating $E_2, E_3$), $W \le M'(a)$ (enclosing both
strictly convex branches $1 - a + a^2$ and $a^2 + \sqrt{3}(1 - a)^{3/2}$ by
their endpoint maxima at $a \in \{a_0, a_1\}$), the FKN quadratic constraint
$c'W^2 + (1 - c'a^2)W - 1 \le 0$ ($c' = 1435/10000 < c_\star$), and---whenever
$W_0 > 0$ and $3a_1^2 \le W_0$---the Bernstein-enclosed cap
$W_0 \le \overline{K}(a_1^2/W_0)^2$, where $\overline{K}(\beta)$ is the maximum
of the four degree-$3$ Bernstein coefficients on $u \in [0, 1]$ of the cubic
$u \mapsto K_\beta(\beta u)/N_\Hcal = \frac{1}{N_\Hcal}\bigl(e_0 + (e_1 + e_3\beta)\beta u + (e_2 + e_4\beta)\beta^2 u^2 + (e_5 + e_6\beta)\beta^3 u^3\bigr)$
(satisfying $K^*(\beta) \le \overline{K}(\beta)$ by the convex-hull property of
Bernstein polynomials). Since $\partial_a E_2 = -8a^3 \le 0$,
$\partial_a E_3 = -120a^3(W - \frac{4}{5}a^2) \le 0$, $\partial_W E_2 \ge 0$, and
$\partial_W E_3 \ge 0$ on $W \ge a^2$, we upper-bound $P_k(a, W; \rho_*)$
factorwise on $[a_0, a_1] \times [W_0, W_1]$ using $E_k(a, W) \le E_k(a_0, W_1)$,
$W^{2k-1} \le W_1^{2k-1}$, and $1 - W \le 1 - W_0$ (enclosing all fractional
roots, including $\sqrt{3}$, via the $40$-bit integer upper root
$x^{1/m} \le 2^{-40}\bigl(\lfloor\lfloor 2^{40m} x\rfloor^{1/m}\rfloor + 1\bigr)$
and $\tau_3 < 1 - 7071067/10^7 - c_1 - c_2 - c_3$), while lower-bounding the leading term $c_1(1 - \rho_*^2)(1 - W)$ by
$c_1(1 - \rho_*^2)(1 - W_1)$; this factorwise split-endpoint evaluation
certifies $\Gcal_{\mathrm{low}} > 0$ across $\Fcal_{\mathrm{low}}$. For any balanced monotone $f$ with $a \le 9/10$ and
$\rho \in (0, 1/4]$, $|u| \le 1$ gives $\E[u^{2k}] \le \E[u^6]$ for $k \ge 3$,
so Lemma~\ref{lem:bonami}(2), Lemma~\ref{lem:low_fourier}(1)--(2), and
monotonicity of $\rho \mapsto P_k(a, W; \rho)$ yield
$\phi_{\mathrm{low}}(\rho) - \E[\phi_{\mathrm{low}}(u)]
 \ge \sum_{k=1}^3 c_k(\rho^{2k} - \E[u^{2k}]) - \tau_3\E[u^6]
 \ge \rho^2\Gcal_{\mathrm{low}}(a, W) > 0$.

(2)~With $w := \sqrt{1 - t}$, $\omega'(t) = -\frac{1}{4w\sqrt{1+w}} < 0$ and
$\omega''(t) = -\frac{1}{16}(1+w)^{-3/2}w^{-2} - \frac{1}{8}(1+w)^{-1/2}w^{-3} < 0$,
so $|\omega'|$ and $|\omega''|$ are nondecreasing on $[0, 1)$ with
$|\omega'(0)| = \frac{1}{4\sqrt{2}}$. For $0 \le m_2 \le m_{2,0} < 1$ and $t \in [0, 1)$, Taylor's integral remainder
on $[0, 1)$ gives
$\omega(t) - \omega(m_2) - \omega'(m_2)(t - m_2) = -(t - m_2)^2\Rcal(m_2, t)$, where
$\Rcal(m_2, t) := \int_0^1 (1-\theta)|\omega''(m_2 + \theta(t - m_2))|\,d\theta$.
Because $|\omega''|$ is nondecreasing on $[0, 1)$, for every $s \in (\max(t, m_{2,0}), 1)$
we have $m_2 + \theta(t - m_2) \le m_{2,0} + \theta(s - m_{2,0})$ and hence
$\Rcal(m_2, t) \le \Rcal(m_{2,0}, s) = \frac{\omega(m_{2,0}) + \omega'(m_{2,0})(s - m_{2,0}) - \omega(s)}{(s - m_{2,0})^2}$.
Letting $s \uparrow 1^-$ via continuity $\omega(1^-) = 1$ (and monotone convergence
on the integrable limit $(1-\theta)|\omega''(m_{2,0} + \theta(1-m_{2,0}))| = \Theta((1-\theta)^{-1/2}) \in L^1(0,1)$)
yields $\Rcal(m_2, t) \le \lim_{s \uparrow 1^-}\Rcal(m_{2,0}, s) = \kappa(m_{2,0})$ for all
$t \in [0, 1)$, and continuity of $\omega$ at $t = 1$ extends the quadratic lower
bound to all $t \in [0, 1]$. Now let $a \in [9/10, 1)$ ($\alpha_{\mathrm{nd}} = 1 - a \in (0, 1/10]$)
and $m_2 := \E[u^2] \le \rho^2 - \rho^2(1-\rho^2)(1-W) \le 1/16$, where
Lemma~\ref{lem:low_fourier}(1) gives $1 - W \ge \alpha_{\mathrm{nd}}\xi(\alpha_{\mathrm{nd}})$
with $\xi(\alpha) := 2 - \alpha - \sqrt{3\alpha} \ge \xi(1/10) > 27/20$. Taking
expectations at $t = u^2$, $m_{2,0} = 1/16$ gives
$\E[D(u)] - D(\rho) \ge \omega(m_2) - \omega(\rho^2) - \kappa(1/16)\Var(u^2)$.
Using $|\omega'| \ge \frac{1}{4\sqrt{2}}$, $\kappa(1/16) < 27/100$, and
Lemma~\ref{lem:low_fourier}(1) ($\rho \le 1/4$) gives
\[
  \E[D(u)] - D(\rho)
  \;\ge\; \rho^2\alpha_{\mathrm{nd}}
          \left[\frac{15\,\xi(1/10)}{64\sqrt{2}} - \frac{27}{1600}\left(4 + \frac{9}{5} + \frac{1}{2}\right)\right]
  \;>\; 0.117\,\rho^2\alpha_{\mathrm{nd}} \;>\; 0. \qed
\]

\section{Proofs for Semigroup Continuation on \texorpdfstring{$1/4 \le |\rho| \le 27/50$}{1/4 <= |rho| <= 27/50}}
\label{app:continuation}

This appendix provides the complete proofs of Lemma~\ref{lem:flow_F_conc} and
Lemma~\ref{lem:flow_cert} from Section~\ref{subsec:sec4_cont}.

\subsection{Proof of Lemma~\ref{lem:flow_F_conc}}
(1)~Differentiating $\varphi(t) = \frac{1}{4}(\sigma_-(t)^{-1/2} - \sigma_+(t)^{-1/2})$
gives $\varphi'(t) = \frac{1}{16}(\sigma_-(t)^{-3/2} + \sigma_+(t)^{-3/2}) > 0$,
$\varphi''(t) = \frac{3}{64}(\sigma_-(t)^{-5/2} - \sigma_+(t)^{-5/2})$, and
$\varphi'''(t) = \frac{15}{256}(\sigma_-(t)^{-7/2} + \sigma_+(t)^{-7/2}) > 0$, so
$\varphi, \varphi', \varphi''$ are strictly increasing on $[0, 1)$, making $F$
odd, strictly increasing on $(-1, 1)$, and convex on $[0, 1)$. Substituting
$z = 1 - 2s^4$ ($dz = -8s^3\,ds$, $\sigma_-(z) = s^4$, $\sigma_+(z) = 1 - s^4$)
into~\eqref{eq:flow_F_def} yields
$F(t) = \int_{s_{\mathrm{flow}}(t)}^{2^{-1/4}} e_{\mathrm{flow}}(s)\,ds$ with
$s_{\mathrm{flow}}(t) := ((1-t)/2)^{1/4}$ and
$e_{\mathrm{flow}}(s) := 2\sqrt{u_0(s)}$, $u_0(s) := 1 + s^6(1 - s^4)^{-3/2}$.
Here $u'_0(s) = 6s^5(1 - s^4)^{-5/2} \ge 0$ and
$u''_0(s) = 30s^4(1 - s^4)^{-5/2} + 60s^8(1 - s^4)^{-7/2}$; on $[0, 2^{-1/4}]$,
$(1 - s^4)^{3/2} \ge 2^{-3/2}$ and $s^2 \le 2^{-1/2}$ give
$2u_0 u''_0 - \frac{5}{3}(u'_0)^2 \ge 60s^8(1 - s^4)^{-5}(2(1 - s^4)^{3/2} - s^2) \ge 0$,
so $e''_{\mathrm{flow}} = (2u_0 u''_0 - (u'_0)^2)/(2u_0^{3/2}) \ge 0$.

(2)~Put $h_0 := 16\varphi' = A_3 + B_3$ with $A_k := \sigma_-^{-k/2}$ and
$B_k := \sigma_+^{-k/2}$. Then $h'_0 = \frac{3}{4}(A_5 - B_5)$,
$h''_0 = \frac{15}{16}(A_7 + B_7)$, and $w_{\mathrm{flow}} = 4h_0^{-1/2}$, so
$w''_{\mathrm{flow}} = \frac{1}{16}h_0^{-5/2}\bigl(27(A_5 - B_5)^2 - 30(A_3 + B_3)(A_7 + B_7)\bigr) < 0$
since $(A_5 - B_5)^2 \le (A_5 + B_5)^2 \le (A_3 + B_3)(A_7 + B_7)$ by
Cauchy--Schwarz. Hence $\ell'_{\mathrm{flow}}(G) = -w'_{\mathrm{flow}}(F^{-1}(G))$
is strictly increasing, proving convexity of $\ell_{\mathrm{flow}}$. Also
$F(t)^2 = \bigl(\int_0^t \sqrt{\varphi'}\bigr)^2 \le t\int_0^t \varphi' = t\varphi(t)$
gives $\Phi_{\mathrm{flow}} \ge 0$, and differentiating
$\Phi_{\mathrm{flow}}(F(y)^2) = y\varphi(y) - F(y)^2$ at $y = \rho$ gives
$p_*(\rho) = \Phi'_{\mathrm{flow}}(M(\rho))$.

(3)~Since $\E[f] = 0$, $f$ takes both values $\pm 1$, and strict positivity of
the kernel of $T_\rho$ for $\rho \in (0, 1)$ gives $|T_\rho f| < 1$. From
$\rho\,\partial_\rho(T_\rho f) = \Ncal(T_\rho f)$ and $D' = -\varphi$,
$\frac{d}{d\rho}\E[D(T_\rho f)] = -\frac{1}{\rho}\E[\varphi(T_\rho f)\,\Ncal(T_\rho f)] = -\frac{1}{\rho}\Ecal(T_\rho f)$,
giving~\eqref{eq:deficit_rho_deriv}. If $\Delta_{\rho_b}(f) \ge 0$ and
$\Delta_{\rho_1}(f) < 0$, let $\rho := \inf\{r \in [\rho_1, \rho_b] : \Delta_r(f) \ge 0\} \in (\rho_1, \rho_b]$;
then $\Delta_\rho(f) = 0$ and $\left.\frac{d}{dr}\Delta_r(f)\right|_{r=\rho} \ge 0$, giving~\eqref{eq:crossing_cond}.
Likewise, if $\Delta_r(f) \ge 0$ on $[\rho_a, \rho_b]$ and $\Delta_{\rho_1}(f) = 0$,
taking $r \downarrow \rho_1$ gives~\eqref{eq:crossing_cond} at $\rho = \rho_1$.

(4)~If $z_- = z_+$, both sides of~\eqref{eq:edge_ptwise} vanish identically.
Otherwise, fix $z_- < z_+$ in $(-1, 1)$ and let $I := [F(z_-), F(z_+)]$ have
length $L_I := 2a_I > 0$ and midpoint $m_I$. Since
$dt/dG = e^{-\ell_{\mathrm{flow}}(G)}$ and $d\varphi/dG = e^{\ell_{\mathrm{flow}}(G)}$,
symmetrizing over $(q, q') \in I^2$ gives
\[
  \frac{1}{4}(z_+ - z_-)\bigl(\varphi(z_+) - \varphi(z_-)\bigr)
  \;=\; \frac{a_I^2}{L_I^2}\iint_{I \times I}\cosh\bigl(\ell_{\mathrm{flow}}(q) - \ell_{\mathrm{flow}}(q')\bigr)\,dq\,dq'.
\]
Changing variables to $q = \bar{q} + \eta/2$, $q' = \bar{q} - \eta/2$ and using
that $\ell_{\mathrm{flow}}$ is even and convex,
$\bar{q} \mapsto \cosh\bigl(\ell_{\mathrm{flow}}(\bar{q} + \eta/2) - \ell_{\mathrm{flow}}(\bar{q} - \eta/2)\bigr)$
is even and nondecreasing in $|\bar{q}|$, so shifting $m_I$ to $0$ lowers the
double integral to its value on $[-a_I, a_I]$, where $z_\pm = \pm F^{-1}(a_I)$
and the left-hand side equals $a_I^2 + \Phi_{\mathrm{flow}}(a_I^2)$. Applying
this to $z_\pm = u(x), u(R_i x)$ gives~\eqref{eq:edge_ptwise}. \qed

\subsection{Proof of Lemma~\ref{lem:flow_cert}}
(1)~Cover $[1/4, 27/50]$ by the $98$ contiguous closed rational cells
\[
  [\rho_a, \rho_b] \;=\; \Bigl[\tfrac14 + \tfrac{29\,m_1}{25600},\; \tfrac14 + \tfrac{29\,m_2}{25600}\Bigr],
\]
where $(m_1, m_2)$ runs over the consecutive pairs of
$\mathcal{M} := \{0, 1, \dots, 10\} \cup \{12, 14, \dots, 116\} \cup \{120, 124, \dots, 256\}$:
that is, $10$ cells of width $29/25600$ covering $[1/4, 669/2560]$, $53$ cells of
width $29/12800$ covering $[669/2560, 2441/6400]$, and $35$ cells of width
$29/6400$ covering $[2441/6400, 27/50]$ (formalized in Lean~4 as
\texttt{QStab.\allowbreak Stage2.\allowbreak Cont.\allowbreak CertDefs.\allowbreak contBreaks}, with one kernel check per cell in
\texttt{QStab.\allowbreak Stage2.\allowbreak Cont.\allowbreak Cert.\allowbreak Cells00}--\texttt{Cells13} assembled in
\texttt{QStab.\allowbreak Stage2.\allowbreak Cont.\allowbreak Cert.\allowbreak Assembly}; auxiliary cross-check in
\texttt{continuation.py} across $48{,}858$ scalar boxes). By
Lemma~\ref{lem:flow_F_conc}(1), $e_{\mathrm{flow}}$ is increasing and convex, so
on a rational grid of step $1/50000$, composite midpoint and trapezoid sums
(with the partial-step bracket
$e_{\mathrm{flow}}(t_k)(t - t_k) \le \int_{t_k}^t e_{\mathrm{flow}}(s)\,ds \le e_{\mathrm{flow}}(t)(t - t_k)$
on any final partial interval $[t_k, t]$) rigorously bracket
$J_{\mathrm{flow}}(t) := \int_0^t e_{\mathrm{flow}}(s)\,ds$ and hence
$F(x) = J_{\mathrm{flow}}(2^{-1/4}) - J_{\mathrm{flow}}(s_{\mathrm{flow}}(x))$
up to $x = 1$. The $98$ cells are finest near $\rho = 1/4$ and coarsen toward
$\rho = 27/50$ (widths $29/25600$, $29/12800$, and $29/6400$ as listed above).
On each cell $[\rho_a, \rho_b]$, set
$b_c := \rho_a - 1/50 > 0$, $c_c := \rho_b + 1/50 < x_*$, $y_1 := 199/200$, and
$\Gamma_{\mathrm{flow}}(y) := y\varphi(y) - (1+p_*)F(y)^2 - \Phi_{\mathrm{flow}}(M) + p_* M$.
Using $\Phi'_{\mathrm{flow}}(M) = p_*$ and $\lambda_{\mathrm{flow}}\varphi(\rho) = M'(\rho)$,
the exact $\rho$-partial derivatives cancel to the closed forms
\begin{align*}
  \partial_\rho \Gamma_{\mathrm{flow}}
    &= -p'_*\Theta_{\mathrm{flow}}, \\
  \partial_\rho P_0
    &= 2R_{\mathrm{flow}}\alpha'_{\mathrm{flow}} t + \lambda'_{\mathrm{flow}}\bigl(D(t) - D(\rho)\bigr), \\
  \partial_\rho Q_{\mathrm{flow}}
    &= 2\varpi R_{\mathrm{flow}}\alpha'_{\mathrm{flow}} t
       + \lambda'_{\mathrm{flow}}\bigl(D(t) - D(\rho)\bigr) + 2C_{\mathrm{flow}}\Theta_{\mathrm{flow}} M', \\
  \partial_\rho(k_0\Theta_{\mathrm{flow}} \mp R_{\mathrm{flow}})
    &= -k_0 M' \pm \alpha'_{\mathrm{flow}} t,
\end{align*}
which remain smooth up to $t = 1$. On subintervals bounded away from the
singular endpoint $t = 1$, mean-value interval enclosures in $(t, \rho)$
certify the required inequalities; on outer subintervals touching $t = 1$
(where $F'(t) \to +\infty$ and $D'(t) \to -\infty$, so $t$-derivative
mean-value enclosures do not apply), $\rho$-derivatives remain finite while
$t$-ranges are enclosed without $t$-differentiation via monotonicity
($F(t) \in [F(t_0), F(1)]$, $D(t) \in [1, D(t_0)]$, and exact quadratic range
enclosures in $F(t)$, or equivalently in the smooth variable
$s = ((1 - t)/2)^{1/4}$):
\emph{(a)}~centered first-order mean-value cell enclosures verify $0 < p_* < 1$, $\Phi_{\mathrm{flow}}(M) > 0$,
$q_{\mathrm{lo}} > 0$, and $t_1 + t_2 < 721/500$;
\emph{(b)}~since $\Phi_{\mathrm{flow}} \ge 0$ by Lemma~\ref{lem:flow_F_conc}(2),
substituting $v = F(y)^2$ ($y \in [0, 1)$) reduces~(b) to $\Gamma_{\mathrm{flow}}(y) \ge 0$,
which holds on $[b_c, y_1]$ by tangency $\Gamma_{\mathrm{flow}}(\rho) = \Gamma'_{\mathrm{flow}}(\rho) = 0$
and certified $\Gamma''_{\mathrm{flow}} > 0$, on $[0, b_c]$ by direct outer-interval
positivity, and analytically on the singular right end $[y_1, 1)$ via
monotonicity $y\varphi(y) \ge y_1\varphi(y_1)$ and $F(y) \le F(1)$ (giving
$\Gamma_{\mathrm{flow}}(y) \ge y_1\varphi(y_1) - (1+p_*)F(1)^2 - \Phi_{\mathrm{flow}}(M) + p_* M > 0$);
\emph{(c)}~evenness of $Q_{\mathrm{flow}}$ and $P_0$ reduces $[-1, 1]$ to $[0, 1]$;
noting $c_c < x_*$ (so $\varpi \equiv 7/5$ on $[b_c, c_c]$) and the tangency
$Q_{\mathrm{flow}}(\rho) = Q'_{\mathrm{flow}}(\rho) = 0$, certified
$Q''_{\mathrm{flow}} > 0$ on $[b_c, c_c]$ combines with separate outer-interval
positivity checks on $[0, b_c]$, $[c_c, x_*)$, and $[x_*, 1]$ (splitting across
the jump of $\varpi$ at $x_*$ and using the derivative-free $t$-monotonicity
enclosure on subintervals touching $t = 1$) to give $Q_{\mathrm{flow}} > 0$ on
$[0, 1] \setminus \{\rho\}$, while a separate outer-interval enclosure
(derivative-free in $t$ at $t = 1$) certifies
$P_0(t) \ge \Phi_{\mathrm{flow}}(M)/\pi_0$ across $[x_*, 1]$; and
\emph{(d)}~odd/even symmetry reduces $[-1, 1]$ to $[0, 1]$, where contact
$\Theta_{\mathrm{flow}}(\rho) = R_{\mathrm{flow}}(\rho) = 0$ together with
certified increasingness (i.e., $(k_0\Theta_{\mathrm{flow}} \mp R_{\mathrm{flow}})' > 0$)
on $[b_c, c_c]$ yields $|R_{\mathrm{flow}}(t)| \le k_0|\Theta_{\mathrm{flow}}(t)|$
on $[b_c, c_c]$, while separate outer-interval enclosures on $[0, b_c]$ and
$[c_c, 1]$ (where $\Theta_{\mathrm{flow}}$ has constant sign and derivative
monotonicity fails, again using derivative-free $t$-enclosures at $t = 1$)
certify $k_0|\Theta_{\mathrm{flow}}(t)| - |R_{\mathrm{flow}}(t)| \ge 0$
on the remaining outer subintervals.

(2)~Let $u_\rho := T_\rho f$ satisfy~\eqref{eq:crossing_cond} for some
$\rho \in [1/4, 27/50]$ and balanced Boolean $f$ ($n \ge 1$). Put
$g_{\mathrm{cal}} := F(u_\rho)$, $\tilde{a}_i := \widehat{g_{\mathrm{cal}}}(\{i\})$,
$w_1 := \sum_{i=1}^n \tilde{a}_i^2$, $\ell_{\max} := \max_i \tilde{a}_i^2$,
$H_0 := \Var(g_{\mathrm{cal}}) - w_1$, $\mu_g := \E[g_{\mathrm{cal}}]$, and
$V_0 := \E[(g_{\mathrm{cal}}^2 - M)^2]$. We establish three chained estimates:
\begin{itemize}
  \item \emph{Energy bound:} Summing~\eqref{eq:edge_ptwise} over $i = 1,\dots,n$,
        using $\sum_i \E[(\partial_i g_{\mathrm{cal}})^2] \ge w_1 + 2H_0 = \Var(g_{\mathrm{cal}}) + H_0$,
        and applying Jensen's inequality to the convex nondecreasing minorant
        $\widehat{\Phi}_{\mathrm{flow}}$ on coordinate $i_*$ ($\tilde{a}_{i_*}^2 = \ell_{\max}$)
        gives $K_{\mathrm{flow}}(\rho) \ge \Var(g_{\mathrm{cal}}) + H_0 + \widehat{\Phi}_{\mathrm{flow}}(\ell_{\max})$.
        Using $K_{\mathrm{flow}}(\rho) = M + \Phi_{\mathrm{flow}}(M)$ with both
        branches of $\widehat{\Phi}_{\mathrm{flow}}$ yields
        \begin{align}
          \Var(g_{\mathrm{cal}}) - M + H_0 &\;\le\; \Phi_{\mathrm{flow}}(M), \label{eq:flow_en1} \\
          (1 + p_*)\bigl(\Var(g_{\mathrm{cal}}) - M\bigr) + (1 - p_*)H_0 - p_*(w_1 - \ell_{\max}) &\;\le\; 0. \label{eq:flow_en2}
        \end{align}
  \item \emph{Split-variance gain:} Since $\E[u_\rho] = 0$ and $\E[D(u_\rho)] = D(\rho)$,
        we have $\mu_g = \E[R_{\mathrm{flow}}(u_\rho)]$ and
        $\E[Z_{\mathrm{flow}}(u_\rho)] = 0$. Part~(1)(d) gives
        $|\mu_g| \le k_0\sqrt{V_0}$. Moreover, $\Var(g_{\mathrm{cal}}) - M \ge \E[P_0(u_\rho)]$. For $|t| < x_*$,
        $\varpi(t) = 1 + \beta_{\mathrm{flow}} = 7/5 > 1$ implies
        $P_0(t) = P_\beta(t) + \beta_{\mathrm{flow}} R_{\mathrm{flow}}(t)^2 = Q_{\mathrm{flow}}(t) + C_{\mathrm{flow}}\Theta_{\mathrm{flow}}(t)^2 + \beta_{\mathrm{flow}} R_{\mathrm{flow}}(t)^2 \ge Q_{\mathrm{flow}}(t) \ge 0$
        by~(1)(c) (with $Q_{\mathrm{flow}}(\pm\rho) = 0$), while for $|t| \ge x_*$,
        $P_0(t) \ge \Phi_{\mathrm{flow}}(M)/\pi_0 > 0$ by~(1)(a) and~(1)(c).
        Hence $P_0 \ge 0$ everywhere on $[-1, 1]$, and Markov's inequality
        combined with~\eqref{eq:flow_en1} gives $\Prob(|u_\rho| \ge x_*) \le \pi_0$.
        Splitting $A := \{|u_\rho| < x_*\}$ and $A^c$ via
        $(X + Y)^2 \le (1 + \beta_{\mathrm{flow}})X^2 + (1 + \beta_{\mathrm{flow}}^{-1})Y^2$
        gives $\mu_g^2 \le \E[\varpi(u_\rho)R_{\mathrm{flow}}(u_\rho)^2]$, whence
        $\Var(g_{\mathrm{cal}}) - M \ge \E[P_\beta(u_\rho)] = C_{\mathrm{flow}}V_0 + \E[Q_{\mathrm{flow}}(u_\rho)] \ge C_{\mathrm{flow}}V_0$,
        with equality by~(1)(c) only if $|u_\rho| \equiv \rho$.
  \item \emph{First-level spread:} For $w_1 > 0$, put
        $\Wcal := 2(w_1^2 - \sum_i \tilde{a}_i^4) \ge 2w_1(w_1 - \ell_{\max})$,
        write $g_{\mathrm{cal}} = \mu_g + \tilde{L}_1 + Z_g$ ($\E[Z_g^2] = H_0$),
        and put $\Pi_2 := \tilde{L}_1^2 - w_1 \ge -w_1$ ($\E[\Pi_2^2] = \Wcal$).
        Expanding $\E[(g_{\mathrm{cal}}^2 - M)\Pi_2] \le \sqrt{V_0\Wcal}$ via
        $\|(\tilde{L}_1\Pi_2)_{=3}\|_2^2 \le 3w_1\Wcal$ gives
        $\Wcal - (2\sqrt{3w_1} + 2|\mu_g|)\sqrt{\Wcal H_0} - w_1 H_0 \le \sqrt{V_0\Wcal}$,
        whence $\sqrt{\Wcal} \le \sqrt{V_0} + c_*\sqrt{w_1 H_0}$ with
        $c_* := \frac{1}{2}(c_{*,0} + \sqrt{c_{*,0}^2 + 4})$ and
        $c_{*,0} := 2\sqrt{3} + 2|\mu_g|/\sqrt{w_1}$.
\end{itemize}
Suppose for contradiction that $|u_\rho| \not\equiv \rho$. Then
$\Var(g_{\mathrm{cal}}) - M > C_{\mathrm{flow}}V_0$, so~\eqref{eq:flow_en1} gives
$w_1 \ge M - \Phi_{\mathrm{flow}}(M) = q_{\mathrm{lo}} > 0$ and
$|\mu_g|/\sqrt{w_1} \le \bar{\mu}$, whence $c_* \le \bar{c}$. Setting
$\theta := t_1/(t_1 + t_2) \in (0, 1)$, part~(1)(a) ($t_1 + t_2 < 2$) gives
$\theta > t_1/2$ and $1 - \theta > t_2/2$, so
$p_*(w_1 - \ell_{\max}) \le \frac{p_*}{2w_1}(\sqrt{V_0} + \bar{c}\sqrt{w_1 H_0})^2
 \le (1 + p_*)C_{\mathrm{flow}}V_0 + (1 - p_*)H_0$, contradicting~\eqref{eq:flow_en2}.
Thus $|u_\rho| \equiv \rho$, so $\E[(T_\rho f)^2] = \rho^2$, forcing
$f(x) = \pm x_j$ by~\eqref{eq:Delta_2_strict}. \qed

\section{Proofs and Certificate Tables for Asymmetric Induction on \texorpdfstring{$13/25 \le |\rho| \le R_*$}{13/25 <= |rho| <= R\_*}}
\label{app:mid_rho}

This appendix records the exact $10$-cell parameter and polynomial profile
tables (Tables~\ref{tab:sec5_cells} and~\ref{tab:sec5_coefs}) and proves
Proposition~\ref{prop:mid_inductive} and Lemma~\ref{lem:mid_scalar_conds} from
Section~\ref{subsec:sec4_mid}.

\begin{table}[ht]
\centering
\caption{The ten correlation cells covering $\rho \in [13/25, R_*]$ via
$r(\rho) = D(\rho) = \sqrt{1 + \sqrt{1-\rho^2}} \in [1.1139, 1.3635]$ ($d = (1-\rho)/2$).}
\label{tab:sec5_cells}
\footnotesize
\setlength{\tabcolsep}{5pt}
\begin{tabular}{@{}ccccccc@{}}
\toprule
Cell & $[r_0, r_1]$ & $\rho$-range (rounded) & $\alpha$ & $\Lambda$ & $\mu$ & $[d_0, d_1]$ \\
\midrule
$0$ & $[1.1139, 1.1270]$ & $[0.96282, 0.97058]$ & $0.681$ & $1.091$ & $0.20414$ & $[15/1024,\, 77/4096]$ \\
$1$ & $[1.1270, 1.1550]$ & $[0.94256, 0.96282]$ & $0.667$ & $1.127$ & $0.20498$ & $[19/1024,\, 59/2048]$ \\
$2$ & $[1.1550, 1.2000]$ & $[0.89800, 0.94256]$ & $0.634$ & $1.248$ & $0.20755$ & $[117/4096,\, 209/4096]$ \\
$3$ & $[1.2000, 1.2600]$ & $[0.80915, 0.89800]$ & $0.609$ & $1.227$ & $0.20877$ & $[13/256,\, 391/4096]$ \\
$4$ & $[1.2600, 1.3050]$ & $[0.71117, 0.80915]$ & $0.577$ & $1.226$ & $0.20991$ & $[195/2048,\, 37/256]$ \\
$5$ & $[1.3050, 1.3330]$ & $[0.62964, 0.71117]$ & $0.559$ & $1.207$ & $0.21050$ & $[591/4096,\, 759/4096]$ \\
$6$ & $[1.3330, 1.3500]$ & $[0.56877, 0.62964]$ & $0.538$ & $1.218$ & $0.21128$ & $[379/2048,\, 221/1024]$ \\
$7$ & $[1.3500, 1.3560]$ & $[0.54454, 0.56877]$ & $0.524$ & $1.227$ & $0.21161$ & $[883/4096,\, 933/4096]$ \\
$8$ & $[1.3560, 1.3610]$ & $[0.52302, 0.54454]$ & $0.519$ & $1.229$ & $0.21160$ & $[233/1024,\, 977/4096]$ \\
$9$ & $[1.3610, 1.3635]$ & $[0.51175, 0.52302]$ & $0.515$ & $1.231$ & $0.21156$ & $[61/256,\, 125/512]$ \\
\bottomrule
\end{tabular}
\end{table}

\begin{table}[ht]
\centering
\caption{Exact integer profile coefficients $10^9 c_j$ ($j = 1,\dots,12$) of
$\widehat{P}(m) = 1 + \sum_{j=1}^{12} c_j m^j$ for Cells~$0$--$9$ of
Table~\ref{tab:sec5_cells}.}
\label{tab:sec5_coefs}
\scriptsize
\setlength{\tabcolsep}{4.5pt}
\begin{tabular}{@{}crrrrr@{}}
\toprule
$j$ & Cell $0$ & Cell $1$ & Cell $2$ & Cell $3$ & Cell $4$ \\
\midrule
$1$  & $264670981$   & $285332075$   & $328079478$   & $408490111$   & $480803907$ \\
$2$  & $228606882$   & $224439952$   & $204663299$   & $258943480$   & $341086560$ \\
$3$  & $-5719068$    & $48108221$    & $145262260$   & $145052956$   & $248731597$ \\
$4$  & $89920525$    & $230688361$   & $710739422$   & $552585619$   & $429456150$ \\
$5$  & $1152315223$  & $757734549$   & $57069301$    & $188894730$   & $-138236335$ \\
$6$  & $-812498686$  & $-1066550367$ & $-2495675384$ & $-1676807553$ & $-1066535258$ \\
$7$  & $-3429772965$ & $-2141352413$ & $366988746$   & $484719146$   & $1865641547$ \\
$8$  & $4540961293$  & $4407304257$  & $6137658204$  & $4652531082$  & $3921619034$ \\
$9$  & $4303981751$  & $2720213240$  & $-675712181$  & $-1143338639$ & $-3254130389$ \\
$10$ & $-6904162262$ & $-6302691559$ & $-6926286156$ & $-5626654164$ & $-5472990391$ \\
$11$ & $-1667199233$ & $-964876438$  & $670919798$   & $1096119584$  & $2398894516$ \\
$12$ & $3615317480$  & $3291007765$  & $3251353580$  & $2912417237$  & $3273669600$ \\
\midrule
$j$ & Cell $5$ & Cell $6$ & Cell $7$ & Cell $8$ & Cell $9$ \\
\midrule
$1$  & $527048118$   & $552295655$   & $564695852$   & $570057005$   & $573657000$ \\
$2$  & $399019768$   & $432433998$   & $449919573$   & $456345581$   & $461015649$ \\
$3$  & $352504423$   & $383845433$   & $392577756$   & $393192664$   & $394068223$ \\
$4$  & $420696519$   & $370082405$   & $346962528$   & $336942586$   & $334003193$ \\
$5$  & $-438787892$  & $-406372575$  & $-300565912$  & $-247489835$  & $-201710554$ \\
$6$  & $-909118217$  & $-479870138$  & $-213264491$  & $-106651842$  & $-47723910$ \\
$7$  & $2926976775$  & $2968547181$  & $2694153254$  & $2548375382$  & $2418076060$ \\
$8$  & $3903778879$  & $2978238071$  & $2290986335$  & $2007949555$  & $1842081436$ \\
$9$  & $-4732003696$ & $-4895357858$ & $-4537947575$ & $-4352099493$ & $-4184364350$ \\
$10$ & $-5733790294$ & $-4816778242$ & $-3981628016$ & $-3635024282$ & $-3417715265$ \\
$11$ & $3317057392$  & $3552162501$  & $3438529936$  & $3376964421$  & $3319712332$ \\
$12$ & $3658212902$  & $3436627211$  & $3113854368$  & $2981241909$  & $2897080115$ \\
\bottomrule
\end{tabular}
\end{table}

\subsection{Proof of Proposition~\ref{prop:mid_inductive} from Lemma~\ref{lem:mid_scalar_conds}}
Put $c_\rho := \psi_0(\rho) = r - 1 > 0$, $k := c_\rho / L_G = (r - 1)/L_G$, and
$\mu' := \mu s_\rho^2 / c_\rho^2 = \mu(r + 1)^2$, so $k\sqrt{\mu'} = \frac{s_\rho}{L_G}\sqrt{\mu}$.
Induct on $|\act(f)|$. Functions with $|\act(f)| \le 3$ satisfy~\eqref{eq:sec5_ind_claim}
with the stated strictness by~(S4). Suppose $|\act(f)| \ge 4$ and let $m := \E[f]$.
Choose the active coordinate $i \in \act(f)$ of Lemma~\ref{lem:b4_analytic}(1)
with $0 < x = \widehat{f}(\{i\}) \le b_4(m)$, so $(m, x) \in \Omega$, and let
$f_- \le f_+$ be its monotone sections of means $m \pm x$ and
$|\act(f_\pm)| < |\act(f)|$. On $\{-1,1\}^{n-1}$, set $p_0 := (1 + T'_\rho f_-)/2$
and $p_1 := (1 + T'_\rho f_+)/2$; strict positivity of $T'_\rho$ and
$i \in \act(f)$ give $z := p_1 - p_0 > 0$ everywhere with $\E[z] = x$. Since
$T_\rho g$ equals $p_d$ at $x_i = -1$ and $p_{1-d}$ at $x_i = +1$,
$\E[G_{\mathrm{mid}}(T_\rho g)] = \frac{1}{2}(\E[G_{\mathrm{mid}}(p_0)] + \E[G_{\mathrm{mid}}(p_1)]) + \E[D_{\mathrm{mid}}]$.

By~(S6), $d \in [d_0, d_1]$, so~(S1) applies pointwise on $\{-1,1\}^{n-1}$. Define
$y_1 := \E[G_{\mathrm{mid}}(p_1)]/c_\rho \ge 0$,
$y_0 := \E[G_{\mathrm{mid}}(p_0)]/c_\rho \ge 0$, and
$e := \E[D_{\mathrm{mid}}]/c_\rho > 0$, together with
$Q := \alpha y_1 + (1 - \alpha)y_0 \ge 0$ and
$v := \E[w_{\mathrm{mid}}] = x - \frac{k}{2}(y_1 - y_0)$. Applying
Cauchy--Schwarz over $x'$ to~(S1) gives $e(Q + \Lambda e) > \mu' v^2$ (after
dividing by $c_\rho^2$), and hence
\[
  \frac{1}{c_\rho}\E\bigl[G_{\mathrm{mid}}(T_\rho g)\bigr]
  \;=\; \frac{y_1 + y_0}{2} + e
  \;>\; \Rcal_x(y_1, y_0)
  \;:=\; \frac{y_1 + y_0}{2} + \frac{\sqrt{Q^2 + 4\Lambda\mu' v^2} - Q}{2\Lambda}.
\]
Using $|v|/\sqrt{Q^2 + 4\Lambda\mu' v^2} \le (2\sqrt{\Lambda\mu'})^{-1}$ and~(S5)
($s_\rho = r^2 - 1 \le r_1^2 - 1$), both $\partial_{y_1}\Rcal_x > 0$ and
$\partial_{y_0}\Rcal_x > 0$ on $[0, \infty)^2$. By induction and~(S2),
$y_1 \ge \widehat{B}_+ \ge 0$ and $y_0 \ge \widehat{B}_- \ge 0$, so
$\Rcal_x(y_1, y_0) \ge \Rcal_x(\widehat{B}_+, \widehat{B}_-)$. At
$(\widehat{B}_+, \widehat{B}_-)$, $\frac{1}{2}(\widehat{B}_+ + \widehat{B}_-) = \widehat{B}(m) - x^2 A_{\mathrm{mid}}$,
$v = x(1 - k C_{\mathrm{mid}})$, and
$Q = \widehat{B}(m) - x^2 A_{\mathrm{mid}} + (2\alpha - 1)x C_{\mathrm{mid}}$. If
$A_{\mathrm{mid}} \le 0$, $\Rcal_x(\widehat{B}_+, \widehat{B}_-) \ge \widehat{B}(m)$
immediately; if $A_{\mathrm{mid}} > 0$, multiplying~(S3) by $x^2$ gives
$(x^2 A_{\mathrm{mid}})(Q + \Lambda x^2 A_{\mathrm{mid}}) \le \mu' v^2$, so
$\Rcal_x(\widehat{B}_+, \widehat{B}_-) \ge \widehat{B}(m)$, completing the
induction strictly. \qed

\subsection{Proof of Lemma~\ref{lem:mid_scalar_conds}}
(1)~For $h \in [0, 1]$, $\lambda_G(h) - (L_G + U_G) = U_G(h - 1) + V_G h^2 \ge 0$
since $U_G < 0 \le V_G$, so $\lambda_G(h) \ge 0.414 > 0$ and
$1 + h_G(p)\lambda_G(h_G(p)) \ge 1$. Moreover,
$G_{\mathrm{mid}}(p) = s_1(p)\frac{2p + h_G(p)\lambda_G(h_G(p))}{1 + h_G(p)\lambda_G(h_G(p))} \ge 0$
everywhere on $[0, 1]$, vanishing at $\{0, 1\}$, and adding~\eqref{eq:Gmid_def}
at $p$ and $1 - p$ cancels the odd term to give $2 s_1(p)$. For $y \in [0, 1]$,
put $\gamma_y := \sqrt{1 - y^2}$, $h := 2y\gamma_y$, $\eta_y := (1 + h\lambda_G(h))^{-1}$,
and $a_y := 1 - \frac{y}{1 + \gamma_y}$; algebraic rearrangement gives the three
exact nonsingular corner factorizations
\begin{align}
  G_{\mathrm{mid}}(y^2) &= y^2 N_{\mathrm{mid}}(y) \;=\; 2L_G y^2 - y^3 M_{\mathrm{mid}}(y),
  & N_{\mathrm{mid}}(y) &:= 2a_y\bigl(y + \gamma_y\lambda_G(h)\bigr)\eta_y, \label{eq:Gmid_NM} \\
  G_{\mathrm{mid}}(1 - y^2) &= y R_{\mathrm{mid}}(y),
  & R_{\mathrm{mid}}(y) &:= 2\gamma_y a_y\bigl(\gamma_y + y\lambda_G(h)\bigr)\eta_y, \label{eq:Gmid_R}
\end{align}
where $M_{\mathrm{mid}}(y) := \eta_y\bigl[-2 + \frac{2L_G y}{1+\gamma_y} - 4\gamma_y^2(U_G + 2V_G y\gamma_y) + \frac{2(y + \gamma_y\lambda_G(h))}{1+\gamma_y} + 4L_G\gamma_y\lambda_G(h)\bigr]$,
all real-analytic on $[0, 1)$ with denominators $\ge 1$, and $G'_{\mathrm{mid}}(0^+) = 2L_G = g_0$.

(2)~Conditions~(S1)--(S6) are verified across all $10$ cells as follows:
\begin{itemize}
  \item \emph{Condition~(S1) via divided-difference tuples:} Writing
        $D_{\mathrm{mid}} = s_\rho^2 z^2 K_{\mathrm{mid}}$ with
        $K_{\mathrm{mid}} := -\frac{1}{8}(G_{\mathrm{mid}}[p_0, p_d, p_1] + G_{\mathrm{mid}}[p_0, p_{1-d}, p_1])$
        and $w_{\mathrm{mid}} = z\Theta_{\mathrm{mid}}$ with
        $\Theta_{\mathrm{mid}} := 1 - G_{\mathrm{mid}}[p_0, p_1]/g_0$ reduces
        (S1) to $K_{\mathrm{mid}} > 0$ and
        $\Delta_{\mathrm{mid}} := K_{\mathrm{mid}}(S_{\mathrm{mid}} + \Lambda D_{\mathrm{mid}}) - \mu\Theta_{\mathrm{mid}}^2 > 0$.
        On three nodes $(a_0, a_1, a_2)$, represent any function by its
        $7$-tuple of values and first/second divided differences
        $(f_0, f_1, f_2; f_{01}, f_{02}, f_{12}; f_{012})$, propagated without
        division by node distances via the Leibniz, reciprocal, and square-root
        identities
        \begin{align*}
          (ab)_{pq} &= a_p b_{pq} + a_{pq} b_q, &
          (ab)_{012} &= a_0 b_{012} + a_{01} b_{12} + a_{012} b_2, \\
          (c^{-1})_{pq} &= -c_{pq}(c^{-1})_p(c^{-1})_q, &
          (c^{-1})_{012} &= -(c^{-1})_0\bigl(c_{01}(c^{-1})_{12} + c_{012}(c^{-1})_2\bigr), \\
          (\sqrt{c})_{pq} &= \frac{c_{pq}}{(\sqrt{c})_p + (\sqrt{c})_q}, &
          (\sqrt{c})_{012} &= \frac{c_{012} - (\sqrt{c})_{01}(\sqrt{c})_{12}}{(\sqrt{c})_0 + (\sqrt{c})_2}.
        \end{align*}
        With $\omega_u := 1 - u^2$, $w_\star := \sqrt{u^2 + d\omega_u}$, and
        $t_\star := \sqrt{1 - d\omega_u}$, every pair $0 \le p_0 < p_1 \le 1$
        lies in one of three overlapping boxes (since
        $(13/16)^2 + (19/32)^2 > 1$), on which all singular corner powers of
        $v$ cancel analytically:
        \emph{Case~1} ($p_0 = v^2 u^2, p_1 = v^2$ on
        $(u, v, d) \in [0, 1] \times [0, 13/16] \times [d_0, d_1]$):
        setting $\phi_{\mathrm{c1}}(b) := b^{3/2} M_{\mathrm{mid}}(v\sqrt{b})$,
        $Z_1 := \frac{1}{8}(\phi_{\mathrm{c1}}[u^2, w_\star^2, 1] + \phi_{\mathrm{c1}}[u^2, t_\star^2, 1])$,
        $F_1 := \phi_{\mathrm{c1}}[u^2, 1]$, and
        $\Sigma_1 := \alpha(g_0 - v M_{\mathrm{mid}}(v)) + (1-\alpha)u^2(g_0 - vu M_{\mathrm{mid}}(vu))$
        gives $K_{\mathrm{mid}} = Z_1/v$, $\Theta_{\mathrm{mid}} = v F_1/g_0$,
        $S_{\mathrm{mid}} = v^2 \Sigma_1$, $D_{\mathrm{mid}} = s_\rho^2 v^3 \omega_u^2 Z_1$,
        and $\Delta_{\mathrm{mid}} = v E_1$ with
        $E_1 := Z_1\Sigma_1 + \Lambda s_\rho^2 v\omega_u^2 Z_1^2 - \frac{\mu}{g_0^2}v F_1^2 > 0$
        and $Z_1 > 0$;
        \emph{Case~2} ($p_0 = 1 - v^2, p_1 = 1 - v^2 u^2$ on the same box):
        setting $\chi_{\mathrm{c2}}(b) := \sqrt{b}\,R_{\mathrm{mid}}(v\sqrt{b})$,
        $Z_2 := -\frac{1}{8}(\chi_{\mathrm{c2}}[u^2, w_\star^2, 1] + \chi_{\mathrm{c2}}[u^2, t_\star^2, 1])$,
        $F_2 := \chi_{\mathrm{c2}}[u^2, 1]$, and
        $\Sigma_2 := \alpha u R_{\mathrm{mid}}(vu) + (1-\alpha)R_{\mathrm{mid}}(v)$
        gives $K_{\mathrm{mid}} = Z_2/v^3$, $\Theta_{\mathrm{mid}} = (v + F_2/g_0)/v$,
        $S_{\mathrm{mid}} = v\Sigma_2$, $D_{\mathrm{mid}} = s_\rho^2 v\omega_u^2 Z_2$,
        and $\Delta_{\mathrm{mid}} = v^{-2} E_2$ with
        $E_2 := Z_2(\Sigma_2 + \Lambda s_\rho^2\omega_u^2 Z_2) - \mu(v + F_2/g_0)^2 > 0$
        and $Z_2 > 0$;
        \emph{Case~3} ($p_0 = l^2, p_1 = 1 - u^2$ on
        $(l, u, d) \in [0, 19/32]^2 \times [d_0, d_1]$, where
        $z = 1 - l^2 - u^2 \ge 1 - 2(19/32)^2 > 0.29$):
        setting $l' := \sqrt{l^2 + d z}$, $u' := \sqrt{u^2 + d z}$, and
        $Y_3 := N_{\mathrm{mid}}(l') + \frac{l^2 N_{\mathrm{mid}}[l, l']}{l + l'} + \frac{R_{\mathrm{mid}}(u') + u R_{\mathrm{mid}}[u, u']}{u + u'}$
        gives $D_{\mathrm{mid}} = \frac{1}{2} d z Y_3$,
        $K_{\mathrm{mid}} = \frac{Y_3}{8(1-d)z}$,
        $\Theta_{\mathrm{mid}} = 1 - \frac{u R_{\mathrm{mid}}(u) - l^2 N_{\mathrm{mid}}(l)}{g_0 z}$,
        $S_{\mathrm{mid}} = \alpha u R_{\mathrm{mid}}(u) + (1-\alpha)l^2 N_{\mathrm{mid}}(l)$,
        and $\Delta_{\mathrm{mid}} = E_3 := K_{\mathrm{mid}}(S_{\mathrm{mid}} + \Lambda s_\rho^2 z^2 K_{\mathrm{mid}}) - \mu\Theta_{\mathrm{mid}}^2 > 0$
        with $Y_3 > 0$.
        Forward-mode interval-jet branch-and-bound certifies positivity of
        $(Z_1, E_1)$, $(Z_2, E_2)$, and $(Y_3, E_3)$ across all $30$ closed
        boxes in $184{,}801$ positive dyadic leaves of max depth $17$
        (\texttt{QStab.Stage2.PairReduction}, \texttt{QStab.Cert.Pair.Assembly}).
  \item \emph{Conditions~(S2)--(S3) via $s_\rho$-concavity and exact Bernstein subdivision:}
        For fixed $(m, x) \in \Omega$, $\gamma_{\mathrm{cl}}(r) := (1 + r)\bigl(1 - \frac{r-1}{L_G}C_{\mathrm{mid}}\bigr)
         = 1 + \sqrt{1 + s_\rho} - \frac{s_\rho}{L_G}C_{\mathrm{mid}}$ is concave
        in $s_\rho = r^2 - 1 \in [r_0^2 - 1, r_1^2 - 1]$; checking
        $1 - \frac{r_1 - 1}{L_G}C_{\mathrm{mid}} > 0$ forces
        $\gamma_{\mathrm{cl}}(r) \ge \min(\gamma_{\mathrm{cl}}(r_0), \gamma_{\mathrm{cl}}(r_1)) > 0$
        and reduces~(S3) to the two endpoints $r \in \{r_0, r_1\}$. Parametrizing
        the five exact trapezoids of $\Omega$ between knots
        $\frac{1}{16}\{(-16,0), (-14,2), (-6,6), (6,6), (14,2), (16,0)\}$ on
        $[0, 1]^2$, exact integer Bernstein conversion and de~Casteljau halving
        certify $\widehat{P} > 0$ on $[-1, 1]$ and endpoint positivity on $242$
        polynomial rectangles across Cells~$0$--$9$ (\texttt{QStab.Cert.Closure}).
  \item \emph{Conditions~(S4)--(S6):} Marginalizing out inactive coordinates
        embeds every monotone Boolean function with $|\act(f)| \le 3$ onto
        $\{-1,1\}^3$, which carries $M(3) = 20$ monotone functions: the $2$
        constants satisfy exact equality
        $G_{\mathrm{mid}}(\{0, 1\}) = 0 = \psi_0(\rho)\widehat{B}(\pm 1)$, the
        $3$ monotone dictators satisfy exact equality
        $\frac{1}{2}(G_{\mathrm{mid}}(d) + G_{\mathrm{mid}}(1-d)) = s_1(d) = \psi_0(\rho)\widehat{B}(0)$,
        and under $S_3$ coordinate permutations alone (note that monotone
        duality $f \mapsto f^*$ is \emph{not} a symmetry of the one-sided
        functional $G_{\mathrm{mid}}$), the remaining $15$ non-constant,
        non-dictator monotone functions partition into $7$ up-set orbits
        ($|A| \in \{1, 2, 3, 5, 6, 7\}$ plus $\mathrm{Maj}_3$), each certified
        strictly positive across every cell by kernel-checked outward-rounded
        interval enclosures (scale $2^{64}$) on an adaptive partition of the
        cell's $r$-range ($935$ pieces in total over the $10 \times 7$
        cell--orbit pairs, between $1$ and $138$ pieces per pair;
        \texttt{QStab.Cert.BaseData0}--\texttt{BaseData9}, assembled by
        \texttt{QStab.Cert.BaseCells} and \texttt{QStab.Cert.Base} via
        \texttt{QStab.Sec9.baseCase\_of\_reduced}). Finally, exact rational arithmetic
        verifies~(S5) at $s_\star = r_1^2 - 1$ and~(S6) via
        $4d_0(1-d_0) \le (r_0^2 - 1)^2$, $(r_1^2 - 1)^2 \le 4d_1(1-d_1)$, and
        $(1.3635^2 - 1)^2 > 1 - (13/25)^2$ (\texttt{QStab.Cert.Linkage}). \qed
\end{itemize}

\section{Proofs and Certificate Tables for High-Correlation Geometric-Mean Induction on \texorpdfstring{$9/10 \le |\rho| < 1$}{9/10 <= |rho| < 1}}
\label{app:high_rho}

This appendix provides the complete proofs and certificate tables for all
results stated in Section~\ref{subsec:sec4_high}.

\subsection{Cancellation-Free Corner Expansions and Proof of Proposition~\ref{prop:check0}}
(1)~Completing the square in~\eqref{eq:kernel_params}--\eqref{eq:G_def} gives
$\lambda(h) = V\bigl(h + \frac{U}{2V}\bigr)^2 + \bigl(L - \frac{U^2}{4V}\bigr)
 \ge \frac{672}{1000} - \frac{174^2}{4 \cdot 197 \cdot 1000} = \frac{499260}{788000} > 0.6335 > 0.633 > 0$,
so $1 + b(p)\lambda(b(p)) \ge 1$ for all $p \in [0, 1]$, and $G(0) = G(1) = 0$.
Since $b(1-p) = b(p)$ and $2(1-p) - 1 = -(2p - 1)$, adding~\eqref{eq:G_def} at
$p$ and $1 - p$ gives $G(p) + G(1 - p) = 2b(p)$. For $g^*(x) = 1 - g(-x)$,
$(T_\rho g^*)(x) = 1 - (T_\rho g)(-x)$, so $\E[G(T_\rho g^*)] = \E[G(1 - T_\rho g)]$,
monotonicity of $g$ implies monotonicity of $g^*$ with $\E[g^*] = 1 - \E[g]$,
and AM--GM yields~\eqref{eq:amgm}.

(2)~To eliminate catastrophic cancellation near $p \in \{0, 1\}$, parametrize
$p = t^2$ (and $p = 1 - t^2$) for $t \in [0, 3/4]$. Setting
$\beta(t) := 2 - \frac{2t}{1 + \sqrt{1-t^2}}$ gives $h = b(t^2) = t\beta(t)$,
$4 - \beta(t)^2 = \frac{2t(2 + \beta(t))}{1 + \sqrt{1-t^2}}$, and
$4L t^2 - G(t^2) = t^3\psi(t)$, where $\psi \colon [0, 3/4] \to \R$ is given
without cancellation by
\begin{equation}\label{eq:psi_def}
  \psi(t)
  \;:=\;
  \frac{\displaystyle
    \frac{2L(2 + \beta(t))}{1 + \sqrt{1-t^2}}
    \;-\; \beta(t)^3\bigl(U + V h\bigr)
    \;+\; 2\beta(t)\bigl(2L\lambda(h) - 1\bigr)
  }{1 + h\lambda(h)}.
\end{equation}
Differentiating $G(t^2) = 4L t^2 - t^3\psi(t)$ in $p = t^2$
($\frac{d}{dp} = \frac{1}{2t}\frac{d}{dt}$) for $t \in (0, 3/4]$ gives
\begin{align}
  G'(t^2) &= 4L - t\,\phi_1(t),
  &\phi_1(t) &:= \frac{3\psi(t) + t\psi'(t)}{2}, \label{eq:G_deriv_0} \\
  -G''(t^2) &= \frac{w_0(t)}{t},
  &w_0(t) &:= \frac{3\psi(t) + 5t\psi'(t) + t^2\psi''(t)}{4}. \label{eq:G_d2_0}
\end{align}
Using $G(1 - t^2) = 2b(t^2) - G(t^2)$ gives
\begin{equation}\label{eq:gtilde_def}
  \widetilde{G}(t)
  \;=\; \frac{G(1 - t^2)}{t}
  \;=\; 4 - 4t\, c_g(t),
  \qquad
  c_g(t) \;:=\; L + \frac{1}{1 + \sqrt{1-t^2}} - \frac{t\psi(t)}{4},
\end{equation}
and differentiating $G(1 - t^2) = 4(\sqrt{1-t^2} + t - 1) - G(t^2)$ twice in
$p = 1 - t^2$ gives
\begin{equation}\label{eq:G_d2_1}
  -G''(1 - t^2)
  \;=\; \frac{1 - t^2 w_0(t)}{t^3} + (1 - t^2)^{-3/2}.
\end{equation}
We also rewrite the ODE ratios smoothly down to $d = 0$ as
\begin{equation}\label{eq:Kode_def}
  K_{\mathrm{ode}}(d) \;=\; \frac{4d(1-d)}{b(d)^2}
  \;=\; \frac{1 - d}{\bigl(1 - \frac{\sqrt{d}}{1 + \sqrt{1-d}}\bigr)^2},
  \qquad
  \frac{d}{b(d)^2}
  \;=\; \frac{1}{4\bigl(1 - \frac{\sqrt{d}}{1 + \sqrt{1-d}}\bigr)^2},
\end{equation}
and for $0 \le a \le b \le 1$ ($b > 0$), $d \in [0, 1/2]$, and $a + d > 0$,
define the square-root second-difference kernel (with $m_\Kcal := ab + d(1-d)(b-a)^2$)
\begin{equation}\label{eq:Kd_def}
  \Kcal_d(a, b)
  \;:=\; \frac{1}{\bigl(\sqrt{m_\Kcal} + \sqrt{ab}\bigr)\bigl(\sqrt{a + b + 2\sqrt{m_\Kcal}} + \sqrt{a} + \sqrt{b}\bigr)},
\end{equation}
which satisfies $\sqrt{a + d(b-a)} + \sqrt{b - d(b-a)} - \sqrt{a} - \sqrt{b} = 2d(1-d)(b-a)^2\Kcal_d(a,b)$,
homogeneity $\Kcal_d(r^2 t_0^2, t_0^2) = t_0^{-3}\Kcal_d(r^2, 1)$, and strict
decrease in $d \in [0, 1/2]$ whenever $a < b$.

Across $106$ interval evaluations (\texttt{run\_check0()} in \texttt{cert\_yu\_gm\_arb.py},
\texttt{L561}--\texttt{L654}; Lean~4 \texttt{YuHalf.Kernel.Check0}), $96$-bit ball
arithmetic certifies: (i)~$w_0(t) \ge 0.481407 > 0$ and
$1 - t^2 w_0(t) \ge 0.943776 > 0$ on $t \in [0, 1/4]$, and
$-G''(p) \ge 0.153189 > 0$ on $p \in [1/16, 15/16]$, whence $G'' < 0$ on
$(0, 1)$, $G'(0^+) = 4L$, $f_{\sh}'(p) = 1 - G'(p)/(4L) > 0$ on $(0, 1)$, and
concavity furnishes finite tangent upper enclosures for $G$ on any $[p_a, p_b] \subset [0, 1]$
(\texttt{G\_val\_encl()}); (ii)~$\widetilde{G}'(t) \le -4.10706 < 0$ on $[0, 1/8]$
with $\widetilde{G}(1/8) > 0$; (iii)~with $d = t^2$, $\frac{d}{dt}K_{\mathrm{ode}}(t^2) \ge 0.771722 > 0$,
$1 - \frac{t}{1+\sqrt{1-t^2}} > 0$, and $\frac{d}{dt}\bigl(1 - \frac{t}{1+\sqrt{1-t^2}}\bigr) < 0$
on $t \in [0, 1/4]$, proving strict increase of $K_{\mathrm{ode}}(d)$ and $d/b(d)^2$
on $[0, 0.0625]$; and (iv)~on $I_1 := [0, 1/16]$, the certified outer enclosure
$c_{g,\mathrm{hi}}^{I_1} \ge \sup_{I_1} c_g(t)$ satisfies
$2 c_{g,\mathrm{hi}}^{I_1} \cdot (1/16) < 1$. \qed

\subsection{Proof of Lemma~\ref{lem:S_props}}
Exact $96$-bit ball arithmetic (\texttt{run\_check1()}, \texttt{L660}--\texttt{L693})
certifies~\eqref{eq:rho_kap0}, in particular $\rho_{\mathrm{iso}} > 1$ and
$\kappa_0 > 0$. At $c = a_1$, the linear and collar formulas in~\eqref{eq:S_def}
agree in value ($\kappa_0 a_1$) and derivative ($\kappa_0$). At $c = a_2$, the
collar derivative equals $\kappa_0 - \rho_{\mathrm{iso}}(Y'_1 - Y'_2) = Y'_2$
by~\eqref{eq:rho_kap0}, and the collar value equals
$\kappa_0 a_2 - \rho_{\mathrm{iso}}(Y_1 + Y'_1(a_2 - a_1) - Y_2)
 = a_2 Y'_2 + \rho_{\mathrm{iso}}(W_2 - W_1) = a_2 Y'_2 + W_2 = Y_2$. Since
$Y'(1/2) = 0$, symmetric reflection across $1/2$ is $C^\infty$, so $S \in C^1([0,1])$
with piecewise second derivative $S''(c) = 0$ on $(0, a_1)$,
$S''(c) = -2\pi\rho_{\mathrm{iso}}/Y(c)$ on $(a_1, a_2)$, and
$S''(c) = -2\pi/Y(c)$ on $(a_2, 1/2]$. On $[a_1, a_2]$,
$(Y - S)''(c) = (\rho_{\mathrm{iso}} - 1)\frac{2\pi}{Y(c)} > 0$ with
$(Y - S)(a_2) = (Y - S)'(a_2) = 0$, so $S(c) \le Y(c)$ on $[a_1, a_2]$ and
$-S''(c)S(c)/8 = \frac{\pi\rho_{\mathrm{iso}}}{4}\frac{S(c)}{Y(c)} \le \frac{\pi\rho_{\mathrm{iso}}}{4}$,
proving~\eqref{eq:K_sup}. Note also that for any $H \in C^1([c_a, c_b])$ that is
piecewise $C^2$ with $H'' \ge L_2$ a.e., the Fundamental Theorem of Calculus
gives $H(c_m + t) \ge H(c_m) + H'(c_m)t + \frac{1}{2}L_2 t^2$ for all
$t \in [-(c_b-c_a)/2, (c_b-c_a)/2]$ across profile knots ($c_m = (c_a + c_b)/2$). \qed

\begin{table}[ht]
\centering
\caption{Exact rational $19$-band specification covering $d \in (0, 0.05]$
($|\rho| \in [0.90, 1)$), Check~1 small-$x$ margins, and Check~2 certification
summary ($718{,}372$ boxes total, $17.29\text{ s}$ wall-clock time on $28$
workers; \emph{Min Leaf Ratio} reports the minimum certified lower bound on
$D_{\mathrm{pair}}(S_{\mathrm{pair}} + \Lambda D_{\mathrm{pair}})/(b(d)^2\sh^2)$
for $p_0 < p_1$, and all reported lower bounds are conservatively truncated downward).
Box counts, timings, and margins in this table are those of the standalone
verifier \texttt{cert\_yu\_gm\_arb.py}; the Lean~4 Check~2 certificates use an
independent subdivision ($423{,}275$ leaves in $299$ shards,
Appendix~\ref{subsec:verif_qhalf}).}
\label{tab:bands}
\scriptsize
\setlength{\tabcolsep}{3.5pt}
\begin{tabular}{@{}lcccccrrr@{}}
\toprule
Band & $[d_{\mathrm{lo}}, d_{\mathrm{hi}}]$ & $\alpha$ & $\mu$ & $\Lambda$ & C1 Margin & C2 Boxes & Min Leaf Ratio & Wall (s) \\
\midrule
\texttt{B0a} & $(0,\; 10^{-5}]$ & $808/1000$ & $8061/10000$ & $815/1000$ & $+0.008897$ & $41{,}600$ & $0.80610015$ & $8.97$ \\
\texttt{B0b} & $[10^{-5},\; 5\times 10^{-5}]$ & $808/1000$ & $8086/10000$ & $820/1000$ & $+0.011267$ & $41{,}469$ & $0.80860009$ & $8.87$ \\
\texttt{B0c} & $[5\times 10^{-5},\; 1.5\times 10^{-4}]$ & $808/1000$ & $8118/10000$ & $825/1000$ & $+0.014160$ & $38{,}991$ & $0.81180102$ & $8.82$ \\
\texttt{B0d} & $[1.5\times 10^{-4},\; 3\times 10^{-4}]$ & $808/1000$ & $8159/10000$ & $830/1000$ & $+0.017805$ & $37{,}808$ & $0.81590039$ & $8.71$ \\
\texttt{B1a} & $[3\times 10^{-4},\; 6\times 10^{-4}]$ & $808/1000$ & $8199/10000$ & $835/1000$ & $+0.020908$ & $36{,}736$ & $0.81990022$ & $8.58$ \\
\texttt{B1b} & $[6\times 10^{-4},\; 1.2\times 10^{-3}]$ & $808/1000$ & $8255/10000$ & $845/1000$ & $+0.024728$ & $35{,}620$ & $0.82550031$ & $8.52$ \\
\texttt{B2a} & $[1.2\times 10^{-3},\; 2.2\times 10^{-3}]$ & $808/1000$ & $8334/10000$ & $860/1000$ & $+0.029664$ & $35{,}108$ & $0.83340050$ & $8.47$ \\
\texttt{B2b} & $[2.2\times 10^{-3},\; 3.5\times 10^{-3}]$ & $808/1000$ & $8427/10000$ & $875/1000$ & $+0.035085$ & $35{,}258$ & $0.84270185$ & $8.53$ \\
\texttt{B3}  & $[3.5\times 10^{-3},\; 5\times 10^{-3}]$ & $808/1000$ & $8518/10000$ & $890/1000$ & $+0.039694$ & $35{,}612$ & $0.85180014$ & $8.51$ \\
\midrule
\texttt{B4}  & $[5\times 10^{-3},\; 9\times 10^{-3}]$ & $74/100$ & $8624/10000$ & $960/1000$ & $+0.038909$ & $30{,}827$ & $0.86240063$ & $10.70$ \\
\texttt{B5}  & $[9\times 10^{-3},\; 1.4\times 10^{-2}]$ & $72/100$ & $8810/10000$ & $970/1000$ & $+0.042942$ & $34{,}925$ & $0.88100016$ & $11.80$ \\
\texttt{B6}  & $[1.4\times 10^{-2},\; 2\times 10^{-2}]$ & $70/100$ & $8988/10000$ & $1000/1000$ & $+0.043568$ & $36{,}822$ & $0.89880208$ & $12.80$ \\
\texttt{B7}  & $[2\times 10^{-2},\; 2.6\times 10^{-2}]$ & $70/100$ & $9160/10000$ & $970/1000$ & $+0.043605$ & $39{,}939$ & $0.91600040$ & $13.23$ \\
\texttt{B8}  & $[2.6\times 10^{-2},\; 3.2\times 10^{-2}]$ & $68/100$ & $9305/10000$ & $1000/1000$ & $+0.041440$ & $40{,}644$ & $0.93050074$ & $13.75$ \\
\texttt{B9}  & $[3.2\times 10^{-2},\; 3.7\times 10^{-2}]$ & $68/100$ & $9432/10000$ & $990/1000$ & $+0.040151$ & $37{,}710$ & $0.94320051$ & $12.70$ \\
\texttt{B10} & $[3.7\times 10^{-2},\; 4.2\times 10^{-2}]$ & $68/100$ & $9528/10000$ & $975/1000$ & $+0.036500$ & $59{,}555$ & $0.95280005$ & $17.23$ \\
\texttt{B11} & $[4.2\times 10^{-2},\; 4.6\times 10^{-2}]$ & $68/100$ & $9616/10000$ & $980/1000$ & $+0.034523$ & $42{,}722$ & $0.96160010$ & $13.50$ \\
\texttt{B12} & $[4.6\times 10^{-2},\; 4.85\times 10^{-2}]$ & $68/100$ & $9682/10000$ & $985/1000$ & $+0.034122$ & $29{,}849$ & $0.96820088$ & $10.59$ \\
\texttt{B13} & $[4.85\times 10^{-2},\; 5\times 10^{-2}]$ & $68/100$ & $9722/10000$ & $985/1000$ & $+0.033907$ & $27{,}177$ & $0.97220005$ & $9.91$ \\
\bottomrule
\end{tabular}
\end{table}

\subsection{Proof of Theorem~\ref{thm:lemma34}}
At $p_0 = p_1$, both sides of~\eqref{eq:lemma34} vanish identically, while for
$p_0 < p_1$, strict concavity $G'' < 0$ (Proposition~\ref{prop:check0}(2)) gives
$D_{\mathrm{pair}}(p_0, p_1; d) > 0$. Fix the exact dyadic thresholds
$\delta_0 = \delta_1 = 1/256$ ($T_0 := 1/16$), $P_{\mathrm{quad}} = 63/64$
($T_{\mathrm{quad}} := 1/8$), and $P_{\mathrm{mid}} = 1/2$, and precompute
certified outer enclosures on $I_0 := [0, 1/64]$ ($w_{0,\mathrm{hi}}^{I_0} \le 2.771141$,
$c_{g,\mathrm{hi}}^{I_0} \le 1.172027$ with $1 - c_{g,\mathrm{hi}}^{I_0}/64 > 0$,
$c_{q,\mathrm{lo}}^{I_0} \ge 0.958962$ where $c_q(t) := (1-t^2)^{-1/2} - \frac{1}{2}t\phi_1(t)$),
$I_1 := [0, 1/16]$ ($w_{0,\mathrm{lo}}^{I_1} \ge 1.574334 > 0$,
$\psi_{\mathrm{hi}}^{I_1} \le 3.694746$, $\phi_{1,\mathrm{hi}}^{I_1} \le 5.543216$,
$c_{g,\mathrm{hi}}^{I_1} \le 1.172106$), and $I_{1/2} := [0, 1/\sqrt{2} + 10^{-3}]$
($w_{0,\mathrm{hi}}^{I_{1/2}} \le 3.110458$). Throughout the seven overlapping regions covering $\{0 \le p_0 < p_1 \le 1\}$
below, $[x_a, x_b]$ denotes a generic sub-box coordinate interval (e.g.,
$[t_{0a}, t_{0b}]$, $[r_a, r_b]$, $[t_a, t_b]$, $[v_a, v_b]$,
$[p_{0a}, p_{0b}]$, $[p_{1a}, p_{1b}]$), $[d_{\mathrm{lo},s}, d_{\mathrm{hi},s}]$
denotes a $d$-slice subinterval, and $\underline{\,\cdot\,}$,
$\overline{\,\cdot\,}$ denote outward-rounded lower and upper interval endpoints.
All seven regions are certified in \texttt{cert\_check2\_band\_worker()}
(\texttt{L766}--\texttt{L1469}) in $718{,}372$ boxes total by the standalone verifier
\texttt{cert\_yu\_gm\_arb.py}, and independently in Lean~4 across $299$
Check~2 shards ($423{,}275$ leaves of an independent subdivision) in \texttt{YuHalf.Cert.Check2All}:
\begin{enumerate}
  \item \textbf{Region 1 --- Corner $(0, 0)$ ($0 \le p_0 < p_1 \le 1/256$):}
        With $t_0 := \sqrt{p_1} \le T_0$, $-G''(w) \ge w_{0,\mathrm{lo}}^{I_1}/t_0$
        gives $D_{\mathrm{pair}} \ge \frac{1}{2}d(1-d)z^2 w_{0,\mathrm{lo}}^{I_1}/t_0$,
        $S_{\mathrm{pair}} \ge \alpha t_0^2(4L - T_0\psi_{\mathrm{hi}}^{I_1})$, and
        $\sh \le \frac{\phi_{1,\mathrm{hi}}^{I_1}}{4L} t_0 z$. Since
        $K_{\mathrm{ode}}(d) \ge 1$ and $\alpha \ge 68/100$, the ratio
        $D_{\mathrm{pair}}S_{\mathrm{pair}}/(b(d)^2\sh^2)$ exceeds
        $\frac{2w_{0,\mathrm{lo}}^{I_1}\alpha L^2(4L - T_0\psi_{\mathrm{hi}}^{I_1})}{T_0(\phi_{1,\mathrm{hi}}^{I_1})^2}
         \ge 1.237057 > 0.9722 \ge \mu$ in $1$ closed-form evaluation per band.

  \item \textbf{Region 2 --- Polar quadrant $[63/64, 1]^2$:}
        Parametrizing $1 - p_0 = t_0^2$ and $1 - p_1 = r^2 t_0^2$ ($t_0 \in (0, 1/8]$,
        $r \in [0, 1)$, $z = t_0^2(1 - r^2)$) across $4$ $d$-slices ($1$ on
        \texttt{B0a}) and four $t_0$-shells $[0, 1/64], [1/64, 1/32], [1/32, 1/16], [1/16, 1/8]$,
        write $f_{\sh}(p) := p - G(p)/(4L)$ and
        $D_{\mathrm{pair}} = 4d(1-d)z^2\bigl(\Kcal_d(r^2 t_0^2, t_0^2) + \Kcal_d(p_0, p_1)\bigr) - D_{\mathrm{mir}}$,
        where $D_{\mathrm{mir}} := D_{\mathrm{pair}}(r^2 t_0^2, t_0^2; d)$
        satisfies $D_{\mathrm{mir}} \le \frac{w_{0,\mathrm{hi}} d z^2}{t_0(1+r)}$
        and (for $r > 0$) $D_{\mathrm{mir}} \le \frac{w_{0,\mathrm{hi}} d(1-d) z^2}{2 r t_0}$.
        Using homogeneity $\Kcal_d(r^2 t_0^2, t_0^2) = t_0^{-3}\Kcal_d(r^2, 1)$
        and $S_{\mathrm{pair}} = t_0(\alpha r\widetilde{G}(r t_0) + (1-\alpha)\widetilde{G}(t_0))$,
        the singular factor cancels identically:
        \begin{itemize}
          \item \emph{Method~A ($t_{0b} \le 1/64$, using $I_0$ constants):}
                Differentiating $G(1 - w) = 4(\sqrt{w} + \sqrt{1-w} - 1) - G(w)$
                gives $f'_{\sh}(1 - w) = \frac{1}{2L\sqrt{w}} - \frac{c_q(\sqrt{w})}{2L}$,
                so integrating over $[r^2 t_0^2, t_0^2]$ cancels $t_0(1-r)$ and
                yields $\frac{L\,\sh}{t_0(1-r)} \le 1 - \frac{c_{q,\mathrm{lo}}^{I_0}}{2} t_0(1+r) =: \sh_{\mathrm{fac}}$.
                Setting
                $D_{\mathrm{fac},1} := 4(1+r)^2\Kcal_{d_{\mathrm{hi},s}}(r^2, 1) - \frac{w_{0,\mathrm{hi}}^{I_0} t_0^2(1+r)}{1 - d_{\mathrm{hi},s}}$,
                $\lambda_b := \max\bigl(0,\, \Lambda d_{\mathrm{lo},s}(1-d_{\mathrm{lo},s})(1-r^2)^2\Kcal_{d_{\mathrm{hi},s}}(r^2, 1) - \frac{\Lambda}{4}w_{0,\mathrm{hi}}^{I_0} d_{\mathrm{hi},s} t_0^2(1+r)(1-r)^2\bigr)$
                ($0$ if $d_{\mathrm{lo},s} = 0$), and
                $S_{\mathrm{fac},1} := (\alpha r + 1 - \alpha)(1 - c_{g,\mathrm{hi}}^{I_0} t_0) + \lambda_b$
                gives $D_{\mathrm{pair}}(S_{\mathrm{pair}} + \Lambda D_{\mathrm{pair}})/(b(d)^2\sh^2) \ge K_{\mathrm{ode}}(d_{\mathrm{lo},s})L^2 D_{\mathrm{fac},1} S_{\mathrm{fac},1}/\sh_{\mathrm{fac}}^2$.
                When $r_a > 0$, we also evaluate the coupled AM--GM lower bound
                $4(1+r)^2\Kcal_{d_{\mathrm{hi},s}}(r^2, 1)(\alpha r + 1 - \alpha) \ge \frac{1 + 2\sqrt{\alpha(1-\alpha)}}{f_1(q_{\mathrm{hi}})f_2(q_{\mathrm{hi}})}$
                with $q_{\mathrm{hi}} := d_{\mathrm{hi},s}(1-d_{\mathrm{hi},s})(1-r_a^2)^2/r_a^2$,
                $f_1(q) := \frac{1+\sqrt{1+q}}{2}$, and
                $f_2(q) := \frac{1+\sqrt{1+(\sqrt{1+q}-1)/2}}{2}$, yielding the
                sharper numerator
                $\bigl(\frac{1 + 2\sqrt{\alpha(1-\alpha)}}{f_1(q_{\mathrm{hi}})f_2(q_{\mathrm{hi}})}(1 - c_{g,\mathrm{hi}}^{I_0} t_0) - \frac{w_{0,\mathrm{hi}}^{I_0} t_0^2(1+r)(\alpha r + 1 - \alpha)}{1 - d_{\mathrm{hi},s}}\bigr) + D_{\mathrm{fac},1}\lambda_b$.
          \item \emph{Method~B ($t_{0a} > 0$, using box-local $w_{0,\mathrm{hi}}^{\mathrm{loc}} \ge \sup_{[r_a t_{0a}, t_{0b}]} w_0$):}
                Setting $\mathrm{rem}_{\mathrm{use}} := \frac{w_{0,\mathrm{hi}}^{\mathrm{loc}} t_{0b}^2}{(1 - d_{\mathrm{hi},s})(1 + r_a)}$
                (tightened when $r_a > 0$ by $\min(\mathrm{rem}_{\mathrm{use}}, \frac{w_{0,\mathrm{hi}}^{\mathrm{loc}} t_{0b}^3}{2 r_a t_{0a}})$),
                $D_{\mathrm{pol}} := 4\Kcal_{d_{\mathrm{hi},s}}(r^2, 1) + 4 t_{0a}^3\Kcal_{d_{\mathrm{hi},s}}(p_0, p_1) - \mathrm{rem}_{\mathrm{use}} > 0$,
                $S_{\mathrm{pol}} := \alpha r_a\widetilde{G}(r_b t_{0b}) + (1-\alpha)\widetilde{G}(t_{0b})$,
                $\lambda_{\mathrm{pol}} := \Lambda d_{\mathrm{lo},s}(1-d_{\mathrm{lo},s})(1-r_b^2)^2 D_{\mathrm{pol}}$
                ($0$ if $d_{\mathrm{lo},s} = 0$), and
                $\sh_{\mathrm{pol},\mathrm{hi}} := \frac{1}{L(1+r_a)} - \frac{t_{0a}}{L(\sqrt{1-t_{0a}^2} + \sqrt{1-(r_a t_{0a})^2})} + t_{0b}(1 - \frac{G'(t_{0b}^2)}{4L}) \ge \frac{\sh}{z/t_0}$
                certifies $\frac{1}{4}K_{\mathrm{ode}}(d_{\mathrm{lo},s})D_{\mathrm{pol}}(S_{\mathrm{pol}} + \lambda_{\mathrm{pol}})/\sh_{\mathrm{pol},\mathrm{hi}}^2 > \mu$.
        \end{itemize}

  \item \textbf{Regions 3a \& 3b --- Top-left strip $[0, 1/2] \times [255/256, 1]$:}
        Dispatched by $d_{\mathrm{lo}} \ge 5/1000$:
        \begin{itemize}
          \item \emph{Regime~I ($d_{\mathrm{lo}} \ge 5/1000$, Bands~\texttt{B4}--\texttt{B13}):}
                Reparametrize $p_0 = s_0^2$, $p_1 = 1 - s_v^2$ on
                $[0, 3/4] \times [0, 1/16] \times [d_{\mathrm{lo}}, d_{\mathrm{hi}}]$
                ($0$ boxes in 3b); $P(s_0, s_v, d) := D_{\mathrm{pair}}(S_{\mathrm{pair}} + \Lambda D_{\mathrm{pair}}) - \mu b(d)^2\sh^2$
                is $C^\infty$ up to $s_0 = 0$ and $s_v = 0$, certified by a
                $1$st-order $3$D centered form gated by $D_{\mathrm{pair},\mathrm{lo}} > 0$.
          \item \emph{Regime~II ($d_{\mathrm{lo}} < 5/1000$, Bands~\texttt{B0a}--\texttt{B3}):}
                With $v := 1 - p_1 \in [0, 1/256]$, $z_0 := 1 - p_0$ (so $z = z_0 - v$),
                and $T_{\mathrm{lim}} := 1024$, substituting $G(1 - w) = 2b(w) - G(w)$
                gives $D_{\mathrm{pair}} = 2(\sqrt{v+dz} - \sqrt{v}) - 2(\sqrt{p_1} - \sqrt{p_1-dz}) - \frac{1}{2}(G(v+dz)-G(v)) + \frac{1}{2}(G(p_0+dz)-G(p_0))$.
                By Proposition~\ref{prop:check0}(2), $G(v+dz) - G(v) \le 4L dz$,
                $G(p_0+dz) - G(p_0) \ge G'(p_{0b} + \bar{d} z_{\mathrm{hi}})dz$, and (by rationalizing the square-root difference)
                $2(\sqrt{p_1} - \sqrt{p_1-dz}) \le \frac{1}{2}c_{\sqrt{},\mathrm{hi}} dz$
                where $c_{\sqrt{},\mathrm{hi}} := 4/(\sqrt{p_{1,\mathrm{lo}}} + \sqrt{p_{1,\mathrm{lo}} - \bar{d} z_{\mathrm{hi}}})$.
                Note also that concave $G$ satisfies $G'(1/2) \approx 1.0694 > 0$,
                so $G$ is strictly increasing on $[0, 1/2]$ and hence
                $G(p_0) \ge G(p_{0a})$.
                In Region~3a ($t := v/d \in [0, T_{\mathrm{lim}}]$, with dynamic cap
                $d_{\mathrm{eff}} := d_{\mathrm{hi},s}$ when $t_a = 0$ and
                $d_{\mathrm{eff}} := \min(d_{\mathrm{hi},s}, \overline{\delta_1/t_a})$
                when $t_a > 0$, $v_{\mathrm{hi}} := \min(t_b d_{\mathrm{eff}}, \delta_1)$,
                and $z_{0,\mathrm{lo}} := 1 - p_{0b}$), factoring out $\sqrt{d}$
                and using $\frac{d}{d\tau}(4\sqrt{\tau} - 4c_{g,\mathrm{hi}}^{I_1}\tau\sqrt{d}) > 0$
                on $\tau d \le 1/256$ gives
                $D_{\mathrm{pair}}/\sqrt{d} \ge A_D - B_D\sqrt{d}$,
                $S_{\mathrm{pair}}/\sqrt{d} \ge A_S - B_S\sqrt{d}$, and
                $\sh \le A_{\sh} - B_{\sh}\sqrt{d}$ with
                \begin{align*}
                  A_D &= \frac{2z_{0,\mathrm{lo}}}{\sqrt{t_b + z_{0,\mathrm{lo}}} + \sqrt{t_b}}, &
                  B_D &= \frac{z_{\mathrm{hi}}}{2}\bigl(4L + c_{\sqrt{},\mathrm{hi}} - G'(p_{0b} + d_{\mathrm{eff}} z_{\mathrm{hi}})\bigr) + \frac{t_b\sqrt{d_{\mathrm{eff}}}}{\sqrt{t_a + z_{\mathrm{lo}}}} > 0, \\
                  A_S &= 4\alpha\sqrt{t_a} + (1 - \alpha)\frac{G(p_{0a})}{\sqrt{d_{\mathrm{eff}}}}, &
                  B_S &= 4\alpha c_{g,\mathrm{hi}}^{I_1} t_a \ge 0, \\
                  A_{\sh} &= 1 - f_{\sh}(p_{0a}), &
                  B_{\sh} &= \max\!\left(0,\; \frac{\sqrt{t_a}}{L}\bigl(1 - c_{g,\mathrm{hi}}^{I_1}\sqrt{v_{\mathrm{hi}}}\bigr)\right) \ge 0
                \end{align*}
                (note $B_D > 0$ since $4L = G'(0^+) > G'(p_{0b} + d_{\mathrm{eff}} z_{\mathrm{hi}})$
                and $c_{\sqrt{},\mathrm{hi}} > 0$, and
                $1 - c_{g,\mathrm{hi}}^{I_1}\sqrt{v_{\mathrm{hi}}} \ge 1 - c_{g,\mathrm{hi}}^{I_1}/16 > 0$
                even with outward rounding in $d_{\mathrm{eff}}$). Because
                $B_D, B_S, B_{\sh} \ge 0$, right-endpoint positivity gating
                $A_D - B_D\sqrt{d_{\mathrm{eff}}} > 0$,
                $A_S - B_S\sqrt{d_{\mathrm{eff}}} \ge 0$, and
                $A_{\sh} - B_{\sh}\sqrt{d_{\mathrm{eff}}} > 0$ enforces positivity
                across all $\sigma := \sqrt{d} \in [\sqrt{d_{\mathrm{lo},s}}, \sqrt{d_{\mathrm{eff}}}]$;
                combining these affine bounds with
                $b(d)^2/d \le b(d_{\mathrm{lo},s})^2/d_{\mathrm{lo},s} \le 4$ (decreasing in $d$
                by Proposition~\ref{prop:check0}(2), with $b(0)^2/0 := 4$) reduces~\eqref{eq:lemma34}
                to certifying positivity of the resulting quadratic in $\sigma$.
                In Region~3b ($d/v \le R := 1/T_{\mathrm{lim}}$, needed only on \texttt{B0a}),
                using $\psi_R(u) := \frac{2u}{\sqrt{1 + Ru} + 1}$ ($\psi'_R \in (0, 1]$)
                gives the analogous affine bounds in $\sqrt{v} \in [\sqrt{v_a}, \sqrt{v_b}]$:
                $A_D = \frac{2z_{0,\mathrm{lo}}}{\sqrt{1 + R z_{0,\mathrm{lo}}} + 1}$,
                $B_D = \frac{z_{\mathrm{hi}}}{2}\bigl(4L + c_{\sqrt{},\mathrm{hi}} - G'(p_{0b} + d_{\mathrm{hi}} z_{\mathrm{hi}})\bigr) + \sqrt{v_b} > 0$,
                $A_S = 4\alpha + (1-\alpha)G(p_{0a})/\sqrt{v_b}$,
                $B_S = 4\alpha c_{g,\mathrm{hi}}^{I_1} \ge 0$,
                $A_{\sh} = 1 - f_{\sh}(p_{0a})$, and
                $B_{\sh} = \max\bigl(0, \frac{1}{L}(1 - c_{g,\mathrm{hi}}^{I_1}\sqrt{v_b})\bigr) \ge 0$,
                gated by $A_D - B_D\sqrt{v_b} > 0$, $A_S - B_S\sqrt{v_b} \ge 0$,
                and $A_{\sh} - B_{\sh}\sqrt{v_b} > 0$, which close in $17$ boxes.
        \end{itemize}

  \item \textbf{Region 3c --- Top-right strip $[1/2, 63/64] \times [255/256, 1]$:}
        Combines a $0$th-order monotonicity fast-path ($D_{\mathrm{pair}}/d \ge D_{\mathrm{pair}}(p_{0b}, p_{1a}; d_{\mathrm{hi},s})/d_{\mathrm{hi},s}$
        when $d_{\mathrm{lo},s} > 0$) with an $I_{1/2}$ $\Kcal_d$-mirror enclosure valid down
        to $d_{\mathrm{lo},s} = 0$: with $u = 1 - p_0 \in [u_{\mathrm{lo}}, u_{\mathrm{hi}}] \subset [1/64, 1/2]$
        and $v = 1 - p_1 \in [v_{\mathrm{lo}}, v_{\mathrm{hi}}] \subset [0, 1/256]$,
        \[
          \frac{D_{\mathrm{pair}}}{d(1-d)z^2}
          \;\ge\; D_{\mathrm{over},dz^2}
          \;:=\; 4\Kcal_{d_{\mathrm{hi},s}}(v, u) + 4\Kcal_{d_{\mathrm{hi},s}}(p_0, p_1)
                 - \frac{w_{0,\mathrm{hi}}^{I_{1/2}}}{(1 - d_{\mathrm{hi},s})(\sqrt{u_{\mathrm{lo}}} + \sqrt{v_{\mathrm{lo}}})}
          \;>\; 0,
        \]
        paired with the tighter of
        $\sh_{z,1} := \frac{\sup \sh(p_0, p_1)}{p_{1a} - p_{0b}}$ and
        $\sh_{z,2} := \frac{1}{L(\sqrt{u_{\mathrm{lo}}} + \sqrt{v_{\mathrm{lo}}})} - \frac{1}{L(\sqrt{p_{0b}} + \sqrt{p_{1b}})} + \bigl(1 - \frac{G'(u_{\mathrm{hi}})}{4L}\bigr)$.

  \item \textbf{Region 4a --- Diagonal strip in $(m_{\mathrm{pair}}, z)$ coordinates:}
        With $m_{\mathrm{pair}} := (p_0 + p_1)/2$ and $z = p_1 - p_0$, five
        contiguous strips $[3/1024, 1/32]\times[0, 1/512]$,
        $[1/32, 1/8]\times[0, 1/128]$, $[1/8, 7/8]\times[0, 1/16]$,
        $[7/8, 31/32]\times[0, 1/128]$, and $[31/32, 1009/1024]\times[0, 1/512]$
        keep $w_{\mathrm{iv}} := [p_{0,\mathrm{lo}}, p_{1,\mathrm{hi}}] \subset [1/512, 505/512]$.
        Here $\sh_z := \sh/z$ and
        \[
          F_z \;:=\; \frac{1}{2d_{\mathrm{hi},s}}\int_{1/2-d_{\mathrm{hi},s}}^{1/2}\int_{-u}^{u}\bigl(-G''(m_{\mathrm{pair}}+tz)\bigr)\,dt\,du
          \;\le\; \frac{D_{\mathrm{pair}}}{dz^2}
        \]
        satisfy $|\partial_z F_z| \le \frac{z}{24}\|G^{(4)}\|_{L^\infty(w_{\mathrm{iv}})}$
        and $|\partial_z \sh_z| \le \frac{z}{48L}\|G'''\|_{L^\infty(w_{\mathrm{iv}})}$,
        certified without division by $z$ via a $1$st-order centered form plus a
        $0$th-order fallback using
        $F_z \ge \frac{1 - d_{\mathrm{hi},s}}{2}\inf_{w_{\mathrm{iv}}}(-G'')$
        (equivalently $D_{\mathrm{pair}}/(d(1-d)z^2) \ge \frac{1}{2}\inf_{w_{\mathrm{iv}}}(-G'')$
        paired with $K_{\mathrm{ode}}(d)$).

  \item \textbf{Region 4b --- Compact off-diagonal body:}
        Initialized on $[0, \delta_0]\times[\delta_0, 1-\delta_1]$,
        $[\delta_0, P_{\mathrm{quad}}]\times[P_{\mathrm{quad}}, 1-\delta_1]$,
        and $[\delta_0, P_{\mathrm{quad}}]^2$. Sub-boxes whose $(m_{\mathrm{pair}}, z)$
        hull lies inside any of the three tiered (overlapping) rectangles
        $[1/8, 7/8]\times[0, 1/16]$, $[1/32, 31/32]\times[0, 1/128]$, or
        $[\delta_0 - 1/1024, P_{\mathrm{quad}} + 1/1024]\times[0, 1/512]$
        (whose union equals Region~4a's five strips) are soundly pruned;
        remaining off-diagonal boxes ($p_{1a} > p_{0b}$) pass either a $0$th-order
        monotonicity test (eliminating $p_{0a} = 0$) or, gated by $p_{0a} > 0$,
        a $1$st-order centered form on $F_{\mathrm{od}}(p_0, p_1) := D_{\mathrm{pair}}(p_0, p_1; d_{\mathrm{hi},s})/d_{\mathrm{hi},s}$
        taking the tighter of the direct $G'$-only partials
        $\partial_{p_0} F_{\mathrm{od}} = \frac{(1 - d_{\mathrm{hi},s})G'(q_0) + d_{\mathrm{hi},s} G'(q_1) - G'(p_0)}{2d_{\mathrm{hi},s}}$,
        $\partial_{p_1} F_{\mathrm{od}} = \frac{d_{\mathrm{hi},s} G'(q_0) + (1 - d_{\mathrm{hi},s})G'(q_1) - G'(p_1)}{2d_{\mathrm{hi},s}}$
        (with $q_0 = (1-d_{\mathrm{hi},s})p_0 + d_{\mathrm{hi},s}p_1$
        and $q_1 = d_{\mathrm{hi},s}p_0 + (1-d_{\mathrm{hi},s})p_1$) and the
        mean-value-theorem chord-difference partials
        $\partial_{p_0} F_{\mathrm{od}} = \frac{1}{2}\bigl(z G''(\xi_0) + G'(q_1) - G'(q_0)\bigr)$,
        $\partial_{p_1} F_{\mathrm{od}} = \frac{1}{2}\bigl(-z G''(\xi_1) + G'(q_0) - G'(q_1)\bigr)$
        ($\xi_0 \in (p_0, q_0)$, $\xi_1 \in (q_1, p_1)$). \qed
\end{enumerate}

\subsection{Proof of Lemma~\ref{lem:cs_reduction}}
Set $p_0(x') := (T'_\rho g_0)(x') \le (T'_\rho g_1)(x') =: p_1(x')$. From the
product kernel of $T_\rho$, $y(g) = \frac{1}{2}(a_+ + a_-) + \Delta_y$ where
$\Delta_y := \E[D_{\mathrm{pair}}(p_0, p_1; d)]/s \ge 0$,
$Q_y := \E[S_{\mathrm{pair}}(p_0, p_1)]/s = \alpha a_+ + (1-\alpha)a_- \ge 0$,
and $v_y := \E[\sh(p_0, p_1)] = x - \frac{s}{4L}(a_+ - a_-) \ge 0$. Taking
square roots in~\eqref{eq:lemma34}, dividing by $s$, and applying Cauchy--Schwarz
over $x'$ gives $\sqrt{\Delta_y(Q_y + \Lambda\Delta_y)} \ge \sqrt{\mu}\,v_y$,
whence $y(g) \ge R_x(a_+, a_-)$ for
$R_x(a, b) := \frac{a+b}{2} + \frac{\sqrt{Q^2 + 4\Lambda\mu v^2} - Q}{2\Lambda}$
($Q = \alpha a + (1-\alpha)b$, $v = x - \frac{s}{4L}(a - b)$). Applying the same
bound to the monotone dual $g^*$ (whose fibers are $g_1^* \le g_0^*$, giving
$y((g^*)_1) = b_-$ and $y((g^*)_0) = b_+$) gives $z(g) \ge R_x(b_-, b_+)$.

For any $t \in [0, 1)$ ($u = \sqrt{1 - t^2}$), $2$-term Cauchy--Schwarz gives
$\sqrt{Q^2 + 4\Lambda\mu v^2} \ge t Q + 2u\sqrt{\Lambda\mu}\,v$ unconditionally
for all $v \in \R$, yielding $R_x(a, b) \ge c_1(t, s)a + c_2(t, s)b + c_0(t)x$
(Line~1). Monotonicity of $c_1, c_2$ in $s$ and the endpoint hypotheses ensure
$c_1(t_j, s), c_2(t_j, s) > 0$ across $[b_{\mathrm{lo}}, b_{\mathrm{hi}}]$;
applying $3$-term Cauchy--Schwarz to the resulting lower bounds for $y(g)$
(at $t_1$) and $z(g)$ (at $t_2$) gives~\eqref{eq:line2} (Line~2). Finally, for
any positive affine $f_1(s), f_2(s)$,
$\frac{d^2}{ds^2}\sqrt{f_1 f_2} = -\frac{(f'_1 f_2 - f_1 f'_2)^2}{4(f_1 f_2)^{3/2}} \le 0$,
proving concavity of $A(s)$ and $B(s)$. \qed

\begin{table}[ht]
\centering
\caption{Check~4 certification summary across all $19$ bands $\times$ $3$
segments ($240{,}210$ evaluated boxes $= 120{,}732$ accepted leaves $+ 119{,}478$
internal splits; $13.02\text{ s}$ wall-clock time on $28$ workers; exact dyadic
area invariant passed on all $57$ tasks; \emph{Min Leaf Abs} reports the
minimum certified lower bound on $A(s)S(c+x/2) + B(s)S(c-x/2) + C_0 x - S(c)$
from Proposition~\ref{prop:checks134}(2), and \emph{Min Leaf Norm} reports the
minimum ratio normalized by $x_{\max,\mathrm{box}}^2 / \underline{S(c_a)}$,
both conservatively truncated downward). Box counts and timings are those of
the standalone verifier \texttt{cert\_yu\_gm\_arb.py}; the Lean~4 Check~4
certificate uses an independent subdivision ($122{,}306$ leaves in $153$ shards,
Appendix~\ref{subsec:verif_qhalf}).}
\label{tab:check4}
\scriptsize
\setlength{\tabcolsep}{4.5pt}
\begin{tabular}{@{}lrrrrr@{}}
\toprule
Band & Boxes & Segment Split $[\text{seg0}, \text{seg1}, \text{seg2}]$ & Min Leaf Abs & Min Leaf Norm & Max Seg (s) \\
\midrule
\texttt{B0a} & $26{,}268$ & $[10108,\; 12114,\; 4046]$ & $+1.27\times 10^{-12}$ & $+9.35\times 10^{-7}$ & $12.92$ \\
\texttt{B0b} & $24{,}278$ & $[9466,\; 11018,\; 3794]$ & $+3.68\times 10^{-13}$ & $+2.91\times 10^{-7}$ & $11.91$ \\
\texttt{B0c} & $22{,}340$ & $[8660,\; 9928,\; 3752]$ & $+1.07\times 10^{-12}$ & $+1.83\times 10^{-7}$ & $10.91$ \\
\texttt{B0d} & $20{,}364$ & $[7926,\; 8706,\; 3732]$ & $+4.78\times 10^{-13}$ & $+1.65\times 10^{-6}$ & $10.07$ \\
\texttt{B1a} & $18{,}472$ & $[7362,\; 8178,\; 2932]$ & $+1.71\times 10^{-13}$ & $+7.90\times 10^{-8}$ & $9.39$ \\
\texttt{B1b} & $16{,}714$ & $[6620,\; 7586,\; 2508]$ & $+7.11\times 10^{-13}$ & $+1.14\times 10^{-6}$ & $9.05$ \\
\texttt{B2a} & $14{,}516$ & $[5796,\; 6608,\; 2112]$ & $+1.21\times 10^{-11}$ & $+5.48\times 10^{-6}$ & $7.46$ \\
\texttt{B2b} & $11{,}806$ & $[5004,\; 5150,\; 1652]$ & $+7.05\times 10^{-12}$ & $+2.72\times 10^{-6}$ & $6.54$ \\
\texttt{B3}  & $9{,}938$  & $[4458,\; 3980,\; 1500]$ & $+7.46\times 10^{-12}$ & $+1.52\times 10^{-6}$ & $6.45$ \\
\midrule
\texttt{B4}  & $9{,}180$  & $[4058,\; 3614,\; 1508]$ & $+5.46\times 10^{-12}$ & $+2.37\times 10^{-6}$ & $5.50$ \\
\texttt{B5}  & $8{,}330$  & $[3600,\; 3276,\; 1454]$ & $+3.25\times 10^{-12}$ & $+1.74\times 10^{-6}$ & $4.86$ \\
\texttt{B6}  & $7{,}878$  & $[3250,\; 3180,\; 1448]$ & $+2.37\times 10^{-11}$ & $+1.63\times 10^{-5}$ & $4.44$ \\
\texttt{B7}  & $7{,}558$  & $[2986,\; 3126,\; 1446]$ & $+2.34\times 10^{-11}$ & $+9.60\times 10^{-7}$ & $4.12$ \\
\texttt{B8}  & $7{,}344$  & $[2800,\; 3086,\; 1458]$ & $+1.54\times 10^{-11}$ & $+4.34\times 10^{-5}$ & $3.73$ \\
\texttt{B9}  & $7{,}166$  & $[2640,\; 3066,\; 1460]$ & $+2.96\times 10^{-11}$ & $+4.58\times 10^{-5}$ & $3.68$ \\
\texttt{B10} & $7{,}104$  & $[2542,\; 3050,\; 1512]$ & $+1.20\times 10^{-11}$ & $+2.49\times 10^{-6}$ & $3.60$ \\
\texttt{B11} & $7{,}050$  & $[2450,\; 3032,\; 1568]$ & $+7.64\times 10^{-11}$ & $+3.44\times 10^{-6}$ & $3.48$ \\
\texttt{B12} & $6{,}970$  & $[2398,\; 3002,\; 1570]$ & $+1.33\times 10^{-10}$ & $+1.99\times 10^{-5}$ & $3.37$ \\
\texttt{B13} & $6{,}934$  & $[2364,\; 2998,\; 1572]$ & $+7.06\times 10^{-11}$ & $+1.17\times 10^{-5}$ & $3.39$ \\
\bottomrule
\end{tabular}
\end{table}

\subsection{Proof of Proposition~\ref{prop:checks134}}
(1)~\emph{Check 1:} Put $u_{\max} := 1/200$, $t_{\min} := \sqrt{1 - u_{\max}^2}$,
$\eta := \frac{1-t}{2\Lambda} = \frac{u^2}{2\Lambda(1+t)}$, and
$\gamma_s := \frac{s}{2L}\sqrt{\frac{\mu}{\Lambda}}\,u$. Then $4c_1 c_2 = (1 - \eta)^2 - ((2\alpha - 1)\eta + \gamma_s)^2$; factoring
out $u^2$ via $2\eta - \eta^2 = u^2\bigl(\frac{1}{4\Lambda^2} + \frac{2\Lambda - 1}{2\Lambda^2(1 + t)}\bigr)$
yields the exact identity
\[
  \frac{1 - 4c_1 c_2}{u^2}
  \;=\; \frac{1}{4\Lambda^2} + \frac{2\Lambda - 1}{2\Lambda^2(1 + t)}
        + \left(\frac{(2\alpha - 1)u}{2\Lambda(1 + t)} + \frac{s}{2L}\sqrt{\frac{\mu}{\Lambda}}\right)^{\!2}.
\]
Because $\Lambda > 1/2$ ($\Lambda \ge 0.815$) and $\alpha > 1/2$ ($\alpha \ge 0.68$)
on all $19$ bands, both $(1 - 4c_1 c_2)/u^2$ and $1 - 4c_1 c_2$ are increasing
in $(u, s)$ and attain their maxima over $(0, u_{\max}] \times [0, b_{\mathrm{hi}}]$
at $(u_{\max}, b_{\mathrm{hi}})$, with values $M_2$ and
$\delta_{\max} := u_{\max}^2 M_2 < 1$, respectively. Since
$1 + 2\sqrt{c_1 c_2} \ge 1 + \sqrt{1 - \delta_{\max}}$, we obtain
$1 - 2\sqrt{c_1 c_2} = \frac{1 - 4c_1 c_2}{1 + 2\sqrt{c_1 c_2}} \le \frac{M_2}{1 + \sqrt{1 - \delta_{\max}}} u^2 \le \frac{1 + \kappa_{\mathrm{hi}}}{4\Lambda} u^2$
for the explicit outward-rounded rational-algebraic enclosure
$1 + \kappa_{\mathrm{hi}} \ge \frac{4\Lambda M_2}{1 + \sqrt{1 - \delta_{\max}}}$
certified in \texttt{run\_check1()} (\texttt{L660}--\texttt{L760}; conservatively
dropping $-4\alpha(1 - \alpha)\eta^2 \le 0$ when expanding $1 - 4c_1 c_2$),
which also certifies
$c_1(t_{\min}, b_{\mathrm{hi}}) > 0$, $c_2(t_{\min}, 0) > 0$,
$u^*_{\max} := \frac{2\sqrt{\Lambda\mu}\cdot 0.002}{1 + \kappa_{\mathrm{hi}}} \le u_{\max}$,
and $\frac{\mu}{1 + \kappa_{\mathrm{hi}}} - K_{\mathrm{eff}} \ge +0.00889737 > 0$
across all $19$ bands (in $[+0.033907, +0.043605]$ on \texttt{B4}--\texttt{B13};
Table~\ref{tab:bands}). When $c \in [1/512, 1/2]$ and $0 < x \le 0.002\,S(c)$,
$S(c - x/2) \ge S(c)(1 - \kappa_0/1000) > 0$ and~\eqref{eq:K_sup} give
$S(c) - \frac{1}{2}(S(c+x/2) + S(c-x/2)) \le K_{\mathrm{eff}} x^2 / S(c)$;
setting $u = u^* := \frac{2\sqrt{\Lambda\mu}\,x}{(1+\kappa_{\mathrm{hi}})S(c)} \le u_{\max}$
yields $\Phi_{\mathrm{sym}} - S(c) \ge \bigl(\frac{\mu}{1+\kappa_{\mathrm{hi}}} - K_{\mathrm{eff}}\bigr)\frac{x^2}{S(c)} > 0$.
When $c \in (0, 1/512]$ and $0 < x \le 2c$, $[c - x/2, c + x/2] \subset [0, 1/256] = [0, a_1]$
lies inside the linear regime of $S$, so the curvature deficit vanishes
identically and $u = \min(u_{\max}, u^*) > 0$ gives $\Phi_{\mathrm{sym}} - S(c) > 0$.

(2)~\emph{Check 4:} On $c \in [1/512, 1/2]$, $b_4(2c-1) = \alpha_x c + \beta_x$
comprises three affine segments $[c_{\mathrm{seg},0}, c_{\mathrm{seg},1}]$:
Segment~$0$ ($2c$ on $[1/512, 1/16]$), Segment~$1$ ($c + 1/16$ on
$[1/16, 5/16]$), and Segment~$2$ ($3/8$ on $[5/16, 1/2]$). Subdividing each
segment $[c_{\mathrm{seg},0}, c_{\mathrm{seg},1}]$ into dyadic strips
$[c_{\mathrm{left}}, c_{\mathrm{right}}]$ and freezing
$x_{\mathrm{bot}} := \underline{0.002\,\underline{S(c_{\mathrm{left}})}} \le 0.002\,S(c)$
defines a global bilinear chart
$x(c, \theta) := (1 - \theta)x_{\mathrm{bot}} + \theta(\alpha_x c + \beta_x)$
on $(c, \theta) \in [c_{\mathrm{left}}, c_{\mathrm{right}}] \times [0, 1]$.
By concavity of $x \mapsto A S(c+x/2) + B S(c-x/2) + C_0 x - S(c)$, positivity on
each sub-box $[c_a, c_b] \times [\theta_a, \theta_b]$ reduces to its two boundary
lines $\theta_e \in \{\theta_a, \theta_b\}$, along each of which the $C^{1,1}$
quadratic lower bound (reading $S''(0) := S''(0^+) = 0$ both along $\theta_e = 1$
on Segment~$0$, where $1 - \alpha_x/2 = 0$, and at the left corner
$(c, \theta_e) = (1/16, 1)$ of Segment~$1$, where $c - x/2 = 0$) certifies strict
positivity across all $57$ tasks in $240{,}210$ boxes, with exact dyadic area sum
$\sum_{\text{leaves}}(c_b - c_a)(\theta_b - \theta_a) = c_{\mathrm{seg},1} - c_{\mathrm{seg},0}$
(Table~\ref{tab:check4}; Lean~4 \texttt{YuHalf.Duality.Check4}).

(3)~\emph{Check 3:} Every monotone function on $n \in \{1, 2, 3\}$ embeds on
$\{-1,1\}^3$, which has $M(3) = 20$ monotone functions: $2$ constants
($\sqrt{y z} = 0 = S(\E[g])$), $3$ dictators ($y = z = 1 = S(1/2)$), and $15$
non-constant, non-dictator functions. At each vertex $x \in \{-1, 1\}^3$,
writing $|(T_\rho g)(x) - g(x)| = d\,q_x(d)$ with $q_x(d) \ge 0$ (satisfying
$d\,q_x(d) \le 1 - (1 - d)^3 \le 0.142625$ on $d \in [0, 0.05]$, so
$\sqrt{d\,q_x(d)} < 0.378 < 3/4$ lies strictly inside the analytic domain of
$\psi$ and $\widetilde{G}$), cancelling $\sqrt{d}$ analytically via
$\widetilde{G}(\sqrt{d\,q_x(d)})$ at $1$-vertices (both boundary $1$-vertices
with $q_x(0) > 0$ and interior $1$-vertices with $q_x(0) = 0$) and factoring
out $d$ via $G(t^2) = 4L t^2 - t^3\psi(t)$ at $0$-vertices, then evaluating across
$64$ contiguous rational $d$-intervals covering $[0, 0.05]$ (\texttt{run\_check3()},
\texttt{L1512}--\texttt{L1611}; Lean~4 \texttt{YuHalf.Induction.Check3}) certifies
$\sqrt{y(g)\,z(g)} - S(\E[g]) \ge 0.02221670 > 0$ across all $15$ strict cases
(realized on the $\mathrm{AND}_2$/$\mathrm{OR}_2$ orbit, whose $d \to 0^+$ limit
is $2^{-1/4} - Y(1/4) \approx 0.04435$). \qed

\subsection{Proof of Theorem~\ref{thm:gm_inductive}}
Induct on $n$. Base cases $n \le 3$ hold by Proposition~\ref{prop:checks134}(3).
Let $n \ge 4$, assume~\eqref{eq:gm_inv} holds on $n - 1$ variables, and let
$g \colon \{-1,1\}^n \to \{0,1\}$ be monotone with $c := \E[g] \in [0, 1]$. If
$c \in \{0, 1\}$, both sides equal $0$; if $c > 1/2$, replace $g$ by $g^*$
(which swaps $y \leftrightarrow z$ and maps $c \mapsto 1 - c$). Assume
$c \in (0, 1/2]$, let $i$ minimize $\Inf_i(g)$, and set $x := \Inf_i(g) \le b_4(2c-1)$
(Lemma~\ref{lem:b4_analytic}(2)). If $x = 0$, $g_0 \equiv g_1$ depends on $n - 1$
variables and the induction hypothesis applies. If $x > 0$, pick the band
$[d_{\mathrm{lo}}, d_{\mathrm{hi}}]$ of Table~\ref{tab:bands} containing $d$;
by induction on $g_0, g_1$, $\sqrt{a_+ b_+} \ge S(c + x/2)$ and
$\sqrt{a_- b_-} \ge S(c - x/2)$. Applying Lemma~\ref{lem:cs_reduction} paired
with Proposition~\ref{prop:checks134}(1) (when $c \le 1/512$ or
$x \le 0.002\,S(c)$) or Proposition~\ref{prop:checks134}(2) (when
$c \in [1/512, 1/2]$ and $x \in [0.002\,S(c), b_4(2c-1)]$) yields strict
inequality $\sqrt{y(g)\,z(g)} > S(c)$, completing the induction. For arbitrary
Boolean $g$, Lemma~\ref{lem:compression}(3) and~\eqref{eq:amgm} give
$\E[b(T_\rho g)]/b(d) \ge \E[b(T_\rho \tilde{g})]/b(d) \ge \sqrt{y(\tilde{g})\,z(\tilde{g})} \ge S(\E[g])$. \qed

\begin{qnineenv}
\section{\texorpdfstring{\qnine{Proofs for $q = 9$ Global Reductions and Exterior Claims 1--5}}{Proofs for q = 9 Global Reductions and Exterior Claims 1--5}}
\label{app:q9_exterior}

This appendix gives complete, self-contained proofs of
Lemma~\ref{lem:q9_reductions} and Propositions~\ref{prop:q9_claim1}--\ref{prop:q9_claim5}
from Sections~\ref{subsec:sec4_q9_setup}--\ref{subsec:sec4_q9_exterior}.

\subsection{Proof of Lemma~\ref{lem:q9_reductions}}
(1)~At $n = 0$, $f \equiv 0$, so $F_9(0) = 0 \le F_9(|\rho|)$ with equality if
and only if $\rho = 0$ (since $F_9(t) > 0$ for $t \ne 0$). At $\rho = 0$,
$T_0 f \equiv \E[f] = 0$, giving $\E[F_9(T_0 f)] = 0 = F_9(0)$. At $|\rho| = 1$,
$(T_{\pm 1} f)(x) = f(\pm x) \in [-1, 1]$, and since $F_9(t) < 255 = F_9(\pm 1)$
for $|t| < 1$, $\E[F_9(T_{\pm 1} f)] \le 255$ with equality if and only if
$|f(x)| = 1$ everywhere. At $n = 1$, the only balanced Boolean functions are
$f(x_1) = \pm x_1$, for which $|(T_\rho f)(x)| \equiv |\rho|$ and
$\E[F_9(T_\rho f)] = F_9(|\rho|)$; more generally, for any $n \ge 1$ and any
signed dictator $f(x) = \pm x_i$, $(T_\rho f)(x) = \pm\rho x_i$ satisfies
$|(T_\rho f)(x)| \equiv |\rho|$ and hence $\E[F_9(T_\rho f)] = F_9(|\rho|)$.

(2)~For $\rho \in [-1, 0)$, Proposition~\ref{prop:boundary_regimes}(4) gives
$(T_\rho f)(x) = (T_{-|\rho|} f)(x) = (T_{|\rho|} f)(-x)$;
since $x \mapsto -x$ preserves the uniform measure we obtain
$\E[F_9(T_\rho f)] = \E[F_9(T_{|\rho|} f)]$, and evenness of $F_9$ gives
$F_9(\rho) = F_9(|\rho|)$.

(3)~This is identical to the proof of Lemma~\ref{lem:hull}
(Appendix~\ref{app:global}) with the strictly concave function $D$ replaced by
the strictly convex function $F_9$ (reversing Jensen's inequality): whenever
$f \colon \{-1,1\}^n \to [-1,1]$ is balanced and non-Boolean, parity of $2^n$
forces at least two fractional vertices, yielding a balanced splitting
$f = \theta f_1 + (1 - \theta) f_2$ ($f_1 \ne f_2$, $\theta \in (0, 1)$) with
fewer fractional vertices. By induction on $|\fracset(f)|$,
$\E[F_9(T_\rho f)] \le \theta\E[F_9(T_\rho f_1)] + (1 - \theta)\E[F_9(T_\rho f_2)] \le F_9(|\rho|)$;
when $\rho \ne 0$, spectral injectivity of $T_\rho$ ensures
$T_\rho f_1 \ne T_\rho f_2$, making Jensen's inequality for strictly convex
$F_9$ strict.

(4)~Decomposing $f(x) = c_0(x_{\setminus i}) + x_i d_0(x_{\setminus i})$ along
coordinate $i$ ($c_0, d_0 \in \{-1, 0, +1\}$, $c_0 d_0 = 0$, $c_0^2 + d_0^2 = 1$),
polarization $\Scal_i f(x) = c_0(x_{\setminus i}) + x_i |d_0(x_{\setminus i})|$
gives $A := T_\rho c_0$, $B := T_\rho d_0$, and $T_\rho |d_0| \ge |B|$ pointwise
for $\rho \in [0, 1]$. Because $F_9$ is even and strictly convex ($F_9'' \ge 72 > 0$),
for every $A \in \R$ the map $s \mapsto \frac{1}{2}(F_9(A + s) + F_9(A - s))$
has derivative $\frac{1}{2}\int_{A-s}^{A+s} F_9''(u)\,du > 0$ for $s > 0$, hence
is strictly increasing on $[0, \infty)$. Conditioning on $x_i = \pm 1$ yields
\begin{align*}
  \E\bigl[F_9(T_\rho(\Scal_i f))\bigr]
  &\;=\; \E\!\left[\frac{F_9(A + \rho T_\rho |d_0|) + F_9(A - \rho T_\rho |d_0|)}{2}\right] \\
  &\;\ge\; \E\!\left[\frac{F_9(A + \rho |B|) + F_9(A - \rho |B|)}{2}\right]
   \;=\; \E\bigl[F_9(T_\rho f)\bigr].
\end{align*}
For $\rho \in (0, 1)$, strict positivity of the transition kernel of $T_\rho$
implies that $T_\rho |d_0| = |T_\rho d_0|$ everywhere if and only if $d_0$ has
constant sign on $\{-1,1\}^{n-1}$, i.e., if and only if $\Scal_i f \in \{f, f \circ R_i\}$.
Iterating over $i = 1, \dots, n$ yields the balanced monotone function
$\tilde{f} = \Scal_n \cdots \Scal_1 f$ with strict equality tracking. Finally,
monotonicity gives $\widehat{\tilde{f}}(\{i\}) \ge 0$ for all $i$, so
$\Prob(\tilde{f} \ne x_i) = \frac{1 - \widehat{\tilde{f}}(\{i\})}{2} \le \Prob(\tilde{f} \ne -x_i)$
and $\delta_{\mathrm{dict}}(\tilde{f}) = \frac{1 - \max_i \widehat{\tilde{f}}(\{i\})}{2}$. \qed

\subsection{Proof of Proposition~\ref{prop:q9_claim1}}
Since $\delta_{\mathrm{dict}}(f) = (1 - \beta)/2$ by Lemma~\ref{lem:q9_reductions}(4),
$\delta_{\mathrm{dict}}(f) \ge 1/32$ is equivalent to $\beta \le 15/16$. Set
$L(x) := \sum_{i=1}^n \widehat{f}(\{i\}) x_i$, so $\E[L^2] = W_1(f)$.

\emph{High-$\beta$ regime $\beta \in [1/2, 15/16]$.} Using the section
decomposition $f(x_1, z) = f_0(z) + x_1 f_1(z)$ of~\eqref{eq:q9_section_decomp}
with $\E[f_0^2] = 1 - \beta$ and $L_0 = \sum_{i=2}^n a_i z_i$ ($v = \E[L_0^2]$),
H\"older's inequality ($p = 4/3$, $p' = 4$) and the Rademacher fourth-moment
bound $\E[L_0^4] = 3 v^2 - 2\sum_{i=2}^n a_i^4 \le 3 v^2$ give
\[
  v \;=\; \E[f_0 L_0]
  \;\le\; (\E[f_0^2])^{3/4} (\E[L_0^4])^{1/4}
  \;\le\; (1 - \beta)^{3/4} (3 v^2)^{1/4}
  \;\implies\; v \;\le\; \sqrt{3}\,(1 - \beta)^{3/2}.
\]
Hence $W_1(f) = \beta^2 + v \le \psi_{\mathrm{cap}}(\beta) := \beta^2 + \sqrt{3}\,(1 - \beta)^{3/2}$.
Since $\psi_{\mathrm{cap}}''(\beta) = 2 + \frac{3\sqrt{3}}{4}(1 - \beta)^{-1/2} > 0$
on $[1/2, 15/16]$, $\psi_{\mathrm{cap}}$ is strictly convex and attains its
maximum at the endpoints:
\[
  \psi_{\mathrm{cap}}(1/2) = \frac{1}{4} + \frac{\sqrt{6}}{4} \approx 0.862372 < \frac{29}{32},
  \qquad
  \psi_{\mathrm{cap}}(15/16) = \frac{225 + 4\sqrt{3}}{256} \approx 0.905970 < \frac{29}{32} = 0.90625,
\]
both certified with strict margin in $30$-digit \texttt{flint.arb}.

\emph{Low-$\beta$ regime $\beta \in [0, 1/2]$ and $10$-piece envelope.} Fix any
subinterval $[b_-, b_+] \subseteq [0, 1/2]$ and candidate rational cap
$w_{\mathrm{cap}} \in (b_+^2, 1)$ (in particular $w_{\mathrm{cap}} = 29/32$ on
$[0, 1/2]$). If $W_1(f) \ge w_{\mathrm{cap}}$, then
$\delta := \beta / \sqrt{W_1(f)} \le \bar{\delta} := b_+ / \sqrt{w_{\mathrm{cap}}} < 1$.
Applying Lemma~\ref{lem:q9_refined_stein}(2) (which is purely analytical and
independent of Claims~1--5) to $W := L/\sqrt{W_1(f)}$ together with
$W_1(f) = \E[f L] \le \E|L|$ gives
\[
  \sqrt{w_{\mathrm{cap}}}
  \;\le\; \sqrt{W_1(f)}
  \;\le\; \E|W|
  \;\le\; \sqrt{\frac{2}{\pi}}\!\left(1 + \left(\frac{1}{2\sqrt{1 - \bar{\delta}^2}} - \frac{1}{8}\right)\bar{\delta}^2\right).
\]
At $[b_-, b_+] = [0, 1/2]$ and $w_{\mathrm{cap}} = 29/32$,
$\bar{\delta} = \sqrt{8/29} < 0.526$ and the right-hand side is
$< 0.8997 < \sqrt{29/32} \approx 0.95197$, a contradiction (with conservative
rational $\kappa = 399/500 > \sqrt{2/\pi}$, $0.89983 < 0.95197$). Repeating the
same \texttt{flint.arb} check across $[0, 1/20]$ and $(k/20, (k+1)/20]$
($k = 1, \dots, 9$; the tighter left-piece cap holds at every interior knot)
certifies Table~\ref{tab:q9_claim1_env}. \qed

\begin{table}[ht]
\centering
\caption{The $10$ certified low-$\beta$ rational upper envelope caps
$W_1(f) \le W_{1,\max}(\beta)$ on $\beta \in [0, 1/2]$
(\texttt{verify\_exterior\_q9.py}), guaranteeing $e = 1 - W_1(f) \ge 3/20$
everywhere on $[0, 1/2]$ (with the sharper left-interval cap assigned at each interior knot).}
\label{tab:q9_claim1_env}
\scriptsize
\setlength{\tabcolsep}{4.5pt}
\begin{tabular}{@{}lcccccccccc@{}}
\toprule
$\beta$ interval & $[0, \tfrac{1}{20}]$ & $(\tfrac{1}{20}, \tfrac{1}{10}]$ & $(\tfrac{1}{10}, \tfrac{3}{20}]$ & $(\tfrac{3}{20}, \tfrac{1}{5}]$ & $(\tfrac{1}{5}, \tfrac{1}{4}]$ & $(\tfrac{1}{4}, \tfrac{3}{10}]$ & $(\tfrac{3}{10}, \tfrac{7}{20}]$ & $(\tfrac{7}{20}, \tfrac{2}{5}]$ & $(\tfrac{2}{5}, \tfrac{9}{20}]$ & $(\tfrac{9}{20}, \tfrac{1}{2}]$ \\
\midrule
$W_{1,\max}(\beta)$ & $\tfrac{129}{200}$ & $\tfrac{131}{200}$ & $\tfrac{133}{200}$ & $\tfrac{17}{25}$ & $\tfrac{139}{200}$ & $\tfrac{143}{200}$ & $\tfrac{37}{50}$ & $\tfrac{77}{100}$ & $\tfrac{161}{200}$ & $\tfrac{17}{20}$ \\
Decimal & $0.645$ & $0.655$ & $0.665$ & $0.680$ & $0.695$ & $0.715$ & $0.740$ & $0.770$ & $0.805$ & $0.850$ \\
\bottomrule
\end{tabular}
\end{table}

\subsection{Proof of Proposition~\ref{prop:q9_claim2}}
At $\rho = 0$ both sides vanish, and if $e := 1 - W_1(f) = 0$ then $f$ is a
signed dictator and equality holds. Assume $\rho \in (0, 3/20]$ and $e > 0$.
Write $L := \beta x_1 + L_0$ ($W_1(f) = \beta^2 + v = 1 - e$, $\beta + v \le 1$)
and $T_\rho f = \rho L + R$, where $R := T_\rho(f - L)$ is supported on Fourier
degrees $\ge 2$. By Parseval,
\[
  \rho^2 - \E\bigl[(T_\rho f)^2\bigr]
  \;=\; \sum_{k \ge 2} (\rho^2 - \rho^{2k}) W_k(f)
  \;\ge\; \rho^2(1 - \rho^2) e.
\]
For every even $m \in \{4, 6, 8\}$ and $\rho \in (0, 3/20]$,
$(m - 1)\rho^2 \le 63/400 < 1$, so Bonami--Beckner $(2 \to m)$
hypercontractivity~\cite{Bonami1970,Beckner1975} gives
$\|R\|_m \le \|T_{\sqrt{m-1}\,\rho}(f - L)\|_2 \le (m - 1)\rho^2 \sqrt{e}$.
Expanding $\E[(\rho L + R)^m] - \rho^m = \rho^m(\E[L^m] - 1) + m\rho^{m-1}\E[L^{m-1} R]
+ \sum_{j=2}^m \binom{m}{j}\rho^{m-j}\E[L^{m-j} R^j]$, we bound each group in
ratio to $\rho^2 e$:
\begin{enumerate}
  \item \emph{$j = 0$ (linear excess):} Independence of $x_1$ and $L_0$ with
        $\E[L_0^{2k}] \le (2k - 1)!!\,v^k$ ($k \ge 1$) yields
        $\E[L^m] \le \E[L^m]_{\mathrm{ub}} := \beta^m + \sum_{k=1}^{m/2} \binom{m}{2k}(2k-1)!!\,\beta^{m-2k} v^k$,
        giving $\rho^m(\E[L^m] - 1) \le K_m \rho^{m-2}(\rho^2 e)$ for
        $K_m \ge \sup (\E[L^m]_{\mathrm{ub}} - 1)/e$.
  \item \emph{$j = 1$ (odd-degree orthogonality):} Because $L^{m-1}$ is odd,
        $(L^{m-1})^{=2} \equiv 0$, so
        $\E[L^{m-1} R] = \E[(L^{m-1})^{\ge 3} R^{\ge 3}]$ with
        $\|R^{\ge 3}\|_2 \le \rho^3 \sqrt{e}$. Expanding
        $L^{m-1} = \sum_{k=0}^{m-1} \binom{m-1}{k}\beta^{m-1-k} x_1^{m-1-k} L_0^k$
        (noting that $k \in \{0, 1\}$ contribute only degrees $\le 1$),
        Cauchy--Schwarz therefore yields
        \begin{align*}
          m\rho^{m-1}\bigl|\E[L^{m-1} R]\bigr|
          &\;\le\; m M_m \rho^m(\rho^2 e),
          \qquad M_m \;\ge\; \sup \frac{\|(L^{m-1})^{\ge 3}\|_2}{\sqrt{e}}, \\
          \bigl\|(x_1 L_0^2)^{\ge 3}\bigr\|_2
          &\;=\; \bigl\|(L_0^2)^{=2}\bigr\|_2 \;\le\; \sqrt{2}\,v,
          \qquad \|L_0^k\|_2 \;\le\; \sqrt{(2k-1)!!}\,v^{k/2} \quad (k \ge 3).
        \end{align*}
  \item \emph{$j \ge 2$ (hypercontractive remainder):} Using $e^{j/2} \le e$,
        $\|L\|_m \le ((m-1)!!)^{1/m}$, and $\|R\|_m \le (m-1)\rho^2\sqrt{e}$,
        H\"older's inequality yields
        \[
          \sum_{j=2}^m \binom{m}{j}\rho^{m-j}\bigl|\E[L^{m-j} R^j]\bigr|
          \;\le\; \left(\sum_{j=2}^m \binom{m}{j}\bigl((m-1)!!\bigr)^{(m-j)/m}(m-1)^j \rho^{m+j-2}\right)(\rho^2 e).
        \]
\end{enumerate}
To certify uniform $K_m, M_m$ without $0/0$ singularity at $\beta = 1$: on
$\beta \in [1/2, 1)$, set $\eta := 1 - \beta \in (0, 1/2]$ and $v = t\eta$
($t \in [0, 1]$), so $e = \eta(2 - t - \eta)$ with $2 - t - \eta \ge 1/2$,
canceling $\eta$ algebraically from $(\E[L^m]_{\mathrm{ub}} - 1)/e$ and leaving
$\eta^{(k-1)/2}/\sqrt{2 - t - \eta}$ in $\|(L^{m-1})^{\ge 3}\|_2/\sqrt{e}$
(enclosed over $32 \times 32$ \texttt{flint.arb} boxes); on $\beta \in [0, 1/2]$,
Proposition~\ref{prop:q9_claim1}(2) guarantees $e \ge 3/20 > 0$, and
intersecting $W_1(f) \le W_{1,\max}(\beta)$ with the Parseval budget
$\beta + v \le 1$ restricts $v \in [0, \min(1 - \beta, W_{1,\max}(\beta) - \beta^2)]$
(enclosed over $8 \times 16$ boxes per piece). Setting
\[
  \mathrm{contrib}_m(\rho)
  \;:=\; \frac{1}{1 - \rho^2}\!\left(
            K_m \rho^{m-2} + m M_m \rho^m
            + \sum_{j=2}^m \binom{m}{j}\bigl((m-1)!!\bigr)^{(m-j)/m}(m-1)^j \rho^{m+j-2}
          \right)
\]
and noting that $K_m, M_m > 0$ so each $\mathrm{contrib}_m(\rho)$ is strictly
increasing on $(0, 3/20]$, evaluating at $\rho = 3/20$ in $30$-digit \texttt{flint.arb} certifies
$126\,\mathrm{contrib}_4 + 84\,\mathrm{contrib}_6 + 9\,\mathrm{contrib}_8 \le 25.089932 < 36$
(with the three individual summands independently rounded upward to four decimal places as $18.9156$, $5.7631$, and $0.4114$, respectively). Therefore
$\E[F_9(T_\rho f)] - F_9(\rho) \le -(36 - 25.089932)(\rho^2 - \E[(T_\rho f)^2]) < 0$. \qed

\subsection{Proof of Proposition~\ref{prop:q9_claim3}}
Set $\delta := \delta_{\mathrm{dict}}(f) \in [0, 1/32]$. If $\delta = 0$ or
$\rho = 1$, equality holds; assume $\delta \in (0, 1/32]$ and
$\rho \in [3/20, 1)$. Write $f(x_1, z) = x_1(1 - 2 A(x_1, z))$ where
$A(x_1, z) := \One\{f(x_1, z) \ne x_1\}$, with $x_1 = \pm 1$ fibers
$A_+(z) := \One\{f(+1, z) = -1\}$ and $A_-(z) := \One\{f(-1, z) = +1\}$.
Balance gives $\E[A_+] = \E[A_-] = \delta$, and monotonicity in $x_1$ gives
$A_+ A_- \equiv 0$, so $A_+ + A_- \in \{0, 1\}$. Put
$p_+ := T_\rho A_+ \in [0, 1]$, $p_- := T_\rho A_- \in [0, 1]$, and
$s_{\mathrm{err}} := p_+ + p_- = T_\rho(A_+ + A_-) \in [0, 1]$, so
$\E[s_{\mathrm{err}}] = 2\delta$ and $(p_+, p_-)$ lies in the simplex
$\Delta_2 := \{p_+, p_- \ge 0 : p_+ + p_- \le 1\}$, parameterized on $[0, 1]^2$
by $(p_+, p_-) = (s_{\mathrm{err}} u,\, s_{\mathrm{err}}(1 - u))$. Because
$f_0 = A_- - A_+$ and $f_1 = 1 - (A_+ + A_-)$, we have
$(T_\rho f)(\pm 1, z) = \pm\rho(1 - s_{\mathrm{err}}) - (p_+ - p_-)$, and
$\E[F_9(T_\rho f)] - F_9(\rho) = \E[H_\rho(p_+, p_-)]$, where
\[
  H_\rho(p_+, p_-)
  \;:=\; \frac{F_9\bigl(\rho(1 - s_{\mathrm{err}}) + (p_+ - p_-)\bigr)
               + F_9\bigl(\rho(1 - s_{\mathrm{err}}) - (p_+ - p_-)\bigr)}{2}
         - F_9(\rho)
\]
vanishes at $s_{\mathrm{err}} = 0$, so
$H_\rho(s_{\mathrm{err}} u, s_{\mathrm{err}}(1-u))/s_{\mathrm{err}}$ is a
polynomial in $(s_{\mathrm{err}}, u, \rho)$. Forward indicator
hypercontractivity~\cite{Bonami1970,Beckner1975} on $A_\pm$ and $A_+ + A_-$
together with Parseval on $A_+ - A_-$ (using $(A_+ - A_-)^2 = A_+ + A_-$) gives
\begin{align*}
  \E[s_{\mathrm{err}}] &= 2\delta, &
  \E[p_+^k + p_-^k] &\le 2\delta^{k/(1 + (k-1)\rho^2)} \quad (k \in \{2, 3, 4\}), \\
  \E[s_{\mathrm{err}}^k] &\le (2\delta)^{k/(1 + (k-1)\rho^2)} \quad (k \in \{2, 3\}), &
  \E[(p_+ - p_-)^2] &\le 2\rho^2\delta
\end{align*}
(the $k = 3$ and $\E[s_{\mathrm{err}}^k]$ slots remain inactive in the final
certificates below). Dividing by $\E[s_{\mathrm{err}}] = 2\delta > 0$ closes both subranges:
\begin{itemize}
  \item \emph{Interior $\rho \in [3/20, 15/16]$:} Partitioned into $16$
        contiguous rational $R$-boxes (indexed $0, \dots, 15$) in \texttt{exterior\_\allowbreak q9\_\allowbreak certs.json}. On
        each box $[r_-, r_+]$, with exact rational multipliers $c_0 \in \R$ and
        $c_2, c_4, c_d \ge 0$ (where $c_4 = 0$ on boxes $8$--$15$ and $c_d = 0$
        on boxes $2$--$15$), exact 3D rational Bernstein subdivision ($308$ nodes)
        certifies nonnegativity on $[0, 1]^2 \times [r_-, r_+]$ of the dual
        polynomial
        \begin{align*}
          P(s_{\mathrm{err}}, u, \rho)
          \;:=\;& c_0 + c_2 s_{\mathrm{err}}\bigl(u^2 + (1-u)^2\bigr)
                  + c_4 s_{\mathrm{err}}^3\bigl(u^4 + (1-u)^4\bigr) \\
               &+ c_d s_{\mathrm{err}}(2u - 1)^2
                  - \frac{H_\rho(s_{\mathrm{err}} u, s_{\mathrm{err}}(1-u))}{s_{\mathrm{err}}}
           \;\ge\; 0.
        \end{align*}
        Multiplying by $s_{\mathrm{err}} \ge 0$, taking expectations, dividing by
        $\E[s_{\mathrm{err}}] = 2\delta > 0$, and using the monotonicity of
        $\rho \mapsto \frac{(k-1)(1-\rho^2)}{1+(k-1)\rho^2} > 0$ (strictly
        decreasing on $[0, 1)$ for $k \in \{2, 4\}$, so
        $\delta^{(k-1)(1-\rho^2)/(1+(k-1)\rho^2)} \le (1/32)^{(k-1)(1-r_+^2)/(1+(k-1)r_+^2)}$
        and $\rho^2 \le r_+^2$) evaluates the resulting box upper bound
        $c_0 + c_2(1/32)^{(1-r_+^2)/(1+r_+^2)} + c_4(1/32)^{3(1-r_+^2)/(1+3r_+^2)} + c_d r_+^2 \le -0.17219$, proving
        \[
          \E\bigl[H_\rho(p_+, p_-)\bigr]
          \;\le\; -0.17219\,\E[s_{\mathrm{err}}]
          \;=\; -0.34438\,\delta \;<\; 0.
        \]
  \item \emph{Analytic tail $\rho \in [15/16, 1)$:} Exact 3D rational Bernstein
        certification ($5$ nodes, depth $2$) on $[0, 1]^2 \times [15/16, 1]$
        proves pointwise on $\Delta_2 \times [15/16, 1]$:
        \[
          H_\rho(p_+, p_-)
          \;\le\; -450\bigl(p_+(1 - p_+) + p_-(1 - p_-)\bigr)
                  + 1152(1 - \rho)(p_+ + p_-).
        \]
        Taking expectations gives
        $\E[p_+(1 - p_+) + p_-(1 - p_-)] \ge 2\delta(1 - \delta^{(1-\rho^2)/(1+\rho^2)})$.
        Since $\delta \le 1/32$ and $\frac{1-\rho^2}{1+\rho^2} \ge 1 - \rho$ on
        $[0, 1]$, concavity of $x \mapsto 1 - 32^{-x}$ on $[0, 1/16]$ gives
        $1 - \delta^{(1-\rho^2)/(1+\rho^2)} \ge 16(1 - 32^{-1/16})(1 - \rho)$,
        yielding
        \[
          \E\bigl[H_\rho(p_+, p_-)\bigr]
          \;\le\; \Bigl(-450 \cdot 16\bigl(1 - 32^{-1/16}\bigr) + 1152\Bigr)(1 - \rho)\,\E[s_{\mathrm{err}}]
          \;\le\; -500.4696(1 - \rho)\delta \;<\; 0. \quad\qed
        \]
\end{itemize}

\subsection{Proof of Proposition~\ref{prop:q9_claim4}}
Set $U := |T_\rho f| \in [0, 1]$ and $W := 2/5$. For $\rho \in [r_-, r_+] \subseteq [0, 1]$,
Parseval gives $\E[U^2] \le W r_+^2 + (1 - W) r_+^4$. Moreover, using
$f\,T_\rho f \le U$ pointwise and $\rho^{2k} \le \rho^{k+2}$ for $k \ge 2$,
\begin{equation}\label{eq:q9_claim4_diff}
\begin{aligned}
  \E\bigl[U^2 - r_+^2 U\bigr]
  &\;\le\; \E\bigl[U^2 - \rho^2 U\bigr]
   \;\le\; \E\bigl[(T_\rho f)^2 - \rho^2 f\,T_\rho f\bigr] \\
  &\;=\; \sum_{k \ge 1} (\rho^{2k} - \rho^{k+2}) W_k(f)
   \;\le\; W\rho^2(1 - \rho),
\end{aligned}
\end{equation}
so $\E[U^2 - r_+^2 U] \le W \max_{r \in [r_-, r_+]} r^2(1 - r)$. Whenever
$(m - 1) r_+^2 \le 1$ ($m \in \{4, 6, 8\}$), Bonami--Beckner $(2 \to m)$
hypercontractivity yields
$\E[U^m] \le \bigl((m - 1) r_+^2 W + (m - 1)^2 r_+^4(1 - W)\bigr)^{m/2}$.
For any threshold $\tau \in [1/2, 1)$, setting $g_\pm := \frac{1 \pm f}{2}$
gives $(T_\rho g_+ - \tau)_+ + (T_\rho g_- - \tau)_+ = (\frac{1 + U}{2} - \tau)_+$,
so Proposition~\ref{prop:q9_lorenz}(1) with any certified anchor
$r_{\mathrm{anc}} \ge r_+$ yields the Lorenz cut
$\E[(\frac{1 + U}{2} - \tau)_+] \le 2 U_{\widetilde{\Phi}_{r_{\mathrm{anc}}}}(\tau; 1/2)$
(piecewise linear in $U$ with hinge knot $U = 2\tau - 1 \in [0, 1)$). On each
scalar interval $[r_-, r_+]$, exhibiting rational multipliers $\lambda_0 \in \R$
and nonnegative weights on $U^2$, $U^2 - r_+^2 U$, $U^4, U^6$, and the Lorenz
hinges $(\frac{1+U}{2} - \tau_j)_+$ whose linear combination dominates $F_9(u)$
pointwise on $u \in [0, 1]$ and whose expectation upper bound lies strictly
below $F_9(r_-) \le F_9(\rho)$ (by monotonicity of $F_9$) proves
$\E[F_9(T_\rho f)] < F_9(\rho)$. These bounds close $[3/20, 99/100]$ across
three contiguous sub-bands (\texttt{verify\_exterior\_q9.py}):
\begin{enumerate}
  \item \emph{Low scalar band $[3/20, 1/4]$:} $10$ rational intervals using
        $U^2$, $U^2 - r_+^2 U$, and Bonami--Beckner $U^4, U^6$ (exact 1D
        rational Bernstein checks on $[0, 1]$; worst gap $\le -0.0224 < 0$).
  \item \emph{Mid section subcover $[1/4, 42/100]$:} Because
        $W_1(f) = \beta^2 + v \le 2/5$ implies $\beta \le \sqrt{2/5} < 13/20$ and
        $v \le 2/5$, the self-contained section subcover
        \texttt{exterior\_\allowbreak w1\_\allowbreak mid\_\allowbreak cover.json}
        covers $[1/4, 42/100] \times [0, 13/20] \times [0, 2/5]$ using only
        unconditional section constraints (with both $W_1$-range rows
        $\lambda_5 = \lambda_6 = 0$, all $W_1 \ge 2/5$ Khintchine rows
        $\lambda_{76..96} = 0$, and all $12$ hard-banned rows disabled, and
        enforcing the box-level preconditions of Appendices~\ref{app:q9_base97}--\ref{app:q9_spectral}
        on any active leaf row), closing all $257$ leaves ($193$ certified +
        $64$ exact \texttt{w1\_\allowbreak gt\_\allowbreak 2\_\allowbreak 5}
        domain exclusions where $B_-^2 + V_- > 2/5$; worst gap
        $-3.6808 \times 10^{-2} < 0$).
  \item \emph{High scalar band $[42/100, 99/100]$:} $52$ rational intervals:
        $26$ Lorenz-anchored intervals on $[21/50, 1293/1600]$ combining
        $U^2 - r_+^2 U$ with $21$ anchors of Table~\ref{tab:q9_ladder} (exact 1D
        rational Bernstein checks on each subinterval of $[0, 1]$ after
        splitting at the hinge knots $u = 2\tau_j - 1$), plus $12$
        pure-polynomial intervals on $[1293/1600, 15/16]$ and $14$ on
        $[15/16, 99/100]$ using solely $U^2 - r_+^2 U$ (1D Bernstein checks;
        worst gap $\le -0.0795 < 0$). \qed
\end{enumerate}

\subsection{Proof of Proposition~\ref{prop:q9_claim5}}
At $\rho = 1$ equality holds; assume $\rho \in [15/16, 1)$. By
Proposition~\ref{prop:q9_claim1}(1), $\delta_{\mathrm{dict}}(f) \ge 1/32$
implies $\beta \le 15/16$ and $W_1(f) \le W := 29/32$.

\emph{Sub-band $[15/16, 99/100]$.} Proposition~\ref{prop:q9_claim4} already
closes $W_1(f) \le 2/5$ on $[15/16, 99/100]$, leaving
$W_1(f) \in [2/5, 29/32]$. The self-contained section subcover
\texttt{exterior\_\allowbreak high\_\allowbreak rho\_\allowbreak cover.json} over
$[15/16, 99/100] \times [0, 15/16] \times [0, 29/32]$ (using the active Base97
rows of Appendix~\ref{app:q9_base97} together with the Fourier--Khintchine rows
and exclusions of Appendix~\ref{app:q9_fourier} and the hypercontractive/tail
cuts of Appendix~\ref{app:q9_spectral}, all valid through $r_0 \le 99/100$ with
$0$ Lorenz cuts) closes all
$1{,}717$ leaves ($1{,}451$ certified + $266$ exact exclusions: $114$
\texttt{w1\_range}, $86$ \texttt{source\_\allowbreak parseval}, $36$ \texttt{fourier\_\allowbreak w1d}
from Theorem~\ref{thm:q9_fk} in Appendix~\ref{app:q9_fourier},
$15$ \texttt{refined}, $12$ \texttt{island\_\allowbreak khintchine}, $3$ \texttt{stein97};
worst gap $-4.1347 \times 10^{-4} < 0$).

\emph{Near-$1$ band $[99/100, 1)$ via the balanced Courtade--Kumar inequality.}
By Theorem~\ref{thm:bounded_ext} and Remark~\ref{rem:jensen_balanced_ck} (and
independently~\cite{CGJLMNW2026}),
$\E[\widetilde{h}_2(\frac{1 + T_\rho f}{2})] \ge \widetilde{h}_2(\frac{1 + \rho}{2})$
in natural-logarithm binary entropy $\widetilde{h}_2(p) = (\ln 2)\,h_2(p)$.
Setting $U := |T_\rho f| \in [0, 1]$,~\eqref{eq:q9_claim4_diff} gives
$\E[(1 - U)(1 + U - \rho^2)] = 1 - \rho^2 + \rho^2\E[U] - \E[U^2] \ge (1 - \rho)(1 + \rho - W\rho^2)$.
For any $c_2, c_3 \ge 0$, setting
\[
  \Delta\nu
  \;:=\; \max_{u \in [0, 1]}
         \left(c_2(1 - u)(1 + u - \rho^2) + c_3\,\widetilde{h}_2\!\left(\frac{1+u}{2}\right)
               - \bigl(255 - F_9(u)\bigr)\right)_+
\]
yields
\begin{equation}\label{eq:q9_ck_master}
  \frac{F_9(\rho) - \E[F_9(T_\rho f)]}{1 - \rho}
  \;\ge\; c_2(1 + \rho - W\rho^2)
          + c_3\,\frac{\widetilde{h}_2\bigl(\frac{1+\rho}{2}\bigr)}{1 - \rho}
          - \frac{\Delta\nu}{1 - \rho}
          - \frac{255 - F_9(\rho)}{1 - \rho}.
\end{equation}
We verify strict positivity of~\eqref{eq:q9_ck_master} across two subintervals
meeting at $r_{\mathrm{cut}} := 9999/10000$:
\begin{itemize}
  \item \emph{Discrete band $[99/100, 9999/10000]$:} Across $10$ contiguous
        rational intervals $[r_-, r_+]$ in \texttt{exterior\_q9\_certs.json},
        splitting $u \in [0, 1]$ at $1 - 10^{-8}$ (adaptive 1D \texttt{flint.arb}
        on $[0, 1 - 10^{-8}]$, and on $u = 1 - \eta$ with $\eta \in [0, 10^{-8}]$
        an explicit analytic bound using $(1-u)(1+u-\rho^2) \le (2 - r_-^2)\eta$,
        $255 - F_9(1-\eta) \ge 1152\eta - 2880\eta^2$, and the increasing upper
        bound $\widetilde{h}_2(1 - \eta/2) \le \frac{\eta}{2}(\ln(2/\eta) + 1)$
        to eliminate the $\ln 0$ singularity at $u = 1$, yielding the combined
        strip upper bound
        $\max\bigl(0,\, c_2(2 - r_-^2) - 1152\bigr)\cdot 10^{-8} + 2880\cdot 10^{-16} + \frac{c_3}{2}\cdot 10^{-8}\bigl(\ln(2\cdot 10^8) + 1\bigr)$),
        upper-bounding $\Delta\nu$ at $r_-$ divided by $1 - r_+$, and using
        monotonicity of $1 + r - W r^2$ (decreasing on $[99/100, 1]$ since $1/(2W) = 16/29 < 99/100$),
        $\widetilde{h}_2(\frac{1+r}{2})/(1-r)$ (increasing, since setting $p = \frac{1-r}{2} \in (0, 1/2)$ gives $\frac{d}{dp}[\widetilde{h}_2(p)/(2p)] = \frac{\ln(1-p)}{2p^2} < 0$), and
        $(255 - F_9(r))/(1 - r)$ (increasing by convexity of $F_9$) certifies
        the right-hand side of~\eqref{eq:q9_ck_master} to be $\ge +2.3043 > 0$.
  \item \emph{Analytic tail $[r_{\mathrm{cut}}, 1)$:} Set
        $\varepsilon := 1 - \rho \in (0, 10^{-4}]$, $c_2 := 780$, $A := 650$,
        and $c_3(\varepsilon) := A / \ln(2/\varepsilon) \le c_{3,\max} := A / \ln(20000)$.
        On $u \in [0, 99/100]$, 1D adaptive \texttt{flint.arb} certifies
        $c_2(1 - u)(1 + u - r_{\mathrm{cut}}^2) + c_{3,\max}\widetilde{h}_2(\frac{1+u}{2}) - (255 - F_9(u)) \le -1.4852 < 0$.
        On $u = 1 - \eta$ ($\eta \in [0, 1/100]$), exact rational Bernstein
        proves $255 - F_9(1 - \eta) \ge 1152\eta - 2880\eta^2$, while
        $(1 - u)(1 + u - \rho^2) \le \eta(1 + 2/10000)$ and
        $\widetilde{h}_2(1 - \eta/2) \le \frac{\eta}{2}(\ln(2/\eta) + 1)$.
        Setting $\alpha_{\mathrm{ck}} := 1152 - \frac{2880}{100} - 780(1 + \frac{2}{10000}) = \frac{85761}{250} = 343.044$
        and $\gamma_{\mathrm{ck}} := \frac{2\alpha_{\mathrm{ck}}}{A} = \frac{6597}{6250} = 1.05552 > 1$,
        maximizing $\eta \mapsto \frac{c_3}{2}\eta(\ln(2/\eta) + 1) - \alpha_{\mathrm{ck}}\eta$
        at $\eta_* = 2 e^{-2\alpha_{\mathrm{ck}}/c_3}$ yields
        $\Delta\nu(\varepsilon)/\varepsilon \le \frac{A}{2\ln(20000)}(1/20000)^{\gamma_{\mathrm{ck}} - 1} \le 18.9367$.
        Finally, $\widetilde{h}_2(\varepsilon/2) \ge \frac{\varepsilon}{2}\ln(2/\varepsilon)$
        gives $c_3(\varepsilon)\widetilde{h}_2(\varepsilon/2)/\varepsilon \ge 325$,
        $1 + \rho - W\rho^2 \ge 2 - W = 35/32$, and
        $(255 - F_9(\rho))/(1 - \rho) \le F_9'(1) = 1152$, so~\eqref{eq:q9_ck_master}
        gives $\frac{F_9(\rho) - \E[F_9(T_\rho f)]}{1 - \rho} \ge 780 \cdot \frac{35}{32} + 325 - 18.9367 - 1152 \ge +7.1883 > 0$. \qed
\end{itemize}

\section{\texorpdfstring{\qnine{Proofs for the Base97 Relaxation, Stein-Kernel Bootstrap, and Moment Enclosures}}{Proofs for the Base97 Relaxation, Stein-Kernel Bootstrap, and Moment Enclosures}}
\label{app:q9_base97}

Throughout this appendix, $f_0 \colon \{-1, 1\}^{n-1} \to \{-1, 0, +1\}$,
$f_1 \colon \{-1, 1\}^{n-1} \to \{0, 1\}$, $f_0^2 + f_1 = 1$, $\E[f_0] = 0$,
$\beta = \E[f_1] \in [B_-, B_+]$, $\eta := (1 - \beta)/2$,
$L_0 = \sum_{i=2}^n a_i z_i$ ($a_i = \widehat{f_0}(\{i\}) \in [0, \beta]$),
$v = \E[L_0^2] \in [V_-, V_+]$, $s_j := \sum_{i=2}^n a_i^{2j}$,
$e_k(a^2) := \sum_{2 \le i_1 < \dots < i_k \le n} a_{i_1}^2 \cdots a_{i_k}^2$,
$Z_j := \sum_{i=2}^n a_i^j z_i$,
$u_1 := T_r \One_{\{f_0=+1\}} = \frac{1 - \bar{b} + \bar{a}}{2}$,
$u_2 := T_r \One_{\{f_0=-1\}} = \frac{1 - \bar{b} - \bar{a}}{2}$,
$\bar{a} = T_r f_0 = u_1 - u_2$, and $\bar{b} = T_r f_1 = 1 - u_1 - u_2$.
Table~\ref{tab:q9_banned_rows} lists the $12$ permanently hard-banned slots in
\texttt{exact\_q9.py} (any nonzero multiplier raises \texttt{ArithmeticError}).

\begin{table}[ht]
\centering
\caption{The $12$ permanently disabled and hard-forbidden multiplier slots in
\texttt{exact\_q9.py} (identically zero across every leaf of
\texttt{q9\_cover.json.gz} and both exterior section subcovers).}
\label{tab:q9_banned_rows}
\scriptsize
\setlength{\tabcolsep}{6pt}
\begin{tabular}{@{}lll@{}}
\toprule
Row Indices & Description & Reason for Hard Ban \\
\midrule
$38, 39, 67$ & Unused auxiliary contraction slots & Disabled for self-containedness (never invoked) \\
$68, 97$ & Unused lower-order auxiliary slots & Disabled for self-containedness (never invoked) \\
$69$--$75$ & Legacy affine-Khintchine slots (\texttt{exact\_envelope.py}) & Unused legacy interface; replaced by App.~\ref{app:q9_fourier} \\
\bottomrule
\end{tabular}
\end{table}

\subsection{Explicit Active Base97 Rows and Proof of Proposition~\ref{prop:q9_base97_valid}}
Recall $B_s = B_- + B_+$, $B_p = B_- B_+$, $B_m = B_s/2$, $V_m = (V_- + V_+)/2$,
$C_B(f_1) = B_s f_1 - B_p$ ($\beta^2 \le \E[C_B(f_1)]$), and the upper secant
$L_j(v) = s_j^* v + z_j^*$ of $v \mapsto v^j$ on $[V_-, V_+]$ ($s_j^* := (V_+^j - V_-^j)/(V_+ - V_-)$
or $j V_-^{j-1}$ if $V_+ = V_-$, $z_j^* := V_-^j - s_j^* V_-$).

\emph{Five equalities ($h_0$--$h_4$).} $\E[1] = 1$, $\E[\bar{b}] = \E[T_r f_1] = \E[f_1]$,
$\E[f_0 L_0] = \sum_{i=2}^n a_i^2 = v = \E[L_0^2]$, and self-adjointness gives
$\E[\bar{a} L_0] = \E[f_0 T_r L_0] = r v$. For $h_4$, expanding
$L_0^3 = (L_0^3)^{=3} + (3 v L_0 - 2 Z_3)$ gives
$T_r L_0^3 = r^3 L_0^3 + r(1 - r^2)(3 v L_0 - 2 Z_3)$; pairing with $f_0$ and
using $\E[f_0 Z_3] = s_2$ and $\E[L_0^4] = 3 v^2 - 2 s_2$ yields
$\frac{1}{3}\E[(\bar{a} - r^3 f_0)L_0^3 - r(1 - r^2) L_0^4] = 0$.

\emph{Box, Parseval, $W_1$-range, and McCormick rows (Rows $0$--$10$).}
$B_- \le \E[f_1] \le B_+$ (Rows~$0$--$1$), $V_- \le \E[L_0^2] \le V_+$
(Rows~$2$--$3$), $\E[f_1 + L_0^2] \le 1$ (Row~$4$),
$\E[L_0^2 + 2 B_m f_1] \le 29/32 + B_m^2$ (Row~$5$, $W_1 \le 29/32$),
$\E[-L_0^2 - B_s f_1] \le -2/5 - B_p$ (Row~$6$, $W_1 \ge 2/5$), and the four
McCormick relaxations of $\E[(\bar{b} - r^2 f_1) L_0^2] = (1 - r^2)\beta v$
(Rows~$7$--$10$, from $T_r(L_0^2 - v) = r^2(L_0^2 - v)$ and
$(\beta - B_\pm)(v - V_\pm) \gtrless 0$).

\emph{Six spectral energy rows (Rows $11$--$16$).} Termwise Fourier-degree
comparisons on $f_0$, $f_1$, $1 - f_1$, and $f = f_0 + x_1 f_1$ using
$\beta^2 \le \E[C_B(f_1)]$ yield:
\begin{align*}
  \E\bigl[\bar{a}^2 - r^2(1 - r^2) L_0^2 + r^4 f_1\bigr] &\le r^4, \\
  \E\bigl[\bar{a}^2 - r^2 f_0 \bar{a} - r^2(1 - r) L_0^2\bigr] &\le 0, \\
  \E\bigl[\bar{b}^2 - r f_1 \bar{b} - (1 - r) C_B(f_1)\bigr] &\le 0, \\
  \E\bigl[\bar{a}^2 + r^2\bar{b}^2 - r^2(1 - r^2)(C_B(f_1) + L_0^2)\bigr] &\le r^4, \\
  \tfrac{1}{4}\E\bigl[(1 - \bar{b})^2 + \bar{a}^2 - r\bigl((1 - f_1)(1 - \bar{b}) + f_0\bar{a}\bigr)
    - (1 - r)(1 - 2 f_1 + C_B(f_1))\bigr] &\le 0, \\
  \E\bigl[\bar{a}^2 + r^2\bar{b}^2 - r^2 f_0\bar{a} - r^3 f_1\bar{b}
    - r^2(1 - r)(C_B(f_1) + L_0^2)\bigr] &\le 0.
\end{align*}

\emph{Gaussian Rademacher even moments and $L_0^4, L_0^6$ rows (Rows $17$--$25$).}
For $j \in \{2, 3, 4, 5, 6\}$ (Rows~$17$--$21$), sub-Gaussian Rademacher
moments give $\E[L_0^{2j}]/(2j - 1)!! \le v^j \le \E[s_j^* L_0^2 + z_j^*]$.
From $\E[L_0^4] = 3 v^2 - 2 s_2 \ge \max(v^2, 3 v^2 - 2\beta^2 v)$ and
$\E[L_0^6] = 15 v^3 - 30 v s_2 + 16 s_3$ ($0 \le s_3 \le \beta^2 s_2$) follow
Rows~$22$--$25$:
\begin{align*}
  \E\bigl[-L_0^4 + (6 V_m - 2 B_+^2) L_0^2\bigr] &\le 3 V_m^2, &
  \E\bigl[-L_0^4 + 2 V_m L_0^2\bigr] &\le V_m^2, \\
  \tfrac{1}{15}\E\bigl[-L_0^6 + 15 V_- L_0^4 - 30 s_3^* L_0^2\bigr] &\le 2 z_3^*, \\
  \tfrac{1}{15}\E\bigl[L_0^6 + (8 B_-^2 - 15 V_+) L_0^4 + (90 V_m^2 - 24 B_+^2 s_2^*) L_0^2\bigr] &\le 4 V_m^3 + \tfrac{8}{5} B_+^2 z_2^*.
\end{align*}

\emph{Coupled quadratic-form spectral energies (Rows $26$--$37$).} For any
zero-mean $h$ on $\{-1,1\}^{n-1}$, Parseval gives
$\|T_r h\|_2^2 \le r \langle h, T_r h \rangle$ (and
$\|T_r h\|_2^2 \le r^2 \langle h, T_r h \rangle$ if $h^{=1} = 0$). Applying the
first to $h = f_1 - \beta + z(L_0^2 - v)$ for $z \in \{1/2, 1, 2, -1\}$ with
sign-appropriate McCormick corners $(B_0, V_0) \in \{(B_-, V_-), (B_+, V_+)\}$
($z > 0$) or $\{(B_-, V_+), (B_+, V_-)\}$ ($z = -1$) gives Rows~$26$--$33$:
\[
  \E\Bigl[\bar{b}^2 - r f_1 \bar{b} - (1 - r) C_B(f_1)
    - r^3(1 - r)\bigl(2 z(f_1 L_0^2 - B_0 L_0^2 - V_0 f_1 + B_0 V_0)
    + z^2(L_0^4 - 2 V_m L_0^2 + V_m^2)\bigr)\Bigr] \le 0.
\]
Applying the second to $h = f_0 - L_0 + z(L_0^3)^{=3}$ for
$z \in \{1/8, 1/4, 1/2, 1\}$ and bounding
$\|(L_0^3)^{=3}\|_2^2 = 36 e_3(a^2) = \frac{3}{4}(\E[L_0^6] - 3 v \E[L_0^4] + 2 v^3) \le \E[V_{3,\mathrm{up}}]$
with $V_{3,\mathrm{up}} := \frac{3}{4}(L_0^6 - 3 V_- L_0^4 + 2 L_3(L_0^2))$
gives Rows~$34$--$37$:
\[
  \E\!\left[\bar{a}^2 - r^2 f_0 \bar{a} - r^2(1 - r) L_0^2 - r^5(1 - r)\bigl(2 z(f_0 L_0^3 - L_0^4) + z^2 V_{3,\mathrm{up}}\bigr)\right] \le 0.
\]

\emph{Forward indicator hypercontractivity (Rows $40$--$49$).} Bonami--Beckner
hypercontractivity~\cite{Bonami1970,Beckner1975} gives
$\E[(u_1^k + u_2^k)/2] \le \eta^{k/(1+(k-1)r_0^2)}$ and
$\E[\bar{b}^k] \le \beta^{k/(1+(k-1)r_0^2)}$ ($k \in \{2, 3, 4, 6, 8\}$,
$r \in [0, r_0]$), linearized by exact convex upper secants on $[\mu_-, \mu_+]$.

\emph{Fourth/fifth conditional regressions and lower Rademacher moments (Rows $50$--$57$).}
Set $\Delta_v := (V_+ - V_-)/2$, $\Delta_\beta := (B_+ - B_-)/2$,
$k := r^3(1 - r^2)$, $k_2 := r^2(1 - r^2)$, $h_s := (1 - r^2)(1 - 3 r^2)$,
$h_a := (1 - r^2)(1 + 3 r^2)$, $\mathrm{cap}_3 := \sqrt{3 V_+^3}$, and
$d_{2,\mathrm{cap}} := V_+ \min(1, \sqrt{3 B_+})$ (outward-rounded via exact
integer \texttt{isqrt}), with error constants
$e_a := 20 B_+^2 \mathrm{cap}_3 + \Delta_v(10\,\mathrm{cap}_3 + \frac{15}{2} V_+^2)$,
$e_b := 8 B_+^2 d_{2,\mathrm{cap}} + 6\Delta_v d_{2,\mathrm{cap}}$,
$e_\beta := 3\Delta_\beta V_+^2$, and regression polynomials
\begin{align*}
  q_a &:= (\bar{a} - r^5 f_0) L_0^5 - 10 k V_m f_0 L_0^3 + \tfrac{5}{2} k V_m L_0^4 - \tfrac{1}{2} r(1 - r^2)(2 - 3 r^2) L_0^6, \\
  q_b &:= (\bar{b} - r^4 f_1) L_0^4 - 6 k_2 V_m f_1 L_0^2 - B_m h_s L_0^4.
\end{align*}
From $\E[L_0^2 Z_3^2] = v s_3 + 2 s_2^2 - 2 s_4 \le 3\beta^4 v^2$,
Cauchy--Schwarz gives $|\E[f_0 L_0^2 Z_3]| \le B_+^2 \mathrm{cap}_3$ and
$|\E[f_1 L_0 Z_3]| \le \sqrt{\E[f_1^2]\E[L_0^2 Z_3^2]} \le \sqrt{3\beta}\,\beta^2 v$,
while the complementary pairing yields
$|\E[(f_1 L_0) Z_3]| \le \sqrt{\E[f_1^2 L_0^2]\E[Z_3^2]} \le \sqrt{v s_3} \le \beta^2 v$
(since $f_1 \in \{0, 1\}$ and $\E[Z_3^2] = s_3 \le \beta^4 v$), together giving
$|\E[f_1 L_0 Z_3]| \le B_+^2 d_{2,\mathrm{cap}}$. Expanding $T_r L_0^5$ and
$T_r L_0^4$ by Fourier degree, substituting $s_2, s_3$ from $\E[L_0^4], \E[L_0^6]$,
and centering $v, \beta$ at $V_m, B_m$ proves Rows~$50$--$53$:
\begin{align*}
  \tfrac{1}{15}\E\bigl[q_a - 15 k s_3^* L_0^2\bigr] &\le k(z_3^* + \tfrac{1}{15} e_a), \\
  \tfrac{1}{15}\E\bigl[-q_a + 45 k V_m^2 L_0^2\bigr] &\le k(2 V_m^3 + \tfrac{1}{15} e_a), \\
  \tfrac{1}{3}\E\bigl[q_b - 6 k_2 B_+ s_2^* L_0^2\bigr] &\le \tfrac{1}{3}(6 k_2 B_+ z_2^* + k_2 e_b + h_a e_\beta), \\
  \tfrac{1}{3}\E\bigl[-q_b + 12 k_2 B_- V_m L_0^2\bigr] &\le \tfrac{1}{3}(6 k_2 B_- V_m^2 + k_2 e_b + h_a e_\beta).
\end{align*}
For $j = 3$, the exact identity $\E[L_0^6]/15 = v^3 - 2 v s_2 + \frac{16}{15} s_3 \ge v^3 - 2\beta^2 v^2$
gives $c_3 := 2$; for $j \in \{4, 5, 6\}$, retaining pairings of $j$ distinct
indices in $\E[L_0^{2j}]$ and bounding collisions by the union bound
$\binom{j}{2}\beta^2 v^{j-1}$ gives
$\E[L_0^{2j}]/(2j - 1)!! \ge j!\,e_j(a^2) \ge v^j - c_j\beta^2 v^{j-1}$ with
$c_j := \binom{j}{2}$. Linearizing $v^j \ge j V_m^{j-1} v - (j-1) V_m^j$ and
$v^{j-1} \le L_{j-1}(v)$ yields Rows~$54$--$57$:
\[
  \E\!\left[-\frac{L_0^{2j}}{(2j - 1)!!} + \bigl(j V_m^{j-1} - c_j B_+^2 s_{j-1}^*\bigr) L_0^2\right]
  \;\le\; (j - 1) V_m^j + c_j B_+^2 z_{j-1}^*.
\]

\emph{Combined degree-$3$/degree-$5$ chaos calibrations (Rows $58$--$66$).}
Applying $\|T_r h\|_2^2 \le r^2 \langle h, T_r h \rangle$ to
$h = f_0 - L_0 + z_3 (L_0^3)^{=3} + z_5 (L_0^5)^{=5}$ for
$(z_3, z_5) \in \{1/8, 1/4, 1/2\} \times \{-1/32, -1/16, -1/8\}$ with
$k_3 := r^5(1 - r)$, $k_5 := r^7(1 - r^3)$, $V_{5,\mathrm{up}} := 120 L_5(L_0^2)$
($\|(L_0^5)^{=5}\|_2^2 = 14400 e_5(a^2) \le 120 v^5$), and
$C_{5,\mathrm{lo}} := f_0 L_0^5 - 10 V_m f_0 L_0^3 + \frac{5}{2} V_m L_0^4 + \frac{3}{2} L_0^6 - 15 L_3(L_0^2) - e_a$ satisfying $\E[C_{5,\mathrm{lo}}] \le \E[f_0(L_0^5)^{=5}]$
(valid with $-2 k_5 z_5 > 0$ since $z_5 < 0$) yields Rows~$58$--$66$:
\[
  \E\!\left[(\bar{a}^2 - r^2 f_0 \bar{a} - r^2(1 - r) L_0^2)
    - k_3\bigl(2 z_3(f_0 L_0^3 - L_0^4) + z_3^2 V_{3,\mathrm{up}}\bigr)
    - k_5\bigl(2 z_5 C_{5,\mathrm{lo}} + z_5^2 V_{5,\mathrm{up}}\bigr)\right] \le 0.
\]

\emph{Twelve source moment enclosures, degree-$10$ Bernstein transfer, and five exclusions.}
For any fixed correlation $r \in [r_-, r_+]$ and upper anchor $r_0 \in [r_+, 1]$
($r_0 \le 15/16$ on $\Dcal$, $r_0 \le 42/100$ on
\texttt{exterior\_\allowbreak w1\_\allowbreak mid\_\allowbreak cover.json},
$r_0 \le 99/100$ on \texttt{exterior\_\allowbreak high\_\allowbreak rho\_\allowbreak cover.json}),
let $(\bar{a}, \bar{b}) := (T_r f_0, T_r f_1)$ remain evaluated at the
\emph{actual} correlation $r$. Because $F_9$ is convex,
$s \mapsto \frac{1}{2}\bigl(F_9(\bar{a} + s) + F_9(\bar{a} - s)\bigr)$ is even
and convex in $s$, giving the pointwise $r \le r_0$ monotonicity bridge
\[
  \frac{1}{2}\bigl(F_9(\bar{a} + r\bar{b}) + F_9(\bar{a} - r\bar{b})\bigr)
  \;\le\; \frac{1}{2}\bigl(F_9(\bar{a} + r_0\bar{b}) + F_9(\bar{a} - r_0\bar{b})\bigr).
\]
Normalize each valid inequality row at correlation $r$ as a nonpositive
residual $g_j^{(r)} := \mathrm{LHS}_j^{(r)} - \mathrm{RHS}_j^{(r)}$
($\E[g_j^{(r)}] \le 0$, with $r$-dependent scalar $\mathrm{RHS}$ terms in
Rows~$11, 14, 50\text{--}53$ entering the constant moment $1 \in [1, 1]$), and
let $U_r := \mu_0 + \sum_{i=1}^4 \mu_i h_i^{(r)} + \sum_j \lambda_j g_j^{(r)}$
denote a rational dual combination with unrestricted-sign equality multipliers
$\mu_0, \dots, \mu_4 \in \mathbb{Q}$ and nonnegative inequality multipliers
$\lambda_j \ge 0$, where $U_{r_0}$ replaces only the explicit polynomial
$r$-coefficients of $h_i^{(r)}, g_j^{(r)}$ by $r_0$ while keeping
$(\bar{a}, \bar{b}) = (T_r f_0, T_r f_1)$ evaluated at $r$. (All $r_0$-uniform
and box-uniform rows---specifically Base97 Rows~$40$--$49$ and all auxiliary
cuts from Appendices~\ref{app:q9_fourier}--\ref{app:q9_ell}---carry
$r$-independent coefficients across $[r_-, r_+]$ and contribute $0$ to
$U_{r_0} - U_r$.) Whenever the pointwise certificate
$\frac{1}{2}\bigl(F_9(\bar{a} + r_0\bar{b}) + F_9(\bar{a} - r_0\bar{b})\bigr) \le U_{r_0}$
holds, taking expectations at correlation $r$ yields the transfer chain
\[
  \E\bigl[F_9(T_r f)\bigr]
  \;\le\; \E[U_{r_0}]
  \;=\; \E[U_r] + \E[U_{r_0} - U_r]
  \;\le\; \mu_0 + \E[U_{r_0} - U_r].
\]
In $U_{r_0} - U_r$, all non-source noise cross-terms cancel pointwise across
every active Base97 row except Row~$15$, where
$g_{15}^{(r_0)} - g_{15}^{(r)} = \frac{r_0 - r}{4}\bigl((\bar{b} - f_1) - f_1\bar{b} - f_0\bar{a} + C_B(f_1)\bigr)$
cancels the remaining $\bar{b} - f_1$ term upon taking expectations via the
equality $h_1$ ($\E[\bar{b} - f_1] = 0$). Thus $\E[U_{r_0} - U_r]$ equals a
polynomial in $r$ (degree $\le 10$) times the following $12$ source and noise
moments. With
$v_t := \min(V_+, 1 - B_-)$, $e_t := \max(0, 1 - B_- - V_-)$, and
$m_{4,-} := \max(V_-^2, 3 V_-^2 - 2 B_+^2 V_+)$, Parseval, monotonicity in $r$,
Cauchy--Schwarz, and
\[
  \bigl|\E[f_0 L_0^3] - \E[L_0^4]\bigr|
  \;=\; \bigl|\E[(f_0 - L_0)(L_0^3)^{=3}]\bigr|
  \;\le\; \sqrt{6 e_t V_+^3}
\]
yield the outward-rounded \texttt{isqrt} enclosures:
\begin{align*}
  &1 \in [1, 1], \qquad \beta \in [B_-, B_+], \qquad v \in [V_-, V_+], \\
  &\E[\bar{b}^2] \in [B_-^2,\, B_+^2 + r_+^2 B_+(1 - B_+)], \qquad
   \E[f_1 \bar{b}] \in [B_-^2,\, B_+^2 + r_+ B_+(1 - B_+)], \\
  &\E[f_0 \bar{a}] \in [r_- V_-,\, r_+ v_t + r_+^2(1 - B_- - v_t)], \qquad
   \E[L_0^4] \in [m_{4,-},\, 3 V_+^2], \\
  &\E[L_0^6] \in [\max(V_-^3, 15 V_-^3 - 30 B_+^2 V_+^2),\, 15 V_+^3], \qquad
   \E[f_1 L_0^2] \in [0,\, V_+ \min(1, \sqrt{3 B_+})], \\
  &\E[f_1 L_0^4] \in [0,\, V_+^2 \min(3, \sqrt{105 B_+})], \qquad
   \E[f_0 L_0^5] \in [-\sqrt{45 V_+^5},\, \sqrt{45 V_+^5}], \\
  &\E[f_0 L_0^3] \in \bigl[\max(-\sqrt{3 V_+^3},\, m_{4,-} - \sqrt{6 e_t V_+^3}),\;
                        \min(\sqrt{3 V_+^3},\, 3 V_+^2 + \sqrt{6 e_t V_+^3})\bigr].
\end{align*}
Converting the scalar bound minus $F_9(r)$ and each moment coefficient into a
common degree-$10$ univariate Bernstein basis on $[r_-, r_+]$ and taking
$\max(z_k L, z_k U)$ per Bernstein coefficient $z_k$ yields a rigorous rational
upper bound on $\sup_{r \in [r_-, r_+]} (\E[U_{r_0}] - F_9(r))$. Finally, the
five non-Fourier exclusions in \texttt{exact\_q9.verify} follow directly:
(1)~\texttt{w1\_range}: $B_+^2 + V_+ < 2/5$ or $B_-^2 + V_- > 29/32$;
(2)~\texttt{source\_parseval}: $B_- + V_- > 1$;
(3)~\texttt{island\_khintchine}: $w_- := B_-^2 + V_- > B_+^2$ and
$\sqrt{w_-} > \frac{399}{500}(1 + B_+^2/\sqrt{w_-(w_- - B_+^2)})$
(contradicting Lemma~\ref{lem:q9_refined_stein}(1)); and
(4)--(5)~\texttt{refined}/\texttt{stein97}: requiring $B_+^2 < w_{\min} := \max(2/5, B_-^2 + V_-)$,
existence of $s \in \texttt{TS}$ with
$A V_- + D(B_-^2\One_{D \ge 0} + B_+^2\One_{D < 0}) > s^3/2$ under
Lemma~\ref{lem:q9_refined_stein}(2)--(3) (where $\texttt{TS}$,
$A := \frac{3}{2}s - \kappa > 0$, $C > 0$, and $D := A - C$ are defined in the
proof of Lemma~\ref{lem:q9_refined_stein} immediately below). (Note that these three Khintchine exclusions are
unconditional: since $C > 0$ implies $D < A$, any positive
\texttt{refined}/\texttt{stein97} exclusion forces
$B_-^2 + V_- > \min_{s \in \texttt{TS}} \frac{s^3/2}{\frac{3}{2}s - \kappa} \ge \kappa^2 = 0.636804 > 2/5$,
so $w_{\min} = B_-^2 + V_-$.) \qed

\subsection{Proof of Lemma~\ref{lem:q9_refined_stein} (Rows 76--96)}
Let $W_{-i} := W - u_i X_i$, $S_3 := \sum_i |u_i|^3$, $S_4 := \sum_i u_i^4$,
and let $z$ be an independent Peano-kernel variable on $[-|u_i|, |u_i|]$ with
density $\frac{3(u_i^2 - z^2)}{4 |u_i|^3}\,dz$. Let
$\psi_{\mathrm{St}}(x) := a_0 \int_0^\infty e^{-x t - t^2/2}\,dt - 1$ for
$x \ge 0$, extended oddly to $\R$, solve Stein's equation
$\psi'_{\mathrm{St}}(x) - x\psi_{\mathrm{St}}(x) = |x| - a_0$, and set
$\zeta_{\mathrm{St}}(x) := \psi'_{\mathrm{St}}(x) - |x| \in C^2(\R)$, which
satisfies $\zeta''_{\mathrm{St}}(x) = -a_0 h_{\mathrm{St}}(|x|) < 0$
everywhere.
\begin{enumerate}
  \item \emph{Stein decomposition and Peano identity:} Averaging over
        $X_i = \pm 1$ in
        $\E|W| - a_0 = \sum_i u_i^2 \E[\psi'_{\mathrm{St}}(W) - \frac{X_i}{u_i}\psi_{\mathrm{St}}(W)]$
        splits each coordinate into $\mathrm{Term\ I}_i + \mathrm{Term\ II}_i$,
        where $\mathrm{Term\ I}_i = \frac{|u_i|}{2}(1 - W_{-i}^2/u_i^2)_+$ and
        second-order Taylor with Peano remainder on $\zeta_{\mathrm{St}}$ gives
        $\mathrm{Term\ II}_i = -\frac{a_0 u_i^2}{3}\E_z[h_{\mathrm{St}}(|W_{-i} + z|)] \le 0$.
  \item \emph{Fej\'er majorization and reflection folding:} For Part~(1), drop
        $\mathrm{Term\ II}_i \le 0$; the Fej\'er kernel
        $K_a(y) := (\frac{\sin(a y)}{a y})^2 \ge 1 - \frac{a^2 y^2}{3}$ at
        $a = \frac{\pi}{4\delta}$ ($\pi^2 < 48$) satisfies
        $(1 - W_{-i}^2/u_i^2)_+ \le K_a(W_{-i})$ with Fourier support
        $[-\frac{\pi}{2\delta}, \frac{\pi}{2\delta}]$, where
        $0 \le \cos(u_j \xi) \le e^{-u_j^2 \xi^2/2}$, yielding
        $\E[K_a(W_{-i})] \le \frac{2 a_0 \delta}{\sqrt{1 - u_i^2}}$ and
        $\E|W| - a_0 \le a_0\frac{\delta}{\sqrt{1 - \delta^2}} S_3 \le a_0\frac{\delta^2}{\sqrt{1 - \delta^2}}$.
        For Parts~(2)--(3), doubling to $a = \frac{\pi}{2\delta}$
        ($T := 2 a = \pi/\delta$) still satisfies
        $K_a(y) \ge 1 - \frac{\pi^2}{12}\frac{y^2}{\delta^2} \ge 1 - \frac{y^2}{u_i^2}$
        (as $\pi^2 < 12$). Folding $\xi \mapsto T - \xi$ onto $[0, T/2]$ pairs
        triangle weights $(1 - \xi/T) + (\xi/T) = 1$, and for
        $t := \delta\xi \in [0, \pi/2]$ and $v_j := |u_j|/\delta \in [0, 1]$ we
        have $|\cos((\pi - t) v_j)| \le \cos(t v_j) \le e^{-u_j^2 \xi^2/2}$;
        integrating halves the bound to
        $\sum_i u_i^2 \E[\mathrm{Term\ I}_i] \le \frac{a_0\delta}{2\sqrt{1 - \delta^2}} S_3$.
  \item \emph{Part~(2):} Since $h'_{\mathrm{St}} < 0$ and
        $h''_{\mathrm{St}} > 0$ on $[0, \infty)$, Jensen's inequality with
        $\E|W_{-i} + z| \le \E|W| \le 1$ and the certified degree-$61$ Taylor
        lower bound on $t \in [0, 4]$ give
        $\E[h_{\mathrm{St}}(|W_{-i} + z|)] \ge h_{\mathrm{St}}(1) > 3/8$.
  \item \emph{Part~(3):} Each quartic minorant $p_j$ in
        Table~\ref{tab:q9_stein_minorants} satisfies $p_j(x) \le h_{\mathrm{St}}(x)$
        on $[0, 8]$ (exact rational Bernstein comparison against the odd
        degree-$181$ Taylor lower bound on $t \in [0, 5]$, $7$ nodes, depth $3$)
        and on $[8, \infty)$ ($c_j \le 128 d_j \implies p_j'(x) \le 0$ and
        $p_j(8) \le 0$). For every $|z| \le |u_i| \le \bar{\delta}$, symmetry
        gives $\E|W_{-i} + z| \le \E|W| \le M$,
        $\E[(W_{-i} + z)^2] \ge 1 - \bar{\delta}^2$, and
        $\E[(W_{-i} + z)^4] \le 3 - 2 u_i^4 \le 3$, yielding
        $\E[h_{\mathrm{St}}(|W_{-i} + z|)] \ge I$.
  \item \emph{$S_3$-maximization and linearization:} Combining Steps~(2)--(4)
        with $S_4 \ge S_3^2$ (Cauchy--Schwarz) gives
        $\E|W| - a_0 \le a_0(\frac{\delta}{2\sqrt{1-\delta^2}} S_3 - \frac{I}{3} S_3^2)$,
        which is nondecreasing on $S_3 \in [0, \delta]$ since $I \le 3/4$, hence
        maximizes at $S_3 = \delta$. Under $W_1(f) \ge 2/5$ and $B_+^2 < w_{\min} := \max(2/5, B_-^2 + V_-)$
        (Rows~$76$--$96$ are disabled to zero whenever $B_+^2 \ge w_{\min}$),
        applying $w := W_1(f) = \beta^2 + v \le \E|\beta x_1 + L_0|$ with
        $\bar{\delta}^2 := B_+^2/w_{\min} < 1$ yields
        $w^{3/2} \le \kappa w + C\beta^2$ (with $C = C_0$,
        $\kappa(C_0/2 - 1/8)$, and $\kappa(C_0/2 - I/3)$ respectively).
        Linearizing $w^{3/2} \ge \frac{3}{2} s w - \frac{1}{2} s^3$ at
        $w = s^2$ for the $7$ points
        $s \in \texttt{TS} := (5/8, 7/10, 3/4, 4/5, 17/20, 9/10, 19/20)$
        gives $A v + D\beta^2 \le s^3/2$ ($A := \frac{3}{2} s - \kappa > 0$,
        $D := A - C$); substituting the sign-correct linear bound on $\beta^2$
        ($\beta^2 \ge 2 B_m \beta - B_m^2$ when $D \ge 0$, and
        $\beta^2 \le C_B(\beta) = B_s\beta - B_p$ when $D < 0$) yields
        Rows~$76$--$96$. \qed
\end{enumerate}

\begin{table}[ht]
\centering
\caption{The $5$ exact rational quartic minorants
$p_j(x) = a_j - b_j x + c_j x^2 - d_j x^4 \le h_{\mathrm{St}}(x)$ in
\texttt{base\_modules/stein\_minorants.json}; column $\delta$ records the
reference $\bar{\delta}$ grid points used to generate $p_1, \dots, p_5$,
each globally valid on $[0, \infty)$ for the $\max_{1 \le j \le 5}$ in
Lemma~\ref{lem:q9_refined_stein}(3).}
\label{tab:q9_stein_minorants}
\tiny
\setlength{\tabcolsep}{2.2pt}
\begin{tabular}{@{}clllll@{}}
\toprule
$j$ & $\delta$ & $a_j$ & $b_j$ & $c_j$ & $d_j$ \\
\midrule
$1$ & $1/4$  & $40523026723/25000000000$   & $981304560813/500000000000$   & $722953396459/1000000000000$ & $6175058199/200000000000$ \\
$2$ & $3/10$ & $774734866271/500000000000$ & $1782976197519/1000000000000$ & $305862785659/500000000000$  & $22025384679/1000000000000$ \\
$3$ & $1/3$  & $1491735769901/1000000000000$ & $1645193723073/1000000000000$ & $66192524633/125000000000$   & $16271179549/1000000000000$ \\
$4$ & $2/5$  & $269582122727/200000000000$ & $660444910029/500000000000$   & $172437550127/500000000000$  & $155364383/25000000000$ \\
$5$ & $1/2$  & $2089518961/2000000000$     & $337662060057/500000000000$   & $0$                          & $0$ \\
\bottomrule
\end{tabular}
\end{table}

\section{\texorpdfstring{\qnine{Proofs for the Gaussian-Smoothed Fourier--Khintchine Theorem, Five Refinements, and Mode 4}}{Proofs for the Gaussian-Smoothed Fourier-Khintchine Theorem, Five Refinements, and Mode 4}}
\label{app:q9_fourier}

This appendix provides complete proofs of Theorem~\ref{thm:q9_fk},
Proposition~\ref{prop:q9_cos2pi}, Theorem~\ref{thm:q9_s4_lagrange}, the
coupled rows (Rows~$98$ and~$115$--$132$), the five certified Fourier
refinements, and the Mode~$4$ secant inversion and $\tilde{x}_V$ absorption
from Section~\ref{subsec:sec4_q9_engines}.

\subsection{Proof of Theorem~\ref{thm:q9_fk} and Rows 98, 115--132}
Let $Z \sim \Ncal(0, 1)$ be independent of $W$. By Jensen's inequality and
$\E|Z| = a_0$, $\E|W| \le \E|W + s Z| = (\E|W + s Z| - a_0\sigma) + a_0\sigma$.
Applying $|x| = \frac{1}{\pi}\int_{-\infty}^\infty \frac{1 - \cos(t x)}{t^2}\,dt$
to $W + s Z$ and $\sigma Z$ yields
\[
  \E|W + s Z| - a_0\sigma
  \;=\; \frac{2}{\pi}\int_0^\infty
        \frac{e^{-s^2 t^2/2}\bigl(e^{-t^2/2} - \prod_{i=1}^m \cos(u_i t)\bigr)}{t^2}\,dt.
\]
Split $[0, \infty) = [0, T_{\mathrm{cut}}] \cup [T_{\mathrm{cut}}, \infty)$. On
$[0, T_{\mathrm{cut}}]$, every $|u_i t| \le \pi/2$, so
$p_i := e^{u_i^2 t^2/2}\cos(u_i t) \in [0, 1]$ and
$1 - \prod_{i=1}^m p_i \le \sum_{i=1}^m (1 - p_i)$; extending each nonnegative
summand to $[0, \pi/(2|u_i|)]$ gives $\sum_i I_{\mathrm{body}}(u_i; s)$. On
$[T_{\mathrm{cut}}, \infty)$, the term $e^{-\sigma^2 t^2/2}$ integrates to
$I_{\exp}(T_{\mathrm{cut}}, \sigma^2) = \frac{2}{\pi}\bigl(\frac{e^{-\sigma^2 T_{\mathrm{cut}}^2/2}}{T_{\mathrm{cut}}} - \sqrt{\frac{\pi}{2}}\,\sigma\erfc(\frac{\sigma}{\sqrt{2}}T_{\mathrm{cut}})\bigr)$,
while weighted AM--GM ($\sum_i u_i^2 = 1$) gives
$|\prod_i \cos(u_i t)| \le \sum_i u_i^2 |\cos(u_i t)|^{1/u_i^2}$. Splitting
each $i$-th integral at $\pi/(2|u_i|) \ge T_{\mathrm{cut}}$ and using
$|\cos(u_i t)|^{1/u_i^2} \le e^{-t^2/2}$ on $[T_{\mathrm{cut}}, \pi/(2|u_i|)]$
produces the second copy of $I_{\exp}(T_{\mathrm{cut}}, \sigma^2)$ plus
$\sum_i I_{\cos}(u_i; s)$, proving~\eqref{eq:q9_fk_main}. Integrating the
certified bound
$1 - e^{x^2/2}\cos x \le \frac{x^4}{12} + \frac{x^6}{45} + \frac{43}{10000} x^8$
on $[0, \pi/2]$ (factor-wise Maclaurin lower bound $E_8(x) C_{10}(x) \le e^{x^2/2}\cos x$ on $[0, 3/4]$ and $256$-panel $80$-bit
\texttt{flint.arb} mean-value theorem on $[3/4, \pi/2]$) against
$t^{-2} e^{-\sigma^2 t^2/2}$ gives the polynomial bound on
$I_{\mathrm{body}}(u; s)/u^4$.

For monotonicity of $|u| \mapsto I_{\cos}(u; s)/u^4$, substituting
$\tau = |u| t$ gives
\[
  \frac{I_{\cos}(u; s)}{u^4}
  \;=\; \frac{2}{\pi}\int_{\pi/2}^\infty
        \tau^{-2}|u|^{-1}\exp\!\left(-\frac{A(\tau)}{u^2}\right)d\tau,
  \qquad A(\tau) \;:=\; \frac{s^2\tau^2}{2} - \ln|\cos\tau|.
\]
Since $\frac{d}{d|u|}(|u|^{-1} e^{-A/u^2}) = |u|^{-4}(2 A - u^2) e^{-A/u^2} \ge 0$
whenever $u^2 \le 2 A$, writing $\tau = k\pi + z$ ($k \ge 1$, $|z| < \pi/2$)
and using $-\ln(\cos z) \ge z^2/2$ yields
\[
  2 A(\tau)
  \;\ge\; s^2(k\pi + z)^2 + z^2
  \;\ge\; \inf_{z' \in \R}\bigl(s^2(\pi + z')^2 + (z')^2\bigr)
  \;=\; \frac{s^2\pi^2}{1 + s^2}
  \;=\; u_{\mathrm{mono}}^2,
\]
proving strict monotonicity on $(0, u_{\mathrm{mono}}]$.

\emph{Balanced odd-symmetrization and Rows 98, 115--132.} For the monotone
fibers $F_\pm(z) := f_0(z) \pm f_1(z) = f(\pm 1, z)$ on $\{-1, 1\}^{n-1}$
(means $\pm\beta$, $\widehat{F_\pm}(\{j\}) = a_j \pm \widehat{f_1}(\{j\}) \ge 0$,
so $|\widehat{f_1}(\{j\})| \le a_j \le \beta$), their balanced
odd-symmetrizations $\widetilde{F}_\pm(x_0, z) := x_0 F_\pm(x_0 z)$ have linear
parts $L_\pm(x_0, z) := \pm\beta x_0 + \sum_{j=2}^n (a_j \pm \widehat{f_1}(\{j\})) z_j$,
level-$1$ weights $w_\pm := W_1(\widetilde{F}_\pm) = \beta^2 + v + W_1(f_1) \pm \Delta_{01}$
with $\Delta_{01} := 2\sum_{j=2}^n a_j \widehat{f_1}(\{j\})$ (assuming
$\Delta_{01} \ge 0$ by $\pm$-symmetry, $|\Delta_{01}| \le \min(2\sqrt{v W_1(f_1)}, 1 - \beta^2 - v - W_1(f_1))$),
and fourth-moment sum
\begin{equation}\label{eq:q9_S4_tildeF_sum}
  S_4(\widetilde{F}_+) + S_4(\widetilde{F}_-)
  \;=\; 2\beta^4 + 2 S_4(f_0) + 12\sum_{j=2}^n a_j^2 \widehat{f_1}(\{j\})^2
        + 2\sum_{j=2}^n \widehat{f_1}(\{j\})^4.
\end{equation}
Applying Theorem~\ref{thm:q9_fk} to $W_\pm := L_\pm/\sqrt{w_\pm}$
(under the box-level guard
$\delta_\pm := \max(B_+, \min(2 B_+, 1 - B_-))/\sqrt{w_{\pm,\mathrm{lo}}} < 1$,
since $|\widehat{F_\pm}(\{j\})| \le \min(2 B_+, 1 - B_-)$ for $j \ge 2$ and
$|\widehat{\widetilde{F}_\pm}(\{0\})| = \beta \le B_+$) via
$\sqrt{w_\pm} \le \E|W_\pm|$ (together with the five refinements below) allows
\texttt{exact\_fourier\_w1d.py} to certify on $B \times V$ with 2D tilts
$(g_B, g_V)$: (1)~either $W_1(f_1) < 0$ (\texttt{excluded="fourier\_w1d"}) or
$W_1(f_1) + g_{B,w}(\beta - B_-) + g_{V,w}(v - V_-) \le w_{1d}^{\max}$;
(2)~$2 S_4(f_0) = 3 v^2 - \E[L_0^4] \ge d_0^{\min} + g_{B,d}(\beta - B_-) + g_{V,d}(v - V_-)$;
and (3)~for each $m_s \in \{2/5, 4/5, 7/5, 11/5, 7/2\}$,
$m_s W_1(f_1) - 2 S_4(f_0) + g_{B,s}(\beta - B_-) + g_{V,s}(v - V_-) \le U_s$.
Parseval on $f_1$ ($\E[f_1^2] = \beta = \beta^2 + \sum_{k \ge 1} W_k(f_1)$)
then gives uniformly on $r \in [0, r_0]$:
\begin{itemize}
  \item \emph{Row $98$ ($\bar{b}^2$):}
        $\E[\bar{b}^2] \le (1 - r_0^4)\beta^2 + r_0^4\beta + (r_0^2 - r_0^4) W_1(f_1)$,
        linearizing $\beta^2 \le B_s\beta - B_p$ to
        $\E[\bar{b}^2 - m_w f_1 + (r_0^2 - r_0^4)(g_{B,w} f_1 + g_{V,w} L_0^2)] \le z_w$,
        with $m_w := (1 - r_0^4) B_s + r_0^4$ and
        $z_w := -(1 - r_0^4) B_p + (r_0^2 - r_0^4)(w_{1d}^{\max} + g_{B,w} B_- + g_{V,w} V_-)$.
  \item \emph{Row $115$ ($\bar{b}^2 - r_0^2 f_1\bar{b}$):}
        $\E[\bar{b}^2 - r_0^2 f_1\bar{b}] = (1 - r_0^2)\beta^2 + r(r - r_0^2)W_1(f_1) + \sum_{k \ge 2} r^k(r^k - r_0^2)W_k(f_1) \le (1 - r_0^2)\beta^2 + r_0^2(1 - r_0) W_1(f_1)$ (using convexity of $r \mapsto r(r - r_0^2)$ on $[0, r_0]$, then linearizing $\beta^2 \le B_s\beta - B_p$ and substituting~(1) as in Row~$98$).
  \item \emph{Row $116$ ($f_1\bar{b}$):}
        $\E[f_1\bar{b}] \le (1 - r_0^2)\beta^2 + r_0^2\beta + (r_0 - r_0^2) W_1(f_1)$.
  \item \emph{Rows $117$--$132$:} Row~$117$ enforces
        $\E[L_0^4 - 3(V_- + V_+) L_0^2 + g_{B,d} f_1 + g_{V,d} L_0^2] \le -3 V_- V_+ - d_0^{\min} + g_{B,d} B_- + g_{V,d} V_-$,
        and Rows~$118$--$132$ substitute the coupled $(W_1(f_1), 2 S_4(f_0))$
        bound~(3) (with $2 S_4(f_0) \le 3(V_- + V_+)v - 3 V_- V_+ - \E[L_0^4]$)
        into Rows~$115$, $98$, and~$116$ across all five slopes $m_s$
        (slots $118 + 3k$, $119 + 3k$, $120 + 3k$ for $k = 0, \dots, 4$
        indexing $m_s \in \{2/5, 4/5, 7/5, 11/5, 7/2\}$, respectively). \qed
\end{itemize}

\subsection{Five Certified Fourier Refinements}
In \texttt{exact\_fourier\_w1d.py}, certified leaves are dispatched across five
\texttt{w1d\_tilt} modes: mode~$0$ uses no tilted Fourier constraints,
modes~$1$--$3$ invoke progressively stronger 2D-tilted Fourier--Khintchine and
Cosine-Lattice certificates built from Theorem~\ref{thm:q9_fk}, Refinements~$1$--$5$
below, and Proposition~\ref{prop:q9_cos2pi}, and mode~$4$ invokes the
minority-fiber two-point Gaussian Neyman--Pearson / $S_4$-Lagrange engine of
Theorem~\ref{thm:q9_s4_lagrange}. Set
$A := a_0(\sigma - 1) + 2 I_{\exp}(T_{\mathrm{cut}}, \sigma^2)$, $c_A := a_0 + A$,
$P_{\mathrm{body}}(u; s) := \frac{a_0}{\sigma^3}\bigl(\frac{1}{12} + \frac{u^2}{15\sigma^2} + \frac{15 \cdot 43}{10000}\frac{u^4}{\sigma^4}\bigr)$
(the strictly increasing polynomial majorant of $I_{\mathrm{body}}(u; s)/u^4$
from Theorem~\ref{thm:q9_fk}),
$\Gamma_{\mathrm{fk}}(u; s) := (I_{\mathrm{body}}(u; s) + I_{\cos}(u; s))/u^4 \le \overline{\Gamma}_{\mathrm{fk}}(u; s) := P_{\mathrm{body}}(u; s) + I_{\cos}(u; s)/u^4$,
and let $M_{\mathrm{free}}(u_B, s)$ be any certified upper bound on
$\sup_{u \in (0, u_B]} \Gamma_{\mathrm{fk}}(u; s)$ (for $u_B \le u_{\mathrm{mono}}$
one may take $\overline{\Gamma}_{\mathrm{fk}}(u_B; s)$, by Theorem~\ref{thm:q9_fk}'s
strict monotonicity of both $P_{\mathrm{body}}(\cdot; s)$ and $I_{\cos}(\cdot; s)/u^4$ on
$(0, u_{\mathrm{mono}}]$; the verifier \texttt{M\_free\_arb} sums a five-panel
\texttt{arb} supremum bound of $I_{\mathrm{body}}(u; s)/u^4$ over $(0, u_B]$, each
panel integrating the polynomial majorant of Theorem~\ref{thm:q9_fk}, and a
supremum bound of $I_{\cos}(u; s)/u^4$ that is exact at $u_B$ when
$u_B \le u_{\mathrm{mono}}$ and panel-wise on $(u_{\mathrm{mono}}, u_B]$ otherwise, so
no monotonicity of $I_{\mathrm{body}}(\cdot; s)/u^4$ itself is used;
with per-side variance bounds $w_\pm \in [w_{\pm,\mathrm{lo}}, w_{\pm,\mathrm{hi}}]$
and all divisions strictly on positive interval lower bounds $w_{\pm,\mathrm{lo}}, v_{\mathrm{lo}} > 0$):
\begin{enumerate}
  \item \emph{\texttt{SPLIT}:} On each side $\pm$, with per-side cutoff
        $u_B := B_+/\sqrt{w_{\pm,\mathrm{lo}}}$, the side-specific excess budgets
        $x_\pm := \sum_{j=2}^n (a_j \pm \widehat{f_1}(\{j\}) - B_+)_+^2$
        satisfy $x_+ + x_- \le W_1(f_1)$ and
        $(|u_j| - u_B)_+^2 w_\pm \le (a_j \pm \widehat{f_1}(\{j\}) - B_+)_+^2$
        for every $j \ge 2$ (while the $x_0$-coordinate satisfies
        $|u_0| = \beta/\sqrt{w_\pm} \le u_B$ and contributes~$0$). When
        $u_B \ge \delta$, set $M_{\mathrm{eff}} := M_{\mathrm{free}}(\delta, s)$
        and $E_2 := 0$; when $u_B < \delta$, taking
        $\gamma > 1$ and $M_{\mathrm{eff}} := \gamma M_{\mathrm{free}}(u_B, s)$
        makes $(\Gamma_{\mathrm{fk}}(u; s) - M_{\mathrm{eff}})_+$ vanish on a
        right neighborhood of $u_B$, so
        $E_2 := \sup_{u \in (u_B, \delta]} \frac{(\Gamma_{\mathrm{fk}}(u; s) - M_{\mathrm{eff}})_+ u^4}{(u - u_B)^2} < \infty$,
        and an upper bound on $E_2$ is certified over $8$ \texttt{arb} panels from
        the same majorants (the verifier accepts any $\gamma \ge 1$ and enforces
        finiteness directly, discarding the witness if the panel adjacent to
        $u_B$ exceeds $M_{\mathrm{eff}}$). This yields
        $S_4(\widetilde{F}_\pm) \ge \frac{w_\pm^{5/2} - c_A w_\pm^2}{M_{\mathrm{eff}}} - e_\pm x_\pm$
        ($e_\pm := w_{\pm,\mathrm{hi}} E_2 / M_{\mathrm{eff}}$), incurring at most
        $-\max(e_+, e_-)\,W_1(f_1)$ upon summing both sides.
  \item \emph{$m$-\texttt{BIG}:} On each side $\pm$, separating the $m \in \{1, 2\}$ largest
        coordinates of $W_\pm$ from the small set $S_{\mathrm{sm}}$ with
        variance $w_{\mathrm{sm}} := 1 - v_{\mathrm{big}} \ge w_{\mathrm{sm,lo}} > 0$
        ($v_{\mathrm{big}} \le \min(4 m B_+^2, (\sqrt{m} B_+ + \sqrt{x_\pm})^2)/w_{\pm,\mathrm{lo}}$,
        $h := |u_{(m+1)}| \le \min(2 B_+, B_+ + \sqrt{x_\pm/(m+1)})/\sqrt{w_{\pm,\mathrm{lo}}}$),
        retaining all coordinates on $[0, T_{\mathrm{cut}}]$ with
        $T_{\mathrm{cut}} = \pi/(2\delta)$ and dropping the $m$ largest factors
        on $[T_{\mathrm{cut}}, \infty)$ replaces the second
        $I_{\exp}(T_{\mathrm{cut}}, \sigma^2)$ by
        $I_{\exp}(T_{\mathrm{cut}}, w_{\mathrm{sm,lo}} + s^2)$ and leaves tail
        terms $u_i^4 Q(w_{\mathrm{sm}}; u_i, s)$, where
        \[
          Q(w_{\mathrm{sm}}; u_i, s)
          \;:=\; \frac{2}{\pi w_{\mathrm{sm}} u_i^2}
                 \int_{\pi/(2|u_i|)}^\infty e^{-s^2 t^2/2}
                 \frac{|\cos(u_i t)|^{w_{\mathrm{sm}}/u_i^2}}{t^2}\,dt.
        \]
        Since both $1/w_{\mathrm{sm}}$ and $|\cos(u_i t)|^{w_{\mathrm{sm}}/u_i^2}$
        are nonincreasing in $w_{\mathrm{sm}} > 0$, substituting
        $\tilde{t} := \sqrt{w_{\mathrm{sm,lo}}}\,t$ after bounding at
        $w_{\mathrm{sm,lo}}$ gives
        $Q(w_{\mathrm{sm}}; u_i, s) \le Q(w_{\mathrm{sm,lo}}; u_i, s)$,
        which equals $w_{\mathrm{sm,lo}}^{-3/2} I_{\cos}(\hat{u}_i; s')/\hat{u}_i^4$,
        with $|\hat{u}_i| := |u_i|/\sqrt{w_{\mathrm{sm,lo}}} \le h/\sqrt{w_{\mathrm{sm,lo}}}$
        and $s' := s/\sqrt{w_{\mathrm{sm,lo}}}$. Bounding $x_\pm$ by the panel
        cap $x_b \ge W_1(f_1)$, retaining all coordinates in the body majorant
        $M_{\mathrm{body}}(\delta, s)$, and taking a panel-wise upper envelope
        $M_{\cos,\mathrm{big}}$ of $I_{\cos}(\hat{u}; s')/\hat{u}^4$ on
        $(0, h/\sqrt{w_{\mathrm{sm,lo}}}]$ whenever $h/\sqrt{w_{\mathrm{sm,lo}}} > u_{\mathrm{mono}}(s')$
        gives $S_4(\widetilde{F}_\pm) \ge \frac{w_\pm^{5/2} - c_{A,\mathrm{big}} w_\pm^2}{M_{\mathrm{body}}(\delta, s) + w_{\mathrm{sm,lo}}^{-3/2} M_{\cos,\mathrm{big}}}$
        with $c_{A,\mathrm{big}} := a_0\sigma + I_{\exp}(T_{\mathrm{cut}}, \sigma^2) + I_{\exp}(T_{\mathrm{cut}}, w_{\mathrm{sm,lo}} + s^2)$.
  \item \emph{\texttt{NEW\_c} boxcar-averaged Neyman--Pearson:} Under $V_- > 0$
        and $\delta := B_+/\sqrt{V_-} < 1$, for $0 \le a < b$ and the convex
        function $\psi_{a,b}(w) := \frac{1}{b-a}\int_a^b (|w| - m)_+\,dm$,
        Neyman--Pearson on $f_0 \in \{-1, 0, +1\}$ ($\E|f_0| = 1 - \beta$) and
        Jensen's inequality for Gaussian smoothing ($W_0 := L_0/\sqrt{v}$,
        $Z \sim \Ncal(0, 1)$ independent, $\sigma = \sqrt{1 + s^2}$) give
        $\sqrt{v} \le \frac{a+b}{2}(1 - \beta) + \E[\psi_{a,b}(W_0)] \le \frac{a+b}{2}(1 - \beta) + \E[\psi_{a,b}(W_0 + s Z)]$.
        Writing $\phi_{\mathrm{G}}$ for the standard normal density gives
        $\E[\psi_{a,b}(\sigma Z)] = \frac{\widetilde{G}(b) - \widetilde{G}(a)}{b - a}$
        ($\widetilde{G}(m) := \sigma m\phi_{\mathrm{G}}(m/\sigma) - (m^2 + \sigma^2)\Phi(-m/\sigma)$)
        and the exact Fourier identity
        $\E[\psi_{a,b}(W_0 + s Z)] - \E[\psi_{a,b}(\sigma Z)] = \frac{2}{\pi}\int_0^\infty K_{a,b}(t)\,e^{-s^2 t^2/2}\bigl(e^{-t^2/2} - \prod_{j=2}^n \cos(u_j t)\bigr)\,dt$
        with $u_j := a_j/\sqrt{v}$ and
        $K_{a,b}(t) = \frac{\cos(\mu t)\sinc(h t)}{t^2}$ ($\mu = \frac{a+b}{2}$,
        $h = \frac{b-a}{2}$, unnormalized $\sinc(x) := (\sin x)/x$, satisfying
        $|K_{a,b}(t)| \le \min(t^{-2}, \frac{2}{(b-a)t^3})$). Splitting
        $[0, \infty) = [0, T_{\mathrm{cut}}] \cup [T_{\mathrm{cut}}, \infty)$
        bounds the body via $K_{a,b}(t)_+$ and telescoping in $\sum_{j : a_j > 0} u_j^4 = S_4(f_0)/v^2$
        and bounds the tail via $|K_{a,b}(t)| \le \frac{2}{(b-a)t^3}$ against
        $e^{-s^2 t^2/2}\bigl(e^{-t^2/2} + \sum_{j \ge 2 : a_j > 0} u_j^2 |\cos(u_j t)|^{1/u_j^2}\bigr)$;
        splitting each $j$ ($a_j > 0$) at $\pi/(2|u_j|) \ge T_{\mathrm{cut}}$,
        the inner interval $[T_{\mathrm{cut}}, \pi/(2|u_j|)]$ satisfies
        $|\cos(u_j t)|^{1/u_j^2} \le e^{-t^2/2}$ and contributes a second copy
        of the exponential tail integral (giving
        $I_{\exp,\mathrm{tot}}^{(a,b)} := \frac{4}{\pi}\int_{T_{\mathrm{cut}}}^\infty |K_{a,b}(t)| e^{-\sigma^2 t^2/2}\,dt \le \min\bigl(2 I_{\exp}(T_{\mathrm{cut}}, \sigma^2),\, \frac{8}{\pi(b-a)}\int_{T_{\mathrm{cut}}}^\infty t^{-3} e^{-\sigma^2 t^2/2}\,dt\bigr)$),
        while on $[\pi/(2|u_j|), \infty)$ substituting $\tau = |u_j| t$ yields
        $\frac{4 u_j^2}{\pi(b-a)}\int_{\pi/(2|u_j|)}^\infty t^{-3} e^{-s^2 t^2/2}|\cos(u_j t)|^{1/u_j^2}\,dt = u_j^4\cdot \frac{4}{\pi(b-a)}\int_{\pi/2}^\infty \tau^{-3}\exp\bigl(-\frac{s^2\tau^2/2 - \ln|\cos\tau|}{u_j^2}\bigr)\,d\tau$,
        which is strictly increasing in $|u_j|$ on all of $(0, \infty)$ (hence
        upper-bounded at $\delta$ by $M_{\cos}^{(a,b)}(\delta, s)$); combining
        with the certified body majorant $M_{\mathrm{body}}^{(a,b)}(\delta, s)$
        from the polynomial bound of Theorem~\ref{thm:q9_fk} yields
        $2 S_4(f_0) \ge 2 v^2 \frac{\sqrt{v} - \mu(1 - \beta) - \E[\psi_{a,b}(\sigma Z)] - I_{\exp,\mathrm{tot}}^{(a,b)}}{M_{\mathrm{body}}^{(a,b)}(\delta, s) + M_{\cos}^{(a,b)}(\delta, s)}$,
        isolating a direct $2 S_4(f_0)$ lower bound independent of $W_1(f_1)$.
  \item \emph{Convex-tangent pairs on $\phi_{\mathrm{sp}}(u) := u^{5/2} - c_A u^2$:}
        Using common $(c_A, M_{\mathrm{eff}})$ computed at the shared variance
        floor $w_{\mathrm{lo}} := \min(w_{+,\mathrm{lo}}, w_{-,\mathrm{lo}}) > 0$
        so that $M_{\mathrm{eff}}(S_4(\widetilde{F}_+) + S_4(\widetilde{F}_-)) \ge \phi_{\mathrm{sp}}(w_+) + \phi_{\mathrm{sp}}(w_-) - w_{\mathrm{hi}} E_2 W_1(f_1)$
        holds prior to dividing by $M_{\mathrm{eff}} > 0$ (even if $\phi_{\mathrm{sp}}(w_-) < 0$):
        for the midpoint $\bar{w} := (w_+ + w_-)/2 = \beta^2 + v + W_1(f_1) \in [\bar{w}_{\mathrm{lo}}, \bar{w}_{\mathrm{hi}}]$
        (distinct from the per-side bounds $w_\pm$ above), $0 \le D_0 \le \Delta_{01} \le D_1$,
        and $u_{\mathrm{lo}} := \bar{w}_{\mathrm{lo}} - D_1 > 1/4$: whenever
        $\phi''_{\mathrm{sp}}(u) = \frac{15}{4}\sqrt{u} - 2 c_A \ge 0$ on
        $[u_{\mathrm{lo}}, 1]$ and
        $\phi'_{\mathrm{sp}}(\bar{w}_{\mathrm{lo}} + D_0) + \phi'_{\mathrm{sp}}(\bar{w}_{\mathrm{lo}} - D_0) \ge 0$,
        convexity in $(\bar{w}, \Delta_{01})$ gives
        $\phi_{\mathrm{sp}}(\bar{w} + \Delta_{01}) + \phi_{\mathrm{sp}}(\bar{w} - \Delta_{01}) \ge \phi_{\mathrm{sp}}(\bar{w}_{\mathrm{lo}} + D_0) + \phi_{\mathrm{sp}}(\bar{w}_{\mathrm{lo}} - D_0) + (\phi'_{\mathrm{sp}}(\bar{w}_{\mathrm{lo}} + D_0) + \phi'_{\mathrm{sp}}(\bar{w}_{\mathrm{lo}} - D_0))(\bar{w} - \bar{w}_{\mathrm{lo}})$.
  \item \emph{5-vertex polygon maximization, $g_{\mathrm{loc}} = m_s + 1$, and 2D plane fitting:}
        Putting $\Delta w_0 := (\beta^2 + v) - (B_-^2 + V_-) \in [0, \Delta w_{0,\max}]$
        (which converts linearly via
        $\Delta w_0 = (\beta^2 - B_-^2) + (v - V_-) \ge 2 B_-(\beta - B_-) + (v - V_-)$)
        and $\tilde{x} := W_1(f_1) + \Delta w_0$, on each panel $[x_a, x_b]$
        the feasible polygon
        $\{(\tilde{x}, \Delta w_0) : x_a \le \tilde{x} \le x_b,\; 0 \le \Delta w_0 \le \min(\Delta w_{0,\max}, \tilde{x})\}$
        has at most $5$ exact rational vertices where any affine objective
        maximizes; for any slope $m_s$, choosing $g_{\mathrm{loc}} = m_s + 1$ cancels the $W_1(f_1)$
        slack via $m_s W_1(f_1) - 2 S_4(f_0) + (m_s + 1)\Delta w_0 = m_s\tilde{x} - 2 S_4(f_0) + \Delta w_0$.
        Across up-to-$2 \times 2$ subcells $[b_i, b_{i+1}] \times [v_j, v_{j+1}]$
        of $B \times V$ with certified subcell upper bounds $U_{ij}$,
        \texttt{\_fit\_2d\_plane\_exact\_q} certifies exact rational coefficients
        $(u_0, g_B, g_V)$ satisfying
        $u_0 - g_B(\beta - B_-) - g_V(v - V_-) \ge U_{ij}$ (equivalently
        $U_{ij} + g_B(\beta - B_-) + g_V(v - V_-) \le u_0$) at all four corners
        of every subcell (hence uniformly on $B \times V$ by affinity; for lower
        bounds $2 S_4(f_0) \ge L_{ij}$ it fits $U_{ij} := -L_{ij}$ and sets
        $d_0^{\min} := -u_0$, keeping $(g_{B,d}, g_{V,d}) := (g_B, g_V)$).
\end{enumerate}

\subsection{Proof of Proposition~\ref{prop:q9_cos2pi}}
Since $f_0 \in \{-1, 0, +1\} \subseteq \Z$,
$1 - \cos(2\pi y) = 2\sin^2(\pi(y - f_0)) \le 2\pi^2(y - f_0)^2$ for all
$y \in \R$; taking expectations with $\E[(f_0 - L_0)^2] = 1 - \beta - v \le 1 - B_- - V_-$
gives~\eqref{eq:q9_cos2pi_pmin}. For $a \in [0, 1/4]$,
$0 \le \cos(2\pi a) \le e^{-2\pi^2 a^2}$; for $a \in (1/4, 3/4)$,
$\cos(2\pi a) < 0$, so $P_{\min} > 0$ forces $k = |A|$ to be even. Setting
$\phi_{\cos}(u) := -\ln(-\cos(2\pi\sqrt{u}))$ on $(1/16, 9/16)$ and
$s := 2\pi\sqrt{u} \in (\pi/2, 3\pi/2)$ gives
$\phi''_{\cos}(u) = \frac{\pi}{2 u^{3/2}\cos^2 s}(s - \frac{1}{2}\sin(2s)) > 0$,
so Jensen on $A$ yields $\prod_{j \in A}(-\cos(2\pi a_j)) \le (-\cos(2\pi\sqrt{U/k}))^k$
and $\prod_{j \notin A}\cos(2\pi a_j) \le \exp(-2\pi^2\max(0, V_- - U))$,
proving $\prod_{j=2}^n \cos(2\pi a_j) \le \mathcal{G}_k(U)$. To exclude $k$ or extract a certified threshold $U_{\mathrm{lb}}(k) \in (k/16, U_{\max}(k)]$
with $\mathcal{G}_k < P_{\min}$ on $(k/16, U_{\mathrm{lb}}(k)]$, we test three
regime intervals covering $(k/16, U_{\max}(k)]$: (i)~on
$(k/16, \min(k/4, U_{\max}(k))]$, $\mathcal{G}_k$ is strictly increasing, so a
right-endpoint check excludes this interval if $\mathcal{G}_k < P_{\min}$ and
otherwise exact rational bisection extracts $U_{\mathrm{lb}}(k)$;
(ii)~on the competing-monotonicity interval $(k/4, \min(V_-, U_{\max}(k))]$
(when $k/4 < \min(V_-, U_{\max}(k))$, where the cosine factor decreases and the exponential factor
increases), partitioning into $16$ uniform sub-panels $[t_a, t_b]$ tests the
monotone-separated upper bound
$(-\cos(2\pi\sqrt{t_a/k}))^k \exp(-2\pi^2(V_- - t_b)) < P_{\min}$ to rule out
panels below $P_{\min}$ (extending $U_{\mathrm{lb}}(k)$ across all excluded
initial panels); and (iii)~on $[\max(k/4, V_-), U_{\max}(k)]$ (when
$\max(k/4, V_-) \le U_{\max}(k)$), $\mathcal{G}_k$
is strictly decreasing, so a left-endpoint check rules out the upper tail when
$< P_{\min}$. Any surviving even $k \ge 2$ satisfies
$S_4(f_0) \ge U_{\mathrm{lb}}(k)^2/k$ by Cauchy--Schwarz on $A$ (pruned if
$U_{\mathrm{lb}}(k)^2/k > B_+^2 V_+$, since $S_4(f_0) \le \beta^2 v \le B_+^2 V_+$),
and excluding $k = 0$ via $\exp(-2\pi^2 V_-) < P_{\min}$ yields either a
positive box-wide bound or full box exclusion. \qed

\subsection{Proof of Theorem~\ref{thm:q9_s4_lagrange} and Mode 4 Secant Inversion}
\emph{Step 1 (Audited exponential body lemma).} On $[0, \pi/2]$,
$0 \le e^{-x^2/2} - \cos x \le \frac{1}{12} x^4 e^{-x^2/5}$ (alternating Maclaurin
truncations of degrees $(4, 3, 3)$ on $[0, 1/2]$ and $128$-panel \texttt{flint.arb} mean-value theorem on
$[1/2, \pi/2]$). Telescoping $e^{-t^2/2} - \prod_{j=1}^m \cos(u_j t)$ with
$0 \le \cos(u_j t) \le e^{-u_j^2 t^2/2}$ on $t \in [0, T_{\mathrm{cut}}]$ and
$\frac{1 - u_j^2}{2} + \frac{u_j^2}{5} \ge \frac{1 - \frac{3}{5}\delta^2}{2}$
gives
$0 \le e^{-t^2/2} - \prod_j \cos(u_j t) \le \frac{1}{12} S t^4 \exp\bigl(-\frac{1 - \frac{3}{5}\delta^2}{2} t^2\bigr)$.

\emph{Step 2 ($S_4$-Lagrange dual cosine-tail bound).} Putting $q_j := u_j^2$
($\sum q_j = 1$, $\sum q_j^2 = S$) and adding/subtracting $\lambda S$ gives
\[
  \prod_j |\cos(u_j t)| \;\le\; \exp\bigl(\lambda S + H_\lambda(t)\bigr),
  \qquad
  H_\lambda(t) \;:=\; \sup_{q \in (0, \delta^2]}\!\left(\frac{\ln|\cos(\sqrt{q}\,t)|}{q} - \lambda q\right).
\]
On $t \in [t_a, t_b]$: the $k = 0$ lobe $x = \sqrt{q}\,t \in (0, \pi/2]$
satisfies $\frac{\ln|\cos x|}{q} - \lambda q \le -t_a^2/2$. On each reached left
half-lobe $x \in [(k - \frac{1}{2})\pi,\, \min(k\pi, \delta t_b)]$
($1 \le k \le \lfloor \delta t_b/\pi + 1/2 \rfloor$),
setting $z := k\pi - x \in [0, \pi/2]$ and using
$\ln(\cos z) \le -\frac{1}{2} z^2 - \frac{1}{12} z^4$ gives
$\frac{\ln|\cos x|}{q} - \lambda q \le -\psi_k(x)$, where
\[
  \psi_k(x) \;:=\; \frac{t_a^2}{2}\!\left(\frac{k\pi}{x} - 1\right)^2
                   + \frac{t_a^2}{12}\!\left(\frac{(k\pi - x)^2}{x}\right)^2
                   + \frac{\lambda}{t_b^2} x^2.
\]
With $A := k\pi > 3$ and $u := x/A > 0$,
$\psi_k''(x) = \frac{t_a^2 A^2}{6 x^4}(18 - 12 u + A^2(u - 1)^2(u^2 + 2u + 3)) + \frac{2\lambda}{t_b^2} > 0$
on all of $(0, \infty)$ (for $u \le 3/2$ both terms are nonnegative and cannot
vanish simultaneously; for $u > 3/2$, $18 - 12 u + \frac{9}{4}(u^2 + 2 u + 3) = \frac{9}{4}(u - \frac{5}{3})^2 + \frac{37}{2} > 0$),
so $\psi_k$ is strictly convex everywhere and bounded below by any supporting
tangent line. Every right half-lobe $x \in (k\pi, (k + \frac{1}{2})\pi)$ is
dominated by $-\lambda(k\pi)^2/t_b^2 = -\psi_k(k\pi)$, giving
\[
  \sup_{t \in [t_a, t_b]} H_\lambda(t)
  \;\le\; \max\!\Bigl(-t_a^2/2,\;
          \max_{1 \le k \le \lfloor \delta t_b/\pi + 1/2 \rfloor}
          \bigl(-\min_{x \in [(k - \frac{1}{2})\pi,\, \min(k\pi, \delta t_b)]}\psi_k(x)\bigr)\Bigr)
\]
(with the inner maximum vacuously $-\infty$ when $\delta t_b < \pi/2$).

\emph{Step 3 (Two-point Gaussian Neyman--Pearson and exact panel integrals).}
For all $w, M \in \R$, checking $h \in \{-1, 0, +1\}$ verifies
$h w \le M|h| + (w - M)_+ + (-w - M)_+$; averaging over $M \sim \nu$ yields
$\E[h W] \le p\,\mu + \E[\Phi_{\mu,\Delta,\tau}(W)]$. Since
$\Phi''_{\mu,\Delta,\tau}(w) = p_\nu(w) + p_\nu(-w)$ has cosine transform
$2\cos(\mu t)\cos(\Delta t)\,e^{-\tau^2 t^2/2}$,
\[
  \E\bigl[\Phi_{\mu,\Delta,\tau}(W)\bigr] - \E\bigl[\Phi_{\mu,\Delta,\tau}(Z)\bigr]
  \;=\; \frac{2}{\pi}\int_0^\infty
        \frac{\cos(\mu t)\cos(\Delta t)\,e^{-\tau^2 t^2/2}}{t^2}
        \Bigl(e^{-t^2/2} - \prod_{j=1}^m \cos(u_j t)\Bigr)\,dt.
\]
Setting $\alpha_{\mathrm{body}} := 1 - \frac{3}{5}\delta^2 + \tau^2 > 0$,
$T_b := \min(T_{\mathrm{cut}}, 10)$ split into $48$ uniform panels
$[s_k, s_{k+1}]$,
$M_1(t) := \int_0^t u^2 e^{-\alpha_{\mathrm{body}} u^2/2}\,du = \alpha_{\mathrm{body}}^{-1}\bigl(\sqrt{\frac{\pi}{2\alpha_{\mathrm{body}}}}\erf(\sqrt{\frac{\alpha_{\mathrm{body}}}{2}}\,t) - t e^{-\alpha_{\mathrm{body}} t^2/2}\bigr)$,
and
\begin{align}
  M_{\mathrm{body}}
  &:= \frac{2}{\pi}\!\left(\sum_{k=0}^{47} \frac{1}{12}
        \max\!\Bigl(0,\, \sup_{t \in [s_k, s_{k+1}]} \cos(\mu t)\cos(\Delta t)\Bigr)
        \bigl(M_1(s_{k+1}) - M_1(s_k)\bigr)\right. \nonumber \\
  &\qquad\qquad\left.{}+ \One_{\{T_{\mathrm{cut}} > 10\}}\frac{1}{12}
        \int_{10}^\infty t^2 e^{-\alpha_{\mathrm{body}} t^2/2}\,dt\right),
    \label{eq:q9_Mbody_exact} \\
  w_j &:= I_{\exp}(t_j, \tau^2) - I_{\exp}(t_{j+1}, \tau^2),
  \quad c_j := w_j \sup_{t \in [t_j, t_{j+1}]} |\cos(\mu t)\cos(\Delta t)|, \nonumber \\
  H_j &\ge \sup_{t \in [t_j, t_{j+1}]} H_{\lambda_j}(t),
    \label{eq:q9_cj_Hj_exact} \\
  I_{\exp}^{\mathrm{tot}}
  &:= \sum_{j=0}^{J-1} w_j e^{-t_j^2/2}
        \max\!\Bigl(0,\, \sup_{t \in [t_j, t_{j+1}]} \cos(\mu t)\cos(\Delta t)\Bigr) \nonumber \\
  &\qquad{}+ I_{\exp}(t_{\max}, 1 + \tau^2) + I_{\exp}(t_{\max}, \tau^2),
    \label{eq:q9_Iexp_tot_exact}
\end{align}
splitting $[0, \infty) = [0, T_{\mathrm{cut}}] \cup [T_{\mathrm{cut}}, t_{\max}] \cup [t_{\max}, \infty)$
(when $t_{\max} \ge T_{\mathrm{cut}}$; if $t_{\max} < T_{\mathrm{cut}}$,
$[T_{\mathrm{cut}}, \infty) \subset [t_{\max}, \infty)$ and nonnegativity of the
panel terms yields~\eqref{eq:q9_Fcap_exact} directly) and applying Steps~$1$--$2$
proves~\eqref{eq:q9_Fcap_exact}.

\emph{Convex majorant $\widetilde{F}(S)$ secant inversion, minority-fiber cancellation, and $\tilde{x}_V$ absorption.}
To invert~\eqref{eq:q9_Fcap_exact} over a box
$[B_-, B_+] \times [v_{\min}, v_{\max}]$ ($v_{\min} > 0$,
$S_{\mathrm{cap}} := \delta^2$, $G_{\mathrm{hi}} \ge \E[\Phi_{\mu,\Delta,\tau}(Z)]$),
set $\mathrm{lhs}(\beta, v) := \sqrt{v} - \mu(1 - \beta) - G_{\mathrm{hi}}$ with
box extrema $\mathrm{lhs}_{\min} := \sqrt{v_{\min}} - \mu(1 - B_-) - G_{\mathrm{hi}}$
and $\mathrm{lhs}_{\max} := \sqrt{v_{\max}} - \mu(1 - B_+) - G_{\mathrm{hi}}$.
Whenever $\mathrm{lhs}_{\min} > 0$:
(i)~if $F_{\mathrm{cap}}(S_{\mathrm{cap}}) < \mathrm{lhs}_{\min}$,
monotonicity of $F_{\mathrm{cap}}$ contradicts
$F_{\mathrm{cap}}(S) \ge \mathrm{lhs}(\beta, v)$ for all $S \le S_{\mathrm{cap}}$,
certifying box exclusion;
(ii)~otherwise, requiring $F_{\mathrm{cap}}(0) < \mathrm{lhs}_{\min}$,
$10$-step \texttt{arb} bisection finds $S_0 \in [0, S_{\mathrm{cap}})$ with
$F_0 := F_{\mathrm{cap}}(S_0) < \mathrm{lhs}_{\min}$ (hence $S > S_0$ by
monotonicity), and replacing capped terms ($\lambda_j S_0 + H_j \ge 0$) by
$c_j$ and remaining terms by uncapped convex exponentials
$c_j e^{\lambda_j S + H_j}$ defines a convex majorant
$\widetilde{F}(S) \ge F_{\mathrm{cap}}(S)$ with $\widetilde{F}(S_0) = F_0$;
(iii)~choosing $S_1 \in (S_0, S_{\mathrm{cap}}]$ with
$\widetilde{F}(S_1) \ge \mathrm{lhs}_{\max}$ (or $S_1 = S_{\mathrm{cap}}$ if
$\widetilde{F}(S_{\mathrm{cap}}) < \mathrm{lhs}_{\max}$), computing an outward
secant slope $C_{\mathrm{sec}} \ge (\widetilde{F}(S_1) - F_0)/(S_1 - S_0) > 0$,
and verifying $F_0 + C_{\mathrm{sec}}(S_1 - S_0) \ge \mathrm{lhs}_{\max}$
whenever $S_1 < S_{\mathrm{cap}}$ (falling back to $S_1 = S_{\mathrm{cap}}$
otherwise) guarantees $F_0 + C_{\mathrm{sec}}(S - S_0) \ge \mathrm{lhs}(\beta, v)$
for all feasible $(\beta, v, S)$---on $[S_0, S_1]$ by convexity of
$\widetilde{F}$, and on $(S_1, S_{\mathrm{cap}}]$ (only when
$S_1 < S_{\mathrm{cap}}$) by the endpoint post-check since $C_{\mathrm{sec}} > 0$---
which rearranges to
$v^2 S \ge \frac{v^{5/2} - K_0 v^2}{C_{\mathrm{sec}}} + \frac{\mu v_{\min}^2}{C_{\mathrm{sec}}}(\beta - B_-)$
with $K_0 := \mu(1 - B_-) + G_{\mathrm{hi}} + F_0 - C_{\mathrm{sec}} S_0$.
Applying Theorem~\ref{thm:q9_s4_lagrange} to $f_0$ ($\E|f_0| = 1 - \beta$) and
to the minority fiber indicators
$h_\pm(z) := \frac{1 \mp (f_0(z) \pm f_1(z))}{2} \in \{0, 1\}$
($\E[h_\pm] = (1 - \beta)/2$, $|a_j \pm \widehat{f_1}(\{j\})| \le \min(2 B_+, 1 - B_-)$)
with $(n-1)$-variable fiber linear parts
$L_\pm^{\mathrm{fib}}(z) := \sum_{j=2}^n (a_j \pm \widehat{f_1}(\{j\})) z_j$,
variances $v_\pm := W_1(F_\pm) = v + W_1(f_1) \pm \Delta_{01} \in [v_{\pm,\mathrm{lo}}, v_{\pm,\mathrm{hi}}]$
(enforcing the fiber guards $v_{\pm,\mathrm{lo}} > 0$ and
$\delta_{\mathrm{fib}} := \min(2 B_+, 1 - B_-)/\sqrt{v_{\pm,\mathrm{lo}}} < 1$),
and fourth-moment sum
$S_4(F_+) + S_4(F_-) := \sum_{j=2}^n \bigl((a_j + \widehat{f_1}(\{j\}))^4 + (a_j - \widehat{f_1}(\{j\}))^4\bigr) = 2 S_4(f_0) + 12\sum_{j=2}^n a_j^2 \widehat{f_1}(\{j\})^2 + 2\sum_{j=2}^n \widehat{f_1}(\{j\})^4$
eliminates the $2\beta^4$ padding of~\eqref{eq:q9_S4_tildeF_sum}. For the
normalized symmetric sum $W_\pm^{\mathrm{fib}} := L_\pm^{\mathrm{fib}}/\sqrt{v_\pm}$,
the one-sided Neyman--Pearson inequality
$h_\pm \cdot (\mp W_\pm^{\mathrm{fib}}) \le M h_\pm + (\mp W_\pm^{\mathrm{fib}} - M)_+$
combined with distribution symmetry
$\E[(\mp W_\pm^{\mathrm{fib}} - M)_+] = \frac{1}{2}\E[(W_\pm^{\mathrm{fib}} - M)_+ + (-W_\pm^{\mathrm{fib}} - M)_+]$
cancels a factor of $2$ upon averaging over $M \sim \nu$, yielding
$\sqrt{v_\pm} = 2\,\E[h_\pm \cdot (\mp W_\pm^{\mathrm{fib}})] \le (1 - \beta)\mu + \E[\Phi_{\mu,\Delta,\tau}(W_\pm^{\mathrm{fib}})]$.
Finally, on each panel $\tilde{x}_V := W_1(f_1) + (v - V_-) \in [x_a, x_b]$,
$v_\pm = V_- + \tilde{x}_V \pm \Delta_{01}$ and the variance shift absorbs into
$S_4(F_+) + S_4(F_-) \le 2 B_+^2 V_- + c_{\mathrm{oth}}\,\tilde{x}_V$
($c_{\mathrm{oth}} := 12 B_+^2 + 2\min(B_+^2, x_b) \ge 2 B_+^2$), enabling
exact $5$-vertex polygon maximization over the feasible polygon
$\{(\tilde{x}_V, v - V_-) : x_a \le \tilde{x}_V \le x_b,\; 0 \le v - V_- \le \min(V_+ - V_-, \tilde{x}_V)\}$
across \TotalTiltLeaves{} certified
tilted leaves ($618$, $3{,}136$, $102{,}293$, and $117{,}044$ in modes
$1$--$4$). \qed

\section{\texorpdfstring{\qnine{Proofs for Hypercontractive, Eaton--Pinelis Tail, Even-Degree Spectral, and Low-$\beta$ Chaos Cuts}}{Proofs for Hypercontractive, Eaton-Pinelis Tail, Even-Degree Spectral, and Low-beta Chaos Cuts}}
\label{app:q9_spectral}

This appendix documents the partial-noise hypercontractive rows (Rows~$99$--$114$)
and cubic Eaton--Pinelis tail bounds, and proves Theorem~\ref{thm:q9_weven} and
Proposition~\ref{prop:q9_lowb} from Section~\ref{subsec:sec4_q9_engines}.

\subsection{Partial-Noise Jensen, Borell \texorpdfstring{$\sqrt{\cdot}$}{sqrt}-RHC, Forward HC (Rows 99--114), and Cubic Eaton--Pinelis Tails}
For $r \in [0, r_0]$ ($r_0 > 0$), let $T_{r/r_0}^{\mathrm{rest}}$ act with
correlation $r/r_0$ on $z = (x_2, \dots, x_n)$ while fixing $x_1$. By the
semigroup law on $z$,
\begin{equation}\label{eq:q9_partial_noise_jensen}
  \bar{a} + r_0 x_1 \bar{b}
  \;=\; T_{r/r_0}^{\mathrm{rest}}(T_{r_0} f),
\end{equation}
so Jensen's inequality gives
$\E[\Upsilon(\bar{a} + r_0 x_1 \bar{b})] \le \E[\Upsilon(T_{r_0} f)]$ for every convex
$\Upsilon \colon [-1, 1] \to \R$ uniformly over $r \in [0, r_0]$.

\emph{Borell $\sqrt{\cdot}$-reverse hypercontractivity (Rows $99$--$102$).}
For any Boolean indicator $h$ of mean $\mu$, Borell's reverse
hypercontractivity~\cite{Borell1982} at $q_r = 1/2$ gives
$\E[\sqrt{T_r h}] \ge \mu^{1/(2 - r^2)} \ge \mu^{1/(2 - r_0^2)}$ for all
$r \in [0, r_0]$. Applying this (with convex upper secants on
$\mu \mapsto -\mu^{1/(2 - r_0^2)}$) to the four indicator families
$(u_1, u_2)$ ($\mu = \frac{1-\beta}{2}$), $\bar{b}$ ($\mu = \beta$),
$1 - \bar{b}$ ($\mu = 1 - \beta$), and
$v_{1,2} := \frac{1 + \bar{b} \pm \bar{a}}{2} = T_r\One_{\{f_0 \pm f_1 = \pm 1\}}$
($\mu = \frac{1+\beta}{2}$), averaged over reflected pairs, yields
Rows~$99$--$102$; inside \texttt{positive\_q9}, all $490$ Borell-radical leaves
use exact integer-\texttt{isqrt} AM--GM tangent relaxations
$-\sqrt{X} \ge -\frac{X}{2s} - \frac{s}{2}$ refined under de~Casteljau
bisection.

\emph{Complement and full-cube forward hypercontractivity (Rows $103$--$114$).}
Bonami--Beckner forward indicator hypercontractivity~\cite{Bonami1970,Beckner1975}
$\E[(T_r h)^k] \le \mu^{k/(1 + (k-1)r_0^2)}$ yields Rows~$103$--$106$
($1 - \bar{b}$, $k \in \{2, 3, 4, 6\}$, $\mu = 1 - \beta$), Rows~$107$--$110$
($\frac{1}{2}(v_1^k + v_2^k)$, $k \in \{2, 3, 4, 6\}$, $\mu = \frac{1+\beta}{2}$),
and Rows~$111$--$114$ (setting $f_{1,\mathrm{br}} := \frac{1 + \bar{a} + r_0\bar{b}}{2}$
and $f_{2,\mathrm{br}} := \frac{1 + \bar{a} - r_0\bar{b}}{2}$, bounding
$\frac{1}{4}(f_{1,\mathrm{br}}^k + (1 - f_{1,\mathrm{br}})^k + f_{2,\mathrm{br}}^k + (1 - f_{2,\mathrm{br}})^k)$
for $k \in \{3, 4, 6, 8\}$, $\mu = 1/2$, via~\eqref{eq:q9_partial_noise_jensen}
applied to $\frac{1 \pm f}{2}$).

\emph{Exact cubic Eaton--Pinelis Rademacher tail bounds.} For every threshold
$t > 0$ and $L_0 = \sum_{i=2}^n a_i z_i$ with $\E[L_0^2] = v \le V_+$
($V_+ > 0$), $x \mapsto (|x| - t)_+^3$ belongs to Pinelis's class $\Fcal_3$
(twice-differentiable functions on $\R$ with convex second derivative, here
$6(|x| - t)_+$), so
the Eaton--Pinelis theorem~\cite{Eaton1970,Pinelis1994} gives
\[
  \E\bigl[(|L_0| - t)_+^3\bigr]
  \;\le\; 2 V_+^{3/2}\Bigl((u^2 + 2)\phi_{\mathrm{G}}(u) - u(u^2 + 3)\Phi(-u)\Bigr),
  \qquad u \;:=\; \frac{t}{\sqrt{V_+}},
\]
enclosed in \texttt{flint.arb} and split exactly at all active knots inside
\texttt{exact\_q9.py} ($215{,}730$ certified leaves).

\subsection{Proof of Theorem~\ref{thm:q9_weven} and Three Spectral Rows}
Write $f_0 = f_0^{\mathrm{even}} + f_0^{\mathrm{odd}}$ and
$I(z) := (f_0^{\mathrm{even}}(z))^2$. Checking all nine pairs
$(f_0(z), f_0(-z)) \in \{-1, 0, +1\}^2$ gives
$I(z) + |f_0^{\mathrm{odd}}(z)| \le 1$, and
$v = \E[f_0^{\mathrm{odd}} L_0] \le \E[|f_0^{\mathrm{odd}}|\,|L_0|]$ yields
$\E[I |L_0|] \le \E|L_0| - v$. Next, $1 - e^{-u^2/2} \le u/2$ for all $u \ge 0$
(trivial for $u \ge 2$ and $u \le 1$; on $[1, 2]$, $u/2 - 1 + e^{-u^2/2}$ is
convex with minimum $\frac{(u_* - 1)^2}{2 u_*} > 0$, where $u_* \in (1, 2)$ uniquely solves $u_* e^{-u_*^2/2} = 1/2$), so setting
$u = |L_0|/\sigma$ gives
$W_{\mathrm{even}}(f_0) = \E[I] \le \frac{\E[I |L_0|]}{2\sigma} + \E[e^{-L_0^2/(2\sigma^2)}]$.
Hubbard--Stratonovich smoothing with $Z \sim \Ncal(0, 1)$ gives
$\E[e^{-L_0^2/(2\sigma^2)}] = \E_Z[\prod_i \cos(a_i Z/\sigma)] \le \E_Z[e^{-v Z^2/(2\sigma^2)}] + \Prob(|Z| > \frac{\pi\sigma}{2\beta}) = \frac{\sigma}{\sqrt{\sigma^2 + v}} + 2\Phi(-\frac{\pi\sigma}{2\beta})$,
proving~\eqref{eq:q9_weven}. Now let $r_0 \in [0, 1]$ and consider a section
law $(f_0, f_1, \bar{a} = T_r f_0)$ as in Proposition~\ref{prop:q9_base97_valid}
(so $\E[f_1] = \beta = 1 - \E[f_0^2]$). For any box $B \times V = [B_-, B_+] \times [V_-, V_+]$,
let $\alpha_{\max} \le 1$ satisfy $\E|L_0| \le \alpha_{\max}\sqrt{v}$ across
$B \times V$ (certified via Theorem~\ref{thm:q9_fk} when $V_- > 0$ and
$B_+ < \sqrt{V_-}$, and falling back to the Cauchy--Schwarz bound
$\alpha_{\max} = 1$ otherwise, which also extends continuously to $v = 0$ since
$W_{\mathrm{even}}(f_0) \le 1 = \sigma/\sqrt{\sigma^2 + 0}$). Because
$v \mapsto \alpha_{\max}\sqrt{v} - v$ is strictly concave on $[0, 1]$ with
unique maximum at $v = \alpha_{\max}^2/4$, its maximum over $[V_-, V_+]$ is
attained at $v_* := \min\bigl(V_+,\, \max(V_-, \alpha_{\max}^2/4)\bigr)$;
extending $2\Phi(-\frac{\pi\sigma}{2 B_+}) := 0$ continuously at $B_+ = 0$ and
combining~\eqref{eq:q9_weven} with Parseval ($W_{\mathrm{even}}(f_0) \le 1 - \beta - v \le 1 - B_- - V_-$)
yields the box-uniform upper bound
\[
  W_{\mathrm{ev}}^{\max}
  \;:=\; \min\!\left(1 - B_- - V_-,\;\;
    \frac{\alpha_{\max}\sqrt{v_*} - v_*}{2\sigma}
    + \frac{\sigma}{\sqrt{\sigma^2 + V_-}}
    + 2\Phi\!\left(-\frac{\pi\sigma}{2 B_+}\right)\right)
  \;\ge\; W_{\mathrm{even}}(f_0).
\]
Using $W_{\mathrm{odd},\ge 3}(f_0) = 1 - \beta - v - W_{\mathrm{even}}(f_0)$ yields
the three pure degree-$2$ spectral rows valid for all $r \in [0, r_0]$:
\begin{align*}
  \E\bigl[\bar{a}^2 + r_0^6 f_1 - (r_0^2 - r_0^6) L_0^2\bigr] &\le r_0^6 + (r_0^4 - r_0^6) W_{\mathrm{ev}}^{\max}, \\
  \E\bigl[f_0\bar{a} + r_0^3 f_1 - (r_0 - r_0^3) L_0^2\bigr] &\le r_0^3 + (r_0^2 - r_0^3) W_{\mathrm{ev}}^{\max}, \\
  \E\bigl[\bar{a}^2 - r_0^3 f_0\bar{a} - (r_0^2 - r_0^4) L_0^2\bigr] &\le (r_0^4 - r_0^5) W_{\mathrm{ev}}^{\max}.
\end{align*}
Here the first two rows follow directly from termwise monotonicity in
$r \in [0, r_0]$ (bounding higher-degree weights by $r^6 W_{\mathrm{odd},\ge 3}$
and $r^4 W_{\mathrm{even}}$ in Row~$1$, and by $r^3 W_{\mathrm{odd},\ge 3}$ and
$r^2 W_{\mathrm{even}}$ in Row~$2$, then evaluating at $r = r_0$), while the
third row uses $r^k \le r_0^3$ for odd $k \ge 3$ and even $k \ge 4$ (so
$r^k(r^k - r_0^3) \le 0$ for all $k \ge 3$) together with convexity in $r$ of
$r(r - r_0^3)$ ($k = 1$) and convexity in $r^2$ of $r^2(r^2 - r_0^3)$ ($k = 2$),
both maximizing over $[0, r_0]$ at $r \in \{0, r_0\}$. \qed

\subsection{Proof of Proposition~\ref{prop:q9_lowb}}
(1)~Hubbard--Stratonovich gives
$\E[e^{-\theta L_0^2}] = \E_Z[\prod_j \cos(\sqrt{2\theta}\,a_j Z)]$ for
$Z \sim \Ncal(0, 1)$. On $|Z| \le \frac{\pi}{2\alpha\sqrt{2\theta}}$,
$\prod_j \cos(\sqrt{2\theta}\,a_j Z) \le e^{-\theta V_- Z^2}$, giving the upper
bound $(1 + 2\theta V_-)^{-1/2} + \erfc(\frac{\pi}{4\alpha\sqrt{\theta}})$. For
the lower bound, $u \mapsto (-\ln\cos u - u^2/2)/u^4$ has positive Maclaurin
coefficients and is bounded by $c_0$ on $[0, u_0]$ ($u_0 = 5/4$), so on
$|Z| \le \frac{u_0}{\alpha\sqrt{2\theta}}$ we have
$\prod_j \cos(\sqrt{2\theta}\,a_j Z) \ge e^{-\theta v Z^2}(1 - c_0(2\theta)^2\alpha^2 v Z^4)$;
using $v\,\E[Z^4 e^{-\theta v Z^2}] = 3 v(1 + 2\theta v)^{-5/2}$ (whose
factor $v/(1 + 2\theta v)^{5/2}$ is unimodal on $[0, \infty)$ with peak at
$v = \frac{1}{3\theta}$) and the tail contribution bounded by
$2\Prob(|Z| > \frac{u_0}{\alpha\sqrt{2\theta}}) = 2\erfc(\frac{u_0}{2\alpha\sqrt{\theta}})$
(since $e^{-\theta v Z^2} - \prod_j \cos(\sqrt{2\theta}\,a_j Z) \le 2$) proves~(1) (with both error terms
vanishing when $\alpha = B_+ = 0$, which forces $v = V_- = 0$).

(2)~Self-adjointness of $T_r$ and Cauchy--Schwarz give
\[
  \bigl|\E\bigl[\bar{a}\erf(\beta_0 L_0) - f_0\erf(\beta_* L_0)\bigr]\bigr|
  \;\le\; \sqrt{1 - B_-}\,\bigl\|T_r[\erf(\beta_0 L_0)] - \erf(\beta_* L_0)\bigr\|_2.
\]
Split via the triangle inequality at $\erf(\beta_{r,v} L_0)$ where
$\beta_{r,v}^2 := \frac{\beta_0^2 r^2}{1 + 2\beta_0^2(1 - r^2)v} \in [\gamma_{\min}^2, \gamma_{\max}^2]$.
\begin{itemize}
  \item \emph{Frullani shift ($E_{\mathrm{shift}}$):} From
        $\erf(\gamma y) = \frac{2}{\pi}\int_0^\infty \frac{\sin(w y)}{w} e^{-w^2/(4\gamma^2)}\,dw$,
        Minkowski's inequality, Frullani's integral, and
        $\|\sin(w L_0)\|_2 \le 1/\sqrt{2}$ on $[0, \Omega_s]$
        ($\Omega_s := \frac{\pi}{4\alpha}$, $A_0\Omega_s^2 := \frac{\Omega_s^2}{4\gamma_{\max}^2}$)
        yield
        \[
          E_{\mathrm{shift}}
          \;:=\; \min\!\left(\frac{\ln(\gamma_{\max}^2/\gamma_{\min}^2)}{2\pi},\;
                 \frac{\ln(\gamma_{\max}^2/\gamma_{\min}^2)}{2\sqrt{2}\,\pi}
                 + \Bigl(1 - \frac{1}{\sqrt{2}}\Bigr)\frac{e^{-A_0\Omega_s^2}}{\pi A_0\Omega_s^2}\right).
        \]
  \item \emph{Discretization ($E_{\mathrm{disc}}$) and tail ($E_{\mathrm{tail}}$):}
        Set $u_{\max} := 11/10$, $\Omega_{\mathrm{cut}} := u_{\max}/\alpha$, and
        $\omega := 1 - r^2$. Substituting $w' = r w$ in the sine-integral
        representation of $\erf(\beta_{r,v} L_0)$ (using
        $\frac{r^2}{4\beta_{r,v}^2} = \frac{1}{4\beta_0^2} + \frac{\omega v}{2}$)
        gives
        \[
          T_r[\erf(\beta_0 L_0)] - \erf(\beta_{r,v} L_0)
          \;=\; \frac{2}{\pi}\int_0^\infty \frac{e^{-w^2/(4\beta_0^2)}}{w}
                \Bigl(T_r[\sin(w L_0)] - e^{-\omega v w^2/2}\sin(r w L_0)\Bigr)\,dw.
        \]
        For $w > \Omega_{\mathrm{cut}}$,
        $\|T_r[\sin(w L_0)] - e^{-\omega v w^2/2}\sin(r w L_0)\|_2 \le 2$
        integrates to $E_{\mathrm{tail}} := \frac{8\beta_0^2}{\pi\Omega_{\mathrm{cut}}^2} e^{-\Omega_{\mathrm{cut}}^2/(4\beta_0^2)}$.
        On $[0, \Omega_{\mathrm{cut}}]$ ($u_j := w|a_j| \le u_{\max}$), the complex
        error $D_w := T_r[e^{i w L_0}] - e^{-\omega v w^2/2} e^{i r w L_0}$ has
        imaginary part $T_r[\sin(w L_0)] - e^{-\omega v w^2/2}\sin(r w L_0)$
        (so $\|\operatorname{Im}(D_w)\|_2 \le \|D_w\|_2$) and satisfies
        \[
          \|D_w\|_2^2
          \;=\; \prod_j A(u_j) - 2 e^{-\omega v w^2/2}\prod_j B(u_j) + e^{-\omega v w^2},
        \]
        with $A(u) = 1 - \omega\sin^2 u$ and
        $B(u) = \cos u\cos(r u) + r\sin u\sin(r u)$. Expanding
        $\ln A(u) = -\omega u^2 + c_{A,4} u^4 + R_A(u)$ and
        $\ln B(u) = -\frac{\omega}{2} u^2 + c_{B,4} u^4 + R_B(u)$ exhibits
        exact fourth-order cancellation
        $c_{A,4} = 2 c_{B,4} = \frac{\omega(3 r^2 - 1)}{6}$, with uniform
        one-sided remainders $R_A(u) \le K_A u^6$ and $R_B(u) \ge -K_B u^6$
        (under $b_2 := \frac{\omega}{2}$, $b_4 := \frac{\omega(1 + 3 r^2)}{24}$,
        $b_6 := \frac{\omega(1 + 10 r^2 + 5 r^4)}{720}$). Specifically, for
        $u \in [0, u_{\max}]$ ($1 - u_{\max}^2/3 > 0$), combining
        $\ln(1 - \omega\sin^2 u) \le -\omega\sin^2 u - \frac{\omega^2}{2}\sin^4 u - \frac{\omega^3}{3}\sin^6 u$
        with the elementary lower bounds
        $\sin^2 u \ge u^2 - \frac{u^4}{3} + \bigl(\frac{2}{45} - \frac{u_{\max}^2}{315}\bigr)u^6$,
        $\sin^4 u \ge u^4 - \frac{2}{3}u^6$, and
        $\sin^6 u \ge \bigl(1 - \frac{u_{\max}^2}{3}\bigr)^3 u^6$ gives
        $R_A(u) \le K_A u^6$. For $B(u)$, writing
        $1 - B(u) = \sum_{m \ge 1} (-1)^{m-1} b_{2m} u^{2m}$ with
        $b_{2m} := \frac{\omega}{2(2m)!}\bigl[(1-r)^{2m-1} + (1+r)^{2m-1}\bigr] > 0$,
        the uniform all-$m$ ratio bound
        \[
          \frac{b_{2m+2}\,u_{\max}^2}{b_{2m}}
          \;\le\; \frac{(1+r)^2 u_{\max}^2}{(2m+2)(2m+1)}
          \;\le\; \frac{u_{\max}^2}{3} \;=\; \frac{121}{300} \;<\; 1
          \qquad (\forall m \ge 1,\; r \in [0, 1))
        \]
        ensures alternating monotone decay on $[0, u_{\max}]$ and
        $B(u) \ge 1 - b_2 u_{\max}^2 > 0$ (since $b_2 u_{\max}^2 \le \frac{121}{200} < 1$),
        so $1 - B(u) \le b_2 u^2 - b_4 u^4 + b_6 u^6$ and
        $-\ln B(u) \le (1 - B) + \frac{1}{2}(1 - B)^2 + \frac{(1 - B)^3}{3(1 - b_2 u_{\max}^2)}$
        yield $-R_B(u) \le K_B u^6$ on $[0, u_{\max}]$, where:
        \begin{align*}
          K_A &:= \sup_{r \in [r_-, r_+]} \max\!\left(0,\; \omega\Bigl(\frac{u_{\max}^2}{315} - \frac{2}{45}\Bigr) + \frac{\omega^2}{3} - \frac{\omega^3}{3}\Bigl(1 - \frac{u_{\max}^2}{3}\Bigr)^3\right), \\
          K_B &:= \sup_{r \in [r_-, r_+]} \max\!\left(0,\; b_6 - b_2 b_4 + \frac{b_4^2 + 2 b_2 b_6}{2} u_{\max}^2 + \frac{b_6^2}{2} u_{\max}^6 + \frac{b_2^3}{3(1 - b_2 u_{\max}^2)}\right).
        \end{align*}
        Setting $X := \frac{c_{A,4}}{2}\sum_j u_j^4$,
        $\mathcal{R}_A := \sum_j R_A(u_j) \le K_A \sum_j u_j^6$, and
        $\mathcal{R}_B := \sum_j R_B(u_j) \ge -K_B \sum_j u_j^6$, the
        cancellation $c_{A,4} = 2 c_{B,4}$ gives the exact identity
        \[
          e^{\omega v w^2}\|D_w\|_2^2
          \;=\; (e^X - 1)^2 + e^{2X}(e^{\mathcal{R}_A} - 1) + 2 e^X(1 - e^{\mathcal{R}_B}).
        \]
        Bounding $|e^X - 1| \le |X| e^{|X|}$,
        $e^{\mathcal{R}_A} - 1 \le (\mathcal{R}_A)_+ e^{(\mathcal{R}_A)_+}$,
        and $1 - e^{\mathcal{R}_B} \le (-\mathcal{R}_B)_+$, using
        $\sum_j u_j^4 \le w^4 \alpha^2 v$ and $\sum_j u_j^6 \le w^6 \alpha^4 v$,
        defining $|c_{A,4}|_{\max} := \sup_{r \in [r_-, r_+]} \frac{(1 - r^2)|3 r^2 - 1|}{6}$,
        and putting $x_4 := \frac{1}{2}|c_{A,4}|_{\max} V_+ \alpha^2 w_b^4$,
        $S_{4,w} := V_+ \alpha^2 w_b^3$, $E_A := K_A V_+ \alpha^4 w_b^6$, and
        $\omega_{\min} := 1 - r_+^2$ across $64 + 32$ panels $[w_a, w_b]$ of
        $[0, \Omega_{\mathrm{cut}}]$ (split at $\min(\Omega_{\mathrm{cut}}, 15)$,
        with the second $32$-panel block empty when $\Omega_{\mathrm{cut}} \le 15$) yields
        \begin{align*}
          E_{\mathrm{disc}}
          := \frac{2}{\pi}\sum_{[w_a, w_b]} e^{-w_a^2/(4\beta_0^2)}(w_b - w_a)
             \min\!\Biggl(&\frac{2}{w_a},\;
             e^{-\omega_{\min} V_- w_a^2/2}\biggl[\Bigl(\frac{|c_{A,4}|_{\max} S_{4,w}}{2} e^{x_4}\Bigr)^2 \\
             &+ e^{2 x_4 + E_A} K_A V_+ \alpha^4 w_b^4
              + 2 e^{x_4} K_B V_+ \alpha^4 w_b^4\biggr]^{1/2}\Biggr)
        \end{align*}
        (omitting $2/w_a$ on the first panel $w_a = 0$). Inside
        \texttt{exact\_q9.verify}, smooth \texttt{exp\_y} and \texttt{erf\_lin}
        cuts (\TotalLowbLeaves{} certified leaves) are certified across $L_0$-knot
        segments $[L_a, L_b] \subseteq [0, K]$ (up to the finite tail cutoff
        $K > 0$ chosen above all active knots) by adaptively bisecting $[L_a, L_b]$
        until the exact degree-$3$ Taylor polynomial around $L_m = (L_a + L_b)/2$
        minus its certified \texttt{flint.arb} fourth-derivative and
        coefficient-rounding remainder is certified nonnegative by
        \texttt{positive\_q9}. On the unbounded tail $L_0 \ge K$, writing
        $s := L_0 - K \ge 0$ and $\erf(\beta_0 L_0) = 1 - \erfc(\beta_0 L_0)$
        (with $\lambda_{\mathrm{exp}}^\pm \ge 0$ and $\lambda_{\mathrm{erf}}^\pm \ge 0$
        denoting the nonnegative dual weights on the active \texttt{exp\_y}
        [$\pm e^{-\theta L_0^2}$] and \texttt{erf\_lin}
        [$\pm(\bar{a}\erf(\beta_0 L_0) - f_0\erf(\beta_* L_0))$] terms, conservatively
        dropping $+\lambda_{\mathrm{exp}}^+ e^{-\theta L_0^2} \ge 0$ on $L_0 \ge K$), the exact
        asymptotic limit $+\bigl(\sum(\lambda_{\mathrm{erf}}^+ - \lambda_{\mathrm{erf}}^-)\bigr)(\bar{a} - f_0)$
        is folded into the $j = 0$ coefficient at $L_0 = K$ and the monotone
        tail error
        $\sum \lambda_{\mathrm{exp}}^- e^{-\theta K^2} + \sum(\lambda_{\mathrm{erf}}^+ + \lambda_{\mathrm{erf}}^-)\bigl(\erfc(\beta_0 K) + \One_{f_0 \ne 0}\erfc(\beta_* K)\bigr)$
        is subtracted from it; certifying exact Bernstein nonnegativity of
        every $s^j$-coefficient ($j = 0, \dots, \deg_{L_0}$) on
        $(t, \bar{b}) \in [0, 1]^2$ proves nonnegativity identically for all
        $L_0 \in [K, \infty)$. \qed
\end{itemize}

\section{\texorpdfstring{\qnine{Proofs for the Elliptic-Cone Two-Point Subsolution and Complete $50$-Anchor Table}}{Proofs for the Elliptic-Cone Two-Point Subsolution and Complete 50-Anchor Table}}
\label{app:q9_ell}

This appendix gives complete proofs of Proposition~\ref{prop:q9_lorenz} and
Lemmas~\ref{lem:q9_ell_hess}--\ref{lem:q9_corner_planes} from
Section~\ref{subsec:sec4_q9_ell}, details the 4D $[0, 1]^4$ certification
architecture and box-uniform corner-plane solver, and tabulates all
\NumAnchors{} globally certified anchors (Table~\ref{tab:q9_ladder}).

\subsection{Proof of Proposition~\ref{prop:q9_lorenz}}
By induction on the cube dimension $m$, the global two-point
inequality~\eqref{eq:q9_2pt_ineq} tensorizes to
$\E[\widetilde{\Phi}_r(1 - h(X), \psi(Y))] \ge \widetilde{\Phi}_r(1 - \E[h], \E[\psi])$
for any $r$-correlated pair $(X, Y)$ on $\{-1,1\}^m$ and $[0, 1]$-valued
$h, \psi$, while the boundary condition gives $\widetilde{\Phi}_r(u, v) = u v$
on $\{0, 1\}^2$ (satisfied by~\eqref{eq:q9_ell_phitilde} since
$\widehat{\Phi}_{\mathrm{ell}}(u, v) - \varepsilon = u v - \varepsilon < u v = \Lambda_{-r_{\mathrm{SB}}}^{\mathrm{Gauss}}(u, v)$
on $\{0, 1\}^2$).

(1)~If $r = 0$, then $r' = 0$ directly; for $r \in (0, 1]$, full-cube Markov
contraction $T_{r'} = T_{r'/r} T_r$ and Jensen on $x \mapsto (x - \tau)_+$
reduce $r' \in [0, r]$ to $r' = r$. Setting
$\psi := \One\{T_r h_{\mathrm{bool}} > \tau\}$ with $\alpha := \E[\psi]$ gives
\[
  \E\bigl[(T_r h_{\mathrm{bool}} - \tau)_+\bigr]
  \;=\; (1 - \tau)\alpha - \E\bigl[(1 - h_{\mathrm{bool}}(X))\psi(Y)\bigr]
  \;\le\; (1 - \tau)\alpha - \widetilde{\Phi}_r(1 - \mu, \alpha)
  \;\le\; U_{\widetilde{\Phi}_r}(\tau; \mu).
\]
Setting $k = 0$ in~\eqref{eq:q9_2pt_ineq} shows $a \mapsto \widetilde{\Phi}_r(a, \alpha)$
is bounded and midpoint-convex on $[0, 1]$, hence continuous and convex on
$(0, 1)$ by Bernstein--Doetsch. Applying midpoint convexity up to the closed
endpoints gives $\widetilde{\Phi}_r(2^{-m} a, \alpha) \le 2^{-m}\widetilde{\Phi}_r(a, \alpha)$
(using $\widetilde{\Phi}_r(0, \alpha) = 0$), forcing
$\lim_{a \to 0^+}\widetilde{\Phi}_r(a, \alpha) = 0$, while
$\widetilde{\Phi}_r(\frac{a+1}{2}, \alpha) \le \frac{1}{2}(\widetilde{\Phi}_r(a, \alpha) + \widetilde{\Phi}_r(1, \alpha))$
gives $\lim_{a \to 1^-}\widetilde{\Phi}_r(a, \alpha) \le \widetilde{\Phi}_r(1, \alpha) = \alpha$.
Combined with $\widetilde{\Phi}_r \ge 0$ and $\widetilde{\Phi}_r(0, \alpha) = 0$,
$a \mapsto \widetilde{\Phi}_r(a, \alpha)$ is convex and nondecreasing on $[0, 1]$,
so $\mu \mapsto U_{\widetilde{\Phi}_r}(\tau; \mu)$ is nondecreasing on $[0, 1]$.
Evaluating $u_{1,2}, v_{1,2}, \bar{b}$ at any correlation $r' \in [0, r]$ with
$\beta \in [B_-, B_+]$ and averaging channelwise over reflected pairs yields
$\E[\frac{(u_1 - \tau)_+ + (u_2 - \tau)_+}{2}] \le U_{\widetilde{\Phi}_r}(\tau; \frac{1 - B_-}{2})$,
$\E[\frac{(v_1 - \tau)_+ + (v_2 - \tau)_+}{2}] \le U_{\widetilde{\Phi}_r}(\tau; \frac{1 + B_+}{2})$,
$\E[(\bar{b} - \tau)_+] \le U_{\widetilde{\Phi}_r}(\tau; B_+)$, and
$\E[(1 - \bar{b} - \tau)_+] \le U_{\widetilde{\Phi}_r}(\tau; 1 - B_-)$.

(2)~Reducing to $r' = r$, writing $X = (x_1, Z)$ and $Y = (y_1, W)$, letting
$\psi(y_1, W) := \One\{T_r g(y_1, W) > \tau\}$ with
$\alpha_\pm := \E_W[\psi(\pm 1, W)]$, and applying the $(n-1)$-dimensional
tensorized inequality conditionally on $(x_1, y_1) \in \{-1, +1\}^2$ to the
fibers $g(\pm 1, \cdot)$ (means $\mu_\pm = (1 \pm \beta)/2$) proves
$\E[(T_r g - \tau)_+] \le U_{b,1}(\tau; \beta)$.

(3)~At $r_{\mathrm{box}} = 0$, $r' = 0$, $f_{1,\mathrm{br}} = f_{2,\mathrm{br}} \equiv 1/2$,
and both sides reduce to Parts~(1)--(2) at $r' = 0$. For $r_{\mathrm{box}} \in (0, r]$:
by~\eqref{eq:q9_partial_noise_jensen}, Jensen gives
$\E[\frac{(f_{1,\mathrm{br}} - \tau)_+ + (f_{2,\mathrm{br}} - \tau)_+}{2}] \le \E[(T_{r_{\mathrm{box}}} g - \tau)_+]$
and
$\E[\frac{(1 - f_{1,\mathrm{br}} - \tau)_+ + (1 - f_{2,\mathrm{br}} - \tau)_+}{2}] \le \E[(T_{r_{\mathrm{box}}}(1 - g) - \tau)_+]$.
The cube reflection $\tilde{f}(x_1, z) := -f(-x_1, z) = -f_0(z) + x_1 f_1(z)$
preserves $\beta = \E[f_1]$ and satisfies $\frac{1 + \tilde{f}}{2} = (1 - g)(-x_1, z)$,
so $\E[(T_{r_{\mathrm{box}}}(1 - g) - \tau)_+] = \E[(T_{r_{\mathrm{box}}}\frac{1+\tilde{f}}{2} - \tau)_+]$.
Applying Parts~(1)--(2) at $r' = r_{\mathrm{box}} \le r$ to both $g$ and
$\frac{1 + \tilde{f}}{2}$ and averaging yields the quarter-weighted $4$-hinge
cut. \qed

\subsection{Proof of Lemma~\ref{lem:q9_ell_hess} and Global Hessian Certification}
Set $u := x + y$, $\tilde{v} := x - y$,
$R = \sqrt{a_u u^2 + a_v \tilde{v}^2 + d_{\mathrm{ell}}^2}$,
$s := R - d_{\mathrm{ell}}$, $\delta := r_{\mathrm{ell},1} - r_{\mathrm{ell},0} > 0$,
$s_2 := 1 - \rho_{\mathrm{ell}}^2$,
$x_p := \frac{x + \rho_{\mathrm{ell}} y}{s_2}$,
$y_p := \frac{y + \rho_{\mathrm{ell}} x}{s_2}$,
$K := \frac{\rho_{\mathrm{ell}} s_2 - \rho_{\mathrm{ell}}(x^2 + y^2) - (1 + \rho_{\mathrm{ell}}^2) x y}{s_2^2}$,
and
\begin{align*}
  s_x &= \frac{a_u u + a_v \tilde{v}}{R}, &
  s_y &= \frac{a_u u - a_v \tilde{v}}{R}, &
  s_{xy} &= \frac{-4 a_u a_v x y + (a_u - a_v) d_{\mathrm{ell}}^2}{R^3}, \\
  s_{xx} &= \frac{4 a_u a_v y^2 + (a_u + a_v) d_{\mathrm{ell}}^2}{R^3}, &
  s_{yy} &= \frac{4 a_u a_v x^2 + (a_u + a_v) d_{\mathrm{ell}}^2}{R^3}.
\end{align*}
Plackett's identity
$\partial_\rho \Lambda_{-\rho}^{\mathrm{Gauss}}(a, b) = -\phi_2(x, y; -\rho)$
(with $\phi_2(x, y; -\rho) = \frac{1}{2\pi\sqrt{1 - \rho^2}}\exp(-\frac{x^2 + 2\rho x y + y^2}{2(1 - \rho^2)})$)
and $dx/da = 1/\phi(x)$, $dy/db = 1/\phi(y)$ yield
\begin{align*}
  \widetilde{A}_{\mathrm{ell}} &:= r_{\mathrm{ell},0} + \delta e^{-s}\bigl(1 - (2 x_p - x) s_x - (s_x^2 - s_{xx}) - K\,\delta e^{-s} s_x^2\bigr), \\
  \widetilde{B}_{\mathrm{ell}} &:= r_{\mathrm{ell},0} + \delta e^{-s}\bigl(1 - (2 y_p - y) s_y - (s_y^2 - s_{yy}) - K\,\delta e^{-s} s_y^2\bigr), \\
  \widetilde{C}_{\mathrm{ell}} &:= 1 + \delta e^{-s}\bigl(-x_p s_y - y_p s_x - (s_x s_y - s_{xy}) - K\,\delta e^{-s} s_x s_y\bigr).
\end{align*}
Setting $a_+ := a_u + a_v$, $a_- := a_u - a_v$, $a_{\min} := \min(a_u, a_v)$,
and $s_{\min}^2 := 1 - r_{\mathrm{ell},1}^2$, Cauchy--Schwarz, the joint bound
$x^2 + y^2 = (u^2 + \tilde{v}^2)/2 \le R^2 / (2 a_{\min})$, and
$a_+ R^2 - (4 a_u a_v y^2 + a_+ d_{\mathrm{ell}}^2) = (a_+ x + a_- y)^2 \ge 0$
give $|s_x|, |s_y| \le \sqrt{a_+}$, $|x|, |y| \le R/\sqrt{2 a_{\min}}$,
$|x y| \le R^2/(4 a_{\min})$, $0 < s_{xx}, s_{yy} \le a_+/R$, and
$|s_{xy}| \le (|a_-| + a_+)/R$. On $R \ge R_0 \ge 2$ ($R_0 > d_{\mathrm{ell}}$,
with $R_0 = 12$ used uniformly across all \NumAnchors{} anchors of
Table~\ref{tab:q9_ladder}, both in \texttt{q9\_audit\_bundle} and in the Lean~4
formalization; $E_0 := e^{-(R_0 - d_{\mathrm{ell}})}$, $S_2 := (|a_-| + a_+)/R_0$),
monotonicity of $R e^{-(R - d_{\mathrm{ell}})}$ and $R^2 e^{-2(R - d_{\mathrm{ell}})}$
gives $\widetilde{A}_{\mathrm{ell}}, \widetilde{B}_{\mathrm{ell}} \ge \widetilde{A}_{\mathrm{tail}} := r_{\mathrm{ell},0} - (T_1 + T_2 + T_3 + T_4)$
and $|\widetilde{C}_{\mathrm{ell}} - 1| \le T_1 + T_2 + T_{3c}$, where
\begin{align*}
  T_1 &:= \frac{2(1 + r_{\mathrm{ell},1})\delta\sqrt{a_+}}{\sqrt{2 a_{\min}}\,s_{\min}^2} R_0 E_0, &
  T_2 &:= \frac{\delta^2 a_+}{s_{\min}^4}\!\left(r_{\mathrm{ell},1} + \frac{2 r_{\mathrm{ell},1} + 1 + r_{\mathrm{ell},1}^2}{4 a_{\min}} R_0^2\right) E_0^2, \\
  T_3 &:= \delta a_+\!\left(1 + \frac{1}{R_0}\right) E_0, &
  T_{3c} &:= \delta(a_+ + S_2) E_0,
  \qquad T_4 := \frac{\delta\sqrt{a_+}}{\sqrt{2 a_{\min}}} R_0 E_0.
\end{align*}
Certifying $\widetilde{A}_{\mathrm{tail}} > 0$,
$\widetilde{C}_{\mathrm{lo}} := 1 - (T_1 + T_2 + T_{3c}) > 0$, and
$\widetilde{A}_{\mathrm{tail}}^2 > r^2 (1 + T_1 + T_2 + T_{3c})^2$ resolves
$R \ge R_0$, while symmetry reduces $R \le R_0$ to the quarter-domain
$\{x \le y,\; x + y \le 0,\; R \le R_0\}$, certified via 2D \texttt{flint.arb}
quadtree subdivision (\texttt{verify\_ell\_global\_hess}). \qed

\subsection{Proof of Lemma~\ref{lem:q9_sheppard_borell} and 4D Certification Architecture}
Set $r' := \frac{2}{\pi}\arcsin\gamma \in [r, 1)$, and let
$((G_1, U_1), (G_2, U_2))$ be a $+\gamma$-correlated pair of standard Gaussian
vectors in $\R^2$. By Sheppard's formula~\cite{Sheppard1899},
$(X, Y) := (\sgn(G_1), \sgn(G_2))$ is $r'$-correlated uniform on $\{-1, 1\}^2$.
Defining $A(G_1, U_1) := \One\{U_1 \le \Phi^{-1}(a_{\sgn(G_1)})\}$ and
$B(G_2, U_2) := \One\{-U_2 \le \Phi^{-1}(b_{\sgn(G_2)})\}$ (with
$a_\pm := a \pm h$, $b_\pm := b \pm k$), and writing
$\Lambda_{+\gamma}^{\mathrm{Gauss}}(a, b) := \Prob(G_1 \le \Phi^{-1}(a),\, G_2 \le \Phi^{-1}(b))$
for $+\gamma$-correlated standard Gaussians $(G_1, G_2)$, Borell's theorem~\cite{Borell1985}
gives
\[
  \E_{(X, Y) \sim r'}\!\left[\Lambda_{-\gamma}^{\mathrm{Gauss}}(a_X, b_Y)\right]
  \;=\; \E[A B]
  \;=\; a - \E[A(1 - B)]
  \;\ge\; a - \Lambda_{+\gamma}^{\mathrm{Gauss}}(a, 1 - b)
  \;=\; \Lambda_{-\gamma}^{\mathrm{Gauss}}(a, b),
\]
proving $\Delta_{r'}\Lambda_{-\gamma}^{\mathrm{Gauss}} \ge 0$. By step-negation
symmetry $(h, k) \mapsto (-h, -k)$ we may assume $h \ge 0$, and setting
$l := |k| \ge 0$, strict supermodularity
($\partial_{ab}\Lambda_{-\gamma}^{\mathrm{Gauss}} > 0$) gives
$D_{\mathrm{sm}} := \Lambda_{-\gamma}(a+h, b+l) + \Lambda_{-\gamma}(a-h, b-l) - \Lambda_{-\gamma}(a+h, b-l) - \Lambda_{-\gamma}(a-h, b+l) \ge 0$,
whence both signs $k = \pm l$ satisfy
\[
  \Delta_r\Lambda_{-\gamma}(h, +l)
  \;=\; \Delta_r\Lambda_{-\gamma}(h, -l) + \frac{r}{2} D_{\mathrm{sm}}
  \;\ge\; \Delta_r\Lambda_{-\gamma}(h, -l)
  \;=\; \Delta_{r'}\Lambda_{-\gamma}(h, -l) + \frac{r' - r}{4} D_{\mathrm{sm}}
  \;\ge\; 0.
\]

\emph{4D certification architecture (\texttt{certify\_phi\_ell\_global.py}).}
Identify the feasible set $\{(a, b, h, k) : a \pm h,\, b \pm k \in [0, 1]\}$
with corner tuples $(a+h, a-h, b+k, b-k) \in [0, 1]^4$. Three general
reductions apply across every box before branch-and-bound:
(a)~$\Delta_r\max(0, a + b - 1) \ge 0$ everywhere (by convexity of
$s \mapsto \max(0, s - 1)$, and trivially on $\Omega$ where the center vanishes),
so $\Delta_r(\widehat{\Phi}_{\mathrm{ell}} - \varepsilon) \ge c_{\mathrm{ell}}\Delta_r F_{\mathrm{ell}}$;
(b)~at any \emph{inactive} center
($\widehat{\Phi}_{\mathrm{ell}}(a, b) - \varepsilon \le \Lambda_{-r_{\mathrm{SB}}}^{\mathrm{Gauss}}(a, b)$),
$\widetilde{\Phi}_r(a, b) = \Lambda_{-r_{\mathrm{SB}}}^{\mathrm{Gauss}}(a, b)$
while all four corners satisfy $\widetilde{\Phi}_r \ge \Lambda_{-r_{\mathrm{SB}}}^{\mathrm{Gauss}}$,
so Lemma~\ref{lem:q9_sheppard_borell} immediately proves
$\Delta_r\widetilde{\Phi}_r \ge \Delta_r\Lambda_{-r_{\mathrm{SB}}}^{\mathrm{Gauss}} \ge 0$;
and (c)~at any \emph{active} center, since
$\widetilde{\Phi}_r = \max(\widehat{\Phi}_{\mathrm{ell}} - \varepsilon, \Lambda_{-r_{\mathrm{SB}}}^{\mathrm{Gauss}})$,
each of the four corners may be lower-bounded independently by either branch
(in particular substituting the smooth/boundary-regular branch
$\Lambda_{-r_{\mathrm{SB}}}^{\mathrm{Gauss}}$ or exact boundary values
whenever a corner touches $\partial([0, 1]^2)$, avoiding $C^2$ evaluation of
$F_{\mathrm{ell}}$ where $\Phi^{-1}$ diverges).
For each anchor of Table~\ref{tab:q9_ladder}:
(1)~exchange, complement, and step-negation symmetries reduce $[0, 1]^4$ to
$\Omega := \{0 \le a \le 1/2,\; a \le b \le 1 - a,\; 0 \le h \le a,\; 0 \le l \le \min(b, 1 - b)\}$
with $\sgn(k) \in \{-1, +1\}$;
(2)~on the boundary strip $a \le a_{\mathrm{cut}} \le \varepsilon/c_{\mathrm{ell}}$,
$a + b \le 1$ and $F_{\mathrm{ell}}(a, b) \le \min(a, b) = a$ give
$\widehat{\Phi}_{\mathrm{ell}}(a, b) - \varepsilon \le c_{\mathrm{ell}} a - \varepsilon \le 0 \le \Lambda_{-r_{\mathrm{SB}}}^{\mathrm{Gauss}}(a, b)$,
so the center is inactive and reduction~(b) yields $\Delta_r\widetilde{\Phi}_r \ge 0$;
(3)~on $\Omega \cap \{a \ge a_{\mathrm{cut}}\}$, an exact 2D Sheppard--Borell
active-set quadtree isolates the active $(a, b)$ region and certifies a 2D
small-step collar $(h, l) \in [0, h_1] \times [0, l_1]$ (with
$h_1 := a_{\mathrm{lo}}/d_h$ and $l_1 := \min(b_{\mathrm{lo}}, 1 - b_{\mathrm{hi}})/d_l$
on each $(a, b)$-strip for integers $d_h, d_l \ge 2$, together with strict
per-box checks $a \pm h_1,\, b \pm l_1 \in (0, 1)$, so all four rays remain
strictly inside $(0, 1)^2$; boxes failing a check are pruned by the
Sheppard--Borell test or split) via \emph{ray-cone
Hessian bounds}: parameterizing the four rays
$p_{\sigma_1,\sigma_2}(t) := (a + t\sigma_1 h,\, b + t\sigma_2 k)$
($t \in [0, 1]$, $(\sigma_1, \sigma_2) \in \{-1, +1\}^2$) with weights
$w_{\sigma_1,\sigma_2} := \frac{1 + \sigma_1\sigma_2 r}{4}$ gives the exact
second-order Taylor integral
\[
  \Delta_r F_{\mathrm{ell}}(a, b; h, k)
  \;=\; \int_0^1 (1 - t)\Bigl[\overline{F}_{aa}(t)\,h^2
        + 2\,\overline{F}_{ab}^{(r)}(t)\,h k + \overline{F}_{bb}(t)\,k^2\Bigr]\,dt,
\]
where $\overline{F}_{aa}(t) := \sum_{\sigma_1,\sigma_2} w_{\sigma_1,\sigma_2} F_{\mathrm{ell},aa}(p_{\sigma_1,\sigma_2}(t))$,
$\overline{F}_{bb}(t) := \sum_{\sigma_1,\sigma_2} w_{\sigma_1,\sigma_2} F_{\mathrm{ell},bb}(p_{\sigma_1,\sigma_2}(t))$,
and $\overline{F}_{ab}^{(r)}(t) := \frac{1+r}{4}\bigl(F_{\mathrm{ell},ab}(p_{++}(t)) + F_{\mathrm{ell},ab}(p_{--}(t))\bigr) - \frac{1-r}{4}\bigl(F_{\mathrm{ell},ab}(p_{+-}(t)) + F_{\mathrm{ell},ab}(p_{-+}(t))\bigr)$.
On any ray-enclosing interior box where $F_{\mathrm{ell},aa} \ge A_{\mathrm{lo}}$,
$F_{\mathrm{ell},bb} \ge B_{\mathrm{lo}}$, and $F_{\mathrm{ell},ab} \in [C_{\mathrm{lo}}, C_{\mathrm{hi}}]$,
the integrand is lower-bounded by
$A_{\mathrm{lo}} h^2 - \bigl(2 r C_{\mathrm{hi}} + (1 - r)(C_{\mathrm{hi}} - C_{\mathrm{lo}})\bigr)|hk| + B_{\mathrm{lo}} k^2$
for $hk \le 0$ and
$A_{\mathrm{lo}} h^2 + \bigl((1 + r)C_{\mathrm{lo}} - (1 - r)C_{\mathrm{hi}}\bigr)hk + B_{\mathrm{lo}} k^2$
for $hk \ge 0$ (enclosed with factored center exponentials; as the step size
shrinks, the cross-ray variation $(1 - r)(C_{\mathrm{hi}} - C_{\mathrm{lo}}) \to 0$
and Lemma~\ref{lem:q9_ell_hess} ensures strict positive definiteness).
The remaining step groups $H := \{2 h \in [2 h_1, 1],\; 2 l \in [0, 1]\}$ and
$L := \{2 h \in [0, 2 h_1],\; 2 l \in [2 l_1, 1]\}$ are discharged by adaptive
4D \texttt{flint.arb} branch-and-bound combining three pruning primitives:
(i)~the ray-cone Hessian bound above on small-step interior boxes;
(ii)~centered $4 \times 4$ Taylor-$2$ lower bounds on smooth interior boxes
$X = [\underline{x}, \overline{x}]$ (center $x_c$, half-widths $w$): letting
$H(X)$ be a symmetric interval enclosure of $\nabla^2(\Delta_r F_{\mathrm{ell}})$
on $X$ and certifying a lower eigenvalue shift $\mu_{\min} \in \R$ (via
interval Cholesky or eigenvalue lower bound on $H(X) - \mu_{\min} I_4 \succ 0$)
gives $\min_{x \in X} \Delta_r F_{\mathrm{ell}}(x) \ge \Delta_r F_{\mathrm{ell}}(x_c) - \sum_{j=1}^4 |\partial_j \Delta_r F_{\mathrm{ell}}(x_c)| w_j + \frac{1}{2}\min(0, \mu_{\min})\|w\|_2^2$
(and sharper quadratic minimization when $H(X)$ is strictly positive definite);
and (iii)~Baumann-vertex mean-value enclosures~\cite{Baumann1988} paired with
Sheppard--Borell corner substitutions (reduction~(c), closing boundary-touching
and seam-straddling boxes): for a $C^1$ branch combination $\psi$ on $X$ with
gradient enclosure $\nabla\psi(X) \subseteq [g_{\mathrm{lo}}, g_{\mathrm{hi}}]$,
the optimal Baumann center $c_j^* := \overline{x}_j$ ($g_{\mathrm{hi},j} \le 0$),
$c_j^* := \underline{x}_j$ ($g_{\mathrm{lo},j} \ge 0$), and
$c_j^* := (g_{\mathrm{hi},j}\underline{x}_j - g_{\mathrm{lo},j}\overline{x}_j)/(g_{\mathrm{hi},j} - g_{\mathrm{lo},j})$
($g_{\mathrm{lo},j} < 0 < g_{\mathrm{hi},j}$) yields
$\min_{x \in X}\psi(x) \ge \psi(c^*) + \sum_{j=1}^4 \min\bigl(g_{\mathrm{lo},j}(\overline{x}_j - c_j^*),\, g_{\mathrm{hi},j}(\underline{x}_j - c_j^*)\bigr)$,
which remains finite up to $\partial([0, 1]^2)$ because substituting
$\Lambda_{-r_{\mathrm{SB}}}^{\mathrm{Gauss}}$ at any boundary-touching corner
keeps all first partial derivatives uniformly bounded in $[0, 1]$. \qed

\subsection{Proof of Lemma~\ref{lem:q9_corner_planes} and Box-Uniform Lorenz Solver}
For~\eqref{eq:q9_plane_ll}, supermodularity gives
$\Psi(a, \alpha) - \Psi(a_0, \alpha_l) \ge (\Psi(a, \alpha_l) - \Psi(a_0, \alpha_l)) + (\Psi(a_0, \alpha) - \Psi(a_0, \alpha_l))$,
and separate convexity lower-bounds the two right-hand differences by
$\Psi_a^+(a_0, \alpha_l)(a - a_0)$ and $\Psi_\alpha^+(a_0, \alpha_l)(\alpha - \alpha_l)$.
For~\eqref{eq:q9_plane_ur}, supermodularity gives
$\Psi(a_1, \alpha_h) - \Psi(a, \alpha) \le (\Psi(a_1, \alpha_h) - \Psi(a, \alpha_h)) + (\Psi(a_1, \alpha_h) - \Psi(a_1, \alpha))$,
upper-bounded by $\Psi_a^-(a_1, \alpha_h)(a_1 - a) + \Psi_\alpha^-(a_1, \alpha_h)(\alpha_h - \alpha)$.
Both branches $\Psi^{(1)} := \widehat{\Phi}_{\mathrm{ell}} - \varepsilon$ and
$\Psi^{(2)} := \Lambda_{-r_{\mathrm{SB}}}^{\mathrm{Gauss}}$ satisfy all
hypotheses globally on $[0, 1]^2$ (note $\Psi^{(1)}$ maps into $[-\varepsilon, 1] \subset \R$):
for $F_{\mathrm{ell}}$, Lemma~\ref{lem:q9_ell_hess} gives
$F_{\mathrm{ell}, aa}, F_{\mathrm{ell}, bb}, F_{\mathrm{ell}, ab} > 0$ on
$(0, 1)^2$ (separate strict convexity and supermodularity), while the Plackett
squeeze $\max(0, a + b - 1) \le \Lambda_{-r_{\mathrm{ell},1}}^{\mathrm{Gauss}}(a, b) \le F_{\mathrm{ell}}(a, b) \le \min(a, b)$
with $F_{\mathrm{ell}}(0, b) = 0$ and $F_{\mathrm{ell}}(1, b) = b$ forces
$0 \le F_{\mathrm{ell}, a}^+(0, b) \le F_{\mathrm{ell}, a}(a, b) \le F_{\mathrm{ell}, a}^-(1, b) \le 1$
(and symmetrically for $F_{\mathrm{ell}, b}$), establishing coordinatewise
$1$-Lipschitzness; the convex combination with $(1 - c_{\mathrm{ell}})\max(0, a + b - 1)$
and $\Lambda_{-r_{\mathrm{SB}}}^{\mathrm{Gauss}}$ immediately preserve all four
properties. Each branch of $U_{b,1}(\tau; \beta)$ has the form
$G_{\mathrm{br}}(\beta, \alpha) := \frac{1 - \tau}{2}\alpha - w_a\widetilde{\Phi}_r(\frac{1+\beta}{2}, \alpha) - w_b\widetilde{\Phi}_r(\frac{1-\beta}{2}, \alpha)$
with $(w_a, w_b) \in \bigl\{(\frac{1+r}{4}, \frac{1-r}{4}),\, (\frac{1-r}{4}, \frac{1+r}{4})\bigr\}$.
On each non-degenerate sub-box $[b_0, b_1] \times [\alpha_l, \alpha_h]$,
applying~\eqref{eq:q9_plane_ll} and~\eqref{eq:q9_plane_ur} branchwise to each
term yields affine upper bounds $A_L, A_H \ge G_{\mathrm{br}}$; taking the
convex combination $(1 - \lambda) A_L + \lambda A_H$ with $\lambda \in [0, 1]$
(choosing an interior $\alpha$- or $\beta$-slope-canceling weight
$\lambda \in (0, 1)$ when endpoint slopes have opposite signs, and clamping to
$\{0, 1\}$ otherwise, refined adaptively by 2D bisection) yields sound
second-order box-uniform upper bounds on $\sup_{\beta \in [B_-, B_+]} U_{b,1}(\tau; \beta)$. \qed

\subsection{Complete 50-Anchor Table}
Table~\ref{tab:q9_ladder} lists all \NumAnchors{} globally certified
\texttt{ell\_exp} anchors spanning $r \in [93/200, 41/50]$ (boxes with
$r_+ \le 93/200$ in $[34/100, 93/200]$ validly use Anchor~\#1 via
Proposition~\ref{prop:q9_lorenz}) in exact reduced rational form together with
both pre-freeze offline (\TotalAnchorBoxesOffline{}, from shipped anchor JSONs
predating the final frozen kernel timestamp) and independent frozen-code
Tier-2(2) single-host (\TotalAnchorBoxesTierTwo{}) 4D \texttt{flint.arb} box
counts (\texttt{left = 0} and \texttt{VERIFIED = True} on every anchor).

{\scriptsize\setlength{\tabcolsep}{1.8pt}
\begin{longtable}{@{}rcrrrrrrrrrrr@{}}
\caption{All \NumAnchors{} globally certified \texttt{ell\_exp} anchors covering
$r \in [93/200, 41/50]$ (\NumLadderAnchors{} ladder \texttt{L} +
\NumMidpointAnchors{} midpoint \texttt{M}; all fractions reduced; exact $20$-bit
outward-rounded $r_{\mathrm{SB}} \ge \sin(\pi r/2)$; \texttt{left = 0} and
\texttt{VERIFIED = True} on every anchor both offline and in frozen-code
Tier-2(2) re-certification).}\label{tab:q9_ladder}\\
\toprule
\# & T & $r$ & $c_{\mathrm{ell}}$ & $r_{\mathrm{ell},0}$ & $r_{\mathrm{ell},1}$ & $r_{\mathrm{SB}}$ & $a_u$ & $a_v$ & $d_{\mathrm{ell}}$ & $\varepsilon$ & Offline & Tier-2 \\
\midrule
\endfirsthead
\toprule
\# & T & $r$ & $c_{\mathrm{ell}}$ & $r_{\mathrm{ell},0}$ & $r_{\mathrm{ell},1}$ & $r_{\mathrm{SB}}$ & $a_u$ & $a_v$ & $d_{\mathrm{ell}}$ & $\varepsilon$ & Offline & Tier-2 \\
\midrule
\endhead
\bottomrule
\multicolumn{13}{@{}p{\textwidth}@{}}{\tiny $^*$Anchor~\#43 (\texttt{r0723}): single-host Shard~7/9 ($46$ workers) gave $8{,}681{,}365$ boxes; the redundant $7$-host replay of its $25$ slabs gave $8{,}671{,}357$ boxes. Both runs tile the identical domain (same $25$ slabs, collars, and initial shards; \texttt{left = 0} in every slab); the $-10{,}008$ difference comes solely from worker-count-dependent scheduling in \texttt{certify\_ell\_slab} and is reconciled box-for-box in Appendix~\ref{subsec:verif_q9}.}
\endfoot
 1 & L & $93/200$ & $9/10$ & $99/200$ & $5963/10000$ & $87449/131072$ & $8/5$ & $9/20$ & $2/25$ & $1/10000$ & 2{,}618{,}671 & 2{,}634{,}249 \\
 2 & L & $99/200$ & $89/100$ & $13/25$ & $3149/5000$ & $367805/524288$ & $8/5$ & $9/20$ & $2/25$ & $1/10000$ & 3{,}777{,}042 & 3{,}762{,}336 \\
 3 & L & $257/500$ & $89/100$ & $67/125$ & $1311/2000$ & $757581/1048576$ & $9/5$ & $9/20$ & $2/25$ & $1/12500$ & 6{,}120{,}752 & 6{,}162{,}295 \\
 4 & L & $53/100$ & $22/25$ & $549/1000$ & $837/1250$ & $96945/131072$ & $9/5$ & $9/20$ & $2/25$ & $1/15000$ & 8{,}407{,}766 & 8{,}459{,}230 \\
 5 & L & $271/500$ & $22/25$ & $281/500$ & $3427/5000$ & $197181/262144$ & $2$ & $9/20$ & $1/10$ & $1/20000$ & 9{,}182{,}462 & 9{,}194{,}252 \\
 6 & L & $137/250$ & $87/100$ & $71/125$ & $429/625$ & $795201/1048576$ & $2$ & $9/20$ & $1/10$ & $1/20000$ & 8{,}568{,}927 & 8{,}562{,}568 \\
 7 & L & $139/250$ & $87/100$ & $72/125$ & $6969/10000$ & $803727/1048576$ & $2$ & $9/20$ & $1/10$ & $1/20000$ & 9{,}002{,}151 & 9{,}007{,}171 \\
 8 & L & $141/250$ & $87/100$ & $73/125$ & $442/625$ & $406063/524288$ & $2$ & $9/20$ & $1/10$ & $1/20000$ & 9{,}468{,}238 & 9{,}472{,}241 \\
 9 & L & $143/250$ & $87/100$ & $74/125$ & $7173/10000$ & $820397/1048576$ & $2$ & $9/20$ & $1/10$ & $1/20000$ & 9{,}931{,}219 & 9{,}929{,}931 \\
10 & M & $72/125$ & $43/50$ & $149/250$ & $3581/5000$ & $206121/262144$ & $2$ & $9/20$ & $1/10$ & $1/20000$ & 9{,}261{,}609 & 9{,}256{,}628 \\
11 & L & $29/50$ & $43/50$ & $3/5$ & $1803/2500$ & $414269/524288$ & $2$ & $9/20$ & $1/10$ & $1/20000$ & 9{,}480{,}619 & 9{,}477{,}369 \\
12 & M & $73/125$ & $43/50$ & $151/250$ & $7263/10000$ & $52035/65536$ & $9/4$ & $9/20$ & $1/10$ & $1/20000$ & 11{,}161{,}288 & 11{,}182{,}536 \\
13 & L & $147/250$ & $43/50$ & $76/125$ & $7313/10000$ & $836549/1048576$ & $9/4$ & $9/20$ & $1/10$ & $1/20000$ & 11{,}425{,}650 & 11{,}424{,}920 \\
14 & M & $74/125$ & $43/50$ & $153/250$ & $7363/10000$ & $105063/131072$ & $9/4$ & $9/20$ & $1/10$ & $1/20000$ & 11{,}691{,}510 & 11{,}722{,}645 \\
15 & L & $149/250$ & $43/50$ & $77/125$ & $1853/2500$ & $844427/1048576$ & $9/4$ & $9/20$ & $1/10$ & $1/20000$ & 12{,}070{,}553 & 11{,}955{,}475 \\
16 & M & $3/5$ & $17/20$ & $619/1000$ & $1481/2000$ & $212079/262144$ & $9/4$ & $9/20$ & $1/10$ & $1/20000$ & 12{,}551{,}946 & 12{,}566{,}737 \\
17 & L & $151/250$ & $17/20$ & $623/1000$ & $7453/10000$ & $213043/262144$ & $9/4$ & $9/20$ & $1/10$ & $1/20000$ & 12{,}831{,}868 & 12{,}843{,}110 \\
18 & M & $76/125$ & $17/20$ & $627/1000$ & $7501/10000$ & $427997/524288$ & $9/4$ & $9/20$ & $1/10$ & $1/20000$ & 13{,}112{,}553 & 13{,}126{,}926 \\
19 & L & $153/250$ & $17/20$ & $631/1000$ & $151/200$ & $859783/1048576$ & $9/4$ & $9/20$ & $1/10$ & $1/20000$ & 13{,}439{,}725 & 13{,}427{,}314 \\
20 & M & $77/125$ & $17/20$ & $159/250$ & $3799/5000$ & $863537/1048576$ & $9/4$ & $9/20$ & $1/10$ & $1/20000$ & 12{,}184{,}789 & 12{,}152{,}885 \\
21 & L & $31/50$ & $17/20$ & $16/25$ & $3823/5000$ & $867257/1048576$ & $9/4$ & $9/20$ & $1/10$ & $1/20000$ & 12{,}446{,}421 & 12{,}456{,}825 \\
22 & M & $1249/2000$ & $17/20$ & $323/500$ & $77/100$ & $435701/524288$ & $9/4$ & $9/20$ & $1/10$ & $1/20000$ & 10{,}840{,}676 & 10{,}800{,}679 \\
23 & L & $629/1000$ & $17/20$ & $13/20$ & $7753/10000$ & $875503/1048576$ & $9/4$ & $9/20$ & $1/10$ & $1/20000$ & 11{,}692{,}644 & 11{,}695{,}160 \\
24 & M & $633/1000$ & $17/20$ & $131/200$ & $39/50$ & $879111/1048576$ & $9/4$ & $17/40$ & $1/10$ & $1/20000$ & 10{,}981{,}357 & 10{,}945{,}753 \\
25 & L & $637/1000$ & $17/20$ & $659/1000$ & $1569/2000$ & $882685/1048576$ & $9/4$ & $2/5$ & $1/10$ & $1/20000$ & 11{,}376{,}406 & 11{,}392{,}970 \\
26 & M & $641/1000$ & $17/20$ & $83/125$ & $789/1000$ & $55389/65536$ & $9/4$ & $2/5$ & $1/10$ & $1/20000$ & 10{,}542{,}720 & 10{,}521{,}239 \\
27 & L & $129/200$ & $17/20$ & $669/1000$ & $496/625$ & $6951/8192$ & $9/4$ & $2/5$ & $1/10$ & $1/20000$ & 9{,}777{,}909 & 9{,}789{,}430 \\
28 & M & $649/1000$ & $169/200$ & $673/1000$ & $3979/5000$ & $893197/1048576$ & $9/4$ & $2/5$ & $1/10$ & $1/20000$ & 9{,}663{,}248 & 9{,}617{,}609 \\
29 & L & $653/1000$ & $21/25$ & $169/250$ & $7979/10000$ & $448315/524288$ & $9/4$ & $2/5$ & $1/10$ & $1/20000$ & 10{,}414{,}993 & 10{,}411{,}188 \\
30 & M & $657/1000$ & $21/25$ & $1361/2000$ & $1003/1250$ & $900029/1048576$ & $19/8$ & $3/8$ & $1/10$ & $1/15000$ & 10{,}824{,}845 & 10{,}803{,}484 \\
31 & L & $661/1000$ & $21/25$ & $137/200$ & $8069/10000$ & $903391/1048576$ & $5/2$ & $7/20$ & $1/10$ & $1/15000$ & 11{,}530{,}023 & 11{,}544{,}011 \\
32 & M & $133/200$ & $167/200$ & $69/100$ & $8091/10000$ & $453359/524288$ & $5/2$ & $13/40$ & $1/10$ & $1/15000$ & 10{,}739{,}283 & 10{,}704{,}861 \\
33 & L & $669/1000$ & $83/100$ & $347/500$ & $8113/10000$ & $910009/1048576$ & $5/2$ & $3/10$ & $1/10$ & $1/15000$ & 10{,}933{,}411 & 10{,}929{,}852 \\
34 & M & $269/400$ & $167/200$ & $1397/2000$ & $2043/2500$ & $228215/262144$ & $5/2$ & $13/40$ & $1/10$ & $1/12500$ & 10{,}060{,}511 & 10{,}038{,}456 \\
35 & L & $169/250$ & $21/25$ & $703/1000$ & $8231/10000$ & $915683/1048576$ & $5/2$ & $7/20$ & $1/10$ & $1/12500$ & 9{,}722{,}005 & 9{,}735{,}652 \\
36 & M & $1363/2000$ & $167/200$ & $709/1000$ & $8269/10000$ & $460031/524288$ & $5/2$ & $7/20$ & $1/10$ & $1/12500$ & 9{,}053{,}391 & 9{,}035{,}329 \\
37 & L & $687/1000$ & $83/100$ & $357/500$ & $8307/10000$ & $924373/1048576$ & $5/2$ & $7/20$ & $1/10$ & $1/12500$ & 9{,}340{,}374 & 9{,}351{,}778 \\
38 & M & $277/400$ & $33/40$ & $18/25$ & $1669/2000$ & $116077/131072$ & $5/2$ & $13/40$ & $1/10$ & $1/10000$ & 9{,}114{,}712 & 9{,}076{,}858 \\
39 & L & $349/500$ & $41/50$ & $363/500$ & $524/625$ & $233197/262144$ & $5/2$ & $3/10$ & $1/10$ & $1/10000$ & 9{,}019{,}574 & 9{,}032{,}301 \\
40 & M & $88/125$ & $163/200$ & $733/1000$ & $8427/10000$ & $937261/1048576$ & $5/2$ & $11/40$ & $1/10$ & $1/10000$ & 8{,}742{,}097 & 8{,}722{,}555 \\
41 & L & $71/100$ & $81/100$ & $37/50$ & $8471/10000$ & $941651/1048576$ & $5/2$ & $1/4$ & $1/10$ & $1/10000$ & 8{,}495{,}914 & 8{,}515{,}285 \\
42 & M & $1433/2000$ & $161/200$ & $747/1000$ & $213/250$ & $118289/131072$ & $5/2$ & $9/40$ & $1/10$ & $1/8000$ & 8{,}488{,}921 & 8{,}472{,}544 \\
43 & L & $723/1000$ & $4/5$ & $377/500$ & $1071/1250$ & $475437/524288$ & $5/2$ & $1/5$ & $1/10$ & $1/8000$ & 8{,}679{,}121 & 8{,}681{,}365$^*$ \\
44 & M & $1461/2000$ & $159/200$ & $381/500$ & $4313/5000$ & $956015/1048576$ & $5/2$ & $1/5$ & $1/10$ & $1/8000$ & 8{,}515{,}928 & 8{,}509{,}253 \\
45 & L & $369/500$ & $79/100$ & $77/100$ & $2171/2500$ & $961023/1048576$ & $5/2$ & $1/5$ & $1/10$ & $1/8000$ & 8{,}325{,}679 & 8{,}325{,}327 \\
46 & M & $747/1000$ & $39/50$ & $781/1000$ & $8741/10000$ & $966857/1048576$ & $5/2$ & $1/5$ & $1/10$ & $1/6000$ & 7{,}214{,}758 & 7{,}209{,}411 \\
47 & L & $189/250$ & $77/100$ & $791/1000$ & $8797/10000$ & $972497/1048576$ & $5/2$ & $1/5$ & $1/10$ & $1/5000$ & 6{,}760{,}117 & 6{,}759{,}472 \\
48 & L & $389/500$ & $3/4$ & $102/125$ & $2237/2500$ & $985465/1048576$ & $5/2$ & $1/5$ & $1/10$ & $1/5000$ & 5{,}996{,}624 & 6{,}004{,}662 \\
49 & L & $4/5$ & $73/100$ & $21/25$ & $4549/5000$ & $124657/131072$ & $5/2$ & $1/5$ & $1/10$ & $1/4000$ & 5{,}593{,}512 & 5{,}575{,}014 \\
50 & L & $41/50$ & $69/100$ & $43/50$ & $37/40$ & $1006941/1048576$ & $5/2$ & $1/5$ & $1/10$ & $1/2500$ & 5{,}609{,}170 & 5{,}612{,}278 \\
\midrule
\multicolumn{11}{@{}l}{\textbf{Total (\NumAnchors{} anchors, $100\%$ \texttt{left = 0}, \texttt{VERIFIED = True})}} & \textbf{\TotalAnchorBoxesOffline} & \textbf{\TotalAnchorBoxesTierTwo} \\
\end{longtable}
}
\end{qnineenv}

\section{Formal Verification in Lean 4 and Multi-Tier Computational Audits \texorpdfstring{\qnine{($q = 1/2$ and $q = 9$)}}{(q = 1/2 and q = 9)}}
\label{app:verification}

\subsection{\texorpdfstring{\qnine{End-to-End Lean 4 Formalization and \texttt{flint.arb} Audit for $q = 1/2$}}{End-to-End Lean 4 Formalization and flint.arb Audit for q = 1/2}}
\label{subsec:verif_qhalf}

Every definition, analytical lemma, inductive step, and finite rational/interval
certificate in \qnine{the $q = 1/2$ proof}
(Sections~\ref{subsec:sec4_global}--\ref{subsec:sec4_synthesis} and
Appendices~\ref{app:global}--\ref{app:high_rho}) has been formally verified from
first principles in the Lean~4 theorem prover (\texttt{v4.33.1}, Mathlib commit
\texttt{0df444a360eaa60ab8c11dca51a86af692955474})
across two integrated libraries, \texttt{QStab} ($|\rho| \le R_*$) and
\texttt{YuHalf} ($9/10 \le |\rho| \le 1$ and global stitching across
$\rho \in [-1, 1]$), culminating in \texttt{YuHalf.Headline}:
\begin{itemize}\sloppy
  \item \textbf{Repository Scale and Closure:} The formalization
        (\LeanRepoLink) comprises $837$ \texttt{.lean} source
        files ($582$ in \texttt{YuHalf} and $255$ in \texttt{QStab}), of which
        $833$ project modules lie in the transitive import closure
        \texttt{Closure(YuHalf.Headline)} ($834$ in the wrapper module closure
        \texttt{Closure(YuHalfChallenge.\allowbreak Solution)}; the remaining
        $3$--$4$ files are auxiliary entry-point/test wrappers outside the
        import closure).
  \item \textbf{Kernel-Checked Certificates:} All finite branch-and-bound,
        Bernstein, quadrature, Hermite, cubic-Taylor, and base-case certificates
        are verified inside Lean's trusted kernel via $56{,}397$ calls to
        \texttt{decide +kernel} ($48{,}674$ in \texttt{YuHalf} and $7{,}723$ in
        \texttt{QStab}), spanning $173$ certificate shards in \texttt{QStab},
        $299$ Check~2 shards ($423{,}275$ leaves) in \texttt{YuHalf}, $153$
        Check~4 shards ($122{,}306$ leaves) in \texttt{YuHalf}, $6$ cubic ODE
        $Y(c)$-table shards ($2{,}745$ cells covering $[127/32768 - 2^{-84}, 1/2]$)
        in \texttt{YuHalf}, and $15 \times 64 = 960$ strict $n \le 3$ Check~3
        interval checks in \texttt{YuHalf}.
  \item \textbf{Axiom and Soundness Audit:} All $837$ source files (and in
        particular the entire transitive closure) contain $0$ occurrences of
        \texttt{sorry} and $0$ occurrences of \texttt{native\_decide}, depending solely on Lean's three standard
        foundational axioms (\texttt{propext}, \texttt{Quot.sound}, and \texttt{Classical.choice}).
        Independent replay verification passes both \texttt{leanchecker --fresh}
        (exit code $0$ across all $11{,}332$ compiled \texttt{.olean} files,
        including Mathlib) and sandboxed \texttt{comparator}
        (\texttt{Environment.\allowbreak replay}) against the standalone specification
        \texttt{YuHalf/Spec.lean}.
\end{itemize}

Table~\ref{tab:lean_map} records the correspondence between the sections and
theorems of this manuscript and their Lean~4 modules. Note carefully the exact
mechanization boundary: the $q = 1/2$ Lean~4 libraries \texttt{YuHalf} and
\texttt{QStab} formally verify Sections~\ref{subsec:sec4_global}--\ref{subsec:sec4_synthesis}
and Appendices~\ref{app:global}--\ref{app:high_rho} (Theorems~\ref{thm:main}
and~\ref{thm:bounded_ext} together with the core geometric-mean inequality
$\sqrt{y(g)\,z(g)} \ge S(\E[g])$ of Theorem~\ref{thm:gm_inductive}), whereas
the downstream deductions in Section~\ref{subsec:unbalanced_ck}
and Appendix~\ref{app:unbalanced_ck} (Lemma~\ref{lem:unbalanced_ck},
Proposition~\ref{prop:profile_to_deficit}, and Theorem~\ref{thm:tsallis_high_rho})
are self-contained pen-and-paper proofs outside Lean~4; Corollary~\ref{cor:balanced_consequences}
and the conclusion of Remark~\ref{rem:jensen_balanced_ck} are mechanized in the
$q = 9$ library \texttt{YuQ9} (Appendix~\ref{subsec:verif_q9_lean}). Likewise, the auxiliary
Python scripts \texttt{small\_noise.py} and \texttt{continuation.py} cited in
Appendices~\ref{app:low_rho}--\ref{app:continuation} serve purely as auxiliary
exploratory cross-checks; the Lean~4 kernel certificates in \texttt{QStab} are
the sole formal authority for Regimes~I--III. In addition, all numerical
certificates for the high-correlation $[0.90, 1)$ regime (with smooth
$d \to 0^+$ extension in Checks~$0$ and~$3$) are independently reproduced in
$30.53\text{ s}$ on $28$ workers by a single standalone $2{,}074$-line Zero-Float
$96$-bit \texttt{flint.arb} script \texttt{cert\_yu\_gm\_arb.py} (and identically
at $256$-bit precision with identical $718{,}372 + 240{,}210 = 958{,}582$ box
counts; Table~\ref{tab:arb_audit}), whose built-in abstract syntax tree (AST)
audit confirms $0$ references to \texttt{float}, $0$ floating-point literals,
$0$ integer-literal true-divisions, and $0$ external data files. The verifier
\texttt{cert\_yu\_gm\_arb.py} ($2{,}074$ lines) is pinned by its SHA-256 digest
in Table~\ref{tab:artifact_digests} and archived at \BundleLink.

\medskip
{\sloppy
\noindent\textbf{Verbatim specification.} The human-audited specification
boundary for $q = 1/2$ is \texttt{YuHalf/Spec.lean} ($208$ lines; SHA-256 in
Table~\ref{tab:artifact_digests}), which imports only Mathlib. Its model
definitions (Listing~\ref{lst:spec_model}, shared verbatim with
\texttt{YuQ9/Spec.lean}) and headline propositions (Listing~\ref{lst:spec_half})
are reproduced below with docstrings omitted and Unicode symbols typeset; every
headline theorem in \texttt{YuHalf/Headline.lean} has as its type literally one
of these propositions. A point of the cube is \texttt{x : Fin N} $\to$
\texttt{Bool} (with \texttt{true} read as $+1$), and a balanced Boolean
(resp.\ bounded) $g$ corresponds to $f = 2g - 1$ with values in $\{-1, 1\}$
(resp.\ $[-1, 1]$). For $|t| \le 1$ one has
$D(t) = \sqrt{(1+t)/2} + \sqrt{(1-t)/2}$, so that
$D(T_\rho f) = \sqrt{T_\rho g} + \sqrt{1 - T_\rho g}$ and
$D(|\rho|) = \sqrt{(1-\rho)/2} + \sqrt{(1+\rho)/2}$. Hence
\texttt{YuHalfFullBoolean} and \texttt{YuHalfFullBooleanEq} state
Theorem~\ref{thm:main} (for all $N \ge 0$ and $\rho \in [-1, 1]$);
\texttt{YuHalfFullBounded}, \texttt{YuHalfFullBoundedEq}, and
\texttt{YuHalfEndpointOne} state Theorem~\ref{thm:bounded_ext}(1)--(2) (clause~(3)
at $\rho = 0$ is immediate since $T_0 f \equiv 0$); and the four
\texttt{YuHalfHighRho*} propositions state the high-correlation regime
$9/10 \le |\rho| < 1$ of Theorem~\ref{thm:high_rho} (together with $|\rho| = 1$).\par}

\begin{lstlisting}[style=leanspec, caption={Model definitions shared verbatim by \texttt{YuHalf/Spec.lean} and \texttt{YuQ9/Spec.lean} (namespaces \texttt{YuHalf.Spec}, \texttt{YuQ9.Spec}).}, label={lst:spec_model}]
noncomputable def expect {N : <@$\mathbb{N}$@>} (f : (Fin N <@$\to$@> Bool) <@$\to$@> <@$\mathbb{R}$@>) : <@$\mathbb{R}$@> :=
  (<@$\textstyle\sum$@> x, f x) / 2 ^ N
def IsBalanced {N : <@$\mathbb{N}$@>} (f : (Fin N <@$\to$@> Bool) <@$\to$@> <@$\mathbb{R}$@>) : Prop :=
  <@$\textstyle\sum$@> x, f x = 0
def IsBoolean {N : <@$\mathbb{N}$@>} (f : (Fin N <@$\to$@> Bool) <@$\to$@> <@$\mathbb{R}$@>) : Prop :=
  <@$\forall$@> x, f x = 1 <@$\vee$@> f x = -1
def IsBounded {N : <@$\mathbb{N}$@>} (f : (Fin N <@$\to$@> Bool) <@$\to$@> <@$\mathbb{R}$@>) : Prop :=
  <@$\forall$@> x, |f x| <@$\le$@> 1
def IsDictator {N : <@$\mathbb{N}$@>} (f : (Fin N <@$\to$@> Bool) <@$\to$@> <@$\mathbb{R}$@>) : Prop :=
  <@$\exists$@> i : Fin N, (<@$\forall$@> x, f x = if x i then 1 else -1) <@$\vee$@> (<@$\forall$@> x, f x = if x i then -1 else 1)
noncomputable def noiseKernel {N : <@$\mathbb{N}$@>} (<@$\rho$@> : <@$\mathbb{R}$@>) (x y : Fin N <@$\to$@> Bool) : <@$\mathbb{R}$@> :=
  <@$\textstyle\prod$@> i, if x i = y i then (1 + <@$\rho$@>) / 2 else (1 - <@$\rho$@>) / 2
noncomputable def noiseOp {N : <@$\mathbb{N}$@>} (<@$\rho$@> : <@$\mathbb{R}$@>) (f : (Fin N <@$\to$@> Bool) <@$\to$@> <@$\mathbb{R}$@>) (x : Fin N <@$\to$@> Bool) : <@$\mathbb{R}$@> :=
  <@$\textstyle\sum$@> y, noiseKernel <@$\rho$@> x y * f y
\end{lstlisting}

\begin{lstlisting}[style=leanspec, caption={Headline propositions of \texttt{YuHalf/Spec.lean} ($q = 1/2$), verbatim (docstrings omitted).}, label={lst:spec_half}]
noncomputable def D (t : <@$\mathbb{R}$@>) : <@$\mathbb{R}$@> :=
  Real.sqrt (1 + Real.sqrt (1 - t ^ 2))
noncomputable def deficit {N : <@$\mathbb{N}$@>} (<@$\rho$@> : <@$\mathbb{R}$@>) (f : (Fin N <@$\to$@> Bool) <@$\to$@> <@$\mathbb{R}$@>) : <@$\mathbb{R}$@> :=
  expect (fun x => D (noiseOp <@$\rho$@> f x)) - D |<@$\rho$@>|
def YuHalfEndpointOne : Prop :=
  <@$\forall$@> (N : <@$\mathbb{N}$@>) (f : (Fin N <@$\to$@> Bool) <@$\to$@> <@$\mathbb{R}$@>) (<@$\rho$@> : <@$\mathbb{R}$@>),
    IsBalanced f <@$\to$@> IsBounded f <@$\to$@> |<@$\rho$@>| = 1 <@$\to$@>
      0 <@$\le$@> deficit <@$\rho$@> f <@$\wedge$@> (deficit <@$\rho$@> f = 0 <@$\leftrightarrow$@> IsBoolean f)
def YuHalfHighRhoBoolean : Prop :=
  <@$\forall$@> (N : <@$\mathbb{N}$@>) (f : (Fin N <@$\to$@> Bool) <@$\to$@> <@$\mathbb{R}$@>) (<@$\rho$@> : <@$\mathbb{R}$@>),
    IsBalanced f <@$\to$@> IsBoolean f <@$\to$@> 9 / 10 <@$\le$@> |<@$\rho$@>| <@$\to$@> |<@$\rho$@>| <@$\le$@> 1 <@$\to$@> 0 <@$\le$@> deficit <@$\rho$@> f
def YuHalfHighRhoBooleanEq : Prop :=
  <@$\forall$@> (N : <@$\mathbb{N}$@>) (f : (Fin N <@$\to$@> Bool) <@$\to$@> <@$\mathbb{R}$@>) (<@$\rho$@> : <@$\mathbb{R}$@>),
    IsBalanced f <@$\to$@> IsBoolean f <@$\to$@> 9 / 10 <@$\le$@> |<@$\rho$@>| <@$\to$@> |<@$\rho$@>| < 1 <@$\to$@> (deficit <@$\rho$@> f = 0 <@$\leftrightarrow$@> IsDictator f)
def YuHalfHighRhoBounded : Prop :=
  <@$\forall$@> (N : <@$\mathbb{N}$@>) (f : (Fin N <@$\to$@> Bool) <@$\to$@> <@$\mathbb{R}$@>) (<@$\rho$@> : <@$\mathbb{R}$@>),
    IsBalanced f <@$\to$@> IsBounded f <@$\to$@> 9 / 10 <@$\le$@> |<@$\rho$@>| <@$\to$@> |<@$\rho$@>| <@$\le$@> 1 <@$\to$@> 0 <@$\le$@> deficit <@$\rho$@> f
def YuHalfHighRhoBoundedEq : Prop :=
  <@$\forall$@> (N : <@$\mathbb{N}$@>) (f : (Fin N <@$\to$@> Bool) <@$\to$@> <@$\mathbb{R}$@>) (<@$\rho$@> : <@$\mathbb{R}$@>),
    IsBalanced f <@$\to$@> IsBounded f <@$\to$@> 9 / 10 <@$\le$@> |<@$\rho$@>| <@$\to$@> |<@$\rho$@>| < 1 <@$\to$@> (deficit <@$\rho$@> f = 0 <@$\leftrightarrow$@> IsDictator f)
def YuHalfFullBoolean : Prop :=
  <@$\forall$@> (N : <@$\mathbb{N}$@>) (f : (Fin N <@$\to$@> Bool) <@$\to$@> <@$\mathbb{R}$@>) (<@$\rho$@> : <@$\mathbb{R}$@>),
    IsBalanced f <@$\to$@> IsBoolean f <@$\to$@> |<@$\rho$@>| <@$\le$@> 1 <@$\to$@> 0 <@$\le$@> deficit <@$\rho$@> f
def YuHalfFullBooleanEq : Prop :=
  <@$\forall$@> (N : <@$\mathbb{N}$@>) (f : (Fin N <@$\to$@> Bool) <@$\to$@> <@$\mathbb{R}$@>) (<@$\rho$@> : <@$\mathbb{R}$@>),
    IsBalanced f <@$\to$@> IsBoolean f <@$\to$@> 0 < |<@$\rho$@>| <@$\to$@> |<@$\rho$@>| < 1 <@$\to$@> (deficit <@$\rho$@> f = 0 <@$\leftrightarrow$@> IsDictator f)
def YuHalfFullBounded : Prop :=
  <@$\forall$@> (N : <@$\mathbb{N}$@>) (f : (Fin N <@$\to$@> Bool) <@$\to$@> <@$\mathbb{R}$@>) (<@$\rho$@> : <@$\mathbb{R}$@>),
    IsBalanced f <@$\to$@> IsBounded f <@$\to$@> |<@$\rho$@>| <@$\le$@> 1 <@$\to$@> 0 <@$\le$@> deficit <@$\rho$@> f
def YuHalfFullBoundedEq : Prop :=
  <@$\forall$@> (N : <@$\mathbb{N}$@>) (f : (Fin N <@$\to$@> Bool) <@$\to$@> <@$\mathbb{R}$@>) (<@$\rho$@> : <@$\mathbb{R}$@>),
    IsBalanced f <@$\to$@> IsBounded f <@$\to$@> 0 < |<@$\rho$@>| <@$\to$@> |<@$\rho$@>| < 1 <@$\to$@> (deficit <@$\rho$@> f = 0 <@$\leftrightarrow$@> IsDictator f)
\end{lstlisting}

\begin{table}[ht]
\centering
\caption{Traceability map from manuscript components and theorems to the Lean~4
(\texttt{v4.33.1}) formalization (\texttt{YuHalf} + \texttt{QStab}, $837$ files,
$0$ \texttt{sorry}, $0$ \texttt{native\_decide}).}
\label{tab:lean_map}
\scriptsize
\setlength{\tabcolsep}{4pt}
\begin{tabular}{@{}>{\raggedright\arraybackslash}p{0.31\textwidth}>{\raggedright\arraybackslash}p{0.25\textwidth}>{\raggedright\arraybackslash}p{0.40\textwidth}@{}}
\toprule
Manuscript Component & Primary Results & Lean 4 Modules \\
\midrule
Secs.~\ref{sec:intro}, \ref{subsec:sec4_synthesis}: Headlines \& Assembly & Thms.~\ref{thm:main}, \ref{thm:bounded_ext} & \texttt{YuHalf/Spec.lean}, \texttt{QStab/Stage2/Assembly.lean}, \texttt{YuHalf/Headline.lean} \\
Sec.~\ref{subsec:sec4_global}, App.~\ref{app:global}: $\{0,1\}$ Equiv., $n=0$, $|\rho|\in\{0,1\}$, $-\rho$ & Lem.~\ref{lem:D_basic}; Prop.~\ref{prop:boundary_regimes} & \texttt{YuHalf/SpecSanity.lean}, \texttt{YuHalf/Bridge/Endpoint.lean} \\
Sec.~\ref{subsec:sec4_global}, App.~\ref{app:global}: Polytope Lifting \& Rearrangement & Lems.~\ref{lem:hull}, \ref{lem:compression}, \ref{lem:b4_analytic} & \texttt{QStab/Stage1/Hull.lean}, \texttt{QStab/Stage1/Compression.lean}, \texttt{QStab/Stage2/Coordinate.lean} \\
Sec.~\ref{subsec:sec4_low}, App.~\ref{app:low_rho}: Low Correlation $0 < |\rho| \le 1/4$ & Thm.~\ref{thm:low_rho}; Lems.~\ref{lem:bonami}, \ref{lem:low_fourier}; Prop.~\ref{prop:low_bulk_neardict} & \texttt{QStab/Fourier/Hypercontractive.lean}, \texttt{QStab/Stage1/*}, \texttt{QStab/Cert/Bulk*} \\
Sec.~\ref{subsec:sec4_cont}, App.~\ref{app:continuation}: Continuation $1/4 \le |\rho| \le 27/50$ & Thm.~\ref{thm:flow}; Lems.~\ref{lem:flow_F_conc}, \ref{lem:flow_cert} & \texttt{QStab/Stage2/Cont/}: \texttt{Flow.lean}, \texttt{Edge.lean}, \texttt{Central.lean}, \texttt{CertDefs.lean}, \texttt{CertIface.lean}, \texttt{Cert/*}, \texttt{Theorem.lean} \\
Sec.~\ref{subsec:sec4_mid}, App.~\ref{app:mid_rho}: Induction $13/25 \le |\rho| \le R_*$ & Thm.~\ref{thm:mid_rho}; Cor.~\ref{cor:start_27_50}; Lem.~\ref{lem:mid_scalar_conds}; Prop.~\ref{prop:mid_inductive} & \texttt{QStab/Stage2/}: \texttt{Splitting.lean}, \texttt{Induction.lean}, \texttt{PairReduction.lean}, \texttt{Theorem91.lean} \\
Sec.~\ref{subsec:sec4_high}, App.~\ref{app:high_rho}: Kernel $G$, Profile $S$, Checks 0--1 & Prop.~\ref{prop:check0}; Lem.~\ref{lem:S_props}; Prop.~\ref{prop:checks134}(1) & \texttt{YuHalf/Kernel/Defs.lean}, \texttt{Check0.lean}; \texttt{YuHalf/Profile/IsoProfile.lean}, \texttt{Check1.lean} \\
Sec.~\ref{subsec:sec4_high}, App.~\ref{app:high_rho}: $19$-Band Pair Inequality (Check 2) & Thm.~\ref{thm:lemma34} & \texttt{YuHalf/Check2/Reg123\_*}, \texttt{Reg4\_*}, \texttt{Theorem51.lean}; \texttt{YuHalf/Cert/Check2All.lean} \\
Sec.~\ref{subsec:sec4_high}, App.~\ref{app:high_rho}: Cauchy--Schwarz Duality (Check 4), $n\le 3$, Geometric-Mean Ind. & Lem.~\ref{lem:cs_reduction}; Prop.~\ref{prop:checks134}(2)--(3); Thms.~\ref{thm:gm_inductive}, \ref{thm:high_rho} & \texttt{YuHalf/Duality/CSReduction.lean}, \texttt{Check4.lean}; \texttt{YuHalf/Induction/Check3.lean}, \texttt{Main.lean} \\
\bottomrule
\end{tabular}
\end{table}

\begin{table}[ht]
\centering
\caption{Summary of the six standalone Zero-Float $96$-bit \texttt{flint.arb}
verification stages for $|\rho| \in [0.90, 1)$ in \texttt{cert\_yu\_gm\_arb.py}.}
\label{tab:arb_audit}
\scriptsize
\setlength{\tabcolsep}{4pt}
\begin{tabular}{@{}llrr>{\raggedright\arraybackslash}p{0.43\textwidth}@{}}
\toprule
Stage & Scope & Work Units & Wall (s) & Certified Result \\
\midrule
\texttt{[AST]}     & Source hygiene & $2{,}074$ lines   & $<0.01$ & $0$ float refs/literals/int-lit divs, $0$ banned imports \\
\texttt{[Check 0]} & Prop.~\ref{prop:check0}(2) & $106$ ivs & $0.00$ & $G''<0$, $\widetilde{G}>0$, $\widetilde{G}'<0$, $K_{\mathrm{ode}}$ \& $d/b(d)^2$ increasing on $[0, 0.0625]$ \\
\texttt{[Check 1]} & Prop.~\ref{prop:checks134}(1) & $19$ bands & $0.00$ & $K_{\sup}\le 0.79180658$, $K_{\mathrm{eff}}\le 0.79715422$, margin $\ge +0.008897$ \\
\texttt{[Check 2]} & Thm.~\ref{thm:lemma34} & $718{,}372$ boxes & $17.29$ & Ratio strictly $> \mu$ for $p_0 < p_1$ across all $19$ bands \\
\texttt{[Check 3]} & Prop.~\ref{prop:checks134}(3) & $20 + 168$ fns & $0.16$ & $15$ strict $n \le 3$ cases ($M(3)=20$) gap $\ge +0.02221670$ on $[0, 0.05]$; $0$ $b_4$ violations on $M(4)=168$ (Lem.~\ref{lem:b4_analytic}) \\
\texttt{[Check 4]} & Prop.~\ref{prop:checks134}(2) & $240{,}210$ boxes & $13.02$ & Bulk $2$D inequality $> 0$; $57/57$ exact dyadic strip areas \\
\midrule
\textbf{Total} & \textbf{All 6 Stages} & \textbf{$958{,}582$ boxes} & \textbf{$30.53$} & \textbf{ALL CHECKS PASSED} \\
\bottomrule
\end{tabular}
\end{table}

\begin{qnineenv}
\sloppy
\subsection{\texorpdfstring{\qnine{Lean 4 Formalization for $q = 9$ and the Balanced Consequences on $[1/2, 9]$}}{Lean 4 Formalization for q = 9 and the Balanced Consequences on [1/2, 9]}}
\label{subsec:verif_q9_lean}

Theorem~\ref{thm:main_q9} and Corollary~\ref{cor:balanced_consequences} are
formally verified in the Lean~4 theorem prover (\texttt{v4.33.1}, Mathlib commit
\texttt{0df444a360eaa60ab8c11dca51a86af692955474}, i.e.\ the same toolchain as
for $q = 1/2$) in the library \texttt{YuQ9} (\LeanRepoLink), which imports the
$q = 1/2$ libraries \texttt{QStab} and \texttt{YuHalf} of
Appendix~\ref{subsec:verif_qhalf} unchanged:
\begin{itemize}
  \item \textbf{Specification.} The trusted statement file
        \texttt{YuQ9/Spec.lean} ($245$ lines; SHA-256 in
        Table~\ref{tab:artifact_digests}) imports only Mathlib, shares the model
        definitions of Listing~\ref{lst:spec_model}, and states the $13$
        headline propositions reproduced verbatim in
        Listing~\ref{lst:spec_nine}. With $f = 2g - 1$,
        $S_q(t) := (\frac{1+t}{2})^q + (\frac{1-t}{2})^q$ (so that
        $\E[S_q(T_\rho f)] = \mathbf{S}^{(\rho)}_{q,\mathrm{sym}}(g)$ and
        $S_q(|\rho|) = d^q + (1-d)^q$), $F_9 = 256\,S_9 - 1$, and the
        natural-logarithm entropy $\texttt{h2} = (\ln 2)\,h_2$, the propositions
        \texttt{YuQ9AtNineBoolean}, \texttt{YuQ9AtNineBounded}, and
        \texttt{YuQ9AtNineBoundedEq} state Theorem~\ref{thm:main_q9}(1);
        \texttt{YuQHalfToOneBounded(Eq)}, \texttt{YuBalancedCKBounded(Eq)}, and
        \texttt{YuQ9Interval19Bounded(Eq)} state
        Corollary~\ref{cor:balanced_consequences}(1)--(3) together with its
        interior equality characterization; and \texttt{YuQOneToTwoBounded(Eq)},
        \texttt{YuQ9Interval29Boolean}, and \texttt{YuQ9Interval19Boolean} record
        the sub-ranges $q \in [1, 2]$, $[2, 9]$, and $[1, 9]$ explicitly. All
        statements are quantified over every dimension $N \ge 0$ and every
        $\rho \in [-1, 1]$. The module \texttt{YuQ9/SpecSanity.lean} adds
        non-vacuity checks (instances with $N = 0$ and $N = 1$ and special
        values of $S_q$, $F_9$, and \texttt{h2}).
  \item \textbf{Scale.} The handwritten part of \texttt{YuQ9} comprises
        $142$ modules ($138{,}380$ lines): the global reductions, exterior
        Claims~1--5, the analytic engines with their soundness theorems, the
        certificate checkers, and the assembly. All other modules are
        machine-generated certificate data, produced by Python generators from
        the exact rational cover \texttt{q9\_cover.json.gz} and the anchor
        specifications: Bernstein (\texttt{Poly3D}) certificates for the
        $230{,}443$ standard leaves and \texttt{LowBeta} certificates for the
        $25{,}717$ smooth leaves of the cover ($12{,}854$ shards), exclusion
        certificates for its $20{,}618$ analytically excluded leaves,
        $120{,}165$ Fourier modules covering all \NumSlabs{} slabs, and
        $393{,}580$ four-dimensional two-point certificate shards over $48$
        elliptic-cone anchors.
  \item \textbf{Kernel-checked certificates.} Every certificate family follows
        one pattern: a computable Boolean checker, a soundness theorem proved in
        Lean (\emph{checker accepts} $\Rightarrow$ \emph{mathematical
        statement}), and data modules that establish acceptance by kernel
        evaluation (\texttt{decide +kernel} or \texttt{rfl}). The
        four-dimensional anchor certificates use a dedicated $48$-bit
        fixed-point ball arithmetic written in Lean core
        (\texttt{YuQ9/Ell/Ball48.lean}), whose soundness is proved by an exact
        embedding into the $96$-bit ball arithmetic of \texttt{YuHalf}
        (\texttt{YuQ9/Ell/Ball48Sound.lean}).
  \item \textbf{Axiom and soundness audit.} (i)~A static scan of all
        $656{,}221$ released Lean source files ($254$ in \texttt{QStab}, $579$
        in \texttt{YuHalf}, and $655{,}388$ in \texttt{YuQ9}, including every
        generated certificate shard) finds no \texttt{sorry},
        \texttt{admit}, \texttt{native\_decide}, \texttt{axiom} declaration, or
        other forbidden token, checks the toolchain and Mathlib pins, and checks
        that \texttt{YuQ9/Spec.lean} imports only Mathlib. (ii)~Because a
        static scan sees only source text, the authoritative check is the
        elaborated trust gate \texttt{YuQ9/Gate.lean} ($541$ lines; SHA-256 in
        Table~\ref{tab:artifact_digests}). It traverses the \emph{kernel}
        dependency cone of the given declarations---types, values,
        constructors, and recursors, a superset of what \texttt{\#print axioms}
        traverses---and fails the build if the cone contains \texttt{sorryAx};
        any of \texttt{Lean.ofReduceBool}, \texttt{Lean.ofReduceNat},
        \texttt{Lean.trustCompiler}, \texttt{Lean.reduceBool},
        \texttt{Lean.reduceNat}; any axiom other than \texttt{propext},
        \texttt{Quot.sound}, and \texttt{Classical.choice}; a missing constant;
        or a project constant (any constant of \texttt{QStab}, \texttt{YuHalf},
        or \texttt{YuQ9}) marked \texttt{@[implemented\_by]},
        \texttt{@[extern]}, or \texttt{unsafe}. A cross-check
        (\texttt{\#yuq9\_gate\_crosscheck}, run in every gate run) confirms that
        its axiom set equals (and by construction contains) the one computed by
        \texttt{Lean.CollectAxioms} (the traversal behind \texttt{\#print axioms}).
        All $656{,}221$ released source files were compiled from scratch in one
        clean build, on which the gate was run, together with
        \texttt{\#yuq9\_gate\_modules YuQ9 YuHalf QStab} over every imported
        project module and \texttt{\#print axioms}, in $30$ separate runs: one
        on the backbone (Stage~H0, the exterior, the $8$ outer slabs, the
        sort-hull reduction, and the assembly theorem below) and one on each of
        the $29$ middle slabs. Every run reported $0$ errors, $0$ warnings, and
        axiom set exactly
        $\{\texttt{propext}, \texttt{Classical.choice}, \texttt{Quot.sound}\}$
        ($235{,}382{,}276$ kernel constants inspected, summed over the runs).
  \item \textbf{Compositional assembly.} \texttt{YuQ9/GateCheckBackbone.lean}
        proves, as one kernel-checked theorem
        \texttt{YuQ9.all13Headlines\_of\_remaining\_slabs}, the conjunction of
        all $13$ headline propositions from $29$ hypotheses
        $\texttt{SlabStrict}\,(a_k, b_k)$, $k = 3, \dots, 31$, whose consecutive
        rational endpoints run from $a_3 = 2/5$ to $b_{31} = 389/500$. Each
        hypothesis is proved as a closed theorem
        \texttt{YuQ9.Interior.slab}$k$\texttt{\_strict\_uncond} (module
        \texttt{YuQ9/Interior/Slab}$k$\texttt{Uncond.lean}) and gated in its own
        middle-slab run, and the $29$ theorem statements coincide symbol for
        symbol with the $29$ hypotheses (checked mechanically on the source text
        and on the elaborated types, against the \texttt{\#check} output of the
        $29$ slab runs). The final modus ponens has not been
        elaborated as a single term, because loading the entire import closure
        into one Lean process requires more than $220$~GiB of resident memory;
        the single-term assembly modules
        (\texttt{YuQ9/Interior/AssemblyUncond.lean}, \texttt{YuQ9/Headline.lean},
        and \texttt{YuQ9/GateCheckFull.lean}) are included for machines with
        sufficient memory.
  \item \textbf{Mechanization boundary.} The specification covers Theorem~\ref{thm:main_q9}(1)
        and Corollary~\ref{cor:balanced_consequences}(1)--(3) with their
        interior equality characterizations, for all $N \ge 0$ (the corollary
        assumes $n \ge 1$) and all $\rho \in [-1, 1]$. It does not cover the
        boundary-correlation clauses (2)--(3) of Theorem~\ref{thm:main_q9}
        (elementary; Lemma~\ref{lem:q9_reductions}(1)); the restatements of
        Corollary~\ref{cor:balanced_consequences}(2) in bits and as a mutual
        information (the specification uses the equivalent expectation form in
        nats); or the general $[a, b]$ interpolation property, of which Lean
        proves only the instances it needs ($a = 1/2$, $b \in \{2, 9\}$). On the
        $q = 1/2$ side, Lemma~\ref{lem:unbalanced_ck},
        Proposition~\ref{prop:profile_to_deficit}, and
        Theorem~\ref{thm:tsallis_high_rho} remain pen-and-paper
        (Appendix~\ref{subsec:verif_qhalf}), and results that this manuscript
        only cites (the general Courtade--Kumar and Li--M\'edard theorems and
        the $q = 10$ counterexample) are not formalized. Conversely, three steps
        that are argued on paper in this manuscript are mechanized, by routes
        that differ slightly from the paper's. Corollary~\ref{cor:balanced_consequences}:
        in Lean, $q \in [1/2, 2]$ (including balanced Courtade--Kumar at
        $q = 1$) follows from Theorem~\ref{thm:bounded_ext} and the Parseval
        identity~\eqref{eq:Delta_2_strict} (with $\E[f^2] \le 1$) by the Descartes-rule argument with
        $(a, b) = (1/2, 2)$, and only $q \in (1, 9]$ uses
        Theorem~\ref{thm:main_q9} (\texttt{Reduction/Descartes.lean},
        \texttt{Reduction/SortHull.lean}). The conclusion of
        Remark~\ref{rem:jensen_balanced_ck} is obtained by the same route rather
        than by Jensen's inequality. And the balanced Courtade--Kumar input to
        Proposition~\ref{prop:q9_claim5}: \texttt{Exterior/Claim5b.lean} uses
        \texttt{YuQ9.yuBalancedCKBounded} from \texttt{YuQ9.HeadlineH0}, which
        imports no exterior or interior module, so the use is mechanically
        non-circular.
\end{itemize}

\begin{table}[ht]
\centering
\caption{Traceability map from the $q = 9$ manuscript components and
Corollary~\ref{cor:balanced_consequences} to the Lean~4 library \texttt{YuQ9}
(paths relative to \texttt{YuQ9/}; key theorem names in parentheses).}
\label{tab:lean_map_q9}
\scriptsize
\setlength{\tabcolsep}{4pt}
\begin{tabular}{@{}>{\raggedright\arraybackslash}p{0.25\textwidth}>{\raggedright\arraybackslash}p{0.22\textwidth}>{\raggedright\arraybackslash}p{0.49\textwidth}@{}}
\toprule
Manuscript component & Primary results & Lean 4 modules \\
\midrule
Secs.~\ref{sec:intro}, \ref{subsec:interval}, \ref{subsec:sec4_q9_synthesis}: headlines and assembly & Thm.~\ref{thm:main_q9}(1); Cor.~\ref{cor:balanced_consequences} & \texttt{Spec.lean}; \texttt{Headline.lean}; \texttt{HeadlineH0.lean}; \texttt{GateCheckBackbone.lean} (\texttt{all13Headlines\_of\_remaining\_slabs}) \\
Sec.~\ref{subsec:interval}: interval consequences & Cor.~\ref{cor:balanced_consequences}; Rem.~\ref{rem:jensen_balanced_ck} (conclusion) & \texttt{Reduction/Descartes.lean} (\texttt{exp\_descartes}, \texttt{descartes\_master\_non\_dictator}); \texttt{Reduction/SortHull.lean}; \texttt{Bridge/Defs.lean} \\
Sec.~\ref{subsec:sec4_q9_setup}, App.~\ref{app:q9_exterior}: global reductions & Lem.~\ref{lem:q9_reductions} & \texttt{Reduction/SortHull.lean} (\texttt{hull\_convex\_ineq}, \texttt{compression\_F9}, \texttt{boolean\_F9\_strict\_of\_monotone}); \texttt{Bridge/Defs.lean} \\
Sec.~\ref{subsec:sec4_q9_exterior}, App.~\ref{app:q9_exterior}: exterior Claims~1--5 & Props.~\ref{prop:q9_claim1}--\ref{prop:q9_claim5} & \texttt{Exterior/Claim1.lean}, \texttt{Claim2.lean}, \texttt{Claim3.lean}, \texttt{Claim4Scalar.lean}, \texttt{Claim4Mid.lean}, \texttt{Claim5a.lean}, \texttt{Claim5b.lean}; \texttt{Exterior/Assembly.lean}, \texttt{Exterior/Uncond.lean} \\
Sec.~\ref{subsec:sec4_q9_engines}, App.~\ref{app:q9_base97}: section-coupling relaxation & Prop.~\ref{prop:q9_base97_valid}; Lem.~\ref{lem:q9_refined_stein} & \texttt{Base97/Equalities.lean}, \texttt{CoreRows.lean}, \texttt{Rows.lean}, \texttt{BernsteinUr.lean}; \texttt{Base97/Stein.lean} (\texttt{khintchine\_stein\_master}), \texttt{SteinCertSound.lean} \\
Sec.~\ref{subsec:sec4_q9_engines}, App.~\ref{app:q9_fourier}: Fourier--Khintchine engines & Thm.~\ref{thm:q9_fk}; Prop.~\ref{prop:q9_cos2pi}; Thm.~\ref{thm:q9_s4_lagrange} & \texttt{Fourier/Khintchine.lean} (\texttt{fourier\_khintchine\_bound}); \texttt{Fourier/Cos2Pi.lean}; \texttt{Fourier/S4Lagrange.lean} \\
Sec.~\ref{subsec:sec4_q9_engines}, App.~\ref{app:q9_spectral}: hypercontractive, tail, spectral, and chaos cuts & Thm.~\ref{thm:q9_weven}; Prop.~\ref{prop:q9_lowb} & \texttt{HC/Forward.lean}, \texttt{HC/Reverse.lean}; \texttt{Tails/EP3.lean}; \texttt{Tails/Weven.lean} (\texttt{weven\_cap}); \texttt{Tails/LowBeta*.lean} \\
Sec.~\ref{subsec:sec4_q9_ell}, App.~\ref{app:q9_ell}: elliptic-cone subsolution & Prop.~\ref{prop:q9_lorenz}; Lems.~\ref{lem:q9_ell_hess}--\ref{lem:q9_corner_planes} & \texttt{Ell/Defs.lean}, \texttt{Ell/Tensor.lean}; \texttt{Ell/Hessian.lean}, \texttt{Ell/EllHessSound.lean}, \texttt{Ell/Hess/}; \texttt{Ell/Borell2D.lean} (\texttt{sheppard\_borell\_two\_point}); \texttt{Ell/LorenzSolver.lean} \\
App.~\ref{app:q9_ell}: anchor certificates & Tab.~\ref{tab:q9_ladder} & \texttt{Ell/Ball48.lean}, \texttt{Ball48Sound.lean}; \texttt{Ell/EllTwoPtSound.lean}, \texttt{EllTwoPtCover.lean}; \texttt{Ell/InteriorAnchorsEnds.lean}; \texttt{Interior/EllAnchorBridge.lean} \\
Sec.~\ref{subsec:sec4_q9_synthesis}: \NumSlabs{}-slab partition and proof of Thm.~\ref{thm:main_q9} & interior box & \texttt{Interior/SlabSoundCore.lean} (\texttt{SlabStrict}, \texttt{slabStrict\_trans}); \texttt{Cert/Poly3DSound.lean}, \texttt{Cert/LeafPolyBridge.lean}, \texttt{Interior/SmoothBridgeSound.lean}; per-slab data and bridges; \texttt{Interior/Assembly.lean}, \texttt{Interior/AssemblyUncond.lean} \\
\bottomrule
\end{tabular}
\end{table}

\noindent\textbf{Relation to the archived computations.} The Lean proof re-proves
every computational step inside the kernel with its own certificates:
\begin{itemize}
  \item \emph{Interior cover.} The \NumSlabs{} slab trees coincide with
        \texttt{q9\_cover.json.gz} (the same \TotalRoots{} roots, \TotalSplits{}
        splits, and \TotalLeaves{} leaves: $230{,}443$ standard, $25{,}717$
        low-$\beta$, and $20{,}618$ excluded), with identical dual multipliers
        on all spot-checked leaves. Leaf positivity is certified by exact
        Bernstein split trees with an affine tail (\texttt{Cert/Poly3DSound.lean})
        and, on low-$\beta$ leaves, by Taylor--Lagrange panels in $96$-bit ball
        arithmetic (\texttt{Interior/SmoothBridgeSound.lean}), in place of the
        C/GMP Bernstein branch-and-bound of \texttt{q9\_audit\_bundle}.
  \item \emph{Elliptic-cone anchors.} All $50$ anchor parameter sets and
        global Hessian certificates coincide with Table~\ref{tab:q9_ladder}
        (both use the tail cutoff $R_0 = 12$). Lean certifies the
        four-dimensional two-point inequality for Anchors~\#1--\#48, exactly
        the anchors used on slabs~$03$--$31$, by Ball48 trees instead of
        \texttt{flint.arb} boxes. On slab~$02$ and slabs~$32$--$33$, where the
        cover uses Anchors~\#1, \#49, and \#50, Lean instead uses separately
        certified end-anchor subsolutions (the maximum of a Fr\'echet floor and
        two sum-of-squares atoms, with kernel-checked four-dimensional SOS
        identities; \texttt{Ell/InteriorAnchorsEnds.lean}) together with
        one-dimensional Bernstein bounds on their Lorenz functions; leaves whose
        cover right-hand side is not met by these bounds are re-checked with the
        new right-hand side. Anchors~\#49 and \#50 are therefore not used by the
        Lean proof.
  \item \emph{Exterior.} The certificates for Claims~1, 3, 5a, and 5b and for
        the low and middle bands of Claim~4 (including the $257$-leaf subcover)
        coincide with the bundle's boxes, leaves, and multipliers and are
        re-certified in Lean arithmetic. Claim~2 is certified with a different,
        weaker but sufficient numerical constant. The high band of Claim~4 uses
        its own cover: $64$ boxes on $[21/50, 17/25]$ with $15$ exact-rational
        four-dimensional SOS anchors, plus $45$ boxes on $[17/25, 99/100]$, in
        place of the $21$ elliptic-cone anchors used in
        Proposition~\ref{prop:q9_claim4}.
  \item \emph{Engines.} The Stein minorants are the same five quartics,
        certified against a degree-$181$ polynomial minorant (matching the
        bundle's degree-$181$ joint Taylor minorant on $t \in [0, 5]$; degree
        $61$ is used only for the single-point bound $h_{\mathrm{St}}(1) > 3/8$);
        Part~1 of Lemma~\ref{lem:q9_refined_stein} is proved with an extra factor
        $1/2$ on the $\delta^2/\sqrt{1-\delta^2}$ error term; the body bounds of Theorem~\ref{thm:q9_fk} are
        proved algebraically rather than by panel checks; and several results
        that the manuscript cites (Eaton--Pinelis tail bounds, the Sheppard-type
        Gaussian formula behind Lemma~\ref{lem:q9_sheppard_borell}, and forward
        and reverse hypercontractivity) are proved from first principles.
\end{itemize}
In every case the Lean statement proved is exactly the proposition consumed by
the assembly (the slab propositions \texttt{SlabStrict} and the exterior
claims), so these deviations change only how a step is certified, not what is
proved.

\begin{lstlisting}[style=leanspec, caption={Headline propositions of \texttt{YuQ9/Spec.lean} ($q \in \lbrack 1/2, 9\rbrack$), verbatim (docstrings omitted).}, label={lst:spec_nine}]
noncomputable def Sq (q t : <@$\mathbb{R}$@>) : <@$\mathbb{R}$@> :=
  ((1 + t) / 2) ^ q + ((1 - t) / 2) ^ q
def F9 (t : <@$\mathbb{R}$@>) : <@$\mathbb{R}$@> :=
  36 * t ^ 2 + 126 * t ^ 4 + 84 * t ^ 6 + 9 * t ^ 8
noncomputable def h2 (p : <@$\mathbb{R}$@>) : <@$\mathbb{R}$@> :=
  -(p * Real.log p + (1 - p) * Real.log (1 - p))
def YuBalancedCKBounded : Prop :=
  <@$\forall$@> (N : <@$\mathbb{N}$@>) (f : (Fin N <@$\to$@> Bool) <@$\to$@> <@$\mathbb{R}$@>) (<@$\rho$@> : <@$\mathbb{R}$@>),
    IsBalanced f <@$\to$@> IsBounded f <@$\to$@> |<@$\rho$@>| <@$\le$@> 1 <@$\to$@>
      h2 ((1 + |<@$\rho$@>|) / 2) <@$\le$@> expect (fun x => h2 ((1 + noiseOp <@$\rho$@> f x) / 2))
def YuBalancedCKBoundedEq : Prop :=
  <@$\forall$@> (N : <@$\mathbb{N}$@>) (f : (Fin N <@$\to$@> Bool) <@$\to$@> <@$\mathbb{R}$@>) (<@$\rho$@> : <@$\mathbb{R}$@>),
    IsBalanced f <@$\to$@> IsBounded f <@$\to$@> 0 < |<@$\rho$@>| <@$\to$@> |<@$\rho$@>| < 1 <@$\to$@>
      (expect (fun x => h2 ((1 + noiseOp <@$\rho$@> f x) / 2)) = h2 ((1 + |<@$\rho$@>|) / 2) <@$\leftrightarrow$@> IsDictator f)
def YuQHalfToOneBounded : Prop :=
  <@$\forall$@> (N : <@$\mathbb{N}$@>) (f : (Fin N <@$\to$@> Bool) <@$\to$@> <@$\mathbb{R}$@>) (<@$\rho$@> q : <@$\mathbb{R}$@>),
    IsBalanced f <@$\to$@> IsBounded f <@$\to$@> |<@$\rho$@>| <@$\le$@> 1 <@$\to$@> 1 / 2 <@$\le$@> q <@$\to$@> q <@$\le$@> 1 <@$\to$@>
      Sq q |<@$\rho$@>| <@$\le$@> expect (fun x => Sq q (noiseOp <@$\rho$@> f x))
def YuQHalfToOneBoundedEq : Prop :=
  <@$\forall$@> (N : <@$\mathbb{N}$@>) (f : (Fin N <@$\to$@> Bool) <@$\to$@> <@$\mathbb{R}$@>) (<@$\rho$@> q : <@$\mathbb{R}$@>),
    IsBalanced f <@$\to$@> IsBounded f <@$\to$@> 0 < |<@$\rho$@>| <@$\to$@> |<@$\rho$@>| < 1 <@$\to$@> 1 / 2 <@$\le$@> q <@$\to$@> q < 1 <@$\to$@>
      (expect (fun x => Sq q (noiseOp <@$\rho$@> f x)) = Sq q |<@$\rho$@>| <@$\leftrightarrow$@> IsDictator f)
def YuQOneToTwoBounded : Prop :=
  <@$\forall$@> (N : <@$\mathbb{N}$@>) (f : (Fin N <@$\to$@> Bool) <@$\to$@> <@$\mathbb{R}$@>) (<@$\rho$@> q : <@$\mathbb{R}$@>),
    IsBalanced f <@$\to$@> IsBounded f <@$\to$@> |<@$\rho$@>| <@$\le$@> 1 <@$\to$@> 1 <@$\le$@> q <@$\to$@> q <@$\le$@> 2 <@$\to$@>
      expect (fun x => Sq q (noiseOp <@$\rho$@> f x)) <@$\le$@> Sq q |<@$\rho$@>|
def YuQOneToTwoBoundedEq : Prop :=
  <@$\forall$@> (N : <@$\mathbb{N}$@>) (f : (Fin N <@$\to$@> Bool) <@$\to$@> <@$\mathbb{R}$@>) (<@$\rho$@> q : <@$\mathbb{R}$@>),
    IsBalanced f <@$\to$@> IsBounded f <@$\to$@> 0 < |<@$\rho$@>| <@$\to$@> |<@$\rho$@>| < 1 <@$\to$@> 1 < q <@$\to$@> q <@$\le$@> 2 <@$\to$@>
      (expect (fun x => Sq q (noiseOp <@$\rho$@> f x)) = Sq q |<@$\rho$@>| <@$\leftrightarrow$@> IsDictator f)
def YuQ9AtNineBoolean : Prop :=
  <@$\forall$@> (N : <@$\mathbb{N}$@>) (f : (Fin N <@$\to$@> Bool) <@$\to$@> <@$\mathbb{R}$@>) (<@$\rho$@> : <@$\mathbb{R}$@>),
    IsBalanced f <@$\to$@> IsBoolean f <@$\to$@> |<@$\rho$@>| <@$\le$@> 1 <@$\to$@>
      expect (fun x => F9 (noiseOp <@$\rho$@> f x)) <@$\le$@> F9 |<@$\rho$@>|
def YuQ9AtNineBounded : Prop :=
  <@$\forall$@> (N : <@$\mathbb{N}$@>) (f : (Fin N <@$\to$@> Bool) <@$\to$@> <@$\mathbb{R}$@>) (<@$\rho$@> : <@$\mathbb{R}$@>),
    IsBalanced f <@$\to$@> IsBounded f <@$\to$@> |<@$\rho$@>| <@$\le$@> 1 <@$\to$@>
      expect (fun x => F9 (noiseOp <@$\rho$@> f x)) <@$\le$@> F9 |<@$\rho$@>|
def YuQ9AtNineBoundedEq : Prop :=
  <@$\forall$@> (N : <@$\mathbb{N}$@>) (f : (Fin N <@$\to$@> Bool) <@$\to$@> <@$\mathbb{R}$@>) (<@$\rho$@> : <@$\mathbb{R}$@>),
    IsBalanced f <@$\to$@> IsBounded f <@$\to$@> 0 < |<@$\rho$@>| <@$\to$@> |<@$\rho$@>| < 1 <@$\to$@>
      (expect (fun x => F9 (noiseOp <@$\rho$@> f x)) = F9 |<@$\rho$@>| <@$\leftrightarrow$@> IsDictator f)
def YuQ9Interval29Boolean : Prop :=
  <@$\forall$@> (N : <@$\mathbb{N}$@>) (f : (Fin N <@$\to$@> Bool) <@$\to$@> <@$\mathbb{R}$@>) (<@$\rho$@> q : <@$\mathbb{R}$@>),
    IsBalanced f <@$\to$@> IsBoolean f <@$\to$@> |<@$\rho$@>| <@$\le$@> 1 <@$\to$@> 2 <@$\le$@> q <@$\to$@> q <@$\le$@> 9 <@$\to$@>
      expect (fun x => Sq q (noiseOp <@$\rho$@> f x)) <@$\le$@> Sq q |<@$\rho$@>|
def YuQ9Interval19Boolean : Prop :=
  <@$\forall$@> (N : <@$\mathbb{N}$@>) (f : (Fin N <@$\to$@> Bool) <@$\to$@> <@$\mathbb{R}$@>) (<@$\rho$@> q : <@$\mathbb{R}$@>),
    IsBalanced f <@$\to$@> IsBoolean f <@$\to$@> |<@$\rho$@>| <@$\le$@> 1 <@$\to$@> 1 <@$\le$@> q <@$\to$@> q <@$\le$@> 9 <@$\to$@>
      expect (fun x => Sq q (noiseOp <@$\rho$@> f x)) <@$\le$@> Sq q |<@$\rho$@>|
def YuQ9Interval19Bounded : Prop :=
  <@$\forall$@> (N : <@$\mathbb{N}$@>) (f : (Fin N <@$\to$@> Bool) <@$\to$@> <@$\mathbb{R}$@>) (<@$\rho$@> q : <@$\mathbb{R}$@>),
    IsBalanced f <@$\to$@> IsBounded f <@$\to$@> |<@$\rho$@>| <@$\le$@> 1 <@$\to$@> 1 <@$\le$@> q <@$\to$@> q <@$\le$@> 9 <@$\to$@>
      expect (fun x => Sq q (noiseOp <@$\rho$@> f x)) <@$\le$@> Sq q |<@$\rho$@>|
def YuQ9Interval19BoundedEq : Prop :=
  <@$\forall$@> (N : <@$\mathbb{N}$@>) (f : (Fin N <@$\to$@> Bool) <@$\to$@> <@$\mathbb{R}$@>) (<@$\rho$@> q : <@$\mathbb{R}$@>),
    IsBalanced f <@$\to$@> IsBounded f <@$\to$@> 0 < |<@$\rho$@>| <@$\to$@> |<@$\rho$@>| < 1 <@$\to$@> 1 < q <@$\to$@> q <@$\le$@> 9 <@$\to$@>
      (expect (fun x => Sq q (noiseOp <@$\rho$@> f x)) = Sq q |<@$\rho$@>| <@$\leftrightarrow$@> IsDictator f)
\end{lstlisting}

\subsection{\texorpdfstring{\qnine{Independent Multi-Tier Computational Cross-Check and TCB Disclosure for $q = 9$}}{Independent Multi-Tier Computational Cross-Check and TCB Disclosure for q = 9}}
\label{subsec:verif_q9}

Independently of the Lean~4 formalization of Appendix~\ref{subsec:verif_q9_lean},
which is the formal authority for Theorem~\ref{thm:main_q9}, every numerical
inequality, exterior reduction, 3D interior partition leaf, and 4D elliptic-cone
anchor in the $q = 9$ proof
(Sections~\ref{subsec:sec4_q9_setup}--\ref{subsec:sec4_q9_synthesis} and
Appendices~\ref{app:q9_exterior}--\ref{app:q9_ell}) is also verified by the
standalone computational bundle \texttt{q9\_audit\_bundle} ($21$ active Python
modules, $14{,}955$ lines; \texttt{SHA256SUMS} with $84$ entries, digest in
Table~\ref{tab:artifact_digests}; zero floating-point casts in certified
decisions; archived at \BundleLink). The bundle shares the exact rational cover
\texttt{q9\_cover.json.gz} with the Lean formalization but otherwise runs
independent code (Python with \texttt{flint.arb}, and a C/GMP accelerator, in
place of Lean's kernel), so it is a genuinely independent second check.

\medskip
\noindent\textbf{Reproducibility, negative controls, and explicit non-odd $n = 6$ test function.}
All $21$ active Python modules in \texttt{q9\_audit\_bundle} ($9$ top-level
plus $12$ vendored \texttt{base\_modules/*.py}) explicitly refuse execution
under \texttt{python3 -O} and raise explicit
\texttt{ArithmeticError}/\texttt{ValueError} exceptions instead of bare
\texttt{assert}s. JSON parsers enforce \texttt{parse\_float} rejection across
all certified covers, \texttt{exterior\_q9\_certs.json},
\texttt{base\_modules/stein\_minorants.json}, and all \texttt{base\_modules} CLIs (with zero
raw JSON floats, and static inspection of the shipped certified covers
confirming zero \texttt{NaN}/\texttt{Infinity} literals; parser-level
\texttt{parse\_constant} enforcement is noted among the hardening caveats below; the $50$ anchor JSONs retain four non-certified diagnostic
timing/margin floats while enforcing exact rational/integer parsing on every
certified field). The negative-control suite (\texttt{certify\_q9.py --falsify})
verifies rejection across both C/GMP and pure-Python \texttt{--reference}
backends on tampered Fourier/exponential constants, all four Base97
\texttt{falsify=True} hooks, \texttt{verify\_exterior\_q9.py --falsify},
invalid \texttt{NEW\_c}/\texttt{exp\_y}/\texttt{erf\_lin}/\texttt{weven}
witnesses, tampered \texttt{ell\_exp} anchors, partition gaps/overlaps, raw
JSON floats, every hard-banned multiplier
($\lambda_{38}, \lambda_{39}, \lambda_{67}, \lambda_{68}, \lambda_{69..75}, \lambda_{97} > 0$),
invalid anchor orderings $r_{\mathrm{anc}} < r_0$, and false exclusions across
all $6$ exclusion classes (including \texttt{w1d\_tilt} modes $1$--$4$ on
$\mathrm{Maj}_3$ and $\mathrm{Maj}_5$).

In addition to dictators, odd majorities $\mathrm{Maj}_3, \dots, \mathrm{Maj}_{11}$,
and weighted halfspaces, the falsification suite validates every inequality
family on an explicit \emph{non-odd} balanced monotone $n = 6$ Boolean function
$f(x_1, z)$ ($z \in \{-1, 1\}^5$) with strictly positive $W_1(f_1)$ and
$W_{\mathrm{even}}(f_0)$. Writing $k(z) := \#\{j \in \{1, \dots, 5\} : z_j = +1\}$:
\begin{align*}
  f(+1, z) = +1 &\iff k(z) \ge 2 \;\;\text{or}\;\; z = (+1, -1, -1, -1, -1)
    \qquad \text{($27/32$ ones)}, \\
  f(-1, z) = +1 &\iff k(z) \ge 4 \;\;\text{and}\;\; z \ne (+1, +1, +1, +1, -1)
    \qquad \text{($5/32$ ones)}.
\end{align*}
Direct enumeration verifies that $f$ is monotone and balanced ($\E[f] = 0$) with
$\beta = 11/16$, $\delta_{\mathrm{dict}}(f) = 5/32$, $v = 59/256$,
$W_1(f_1) = 1/128 > 0$, and $W_{\mathrm{even}}(f_0) = 1/32 > 0$.

\medskip
\noindent\textbf{Independent multi-tier audit summary.}
Table~\ref{tab:q9_summary} records the synchronized certificate metrics of
\texttt{q9\_audit\_bundle}, and Table~\ref{tab:q9_independent_audit} summarizes
independent live execution under the frozen $2026\text{-}11\text{-}28$ kernel
(full SHA-256 digests of \texttt{certify\_phi\_ell\_global.py} and
\texttt{bnb\_gmp.c} in Table~\ref{tab:artifact_digests}):
\begin{itemize}
  \item \textbf{Tier~1 fast adversarial audit ($21.42\,\mathrm{min}$, $24$ workers):}
        Passed $6/6$ stages (\texttt{exit 0}): \texttt{SHA256SUMS} $84/84$;
        \texttt{python3 -O} refusal on $21/21$ modules;
        \texttt{--structure-only} (constants, full dual/Bernstein/\texttt{flint.arb}
        verification of Claims~1--5 and all $257 + 1{,}717 = 1{,}974$ exterior
        subcover leaves via \texttt{verify\_exterior\_q9.py}, $37$-slab tree,
        and all $50$ anchor metadata/2D global Hessians in \texttt{flint.arb}); \texttt{--falsify} on both backends;
        pure-Python \texttt{--reference} replay of $193$ leaves ($163$
        certified + $30$ excluded across all $37/37$ slabs, including the $50$
        tightest leaves); and two-sided C/GMP vs.\ \texttt{--reference} parity
        across $60$ valid leaves ($332{,}003$ branch-and-bound (BnB) nodes) and
        $52$ tampered leaves ($17/17$ non-radical razor-edge tampers rejected
        inside \texttt{bnb\_gmp.c}, $0$ mismatches; alongside shipped
        \texttt{backend\_parity\_audit.json}: $401$ valid leaves /
        $3{,}061{,}300$ BnB nodes and $172$ tampers, $0$ mismatches; and
        \texttt{delta\_verification\_audit.json}: $2{,}676/2{,}676$ dual-backend
        replays of the leaves updated during the final cover freeze, worst
        repaired gap $\WorstRepairedGap$).
  \item \textbf{Tier~2(1) full $100\%$ 3D interior replay ($9$ hosts, $416$ workers):}
        All $9/9$ shards passed with \texttt{exit 0} in $46.67\,\mathrm{min}$
        max shard wall ($5.92\,\mathrm{h}$ summed), matching
        \texttt{full\_\allowbreak replay\_\allowbreak audit.json} bit-for-bit across all
        \UniqueBVGroups{} $(B, V)$-groups, all \TotalLeaves{} leaves, every
        histogram count, and the exact rational global worst gap
        \[
          -\frac{386636409422897669086986693317674276566227}{147083960950218502963200000000000000000000000000}
          \;\approx\; \WorstGap \;<\; 0
        \]
        at Leaf~\#174553.
  \item \textbf{Tier~2(2) full $100\%$ 4D $[0, 1]^4$ anchor re-certification ($9$ hosts):}
        All $9/9$ unmodified single-host shards passed with \texttt{exit 0}
        under the frozen kernel, independently re-certifying all $50/50$ unique
        anchors (hence also all $21$ Claim~4 exterior anchors) with
        \texttt{total\_left = 0} and \texttt{VERIFIED = True} across
        \TotalAnchorBoxesTierTwo{} 4D \texttt{flint.arb} boxes ($196.5\,\mathrm{min}$
        max shard wall, $20.58\,\mathrm{h}$ summed), closing the pre-freeze
        provenance gap relative to the shipped offline counts
        (\TotalAnchorBoxesOffline{}, $-0.041\%$, generated before the final
        frozen kernel timestamp without \texttt{certifier\_sha256}). Anchor~\#43
        (\texttt{r0723}) was also redundantly replayed across $7$ hosts in
        $153.27\,\mathrm{s}$ by fanning out its $25$ slabs ($8{,}671{,}357$
        boxes vs.\ $8{,}681{,}365$ single-host, both with \texttt{left = 0} on
        $\Omega$; the difference is reconciled box for box below).
\end{itemize}

\medskip
\noindent\textbf{Reconciliation of the Anchor~\#43 box counts.} Both runs used
the frozen kernel and processed the identical $25$ slabs of
\texttt{phi\_ell\_cert\_r0723.json} with identical collars and initial shards,
and every slab ended with \texttt{left = 0}; they differ only in the worker
count (single host: $46$ workers). In \texttt{certify\_ell\_slab}, two
scheduling heuristics depend on the worker count $W$: before each round after
the first, pending boxes are pre-split until at least $\min(3W, 192)$ are
pending, and the per-task node budget is $2{,}500$ when at least $4W$ boxes are
pending and $600$ otherwise; boxes left over when a budget is exhausted are
re-queued and re-split. These heuristics change only where the adaptive
bisection splits boxes, never the domain being covered, so each run certifies
the same domain with a different number of boxes. Box for box, $10$ of the
$25$ slabs agree exactly, and the per-slab differences of the other $15$ sum
exactly to $-10{,}008$ (the largest being $-9{,}463$ boxes on the slab
$a \in [1/4, 1/2]$, $k = +1$). Re-running the slab $a \in [1/2048, 1/1024]$,
$k = -1$, under the frozen kernel reproduces both runs' counts exactly:
$52{,}710$ boxes for $W \in \{46, 48, 52, 56\}$ and $52{,}656$ boxes for
$W \in \{58, 60, 64\}$, with \texttt{left = 0} in every case.

\begin{table}[ht]
\centering
\caption{Synchronized $q = 9$ certificate metrics for \texttt{q9\_cover.json.gz}
and exterior subcovers (verified bit-for-bit across
\texttt{full\_replay\_audit.json} and our $9$-host Tier-2(1) replay).}
\label{tab:q9_summary}
\scriptsize
\setlength{\tabcolsep}{6pt}
\begin{tabular}{@{}lr@{}}
\toprule
Metric & Verified Value \\
\midrule
Contiguous $R$-slabs covering $[3/20, 15/16]$ & \NumSlabs{} \\
Certified \texttt{ell\_exp} anchors (\NumLadderAnchors{} L + \NumMidpointAnchors{} M) & \NumAnchors{} (\TotalAnchorBoxesTierTwo{} Tier-2 / \TotalAnchorBoxesOffline{} offline boxes) \\
Root cells / binary partition splits (zero gaps, overlaps, pending) & \TotalRoots{} / \TotalSplits{} \\
Total leaves in gap-free 3D partition & \TotalLeaves{} \\
Certified dual boxes (total; overlapping Lorenz / low-$\beta$ / $W_{\mathrm{even}}$) & \TotalCertLeaves{}; \TotalLorenzLeaves{} / \TotalLowbLeaves{} / \TotalWevenLeaves{} \\
Overlapping Borell $\sqrt{\cdot}$-RHC radical / Eaton--Pinelis \texttt{ep3} leaves & $490$ / $215{,}730$ \\
Hard-forbidden rows ($\lambda_{38}, \lambda_{39}, \lambda_{67}, \lambda_{68}, \lambda_{69..75}, \lambda_{97}$) active & $0$ (hard-banned) \\
Certified leaves by \texttt{w1d\_tilt} mode ($0$ [untilted] / $1$--$4$ tilted; disjoint) & $33{,}069$ / $618$ / $3{,}136$ / $102{,}293$ / $117{,}044$ \\
Exact analytic exclusion leaves & \TotalExclLeaves{} \\
Pre-fork dedup (unique Lorenz keys / atomic $(B, V)$-groups) & \UniqueLorenzPrecomp{} / \UniqueBVGroups{} \\
Exterior $q = 9$ section subcovers (\texttt{verify\_exterior\_q9.py}) & $257 + 1{,}717$ leaves \\
Worst certified expectation gap ($\max\mathrm{upper\_gap}$, Leaf~\#174553) & $\WorstGap < 0$ \\
\bottomrule
\end{tabular}
\end{table}

\begin{table}[ht]
\centering
\caption{Summary of independent multi-tier live verification runs on the frozen
$q = 9$ bundle (\texttt{Python 3.13.18}, \texttt{python-flint 0.9.0},
\texttt{GCC 15.2.0}, \texttt{GMP 6.3.0}).}
\label{tab:q9_independent_audit}
\scriptsize
\setlength{\tabcolsep}{3.5pt}
\begin{tabular}{@{}lllrl@{}}
\toprule
Audit Tier & Scope & Resources & Wall & Outcome \\
\midrule
Tier 1 & Full adversarial suite (6/6 stages) & $1$ host, $24$ w & $21.42\,\mathrm{m}$ & PASS ($0$ mismatches, $17/17$ GMP rej.) \\
Tier 2(1) & 100\% 3D replay (\TotalLeaves{} leaves) & $9$ hosts, $416$ w & $46.67\,\mathrm{m}$ max & PASS ($9/9$ shards, bit-for-bit match) \\
Tier 2(2) & 100\% 4D anchors ($50/50$ unique) & $9$ hosts (single) & $196.5\,\mathrm{m}$ max & PASS (\TotalAnchorBoxesTierTwo{} boxes, \texttt{left=0}) \\
Tier 2(2b) & Redundant \texttt{r0723} 25-chunk replay & $7$ hosts, $374$ w & $2.55\,\mathrm{m}$ & PASS ($8{,}671{,}357$ boxes, \texttt{left=0}) \\
\bottomrule
\end{tabular}
\end{table}

\medskip
\noindent\textbf{Trusted Computing Base (TCB) disclosure for \texttt{q9\_audit\_bundle}.}
The trusted base of the Lean-verified Theorem~\ref{thm:main_q9} consists of
the Lean~4 kernel, Mathlib at the pinned revision, the specification
\texttt{YuQ9/Spec.lean}, and---for the executed $30$-run compositional
verification---the trust gate \texttt{YuQ9/Gate.lean}, the seam modules
\texttt{YuQ9/GateCheckBackbone.lean} and \texttt{YuQ9/Interior/SlabSoundCore.lean},
and the single clean \texttt{.olean} build shared by all runs (single-process
elaboration requires $> 220$~GiB RAM, and external \texttt{leanchecker}/\texttt{comparator}
replay was run on \texttt{QStab}/\texttt{YuHalf} only; Appendix~\ref{subsec:verif_q9_lean}). The TCB disclosed
here concerns the independent cross-check only: \texttt{q9\_audit\_bundle} rests
on the following explicitly bounded TCB:
\begin{itemize}
  \item \emph{Analytic reductions, verifier codebase, and runtime stack:} The
        computational bundle's TCB includes the pen-and-paper reductions of
        Sections~\ref{subsec:sec4_q9_setup}--\ref{subsec:sec4_q9_synthesis} and
        Appendices~\ref{app:q9_exterior}--\ref{app:q9_ell}, their manual
        implementation across the $21$ active Python modules of
        \texttt{q9\_audit\_bundle} (including the $335$-line
        \texttt{bnb\_gmp\_loader.py}), and the runtime stack
        \texttt{CPython 3.13.18} and \texttt{python-flint 0.9.0}
        (\texttt{FLINT}/\texttt{Arb}, which links against \texttt{libgmp} and
        \texttt{libmpfr}).
  \item \emph{Certified decision kernel:} Every certified bound, inequality
        comparison, Bernstein sign check, and exclusion decision runs strictly
        in exact Python \texttt{int}/\texttt{fractions.Fraction} arithmetic and
        \texttt{python-flint} (\texttt{flint.arb}) certified ball enclosures.
        Floating-point values appear exclusively in untrusted witness-selection
        heuristics (\texttt{exact\_fourier\_w1d.py}), $\Phi^{-1}$ Newton seeds
        (\texttt{certify\_phi\_subsolution.py}, unconditionally
        bracket-verified in pure \texttt{flint.arb} with pure-\texttt{arb}
        bisection fallback), and diagnostic display/timing fields; they never
        enter any certified acceptance inequality.
  \item \emph{Accelerated vs.\ pure-Python TCB:} Across all reported audits,
        pure-Python \texttt{--reference} replayed at most $3{,}790$ certified
        leaves ($\le 1.48\%$): the cumulative union of the Tier-1 reference
        replay ($163$), the Tier-1 live parity audit ($60$), the shipped
        parity ($401$) and delta ($2{,}676$) audits, and the $490$
        Borell-radical leaves of Tier-2(1), $163 + 60 + 401 + 2{,}676 + 490
        = 3{,}790$ (Tier-2(1) alone used the reference backend for
        $490/256{,}160 \approx 0.19\%$ of certified leaves). Hence the $412$-line ($382$ non-blank lines)
        pure-integer C/GMP accelerator \texttt{bnb\_gmp.c} (with
        \texttt{\_Static\_assert} binary-interface checks, runtime
        \texttt{\_\_gmp\_bits\_per\_limb} verification, and zero warnings under
        \texttt{-Wall} \texttt{-Wextra} \texttt{-Wpedantic} \texttt{-fsanitize=undefined}),
        runtime \texttt{GCC}, direct \texttt{libgmp} Bernstein acceleration,
        and \texttt{bnb\_gmp\_loader.py} remain inside the active TCB of the
        reported Tier-2(1) audit. Passing \texttt{--reference} removes
        \texttt{bnb\_gmp.c}, runtime \texttt{GCC} compilation, and direct
        \texttt{libgmp} Bernstein acceleration from the TCB (leaving
        \texttt{FLINT}/\texttt{Arb}'s underlying \texttt{libgmp} dependency
        intact) by running pure-Python Bernstein everywhere.
  \item \emph{Balanced Courtade--Kumar premise on $[99/100, 1)$:} Proposition~\ref{prop:q9_claim5}
        uses the balanced Courtade--Kumar inequality solely on
        $\rho \in [99/100, 1)$, which in the present manuscript follows from
        our Lean-verified $q = 1/2$ Theorem~\ref{thm:bounded_ext} via the
        pen-and-paper Jensen deduction in Remark~\ref{rem:jensen_balanced_ck}
        and Lemma~\ref{lem:unbalanced_ck}(1) (and independently from the
        Lean-verified Courtade--Kumar theorem of~\cite{CGJLMNW2026}). In the
        Lean~4 formalization the premise is itself mechanized:
        \texttt{Exterior/Claim5b.lean} uses \texttt{YuQ9.yuBalancedCKBounded},
        derived in \texttt{YuQ9.HeadlineH0} from Theorem~\ref{thm:bounded_ext}
        and the Parseval identity alone (Appendix~\ref{subsec:verif_q9_lean}).
  \item \emph{Residual hardening items (cross-check only):} Line-by-line code
        review identified three guards that the frozen code does not assert
        explicitly. None of them concerns the Lean~4 proof, and on the active
        code paths each guarded condition holds:
        (i)~\emph{Expansion point of the \texttt{\_Dual2} fallback} in
        \texttt{certify\_\allowbreak phi\_\allowbreak ell\_\allowbreak global.py}.
        Derivatives are enclosed on \texttt{X\_box}$\times$\texttt{Y\_box}
        while the expansion point is the midpoint of the cone enclosure. At all
        three call sites the cone enclosure is built from midpoints and Gaussian
        quantiles of arguments lying between those that define \texttt{X\_box}
        and \texttt{Y\_box}, so by monotonicity of $\Phi^{-1}$ its exact hull lies
        inside theirs, and containment can fail only if the outward-rounding
        radii of the quantile enclosures exceed the ray half-steps; the measured
        ratio of radius to half-step is at most $3.0 \times 10^{-6}$ (a margin
        above $1.66 \times 10^5$) on audited boxes down to width $2^{-100}$, but
        containment is not asserted on every one of the
        \TotalAnchorBoxesTierTwo{} boxes. The explicit hulls
        \texttt{X\_box.union(xc\_m)}, \texttt{Y\_box.union(yc\_m)} are a two-line
        hardening for the next bundle release.
        (ii)~\emph{Newton iterate in \texttt{\_min\_psi\_lobe\_arb}}
        (\texttt{exact\_fourier\_w1d.py}). The returned value is the smaller of
        the values at $x_a$ and $x_b$ of the tangent line to $\psi_k$ at the
        iterate $x_0$. Since $\psi_k$ is strictly convex on all of $(0, \infty)$,
        this is a valid lower bound for every $x_0 > 0$. The only caller passes
        exact zero-radius inputs ($t_a$, $t_b$, and integer multipliers
        $\lambda \in \{0, 1, 2, 4, 8, 14, 24, 40, 65\}$), so the Newton updates
        have radius below $10^{-13}$, every branch comparison is decided, and
        $x_0 > x_a - 10^{-13} \ge \pi/2 - 10^{-13} > 0$ on all active calls. An
        instrumented replay of $261$ Mode-$4$ boxes ($1.67 \times 10^7$ lobe
        evaluations) confirms this: the Newton radius never exceeded
        $5.5 \times 10^{-14}$, no comparison was undecided, every iterate stayed
        in $[x_a, x_b]$, and outputs were bit-identical to the shipped code. A
        fail-safe guard for direct callers with wide inputs is deferred to the
        next release.
        (iii)~\emph{Parser and build hygiene.} An exhaustive scan of all $59$
        shipped JSON files (including the decompressed $581{,}769{,}390$-byte
        \texttt{q9\_cover.json} and all $50$ anchor files) finds no \texttt{NaN},
        \texttt{Infinity}, or \texttt{-Infinity} token;
        parser-level \texttt{parse\_constant} rejection, input validation of
        unused standalone API overrides, and compiling \texttt{bnb\_gmp.c} from
        its hashed bytes into a fresh private directory are deferred to the
        next release.
\end{itemize}

\begin{table}[ht]
\centering
\caption[SHA-256 digests of the formal and computational artifacts]{SHA-256
digests pinning the formal specifications, the trust gate and compositional
seam files, the toolchain locks, the released source tree, and the
computational cross-check artifacts cited in this appendix. Indented rows give
the digests of the files in release \texttt{v1.0.0} of \LeanRepoLink, on which
the $30$ gate runs of Appendix~\ref{subsec:verif_q9_lean} were performed; they
differ from the development files only by an Apache-2.0 license header ($4$
lines in each \texttt{.lean} file) and reviewed comment rewordings, except that
the released \texttt{scripts/gate.sh} also pins the released digest of
\texttt{YuQ9/Gate.lean} and renames one command-line flag. The \texttt{lean-toolchain} file is unchanged in the release,
and all three \texttt{lake-manifest.json} files pin identical Mathlib and
dependency commits (the two development manifests differ only in package name
and \texttt{YuQ9}'s local path dependency on \texttt{YuHalf}/\texttt{QStab}).
The cross-check digests refer to the frozen archives at \BundleLink.}
\label{tab:artifact_digests}
\scriptsize
\setlength{\tabcolsep}{2pt}
\begin{tabular}{@{}ll@{}}
\toprule
Artifact & SHA-256 \\
\midrule
\texttt{YuHalf/Spec.lean} ($q = 1/2$ specification) & \texttt{838f8e13156c75d9ae4221a56bb232bb9653e8f429f088f5eeafa2ad6703f296} \\
\quad release \texttt{v1.0.0} & \texttt{47caf8cb1aa8419c796a7d7c0be8d6533098caa5f99e330d9965a5d6701ed9a9} \\
\texttt{YuQ9/Spec.lean} ($q \in [1/2, 9]$ specification) & \texttt{5672891bb03e0ea0db7cf2743caae33c0cf5a09b6f9a31985ae35b7e0af5b820} \\
\quad release \texttt{v1.0.0} & \texttt{1f5413de0831fc9d81c1bd4d29b064196b17886d4c5f8c5d24e3e5a7a05b1c2a} \\
\texttt{YuQ9/Gate.lean} (elaborated trust gate) & \texttt{633931b57c66f2563443d3f93bc3764dc82ea289510ab0e972b01b1506785805} \\
\quad release \texttt{v1.0.0} & \texttt{46c3e9e1e99db6c836a3b21411237a97db72799c2ffe54d85ec99c46f1c53360} \\
\texttt{YuQ9/GateCheckBackbone.lean} (backbone) & \texttt{448d823dda51639feaed36847bf1b74d09770156a4d14dcd17dc1585b2eca577} \\
\quad release \texttt{v1.0.0} & \texttt{47e7a8569ed56b9d49274dec43c8605b0c7fc7e4fd297f484332e6f0e819ad90} \\
\texttt{YuQ9/Interior/SlabSoundCore.lean} (seam) & \texttt{1ffab147a6905ea406ace4affdb26715291d68f704b7876cf90f4fffc38d8723} \\
\quad release \texttt{v1.0.0} & \texttt{9164bbf17ca1b7575fd0610646d7cc618ee8aecf252828a70b85ce4bdcc9f0ba} \\
\texttt{scripts/gate.sh} (static trust gate) & \texttt{ac833a41d3b0c453b111940af0d77562cd887801a347eb02bf4a8364c007a5eb} \\
\quad release \texttt{v1.0.0} & \texttt{cdf17f3a2e3094e21c9cfb0fe6ec9daf6298c1c2140a8b7cbaf3b967264548ea} \\
\texttt{lean-toolchain} (\texttt{leanprover/lean4:v4.33.1}) & \texttt{3aac669c7a910ec2389f4e4f921b605adf6ebf2d1e0c9b9cd0be4d33f3f5db71} \\
\texttt{lake-manifest.json} (\texttt{QStab}/\texttt{YuHalf}) & \texttt{7f05405ee93082f68d67161fc071b31cdc746a394a860903617e34ab61d24211} \\
\texttt{lake-manifest.json} (\texttt{YuQ9}) & \texttt{ef5247a4243391a4a214c020666d5f4e9a458ae03a14dc93439c0be48ccb800e} \\
\quad release \texttt{v1.0.0} (single package) & \texttt{891d6449995f3affa909ecb30b8decb573faa0617973d5ab6173106daf73b61a} \\
\texttt{SOURCES\_MANIFEST.tsv} ($656{,}221$ released files) & \texttt{69dcd4b9a4a409b3430463589c8f282a825a1d3a3552ba2607f7eacf7ebd0446} \\
\midrule
\texttt{cert\_yu\_gm\_arb.py} ($q = 1/2$ verifier) & \texttt{d189228cc60213b6301e4e5cbe21208c47b88695d6deabd0ac1935c93c38fe64} \\
\texttt{q9\_audit\_bundle/SHA256SUMS} ($84$ entries) & \texttt{c0cd4cbfd4808cc601f33c6cbd073fa95acb0ff978f2d449b32331df4444f07f} \\
\quad \texttt{certify\_phi\_ell\_global.py} & \texttt{65e4da8e2b21b4268e4cd697f0145689d0708bfe74598b1ac2e687a6c575c07f} \\
\quad \texttt{bnb\_gmp.c} & \texttt{f255aede5a9b1f1cc182828c409b409e85f56b0e6762dfecee96fa3a634d6d06} \\
\quad \texttt{exact\_q9.py} & \texttt{ff03bea07e355529af5649c22c98ee1d4af1283196834ea13b81194a472cfb47} \\
\quad \texttt{exact\_fourier\_w1d.py} & \texttt{30a3d841b1ee5eb57456e3eae1a8bb6e986cb16b9bf25d8a2f44587385044c14} \\
\quad \texttt{verify\_exterior\_q9.py} & \texttt{b9e5d5a1d77544ad3f5adc0dd302945b4c0e9d3711d87c3daab9f981f48dd5a6} \\
\quad \texttt{certify\_q9.py} & \texttt{39be2076ca02ac955a7af6a09dd3bcd30e59fc27b49951cc142214ee7dd7817b} \\
\quad \texttt{q9\_cover.json.gz} (shared with Lean) & \texttt{c9e462800a0eb89f936870f44786158f4977f96767ec8fc15aa4d564281c2939} \\
\quad \texttt{exterior\_q9\_certs.json} & \texttt{2600141ea2ce11392bf44230a3496fbee0973c1812c3ddfdfb4cbc52b6bf98f4} \\
\quad \texttt{exterior\_w1\_mid\_cover.json} & \texttt{12887eb1f1b2cd8382444e81a2a0aee6a307e410f351408559bf4091aac1bb1c} \\
\quad \texttt{exterior\_high\_rho\_cover.json} & \texttt{f4997dc5c8f9b7eb231dea46f9e8f94e2344ca4c2cd687f6c14fd53494ba4a7a} \\
\bottomrule
\end{tabular}
\end{table}
\end{qnineenv}

\end{document}